%% file: 261207_Manuscript.tex
\documentclass[preprint,12pt,3p,nopreprintline]{elsarticle}
\input{supports/initialize_command.tex}

\graphicspath{{./figures/}}
\biboptions{sort&compress}
\usepackage{pdflscape}
\usepackage{fix-cm}

\journal{Applied Thermal Engineering}

\begin{document}
\newgeometry{margin=2.54cm}
\setlength{\emergencystretch}{3em}

\begin{frontmatter}
\clearpage

\title{A connectivity-aware multiscale framework for thermal design of TPMS lattice structures}

\author[cair]{Thoi V. Duong}
\ead{thoi.dv@vinuni.edu.vn}
\author[cair,ugent]{Kim Q. Tran}
\ead{kim.tq@vinuni.edu.vn}
\author[utd]{Nandika Anne Dsouza}
\ead{nandika.dsouza@utdallas.edu}
\author[cair,haui]{Tien-Dat Hoang\corref{cor}}
\ead{dat.ht@vinuni.edu.vn}
\author[utd]{Dong Qian}
\ead{dong.qian@utdallas.edu}
\author[cair,vinuni]{H. Nguyen-Xuan\corref{cor}}
\ead{hung.nx2@vinuni.edu.vn}
\cortext[cor]{Corresponding authors}
\address[cair]{Center for AI Research, VinUniversity, Ho Chi Minh City, Viet Nam}
\address[ugent]{Soete Laboratory, Department of Electromechanical, Systems and Metal Engineering, Faculty of Engineering and Architecture, Ghent University, Belgium}
\address[utd]{Department of Mechanical Engineering, University of Texas at Dallas, Richardson, TX, 75080, USA}
\address[haui]{School of Mechanical and Automotive Engineering (SMAE), Hanoi University of Industry, Hanoi, Viet Nam}
\address[vinuni]{College of Engineering and Computer Science, VinUniversity, Hanoi, Viet Nam}   
\begin{abstract}
Triply periodic minimal surface (TPMS) lattices offer smooth walls well suited to additive manufacturing and lightweight thermal structures. However, component-scale thermal design remains hindered by the cost of resolving individual pores and by conductivity models limited to a few topologies and densities. This paper adapts a unified homogenization framework, originally developed for TPMS elasticity, to steady and transient solid-phase heat conduction. Effective conductivity is computed by voxel-based finite element analysis (FEA) with automated checks of density, cubic symmetry and grid convergence. A percolation formula bounded by the Hashin--Shtrikman (HS) upper bound is then fitted, using critical densities extracted from geometry. Applied to $78$ architectures ($26$ TPMS types in Sheet, Network and Reverse-network forms) over relative densities $\rho^* \in [0.05, 1]$, the fits use two to eight coefficients and achieve $R^2 \ge 0.9993$. Network and Reverse-network lattices stop conducting below critical densities up to $0.489$, whereas all Sheet lattices remain connected. Normalized diffusivity and effusivity follow in closed form, and at $\rho^* = 0.50$, Sheet OCTO (O) reaches $97.3\%$ and $98.6\%$ of their HS bounds. Coupled with NURBS-based isogeometric analysis (IGA), the formulas reproduce pore-resolved conduction temperatures within $0.59\%$ using $512$--$1024$ degrees of freedom. In a cylinder heated for $40$\,min at $\rho^* = 0.50$, Sheet cores stay within $12.13^\circ$C of each other, whereas Reverse-network cores spread over $56.56^\circ$C. For equal-mass graded Sheet-O cores, axial grading increases the steady temperature drop by up to $28.6\%$, while placing the dense end against the heated base lowers the transient base temperature by $38.26^\circ$C compared with the reversed gradient.
\end{abstract}

\end{frontmatter}

\section{Introduction}
\label{sec: Intro}

Thermal management in power electronics, electric-vehicle battery packs and aerospace thermal protection relies on lightweight structures tailored to local heat flux \citep{Nafis21_AdditiveManufacturing, Xu24_ThermologyMechanical}. Metal additive manufacturing allows solid substrates to be replaced by cellular materials that support loads at a fraction of the mass \citep{AlKetan19_MultifunctionalMechanical}. The removal of material reduces both the volumetric heat capacity and the effective conductivity. Under a prescribed heat flux, this reduction can raise transient temperatures \citep{Fan22_ThermalConductivity, Qureshi22_EffectPorosity}. Moreover, solving every pore of a component in a finite element mesh is computationally expensive \citep{Huang24_MultiscaleTopology, Chiodi26_ExperimentalNumerical}. Component-scale models that capture steady and transient solid conduction without meshing individual pores are therefore a necessary starting point.

Triply periodic minimal surfaces (TPMS) are surfaces of zero mean curvature that repeat in three directions. In engineering practice, they are approximated by implicit nodal functions \citep{Daynes24_IsotropicCellular}. Compared with stochastic foams and strut-based lattices \citep{Gibson97_CellularSolids}, TPMS lattices have smooth walls without sharp nodal junctions. This geometry reduces stress concentrations and makes them largely self-supporting during additive manufacturing \citep{AlKetan19_MultifunctionalMechanical}. Their thermal conductivity has also been measured on parts produced by laser powder bed fusion \citep{CatchpoleSmith19_ThermalConductivity, Selo20_OnTheThermal}. A single implicit function yields three solid constructions. Sheet lattices thicken the minimal surface into a wall, whereas Network and Reverse-network lattices fill one of the two sub-domains separated by the surface. Effective conductivity varies with pore geometry and relative density $\rho^*$, which is the solid volume fraction \citep{Abueidda16_EffectiveConductivities}. For the Gyroid, unit-cell homogenization yields a higher conductivity in the Sheet form than in the Network form \citep{Modrek22_OptimizationPorous}. Recent studies have related effective conductivity to path tortuosity \citep{Bartlett25_RelatingTortuosity, Wu26_ThermalTortuosity} and tuned transient heat flow by anisotropic cell rescaling \citep{Molteni26_TuningEffective}. Others have compared periodic and stochastic minimal-surface lattices \citep{Abubaker26_EffectiveElastic} or applied TPMS lattices as lightweight thermal insulators \citep{Zhou23_EffectiveThermal}. Even so, it remains unclear which TPMS types and solid constructions maintain a continuous conduction path at low density and at what threshold that path breaks.

Homogenization avoids meshing the pores by computing effective properties over a representative volume element (RVE) with periodic boundary conditions \citep{Torquato02_RandomHeterogeneous, Hage24_EffectiveThermal}. For two-phase materials, the Hashin--Shtrikman (HS) bounds limit the attainable conductivity \citep{Hashin62_VariationalApproach}. Bicontinuous microstructures bounded by the Schwarz P and D minimal surfaces are known to be optimal for simultaneous heat and electrical transport \citep{Torquato03_OptimalDesign}. Finite element homogenization \citep{Andreassen14_CompositeMaterial} and compact voxel-based codes \citep{Dong19_149Line} compute the effective conductivity matrix $\mathbf{K}^H$ of implicit unit cells. Lattice Boltzmann simulations and effective-medium percolation models provide alternative estimates for porous media \citep{Ghanbarian16_ThermalConductivity, Qin20_LatticeBoltzmann, Wang21_PredictionEffective}. From such RVE data, earlier works fitted an exponential law to the Gyroid \citep{Modrek22_OptimizationPorous}, built Kriging metamodels \citep{Huang24_MultiscaleTopology} and derived cross-property relations between stiffness and conductivity \citep{Wang25_CrossProperty}. Lattice Monte Carlo (LMC) simulations over $\rho^* \in [0.095, 0.299]$ also led to a linear law, $k/k_s \approx 0.7012\rho^*$ \citep{Fiedler25_LatticeMonteCarlo}. Whether these simple laws remain valid across the full density range, or hold for skeletal lattices that pinch off at low density, has not been established.

At the component scale, TPMS lattices have been used as uniform and graded fillers in phase-change materials \citep{Qureshi22_EffectPorosity} and as cold-plate inserts for battery cooling \citep{Cheung25_ThermoMechanical}. Unlike steady conduction, the transient response depends on both effective conductivity and volumetric heat capacity. Together, these quantities determine the thermal diffusivity, which sets the rate of heat spreading inside the solid and the thermal effusivity, which controls heat absorption at a heated boundary. Standard $C^0$ finite elements require faceted approximations of curved boundaries \citep{Liu20_HighOrder, Yan25_PolyhedralScaledBoundary}. By contrast, isogeometric analysis (IGA) based on non-uniform rational B-splines (NURBS) \citep{Hughes05_IsogeometricAnalysis, Cottrell09_IsogeometricAnalysis} represents curved bodies exactly and achieves higher continuity across elements. Thermal IGA has been applied to level-set topology optimization \citep{Jahangiry19_CombinationIGA}, boundary element methods \citep{Gumus22_IsogeometricNURBS}, conduction in curved ducts \citep{ZainalAbidin25_TrigonometricBezier} and graded thermal meta-structures \citep{Jansari22_DesignMetamaterial, Jansari25_DesignThermal}. In addition, functionally graded TPMS (FG-TPMS) beams and plates have been analyzed using higher-order and size-dependent IGA formulations \citep{Viet21_FreeVibration, NguyenXuan23_FGTPMS, Nguyen24_RefinedQuasi3D, PhungVan24_SmallDependent, Tang24_Isogeometric3D}. When homogenized properties are used in transient simulations, the heat capacity must also be scaled by the solid fraction, though this step is not always stated explicitly.

Three gaps emerge from this review. Firstly, the combined effects of TPMS type, solid construction (Sheet, Network, or Reverse-network), relative density and connectivity on effective conductivity have not been mapped with a single consistent procedure. Secondly, existing fits do not capture at once the nonlinearity across the full density range, the critical density where skeletal paths break and the asymmetry between Network and Reverse-network lattices. Thirdly, little attention has been paid to how TPMS type and axial density grading trade steady resistance against transient heating at a fixed thermal mass. These points matter directly in thermal design. Critical densities set the minimum usable density for each lattice, closed-form laws enable fast component-scale prediction and diffusivity and effusivity explain why equal-mass graded cores respond differently under steady and transient loads.

The homogenization procedure of this work builds on the unified framework developed by the authors for the elastic properties of TPMS \citep{Tran26_UnifiedHomogenization}, which consists of geometric pre-processing, homogenization and formulation. Here, the geometric pre-processing is reused directly, while homogenization and formulation are adapted to heat conduction. The resulting two-step procedure covers $78$ architectures ($26$ TPMS types in Sheet, Network and Reverse-network forms) over $\rho^* \in [0.05, 1]$. It is coupled with trivariate NURBS-based IGA, in which volumetric heat capacity scales with the solid fraction. Specifically, this study builds a conductivity database for the $78$ architectures and fits an HS-bounded percolation formula to each. It also derives closed-form thermal diffusivity and effusivity and compares them with HS bounds. Next, the steady and transient IGA solvers are verified against analytical solutions and pore-resolved conduction data from the literature. Finally, the $78$ architectures and equal-mass FG-TPMS cores are evaluated in heated cylindrical demonstrators. Throughout this work, heat transfer is restricted to solid-phase conduction with non-conducting voids and outer-surface convection, without pore fluid flow, radiation or device-level experimental testing. \Cref{sec: Methodology} details the TPMS construction, homogenization procedure and IGA formulation. \Cref{sec: Homogenization_Results} presents the fitted formulas, transient descriptors, solver verification and cylinder demonstrators. \Cref{sec: Conclusion} summarizes the conclusions.

\section{Methodology}
\label{sec: Methodology}

This section describes the computational procedure from the TPMS cell to the component-scale thermal analysis. \Cref{subsec: FG-TPMS} defines the $26$ TPMS types and their three solid constructions. \Cref{subsec: Homogenization} presents the two-step procedure that computes the effective conductivity and fits it with a closed-form formula. \Cref{subsec: IGA} presents the NURBS-based IGA formulation for steady and transient conduction with a volume-averaged heat capacity.

\subsection{Mathematical representation of TPMS architectures}
\label{subsec: FG-TPMS}

A TPMS is represented implicitly as the zero level set of a periodic function, $f(\mathbf{x}) = 0$, with $\mathbf{x} = (x, y, z) \in \mathbb{R}^3$. For a cubic unit cell of side $a$, the dimensionless coordinates are $X = 2\pi x / a$, $Y = 2\pi y / a$ and $Z = 2\pi z / a$. This work considers $26$ TPMS types, from the classical Primitive, Diamond, Gyroid, Neovius and I-WP surfaces to surfaces of higher genus such as Fischer--Koch S, C(Y), Lidinoid, Karcher, PMY and Split-P. Their implicit functions and Sheet unit cells are listed in \Cref{tab:master_tpms_database} (\labelcref{appx: TPMS_formulas}).

Three solid constructions are obtained from the same function $f$ through a level-set parameter $t$, each written as $\phi(\mathbf{x}; t) \le 0$ as in \citet{Tran26_UnifiedHomogenization}:
\begin{itemize}
    \item \textbf{Sheet-based TPMS:} the solid is the wall between the two level sets $f = \pm t$,
    \begin{equation}
        \Omega_{\text{solid}}^{\text{Sheet}} = \left\{ \mathbf{x} \in \Omega \;\middle|\; -t \le f(\mathbf{x}) \le t \right\} \iff \phi(\mathbf{x}; t) = (f(\mathbf{x}) + t)(f(\mathbf{x}) - t) \le 0,
        \label{eq:sheet_def}
    \end{equation}
    where $t \in [0, \max |f(\mathbf{x})|]$ controls the wall thickness and hence the relative density.
    \item \textbf{Network-based TPMS:} the solid fills the sub-domain below the level $t$,
    \begin{equation}
        \Omega_{\text{solid}}^{\text{Net}} = \left\{ \mathbf{x} \in \Omega \;\middle|\; f(\mathbf{x}) \le t \right\} \iff \phi(\mathbf{x}; t) = f(\mathbf{x}) - t \le 0.
        \label{eq:net_def}
    \end{equation}
    \item \textbf{Reverse-network-based TPMS:} the solid fills the complementary sub-domain above the level $t$,
    \begin{equation}
        \Omega_{\text{solid}}^{\text{RevNet}} = \left\{ \mathbf{x} \in \Omega \;\middle|\; f(\mathbf{x}) \ge t \right\} \iff \phi(\mathbf{x}; t) = t - f(\mathbf{x}) \le 0.
        \label{eq:revnet_def}
    \end{equation}
\end{itemize}
For the Network and Reverse-network constructions, $t \in [\min f(\mathbf{x}), \max f(\mathbf{x})]$. The relative density $\rho^*$ is the volume fraction of solid in the cell of volume $V = a^3$:
\begin{equation}
    \rho^* = \frac{1}{V} \int_{\Omega} \mathcal{I}_{\text{solid}}(\mathbf{x}) \, \mathrm{d}V, \quad \mathcal{I}_{\text{solid}}(\mathbf{x}) = \begin{cases} 1, & \mathbf{x} \in \Omega_{\text{solid}} \\ 0, & \mathbf{x} \notin \Omega_{\text{solid}} \end{cases}.
    \label{eq:RD_def}
\end{equation}

\begin{figure}[!ht]
    \centering
    \begin{subfigure}[b]{0.86\textwidth}
        \centering
        \includegraphics[width=\textwidth]{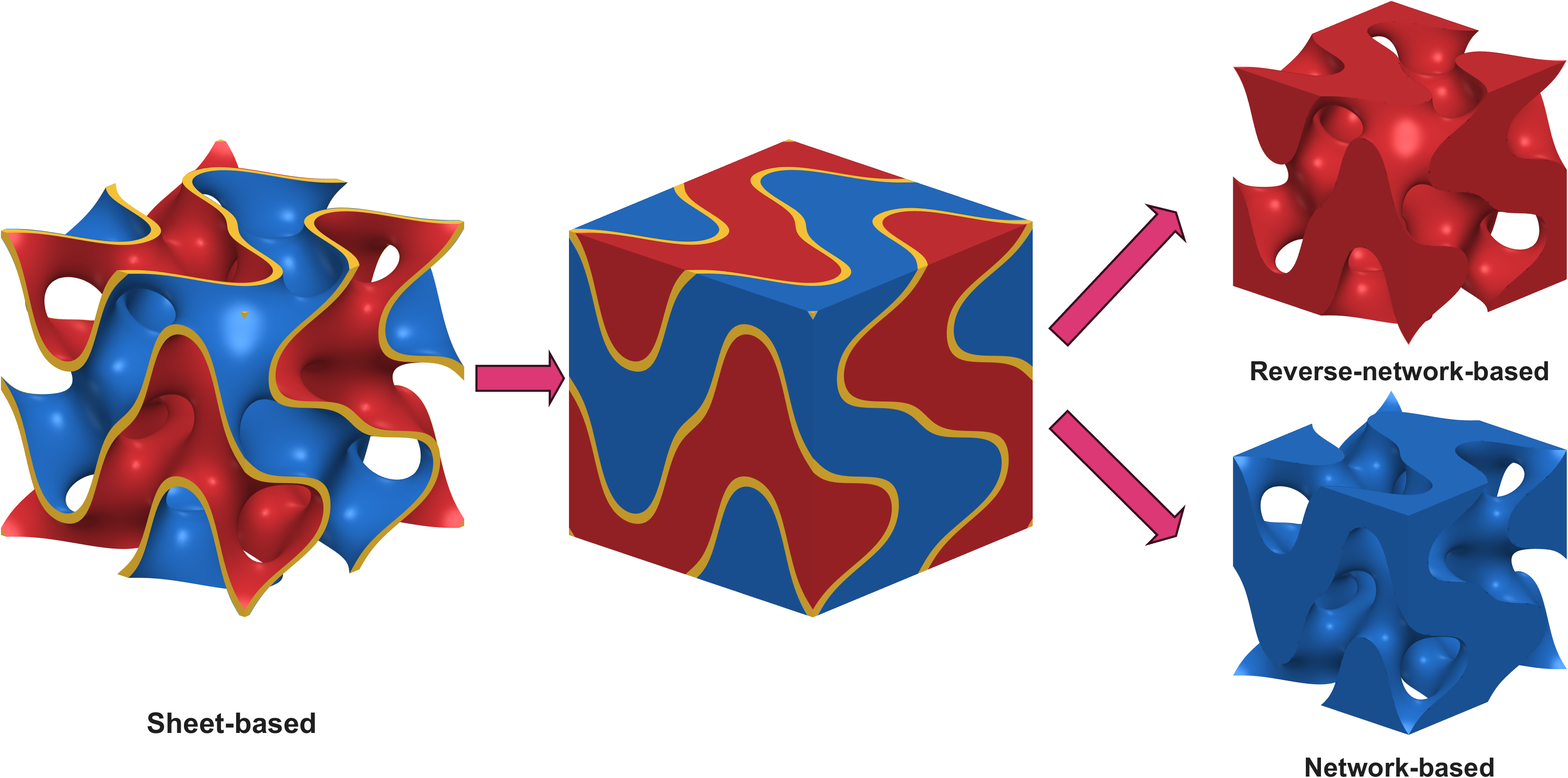}
        \caption{Balanced surface: Fischer--Koch~$\text{S}$ (congruent $50.0\% / 50.0\%$ complementary partitioning at $f = 0$).}
        \label{fig:tpms_balanced_s}
    \end{subfigure}
    \\[3mm]
    \begin{subfigure}[b]{0.86\textwidth}
        \centering
        \includegraphics[width=\textwidth]{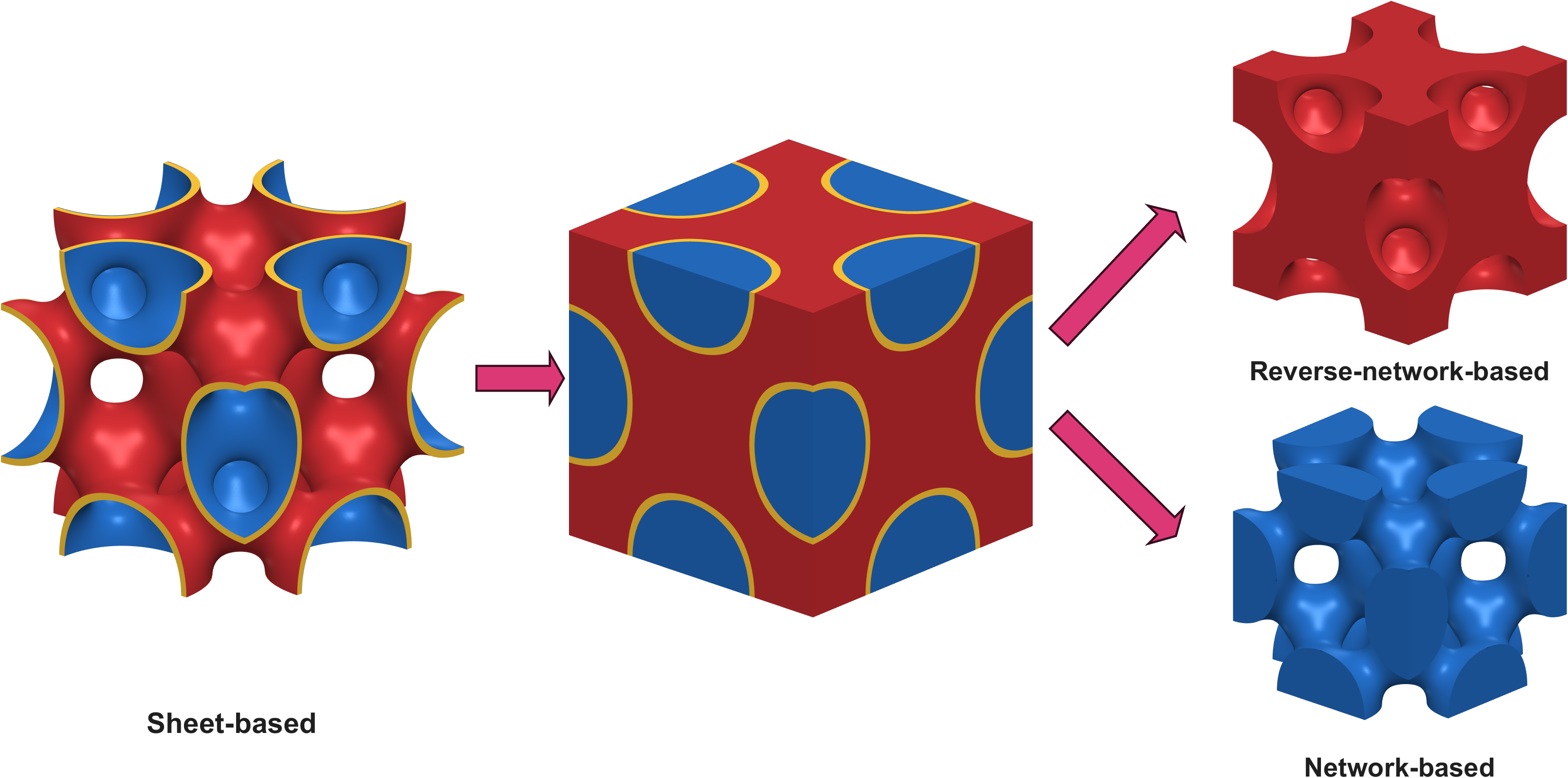}
        \caption{Unbalanced surface: $\text{FRD}$ (asymmetric $46.5\% / 53.5\%$ complementary partitioning at $f = 0$).}
        \label{fig:tpms_unbalanced_frd}
    \end{subfigure}
    \caption{Decomposition of the unit cell by a TPMS into Sheet ($-t \le f \le t$, gold band with blue and red faces), Reverse-network ($f \ge 0$, red) and Network ($f \le 0$, blue) solids: (a) balanced Fischer--Koch~$\text{S}$ surface and (b) unbalanced $\text{FRD}$ surface.}
    \label{fig:tpms_topology_partitioning}
\end{figure}

Whether the Network and Reverse-network lattices of a TPMS type behave alike depends on the symmetry of $f$ about its zero level set (\Cref{fig:tpms_topology_partitioning}). For a balanced surface such as Fischer--Koch~$\text{S}$ (\Cref{fig:tpms_balanced_s}), the two sub-domains separated by $f = 0$ are congruent and each fills $50.0\%$ of the cell. As a result, the Network and Reverse-network lattices share identical effective properties. For an unbalanced surface such as $\text{FRD}$ (\Cref{fig:tpms_unbalanced_frd}), the two sub-domains have unequal volumes at $t = 0$, occupying $46.5\%$ for the Network and $53.5\%$ for the Reverse-network. They also differ in strut and throat geometry as well as the critical density at which conduction breaks. In both balanced and unbalanced cases, the Sheet lattice forms a continuous wall around the surface (the gold band in \Cref{fig:tpms_topology_partitioning}).

\subsection{Two-step homogenization and formulation of the effective conductivity}
\label{subsec: Homogenization}

\begin{figure}[ht!]
    \centering
    \includegraphics[width=\textwidth,height=0.6\textheight,keepaspectratio]{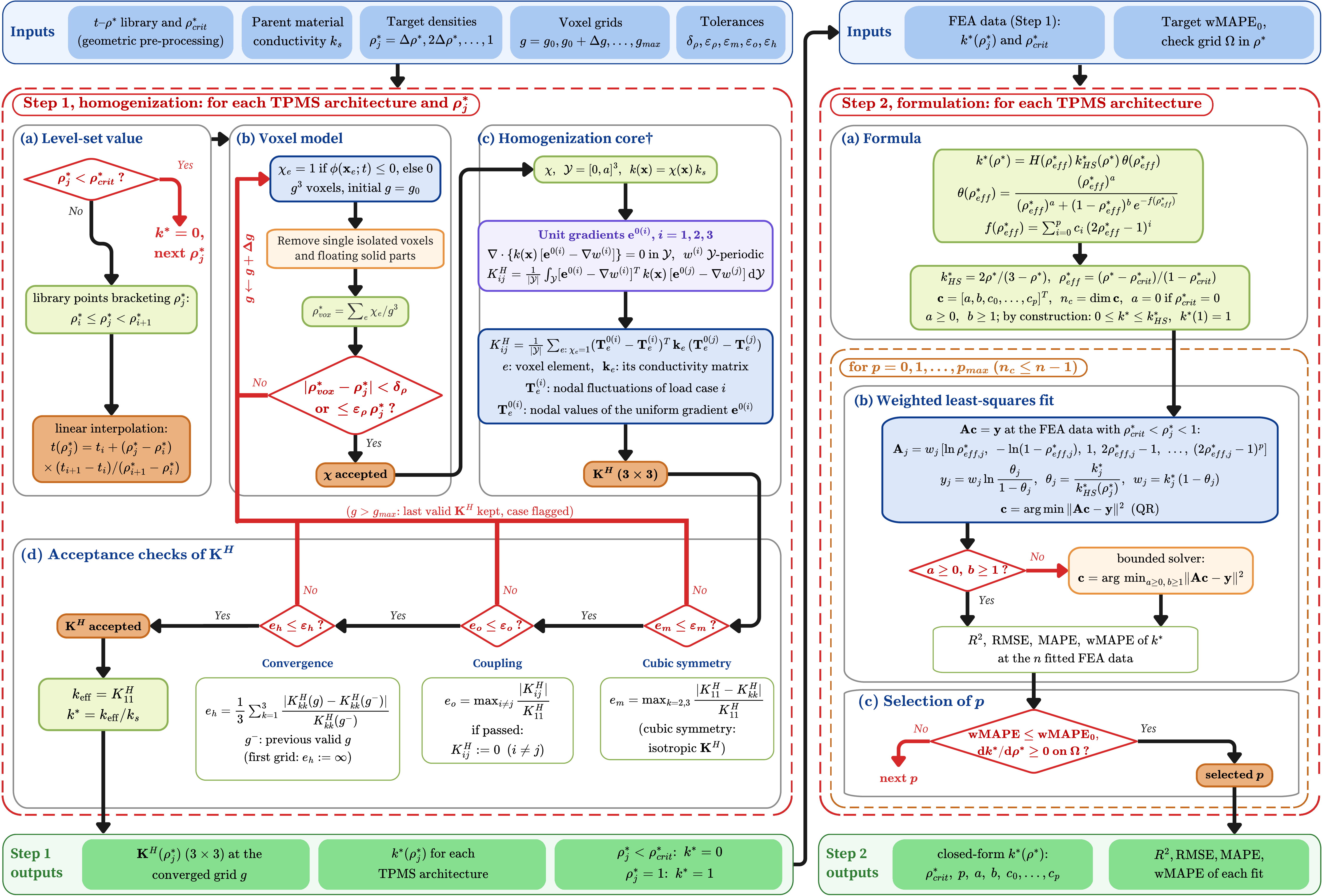}
    \caption{Two-step procedure for the effective conductivity of TPMS architectures. The $t$--$\rho^*$ library and the critical density $\rho^*_{crit}$ come from the geometric pre-processing of the unified framework of \citet{Tran26_UnifiedHomogenization}. Step 1, homogenization: for each architecture and target density, (a) level-set value, (b) voxel model checked against the target density, (c) homogenization core and (d) acceptance checks of $\mathbf{K}^H$, with grid refinement until all checks are passed. Step 2, formulation: for each architecture, (a) formula, (b) weighted least-squares fit and (c) selection of $p$. $^\dagger$FEA core of \citet{Dong19_149Line}. In this work: $k_s = 1$; $\Delta\rho^* = 0.05$, i.e., $\rho^*_j = 0.05, 0.10, \dots, 1$; $g_0 = 40$, $\Delta g = 10$ and $g_{max} = 500$; $\delta_\rho = 0.003$, $\varepsilon_\rho = 1\%$, $\varepsilon_m = 1\%$, $\varepsilon_o = 5\%$ and $\varepsilon_h = 1\%$; $\text{wMAPE}_0 = 1\%$; $\Omega$: $\rho^* = 0, 0.002, 0.004, \dots, 1$, refined by decades towards $0$, $\rho^*_{crit}$ and $1$; $p_{max}$: the highest order with $n_c \le n - 1$; bounded solver: interior-point method with tolerance $10^{-12}$.}
    \label{fig: flowchart conductivity}
\end{figure}

The effective conductivity of each TPMS architecture is computed using the procedure in \Cref{fig: flowchart conductivity}, which adapts the unified homogenization framework of \citet{Tran26_UnifiedHomogenization}. That framework was originally developed for the elastic properties of Sheet TPMS in three stages: geometric pre-processing, homogenization processing and formulation post-processing. Because geometric pre-processing depends only on the cell shape, its outputs are reused here unchanged. Homogenization and formulation are adapted to heat conduction, forming a two-step workflow of homogenization (Step 1) and formulation (Step 2). Following \citet{Tran26_UnifiedHomogenization}, each step is divided into substeps (1a), (1b) and so forth. Inputs appear at the top of \Cref{fig: flowchart conductivity}, per-case operations lie inside the dashed loop, outputs appear at the bottom and the parameter settings are given in the caption. Every substep ends with a quantitative criterion so that all $78$ architectures are evaluated uniformly and any failing case is flagged rather than accepted silently.

\textit{Geometric pre-processing.} For each TPMS type and solid construction, the geometric pre-processing of \citet{Tran26_UnifiedHomogenization} sweeps the level-set parameter over $n_t = 1001$ equally spaced values $t_i$. It computes the relative density $\rho^*(t_i)$ from the triangulated boundary volume to avoid voxel staircase errors and checks on a voxel grid whether the solid connects across opposite faces of the cell. This yields two inputs for the present study: the $t$--$\rho^*$ library and the critical density $\rho^*_{crit}$, defined as the highest density where the solid remains disconnected across the cell (denoted $\rho^*_{crit,solid}$ in \citet{Tran26_UnifiedHomogenization}). Below $\rho^*_{crit}$, no continuous solid path links opposite faces, so the effective conductivity is zero. In the present database, $\rho^*_{crit} = 0$ for all $26$ Sheet lattices.

\textit{Step 1: Homogenization.} The inputs to Step 1 are the $t$--$\rho^*$ library, $\rho^*_{crit}$, the parent conductivity $k_s$, the target densities $\rho^*_j = \Delta\rho^*, 2\Delta\rho^*, \dots, 1$, the voxel grids $g = g_0, g_0 + \Delta g, \dots, g_{max}$ and the acceptance tolerances. Since the cell problem is linear in $k_s$, the computation sets $k_s = 1$ and the normalized conductivity $k^* = k_{\mathrm{eff}}/k_s$ holds for any isotropic solid phase. With $\Delta\rho^* = 0.05$, each architecture is evaluated at $20$ densities between $0.05$ and $1$, giving $1560$ cases in total. The grid search uses $g_0 = 40$, $\Delta g = 10$ and $g_{max} = 500$, passing each case through four substeps.

\textit{Substep 1a: Level-set value.} If $\rho^*_j < \rho^*_{crit}$, the cell is not solved and $k^* = 0$. At $\rho^*_j = 1$, the cell is solid and $k^* = 1$. For intermediate densities, $t(\rho^*_j)$ is found by linear interpolation between the two library entries bracketing $\rho^*_j$.

\begin{figure}[ht!]
    \centering
    \includegraphics[width=0.75\textwidth]{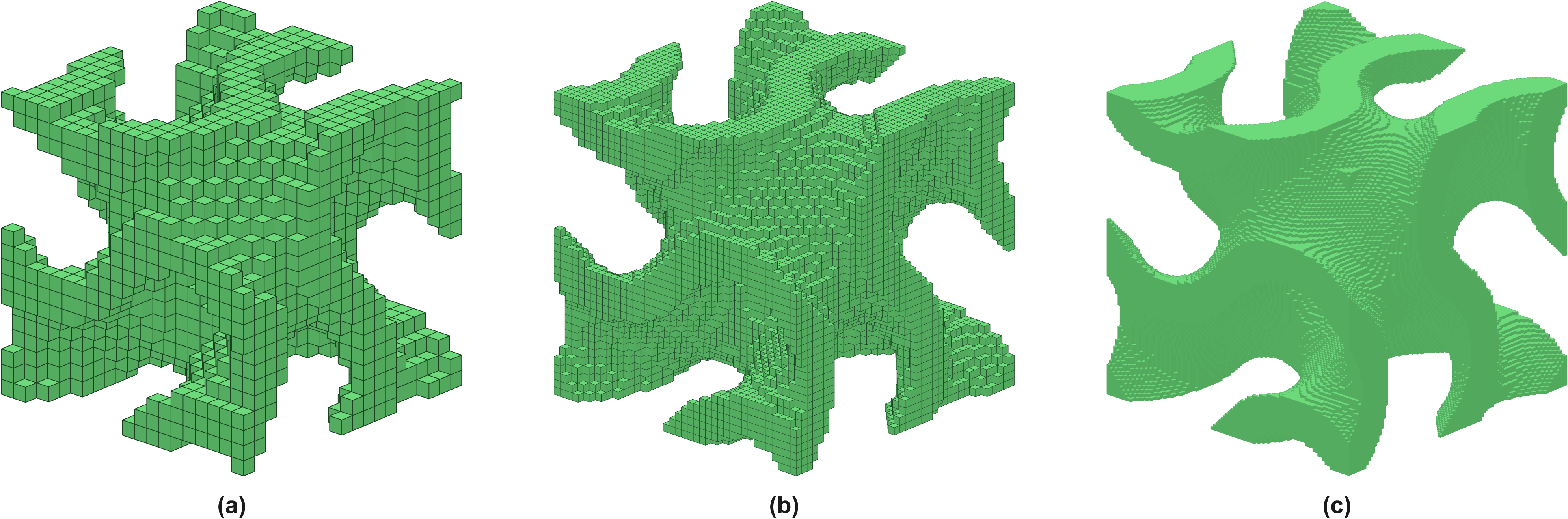}
    \caption{Voxel models of a Sheet Gyroid cell ($\rho^* = 0.35$) on grids of (a) $20^3$, (b) $40^3$ and (c) $100^3$ voxels. The $20^3$ grid only illustrates the staircase error and is coarser than the grids used in this work.}
    \label{fig:gyroid_voxel_mesh_refinement}
\end{figure}

\textit{Substep 1b: Voxel model.} The unit cell is discretized into $g^3$ cubic voxels. Voxel $e$ is assigned to the solid phase ($\chi_e = 1$) if $\phi(\mathbf{x}_e; t) \le 0$ at its centre $\mathbf{x}_e$ (\Cref{eq:sheet_def,eq:net_def,eq:revnet_def}), ensuring exact periodicity. Isolated single solid voxels with no face neighbours are removed. Floating solid fragments disconnected from their periodic images cannot transfer heat across the cell and are also removed. All periodically connected components are retained, including separate interpenetrating networks in double-network lattices. Two solid voxels count as connected when they share a face, edge, or corner (including across opposite cell faces), since those voxels share FEA nodes in (1c). The mesh is accepted when its voxel density $\rho^*_{vox} = \sum_e \chi_e / g^3$ satisfies $|\rho^*_{vox} - \rho^*_j| < \delta_\rho$ or $|\rho^*_{vox} - \rho^*_j| \le \varepsilon_\rho \, \rho^*_j$, with $\delta_\rho = 0.003$ and $\varepsilon_\rho = 1\%$. Otherwise, the mesh is refined by $g \leftarrow g + \Delta g$. The absolute check controls low densities where relative tolerances would demand overly fine grids, while the relative check controls high densities. \Cref{fig:gyroid_voxel_mesh_refinement} illustrates three voxel meshes of a Sheet Gyroid cell.

\textit{Substep 1c: Homogenization core.} The voxel model defines the conductivity field $k(\mathbf{x}) = \chi(\mathbf{x})\, k_s$ over the unit cell $\mathcal{Y}$, with non-conducting voids. At the macroscale, conduction obeys Fourier's law,
\begin{equation}
    \mathbf{q} = -\mathbf{K}^H \nabla \bar{T},
    \label{eq:Fourier_macro}
\end{equation}
where $\mathbf{q}$ is the macroscopic heat flux, $\nabla \bar{T}$ is the macroscopic temperature gradient and $\mathbf{K}^H$ is the $3 \times 3$ effective conductivity matrix. For each of the three unit macroscopic gradients $\mathbf{e}^{0(i)}$, $i = 1, 2, 3$, i.e., the columns of the $3 \times 3$ identity matrix, a $\mathcal{Y}$-periodic temperature fluctuation $w^{(i)}$ is found from the cell problem
\begin{equation}
    \nabla \cdot \left\{ k(\mathbf{x}) \left[ \mathbf{e}^{0(i)} - \nabla w^{(i)} \right] \right\} = 0 \quad \text{in } \mathcal{Y}, \qquad w^{(i)} \ \mathcal{Y}\text{-periodic},
    \label{eq:cell_problem}
\end{equation}
and the effective conductivities are the volume averages of the corresponding energies \citep{Andreassen14_CompositeMaterial, Dong19_149Line}:
\begin{equation}
    K^H_{ij} = \frac{1}{|\mathcal{Y}|} \int_{\mathcal{Y}} \left[ \mathbf{e}^{0(i)} - \nabla w^{(i)} \right]^T k(\mathbf{x}) \left[ \mathbf{e}^{0(j)} - \nabla w^{(j)} \right] \mathrm{d}\mathcal{Y}, \qquad i, j = 1, 2, 3.
    \label{eq:KH_continuous}
\end{equation}

As in \citet{Tran26_UnifiedHomogenization}, the core is a modified version of the FEA code of \citet{Dong19_149Line}, here written for conduction. Each voxel is one 8-node trilinear hexahedral element, so that the element conductivity matrix
\begin{equation}
    \mathbf{k}_e = \int_{\Omega_e} k_s \, (\nabla \mathbf{N})^T (\nabla \mathbf{N}) \, \mathrm{d}\Omega_e,
    \label{eq:element_matrices}
\end{equation}
with the trilinear shape functions $\mathbf{N}$, is identical for all elements and is computed once with $3 \times 3 \times 3$ Gauss points. Void elements are not assembled and periodicity is imposed by assigning the same degree of freedom to the nodes on opposite faces of the cell. Since the temperature fluctuation is defined up to a constant on each solid part, one node of each part, i.e., of each set of elements linked through shared nodes, is fixed. The three load cases are solved with a sparse direct solver, with the preconditioned conjugate gradient method (incomplete Cholesky preconditioner, relative tolerance $10^{-10}$, at most $2000$ iterations) as a fallback when the direct solver exceeds the available memory. \Cref{eq:KH_continuous} is then evaluated element by element as
\begin{equation}
    K^H_{ij} = \frac{1}{|\mathcal{Y}|} \sum_{e:\, \chi_e = 1} \left( \mathbf{T}_e^{0(i)} - \mathbf{T}_e^{(i)} \right)^T \mathbf{k}_e \left( \mathbf{T}_e^{0(j)} - \mathbf{T}_e^{(j)} \right),
    \label{eq:KH_energy_formula}
\end{equation}
where $\mathbf{T}_e^{(i)}$ collects the eight nodal fluctuations of element $e$ in load case $i$ and $\mathbf{T}_e^{0(i)}$ the nodal temperatures that produce the uniform gradient $\mathbf{e}^{0(i)}$ in the element.

\textit{Substep 1d: Acceptance checks of $\mathbf{K}^H$.} A computed matrix is accepted only if it passes three checks in sequence. Since a cubic-symmetric cell has an isotropic conductivity, the cubic-symmetry check requires equal diagonal terms,
\begin{equation}
    e_m = \max_{k = 2, 3} \frac{|K^H_{11} - K^H_{kk}|}{K^H_{11}} \le \varepsilon_m,
    \label{eq:cubic_gate}
\end{equation}
the coupling check requires negligible off-diagonal terms,
\begin{equation}
    e_o = \max_{i \ne j} \frac{|K^H_{ij}|}{K^H_{11}} \le \varepsilon_o,
    \label{eq:coupling_gate}
\end{equation}
after which these terms are set to zero and the convergence check compares the diagonal with that obtained on the previous valid grid $g^-$,
\begin{equation}
    e_h = \frac{1}{3} \sum_{k=1}^{3} \frac{\left| K^H_{kk}(g) - K^H_{kk}(g^-) \right|}{K^H_{kk}(g^-)} \le \varepsilon_h,
    \label{eq:convergence_gate}
\end{equation}
where $e_h$ is set to infinity on the first valid grid, so that at least two grids are always compared. In this work, $\varepsilon_m = 1\%$, $\varepsilon_o = 5\%$ and $\varepsilon_h = 1\%$, as in \citet{Tran26_UnifiedHomogenization}. If any check fails, the grid is refined and the procedure returns to (1b), so that thin walls at low density automatically receive finer grids than thick walls at high density. When all checks are passed, the effective conductivity is $k_{\mathrm{eff}} = K^H_{11}$ and $k^* = k_{\mathrm{eff}}/k_s$. If no grid up to $g_{max}$ satisfies the checks, the last valid matrix is kept and the case is flagged. The output of Step 1 is the set of FEA values $k^*(\rho^*_j)$ of each architecture, together with the grid on which each of them was accepted.

\textit{Step 2: Formulation.} The second step turns the FEA data of each architecture into a closed-form expression. Its inputs are the values $k^*(\rho^*_j)$ of Step 1 and the critical density $\rho^*_{crit}$ of the geometric pre-processing.

\textit{Substep 2a: Formula.} The formula is constructed from the bounds and limits that the conductivity must satisfy. Since the voids do not conduct, the effective conductivity of any arrangement of the solid phase is non-negative and does not exceed the Voigt bound $k^* \le \rho^*$, which corresponds to solid layers parallel to the heat flux. For a two-phase material with an isotropic effective conductivity, which includes all cubic-symmetric cells, the HS upper bound \citep{Hashin62_VariationalApproach} is tighter,
\begin{equation}
\label{eq: k HS}
    k^*(\rho^*) \le k^*_{HS}(\rho^*) = \frac{2\rho^*}{3 - \rho^*} \le \rho^*,
\end{equation}
and is the tightest bound based solely on solid fraction and isotropy. The corresponding lower bound vanishes when voids are non-conducting. The HS upper bound holds for every TPMS architecture in this study because conductivity is a second-order tensor, which is isotropic for cubic symmetry. By contrast, the fourth-order elasticity tensor of a cubic cell is anisotropic, so isotropic HS bounds do not strictly apply to its directional moduli. Earlier elastic results from \citet{Tran26_UnifiedHomogenization} across $26$ Sheet TPMS with $\nu_s = 0.20$--$0.40$ show that axial Young's modulus $E^*$ exceeds its HS bound by up to $25\%$ and shear modulus $G^*$ by up to $2\%$. Only the bulk modulus $K^*$ stays within $1\%$ of its HS bound, while all three normalized moduli remain below the Voigt bound $\rho^*$.

A physical conductivity formula must therefore satisfy four conditions: (i) $0 \le k^* \le k^*_{HS}$ at all densities, (ii) $k^*(1) = 1$ with finite slope at full density, (iii) $k^* = 0$ where the solid is disconnected across the cell and (iv) monotonic increase with density. Direct polynomial or power-law fits to $k^*$ do not enforce these properties and can violate the HS bound between sampled points. Because the FEA data of Step 1 lie between zero and $k^*_{HS}$ (\labelcref{appx: homo_figures}), we express $k^*$ as the HS bound multiplied by a percolation factor $\theta \in [0, 1]$. This factor gives the fraction of the HS bound reached by each lattice and automatically enforces condition (i). Step 1 also showed that Network and Reverse-network lattices lose connectivity across opposite faces below $\rho^*_{crit}$, where $k^* = 0$ (Substep 1a). 

Introducing a Heaviside step at the critical density enforces condition (iii). Combining these terms yields the HS-scaled log-logistic percolation formula
\begin{equation}
\label{eq: k*}
    k^*(\rho^*) = H\left(\rho^*_{eff}\right) \cdot k^*_{HS}(\rho^*) \cdot \theta\left(\rho^*_{eff}\right), \qquad \rho^*_{eff} = \frac{\rho^* - \rho^*_{crit}}{1 - \rho^*_{crit}},
\end{equation}
where $H(\cdot)$ is the Heaviside function, so that $k^* = 0$ for $\rho^* \le \rho^*_{crit}$, as required by condition (iii) and $\rho^*_{eff}$ is the normalized density, which maps the conducting range $\rho^*_{crit} < \rho^* \le 1$ of each architecture onto $(0, 1]$. 

The percolation factor is thus defined on the same interval for all architectures, with the onset of conduction at $\rho^*_{eff} = 0$ and the fully solid cell at $\rho^*_{eff} = 1$. It is a log-logistic function of $\rho^*_{eff}$,
\begin{equation}
\label{eq: theta explicit}
    \theta\left(\rho^*_{eff}\right) = \frac{(\rho^*_{eff})^a}{(\rho^*_{eff})^a + (1 - \rho^*_{eff})^b \, e^{-f(\rho^*_{eff})}}, \qquad f\left(\rho^*_{eff}\right) = \sum_{i=0}^{p} c_i \left(2\rho^*_{eff} - 1\right)^i,
\end{equation}
where $a$ and $b$ are exponents and $f$ is a polynomial of order $p$ in $2\rho^*_{eff} - 1 \in [-1, 1]$ with coefficients $c_0, \dots, c_p$. When $p = 0$, \Cref{eq: theta explicit} reduces to the rational percolation form $(\rho^*_{eff})^a / [(\rho^*_{eff})^a + c(1 - \rho^*_{eff})^b]$ with $c = e^{-c_0}$. Higher polynomial orders adjust the interior curve shape without altering the endpoints.

The formula meets conditions (i)--(iii) by construction. Since $0 \le \theta \le 1$, the bound $0 \le k^* \le k^*_{HS}$ holds at all densities. With $b > 0$, $\theta \to 1$ as $\rho^* \to 1$, giving $k^*(1) = 1$. Setting $b \ge 1$ ensures a finite slope $\mathrm{d}k^*/\mathrm{d}\rho^*$ at $\rho^* = 1$. Near a positive critical density, $\theta \approx e^{f(0)} (\rho^*_{eff})^a$, so $k^*$ grows as a power law with $a \ge 0$ as in percolation theory. When $\rho^*_{crit} = 0$, as in all Sheet lattices and two Reverse-network lattices, the solid remains connected down to $\rho^* \to 0$. Its low-density conductivity is therefore linear, $k^* \approx \tfrac{2}{3}\,\theta(0)\,\rho^*$, where $\theta(0) = 1/[1 + e^{-f(0)}]$. Choosing $a > 0$ would make $k^*$ decay faster than $\rho^*$, contradicting the FEA data where $k^*/k^*_{HS} \in [0.42, 0.96]$ at $\rho^* = 0.05$. Accordingly, $a = 0$ is fixed whenever $\rho^*_{crit} = 0$. The formula then uses $n_c = p + 2$ coefficients ($b, c_0, \dots, c_p$), compared with $n_c = p + 3$ when $\rho^*_{crit} > 0$. Taking $\rho^*_{crit}$ from geometric pre-processing rather than fitting it preserves its physical meaning. Condition (iv) holds automatically for $p = 0$ since $\theta$ increases monotonically with $\rho^*_{eff}$. For $p \ge 1$, $f$ could introduce local decreases, so monotonicity is verified directly in Substep 2c.

\Cref{eq: theta explicit} is nonlinear in $a$, $b$ and $c_0, \dots, c_p$ and so is its logarithm. Fitting it directly to the FEA data would therefore require an iterative nonlinear least-squares solver, whose result depends on an initial guess and on the convergence of the iterations. The logit of $\theta$, i.e., the logarithm of the odds $\theta/(1 - \theta)$, removes this nonlinearity:
\begin{equation}
\label{eq: theta}
    \ln \frac{\theta}{1 - \theta} = a \ln \rho^*_{eff} - b \ln\left(1 - \rho^*_{eff}\right) + f\left(\rho^*_{eff}\right),
\end{equation}
which is linear in all coefficients. Since the logit maps $(0, 1)$ onto the entire real line, every coefficient set yields an admissible $\theta$. The coefficients therefore follow in a single exact linear least-squares step (Substep 2b), without iterations or an initial guess. A similar log-space transformation was used for elastic TPMS properties in \citet{Tran26_UnifiedHomogenization}, allowing candidate formulas of all types to be fitted efficiently.

\textit{Substep 2b: Weighted least-squares fit.} Since \Cref{eq: theta} is linear in $a$, $b$ and $c_0, \dots, c_p$, the coefficient vector $\mathbf{c} = [a, b, c_0, \dots, c_p]^T$ follows from a linear least-squares problem. Each of the $n$ FEA points with $\rho^*_{crit} < \rho^*_j < 1$ gives the factor $\theta_j = k^*_j / k^*_{HS}(\rho^*_j)$ and one row of the system $\mathbf{A}\mathbf{c} = \mathbf{y}$,
\begin{equation}
\label{eq: theta rows}
\begin{aligned}
    &w_j \left[ a \ln \rho^*_{eff,j} - b \ln\left(1 - \rho^*_{eff,j}\right) + \sum_{i=0}^{p} c_i \left(2\rho^*_{eff,j} - 1\right)^i \right] = w_j \ln \frac{\theta_j}{1 - \theta_j}, \\
    &w_j = k^*_j \left(1 - \theta_j\right),
\end{aligned}
\end{equation}
where $\rho^*_{eff,j}$ is the normalized density of point $j$ and the term with $a$ is omitted when $\rho^*_{crit} = 0$. The weights $w_j$ make the fit minimize the errors in $k^*$ rather than in the logit. Without them, least squares would minimize the logit residuals $r_j = L_j - \hat{L}_j$, where $L_j = \ln[\theta_j/(1 - \theta_j)]$ and $\hat{L}_j$ is the right-hand side of \Cref{eq: theta} at $\rho^*_{eff,j}$. Because the logit tends to $-\infty$ as $\theta \to 0$ and to $+\infty$ as $\theta \to 1$, small errors in $k^*$ near $0$ (just above $\rho^*_{crit}$) or near $1$ (near the HS bound) produce large residuals $r_j$. Those few points would then dominate the fit. Since $\theta = 1/(1 + e^{-L})$ gives $\mathrm{d}\theta/\mathrm{d}L = \theta(1 - \theta)$ and $k^* = k^*_{HS}\,\theta$ above $\rho^*_{crit}$, a small residual $r_j$ corresponds to the error in $k^*$
\begin{equation}
\label{eq: weight}
    k^*_j - \hat{k}^*_j \approx \left.\frac{\mathrm{d}k^*}{\mathrm{d}L}\right|_j r_j = k^*_{HS}(\rho^*_j)\,\theta_j \left(1 - \theta_j\right) r_j = k^*_j \left(1 - \theta_j\right) r_j = w_j\, r_j,
\end{equation}
where $\hat{k}^*_j$ is the value of \Cref{eq: k*} at $\rho^*_j$. Multiplying row $j$ by $w_j$ turns its residual into the first-order error in $k^*_j$. Thus, the weighted linear solve minimizes $\sum_j (k^*_j - \hat{k}^*_j)^2$ like a nonlinear fit while keeping an exact closed-form solution. The point at $\rho^* = 1$ is excluded because $k^*(1) = 1$ holds identically. The weighted system is solved via QR decomposition. If $a \ge 0$ or $b \ge 1$ is violated, the system is re-solved with bound-constrained linear least squares and retained only if those bounds hold. Fit accuracy over the $n$ points is measured using the coefficient of determination $R^2$, root-mean-square error (RMSE), mean absolute percentage error (MAPE) and weighted MAPE (wMAPE),
\begin{equation}
\begin{gathered}
    R^2 = 1 - \frac{\sum_{j=1}^{n} \left( k^*_j - \hat{k}^*_j \right)^2}{\sum_{j=1}^{n} \left( k^*_j - \bar{k}^* \right)^2}, \qquad
    \text{RMSE} = \sqrt{\frac{1}{n - n_c} \sum_{j=1}^{n} \left( k^*_j - \hat{k}^*_j \right)^2}, \\
    \text{MAPE} = \frac{1}{n} \sum_{j=1}^{n} \frac{\left| k^*_j - \hat{k}^*_j \right|}{k^*_j}, \qquad
    \text{wMAPE} = \frac{\sum_{j=1}^{n} \left| k^*_j - \hat{k}^*_j \right|}{\sum_{j=1}^{n} k^*_j},
\end{gathered}
    \label{eq:fit_metrics}
\end{equation}
where $\bar{k}^* = \frac{1}{n} \sum_{j=1}^{n} k^*_j$ is the mean of the FEA values.

\textit{Substep 2c: Selection of $p$.} Substep 2b is evaluated for $p = 0, 1, \dots, p_{max}$, where $p_{max}$ is the highest order satisfying $n_c \le n - 1$. We select the lowest order $p$ that satisfies two checks: monotonicity ($\mathrm{d}k^*/\mathrm{d}\rho^* \ge 0$ across consecutive points on a check grid $\Omega$) and accuracy ($\text{wMAPE} \le \text{wMAPE}_0$). This keeps the formula compact with the fewest required coefficients. Among the metrics in \Cref{eq:fit_metrics}, wMAPE is chosen for model selection for clear reasons. First, $R^2$ measures errors relative to the total data spread, which is wide because $k^*$ spans nearly $0$ to $1$. As a result, $R^2$ remains near one even for rough fits and cannot separate polynomial orders well. Second, RMSE is an absolute error dominated by high-density conductivities, so a single RMSE target would be loose for low-conducting lattices and overly strict for high-conducting ones. Third, MAPE weights all points equally. Just above $\rho^*_{crit}$, small conductivities turn tiny absolute errors into large percentage errors, which would force high polynomial orders simply to fit a few near-threshold points. By contrast, wMAPE normalizes the mean absolute error by the mean conductivity. It stays dimensionless and comparable across architectures, yet weights errors by $k^*$ in line with Substep 2b so near-zero values do not skew the order selection. A target $\text{wMAPE}_0$ ensures the average error does not exceed $\text{wMAPE}_0$ of the architecture's mean conductivity. Here, $\text{wMAPE}_0 = 1\%$ and $\Omega$ spans $\rho^* = 0, 0.002, 0.004, \dots, 1$ with decade refinement near $0$, $\rho^*_{crit}$ and $1$. If no order met the target, the lowest-wMAPE admissible fit would be retained, though every architecture met $\text{wMAPE} \le 1\%$ here. Step 2 outputs $\rho^*_{crit}$, order $p$, exponents $a$ and $b$, coefficients $c_0, \dots, c_p$ in \Cref{eq: k*,eq: theta explicit} and the fit metrics for each architecture.

\subsection{NURBS-based 3D isogeometric analysis for thermal conduction}
\label{subsec: IGA}

Isogeometric Analysis (IGA) adopts B-splines or Non-Uniform Rational B-Splines (NURBS) as basis functions for both exact geometric modeling and field approximations \citep{Hughes05_IsogeometricAnalysis, Cottrell09_IsogeometricAnalysis}. A 3D NURBS solid $\Omega \subset \mathbb{R}^3$ is parameterized over the parametric domain $\hat{\Omega} = [0, 1]^3$ using knot vectors $\Xi = \{\xi_1, \dots, \xi_{n+p+1}\}$, $\mathcal{H} = \{\eta_1, \dots, \eta_{m+q+1}\}$ and $\mathcal{Z} = \{\zeta_1, \dots, \zeta_{l+r+1}\}$ of polynomial degrees $p, q, r$.

The univariate B-spline basis functions $N_{i,p}(\xi)$ are constructed recursively via the Cox-de Boor formula:
\begin{equation}
    N_{i,0}(\xi) = \begin{cases} 1, & \xi_i \le \xi < \xi_{i+1} \\ 0, & \text{otherwise} \end{cases}
    \label{eq:cox_de_boor_0}
\end{equation}
\begin{equation}
    N_{i,p}(\xi) = \frac{\xi - \xi_i}{\xi_{i+p} - \xi_i} N_{i,p-1}(\xi) + \frac{\xi_{i+p+1} - \xi}{\xi_{i+p+1} - \xi_{i+1}} N_{i+1,p-1}(\xi)
    \label{eq:cox_de_boor_p}
\end{equation}

The 3D trivariate NURBS basis functions $R_{i,j,k}^{p,q,r}(\xi, \eta, \zeta)$ are defined by weighting the tensor-product B-spline functions:
\begin{equation}
    R_{i,j,k}^{p,q,r}(\xi, \eta, \zeta) = \frac{N_{i,p}(\xi) N_{j,q}(\eta) N_{k,r}(\zeta) w_{i,j,k}}{\sum_{\hat{i}=1}^n \sum_{\hat{j}=1}^m \sum_{\hat{k}=1}^l N_{\hat{i},p}(\xi) N_{\hat{j},q}(\eta) N_{\hat{k},r}(\zeta) w_{\hat{i},\hat{j},\hat{k}}}
    \label{eq:NURBS_basis_3D}
\end{equation}
where $w_{i,j,k}$ are the projective weights. The physical coordinates $\mathbf{x}$ and the temperature field $T(\mathbf{x}, t)$ are discretized using the same basis:
\begin{equation}
    \mathbf{x}(\xi, \eta, \zeta) = \sum_{A=1}^{N_{\text{cp}}} R_A(\xi, \eta, \zeta) \mathbf{P}_A, \quad T(\mathbf{x}, t) = \sum_{A=1}^{N_{\text{cp}}} R_A(\xi, \eta, \zeta) \hat{T}_A(t)
    \label{eq:IGA_field_approx}
\end{equation}
where $\mathbf{P}_A \in \mathbb{R}^3$ are the control points, $\hat{T}_A(t)$ are the control point temperature degrees of freedom and $N_{\text{cp}} = n \times m \times l$ is the total number of control points.

At the component scale, the temperature $T(\mathbf{x}, t)$ in a domain $\Omega$ with boundary $\partial \Omega = \Gamma_D \cup \Gamma_N$ satisfies
\begin{equation}
    (\rho c_p)_{\text{eff}}(\mathbf{x}) \frac{\partial T}{\partial t} - \nabla \cdot \left( \mathbf{K}^H(\mathbf{x}) \nabla T \right) = Q(\mathbf{x}, t) \quad \text{in } \Omega,
    \label{eq:transient_PDE}
\end{equation}
with $T = \bar{T}$ on $\Gamma_D$, the prescribed heat flux $-\left( \mathbf{K}^H \nabla T \right) \cdot \mathbf{n} = \bar{q}$ on $\Gamma_N$ and the initial condition $T(\mathbf{x}, 0) = T_0(\mathbf{x})$. Here, $Q$ is a volumetric heat source and $\mathbf{K}^H(\mathbf{x}) = k_s\, k^*(\rho^*(\mathbf{x}))\, \mathbf{I}$ is given by \Cref{eq: k*} at the local relative density.

The volumetric heat capacity $(\rho c_p)_{\text{eff}}$ must also be homogenized. Unlike the conductivity, which depends on the topology and the tortuosity of the solid, it is an additive quantity, given by the volume average of the two phases:
\begin{equation}
    (\rho c_p)_{\text{eff}}(\mathbf{x}) = \rho^*(\mathbf{x}) \rho_s c_{p,s} + (1 - \rho^*(\mathbf{x})) \rho_{\text{void}} c_{p,\text{void}},
    \label{eq:effective_heat_capacity_full}
\end{equation}
where $\rho_s$ and $c_{p,s}$ are the mass density and specific heat of the parent material. The voids of TPMS components are usually filled with air, vacuum or an inert gas, whose volumetric heat capacity (about $1.2 \times 10^3$~J/(m$^3\cdot$K) for air) is three orders of magnitude lower than that of metals (about $3.45 \times 10^6$~J/(m$^3\cdot$K) for copper and $2.43 \times 10^6$~J/(m$^3\cdot$K) for aluminum). Neglecting the heat stored in the voids gives
\begin{equation}
    (\rho c_p)_{\text{eff}}(\mathbf{x}) \approx \rho^*(\mathbf{x}) \rho_s c_{p,s}.
    \label{eq:effective_heat_capacity_approx}
\end{equation}

\Cref{eq:effective_heat_capacity_approx} is a volume average and does not follow from the conductivity homogenization of \Cref{subsec: Homogenization}. If the heat capacity of the parent material were used without the factor $\rho^*(\mathbf{x})$, the thermal inertia of porous regions would be overestimated and the characteristic response time $\tau \propto (\rho c_p)_{\text{eff}} L^2 / k_{\text{eff}}$ would be too long.

Applying the Galerkin method yields the semi-discrete matrix system:
\begin{equation}
    \mathbf{M} \frac{\mathrm{d}\hat{\mathbf{T}}}{\mathrm{d}t} + \mathbf{K}_{\text{th}} \hat{\mathbf{T}} = \mathbf{F}_{\text{th}}
    \label{eq:semi_discrete_system}
\end{equation}
where the thermal capacity matrix $\mathbf{M}$, thermal conductivity matrix $\mathbf{K}_{\text{th}}$ and heat load vector $\mathbf{F}_{\text{th}}$ are evaluated at Gauss quadrature points in the physical domain:
\begin{equation}
    M_{AB} = \int_{\Omega} (\rho c_p)_{\text{eff}}(\mathbf{x}) R_A R_B \, \mathrm{d}\Omega = \int_{\Omega} {\rho^*(\mathbf{x})} \rho_s c_{p,s} R_A R_B \, \mathrm{d}\Omega
    \label{eq:IGA_M_matrix}
\end{equation}
\begin{equation}
    (K_{\text{th}})_{AB} = \int_{\Omega} (\nabla R_A)^T \mathbf{K}^H(\mathbf{x}) (\nabla R_B) \, \mathrm{d}\Omega
    \label{eq:IGA_K_matrix}
\end{equation}
\begin{equation}
    F_{\text{th}, A} = \int_{\Omega} R_A Q \, \mathrm{d}\Omega - \int_{\Gamma_N} R_A \bar{q} \, \mathrm{d}\Gamma
    \label{eq:IGA_F_vector}
\end{equation}

For steady-state conduction ($\partial T / \partial t = 0$), \Cref{eq:semi_discrete_system} reduces to $\mathbf{K}_{\text{th}} \hat{\mathbf{T}} = \mathbf{F}_{\text{th}}$. For transient analysis, the generalized midpoint rule (with parameter $\beta \in [0, 1]$, where $\beta = 1$ denotes the backward Euler scheme) is implemented:
\begin{equation}
    \left( \mathbf{M} + \beta \Delta t \mathbf{K}_{\text{th}} \right) \hat{\mathbf{T}}_{n+1} = \left( \mathbf{M} - (1 - \beta) \Delta t \mathbf{K}_{\text{th}} \right) \hat{\mathbf{T}}_n + \Delta t \left( \beta \mathbf{F}_{n+1} + (1 - \beta) \mathbf{F}_n \right)
    \label{eq:time_stepping_scheme}
\end{equation}

\section{Results and discussion}
\label{sec: Homogenization_Results}

This section presents the results in four parts. \Cref{subsec: res_homogenization_scaling} presents the conductivity database and the critical densities of the $78$ architectures, the fitted formulas and their comparison with the literature and the resulting diffusivity and effusivity. \Cref{sec: IGA_Verification} verifies the IGA solver against analytical solutions and pore-resolved results. \Cref{subsec: cylinder_78_tpms_all} compares the $78$ architectures in a heated cylinder under steady and transient conditions and \Cref{subsec: fg_tpms} studies functionally graded cores of equal mass.

\subsection{Effective conductivity of the 78 TPMS architectures}
\label{subsec: res_homogenization_scaling}

\subsubsection{Conductivity database and critical densities}
\label{subsec: res_database}

The normalized effective conductivity $k^* = k_{\text{eff}}/k_s$ of all $78$ architectures is plotted against $\rho^* \in [0.05, 1]$ in \Cref{fig:appx_homo_1,fig:appx_homo_2,fig:appx_homo_3,fig:appx_homo_4} (\labelcref{appx: homo_figures}). The fitted curves from Step 2 are overlaid and their coefficients and error metrics appear in \Cref{tab: Fit Network,tab: Fit sheet,tab: Fit RevNetwork}. For nearly all TPMS types, especially when $\rho^* \le 0.40$, Sheet lattices conduct better than Network and Reverse-network lattices of the same surface. A Sheet wall extends in two directions and offers short conduction paths. By contrast, skeletal struts narrow at their junctions and restrict heat flow. At $\rho^* = 0.15$, the highest conductivities belong to Sheet Primitive ($\text{P}$, $k^* = 0.1012$), Diamond ($\text{D}$, $0.0993$), Gyroid ($\text{G}$, $0.0978$) and I-WP ($0.0974$). Those of $\text{D}$, $\text{G}$ and $\text{I-WP}$ exceed their corresponding Network lattices ($0.0594$, $0.0695$ and $0.0540$) by $67\%$, $41\%$ and $80\%$, while Network $\text{P}$ is not yet connected. Sheet Primitive reaches $96.1\%$ of the HS upper bound $k^*_{HS} = 2\rho^*/(3 - \rho^*) = 0.1053$ \citep{Hashin62_VariationalApproach}. As $\rho^*$ increases to $0.30$--$0.50$, the walls thicken and Sheet Tripleplane ($\text{F}$), whose zero level set forms three orthogonal families of planes, overtakes $\text{G}$ and $\text{D}$. It reaches $k^* = 0.2081$ at $\rho^* = 0.30$ and $0.3935$ at $\rho^* = 0.50$, or $98.4\%$ of $k^*_{HS} = 0.4000$. Closely behind are Sheet $\text{C(D)}$ and OCTO ($\text{O}$), both at $0.3914$ and Neovius ($\text{N}$, $0.3892$), ahead of Sheet Gyroid ($0.3691$) and Sheet $\text{C(G)}$ ($0.3132$).

Skeletal lattices stop conducting below their critical densities. While all Sheet lattices remain connected across the tested range ($\rho^*_{crit} = 0$), struts in Network and Reverse-network lattices pinch off below a type-specific threshold where $k^*$ drops to zero. Balanced surfaces have congruent sub-domains, so their Network and Reverse-network lattices share the same critical density. This threshold ranges from near zero for Gyroid ($0.016$) and Diamond ($0.080$) to $0.213$ for Primitive and $0.335$ for Neovius, reaching nearly one half for $\text{W}$ ($0.461$) and Tripleplane $\text{F}$ ($0.489$). For unbalanced surfaces, the two complementary lattices behave quite differently. Reverse-network $\text{I-WP}$ stays connected at all densities ($\rho^*_{crit} = 0$, $k^* = 0.0622$ at $\rho^* = 0.15$), whereas Network $\text{I-WP}$ disconnects below $\rho^*_{crit} = 0.100$ ($k^* = 0.0540$ at $\rho^* = 0.15$). In $\text{O}$, $\rho^*_{crit}$ shifts from $0.225$ in Network form ($k^* = 0.3635$ at $\rho^* = 0.50$) to $0.471$ in Reverse-network form ($k^* = 0.1635$). Conversely, $\text{PN}$ exhibits the reverse shift ($0.410$ vs.\ $0.153$). Together, the continuity of Sheet walls and the critical densities of skeletal struts guide architecture selection for low-density thermal components.

\subsubsection{Closed-form conductivity formulas and comparison with the literature}
\label{subsec: res_regression}

\begin{table}[!ht]
    \centering
    \caption{Critical density, fitting metrics and coefficients of \Cref{eq: k*,eq: theta} for the Network-based TPMS lattices; the coefficients are given to four decimal places.}
    \label{tab: Fit Network}
    \begin{footnotesize}
    {\renewcommand\arraystretch{1.2}
    {\tabcolsep = 1.0mm
    \resizebox{\linewidth}{!}{%
    \begin{tabular}{*{9}l>{\raggedright\arraybackslash}p{6.0cm}}
        \hline
        No. & TPMS type & $\rho^*_{crit}$ & \multicolumn{4}{l}{Fitting metrics} & \multicolumn{3}{l}{Formula coefficients} \\
        \cline{4-10}
        ~ & ~ & ~ & $R^2$ & RMSE & MAPE & wMAPE & $a$ & $b$ & $f(\rho^*_{eff})$ \\
        \hline
        1 & P & 0.213 & 0.9995 & 0.0063 & 1.01\% & 0.85\% & 0.5564 & 1.5929 & $1.3597$ \\
        2 & D & 0.080 & 0.9999 & 0.0030 & 1.49\% & 0.48\% & 0.3818 & 1.1551 & $1.1609$ \\
        3 & G & 0.016 & 1.0000 & 0.0006 & 0.23\% & 0.10\% & 0.2384 & 1.1423 & $0.9673$ \\
        4 & I-WP & 0.100 & 1.0000 & 0.0015 & 0.56\% & 0.29\% & 0.3219 & 1.1603 & $0.9962$ \\
        5 & N & 0.335 & 0.9995 & 0.0071 & 1.52\% & 0.86\% & 0.5201 & 4.0002 & $0.4761$ \\
        6 & O & 0.225 & 0.9997 & 0.0047 & 0.85\% & 0.56\% & 0.5102 & 3.9950 & $1.1090$ \\
        7 & FRD & 0.232 & 0.9998 & 0.0046 & 1.20\% & 0.64\% & 0.5594 & 2.0125 & $1.1622$ \\
        8 & S & 0.115 & 0.9997 & 0.0052 & 1.52\% & 0.80\% & 0.4518 & 1.0846 & $1.2574$ \\
        9 & Y & 0.255 & 0.9998 & 0.0048 & 1.09\% & 0.74\% & 0.2877 & 2.6239 & $0.0151$ \\
        10 & C(S) & 0.233 & 0.9998 & 0.0054 & 2.47\% & 0.63\% & 0.0000 & 2.7980 & $-0.1119 - 0.5873(2\rho^*_{eff} - 1) + 0.4189(2\rho^*_{eff} - 1)^{2} - 0.3717(2\rho^*_{eff} - 1)^{3} - 3.3489(2\rho^*_{eff} - 1)^{4}$ \\
        11 & C(Y) & 0.045 & 0.9999 & 0.0028 & 1.10\% & 0.41\% & 0.3651 & 1.1343 & $0.9725$ \\
        12 & L & 0.253 & 0.9998 & 0.0042 & 0.47\% & 0.53\% & 0.1713 & 2.3403 & $0.4584 - 1.5280(2\rho^*_{eff} - 1) - 1.9651(2\rho^*_{eff} - 1)^{2}$ \\
        13 & K & 0.162 & 0.9999 & 0.0032 & 0.75\% & 0.45\% & 2.0447 & 9.2218 & $-2.3909 - 8.8465(2\rho^*_{eff} - 1) - 5.8674(2\rho^*_{eff} - 1)^{2} - 6.4008(2\rho^*_{eff} - 1)^{3}$ \\
        14 & PN & 0.410 & 0.9998 & 0.0043 & 0.77\% & 0.61\% & 0.5790 & 2.1022 & $0.7857$ \\
        15 & $\pm$Y & 0.342 & 0.9997 & 0.0047 & 0.66\% & 0.61\% & 0.6703 & 2.0524 & $1.6904$ \\
        16 & W & 0.461 & 0.9999 & 0.0017 & 0.14\% & 0.14\% & 1.3535 & 1.1099 & $4.0338$ \\
        17 & F & 0.489 & 0.9999 & 0.0029 & 0.33\% & 0.34\% & 1.1783 & 1.0000 & $4.4165$ \\
        18 & C(D) & 0.360 & 0.9997 & 0.0049 & 0.64\% & 0.57\% & 1.3091 & 1.8094 & $2.6710$ \\
        19 & C(G) & 0.100 & 0.9998 & 0.0053 & 6.56\% & 0.92\% & 0.3237 & 8.4229 & $-4.2069 - 7.3150(2\rho^*_{eff} - 1) - 5.2656(2\rho^*_{eff} - 1)^{2} - 2.1480(2\rho^*_{eff} - 1)^{3}$ \\
        20 & C(I$_{2}$-Y**) & 0.085 & 0.9997 & 0.0051 & 2.63\% & 0.89\% & 0.2689 & 1.6203 & $0.7748$ \\
        21 & C($\pm$Y) & 0.064 & 1.0000 & 0.0017 & 0.77\% & 0.29\% & 0.3219 & 1.0237 & $1.1142$ \\
        22 & G' & 0.058 & 0.9999 & 0.0035 & 1.35\% & 0.69\% & 0.5076 & 1.2658 & $1.4939$ \\
        23 & G'$_{2}$ & 0.075 & 0.9998 & 0.0038 & 1.70\% & 0.62\% & 0.2534 & 1.4782 & $0.8875$ \\
        24 & D' & 0.167 & 0.9998 & 0.0040 & 0.67\% & 0.48\% & 8.9657 & 3.1123 & $5.3938 - 10.0727(2\rho^*_{eff} - 1)$ \\
        25 & P2-DG & 0.140 & 0.9999 & 0.0028 & 1.69\% & 0.48\% & 0.5563 & 1.1565 & $1.4658$ \\
        26 & W$_{z}$I--W$_{xx}$ & 0.084 & 0.9999 & 0.0030 & 0.39\% & 0.40\% & 1.9677 & 1.6494 & $1.7613 - 2.4296(2\rho^*_{eff} - 1)$ \\
        \hline
    \end{tabular}}}}
    \end{footnotesize}
\end{table}

\begin{table}[!ht]
    \centering
    \caption{Critical density, fitting metrics and coefficients of \Cref{eq: k*,eq: theta} for the Sheet-based TPMS lattices; the coefficients are given to four decimal places.}
    \label{tab: Fit sheet}
    \begin{footnotesize}
    {\renewcommand\arraystretch{1.2}
    {\tabcolsep = 1.0mm
    \resizebox{\linewidth}{!}{%
    \begin{tabular}{*{9}l>{\raggedright\arraybackslash}p{6.0cm}}
        \hline
        No. & TPMS type & $\rho^*_{crit}$ & \multicolumn{4}{l}{Fitting metrics} & \multicolumn{3}{l}{Formula coefficients} \\
        \cline{4-10}
        ~ & ~ & ~ & $R^2$ & RMSE & MAPE & wMAPE & $a$ & $b$ & $f(\rho^*_{eff})$ \\
        \hline
        1 & P & 0.000 & 0.9998 & 0.0037 & 1.85\% & 0.67\% & 0.0000 & 2.0396 & $1.8016$ \\
        2 & D & 0.000 & 0.9998 & 0.0044 & 1.90\% & 0.91\% & 0.0000 & 1.0000 & $1.8389$ \\
        3 & G & 0.000 & 1.0000 & 0.0008 & 0.39\% & 0.16\% & 0.0000 & 1.3197 & $1.5698 - 1.0684(2\rho^*_{eff} - 1)$ \\
        4 & I-WP & 0.000 & 0.9997 & 0.0046 & 1.93\% & 0.91\% & 0.0000 & 1.0000 & $1.6401$ \\
        5 & N & 0.000 & 1.0000 & 0.0013 & 0.48\% & 0.25\% & 0.0000 & 2.2868 & $1.9239$ \\
        6 & O & 0.000 & 0.9999 & 0.0023 & 0.71\% & 0.38\% & 0.0000 & 2.8470 & $1.5927$ \\
        7 & FRD & 0.000 & 0.9999 & 0.0032 & 0.93\% & 0.51\% & 0.0000 & 2.0007 & $1.7395$ \\
        8 & S & 0.000 & 0.9999 & 0.0026 & 0.56\% & 0.45\% & 0.0000 & 2.9667 & $0.3425 - 2.2852(2\rho^*_{eff} - 1)$ \\
        9 & Y & 0.000 & 1.0000 & 0.0019 & 0.88\% & 0.35\% & 0.0000 & 2.1567 & $1.2716$ \\
        10 & C(S) & 0.000 & 0.9999 & 0.0024 & 1.09\% & 0.41\% & 0.0000 & 1.4106 & $1.4715$ \\
        11 & C(Y) & 0.000 & 0.9997 & 0.0047 & 1.90\% & 0.91\% & 0.0000 & 1.0000 & $1.5953$ \\
        12 & L & 0.000 & 0.9997 & 0.0050 & 1.17\% & 0.97\% & 0.0000 & 1.0000 & $1.3327$ \\
        13 & K & 0.000 & 0.9997 & 0.0050 & 1.18\% & 0.92\% & 0.0000 & 1.0000 & $1.9446 - 0.4413(2\rho^*_{eff} - 1)$ \\
        14 & PN & 0.000 & 0.9998 & 0.0047 & 1.12\% & 0.68\% & 0.0000 & 3.6196 & $-0.5526 - 2.2663(2\rho^*_{eff} - 1)$ \\
        15 & $\pm$Y & 0.000 & 0.9999 & 0.0033 & 1.21\% & 0.57\% & 0.0000 & 1.2668 & $2.1883$ \\
        16 & W & 0.000 & 0.9999 & 0.0029 & 0.57\% & 0.40\% & 0.0000 & 3.2279 & $0.5157$ \\
        17 & F & 0.000 & 0.9997 & 0.0054 & 1.77\% & 0.97\% & 0.0000 & 1.0000 & $2.6550 + 0.9757(2\rho^*_{eff} - 1)$ \\
        18 & C(D) & 0.000 & 0.9997 & 0.0051 & 3.27\% & 0.96\% & 0.0000 & 1.8416 & $1.9971$ \\
        19 & C(G) & 0.000 & 0.9996 & 0.0061 & 1.11\% & 0.90\% & 0.0000 & 8.6320 & $-4.7590 - 8.0718(2\rho^*_{eff} - 1) - 2.2296(2\rho^*_{eff} - 1)^{2}$ \\
        20 & C(I$_{2}$-Y**) & 0.000 & 0.9999 & 0.0022 & 0.66\% & 0.39\% & 0.0000 & 1.0000 & $1.9195$ \\
        21 & C($\pm$Y) & 0.000 & 1.0000 & 0.0012 & 0.31\% & 0.22\% & 0.0000 & 1.4563 & $1.2292 - 1.0694(2\rho^*_{eff} - 1)$ \\
        22 & G' & 0.000 & 0.9998 & 0.0038 & 1.14\% & 0.77\% & 0.0000 & 1.0000 & $1.7715$ \\
        23 & G'$_{2}$ & 0.000 & 0.9998 & 0.0046 & 1.45\% & 0.86\% & 0.0000 & 1.0552 & $1.8287$ \\
        24 & D' & 0.000 & 0.9999 & 0.0035 & 2.59\% & 0.67\% & 0.0000 & 2.7932 & $-0.1479 - 1.2133(2\rho^*_{eff} - 1)$ \\
        25 & P2-DG & 0.000 & 1.0000 & 0.0020 & 1.33\% & 0.38\% & 0.0000 & 1.0868 & $1.7800$ \\
        26 & W$_{z}$I--W$_{xx}$ & 0.000 & 0.9999 & 0.0033 & 0.52\% & 0.46\% & 0.0000 & 2.6365 & $0.3783 - 2.2538(2\rho^*_{eff} - 1)$ \\
        \hline
    \end{tabular}}}}
    \end{footnotesize}
\end{table}

\begin{table}[!htp]
    \centering
    \caption{Critical density, fitting metrics and coefficients of \Cref{eq: k*,eq: theta} for the Reverse-network-based TPMS lattices; the coefficients are given to four decimal places.}
    \label{tab: Fit RevNetwork}
    \begin{footnotesize}
    {\renewcommand\arraystretch{1.2}
    {\tabcolsep = 1.0mm
    \resizebox{\linewidth}{!}{%
    \begin{tabular}{*{9}l>{\raggedright\arraybackslash}p{6.0cm}}
        \hline
        No. & TPMS type & $\rho^*_{crit}$ & \multicolumn{4}{l}{Fitting metrics} & \multicolumn{3}{l}{Formula coefficients} \\
        \cline{4-10}
        ~ & ~ & ~ & $R^2$ & RMSE & MAPE & wMAPE & $a$ & $b$ & $f(\rho^*_{eff})$ \\
        \hline
        1 & P & 0.213 & 0.9995 & 0.0062 & 1.03\% & 0.86\% & 0.5532 & 1.5994 & $1.3515$ \\
        2 & D & 0.080 & 0.9999 & 0.0030 & 1.49\% & 0.48\% & 0.3818 & 1.1551 & $1.1609$ \\
        3 & G & 0.016 & 1.0000 & 0.0006 & 0.23\% & 0.10\% & 0.2382 & 1.1424 & $0.9670$ \\
        4 & I-WP & 0.000 & 0.9998 & 0.0043 & 4.80\% & 0.88\% & 0.0000 & 1.6656 & $0.3482$ \\
        5 & N & 0.335 & 0.9995 & 0.0071 & 1.52\% & 0.86\% & 0.5201 & 4.0002 & $0.4761$ \\
        6 & O & 0.471 & 0.9998 & 0.0038 & 0.50\% & 0.41\% & 0.6383 & 2.5738 & $1.3467$ \\
        7 & FRD & 0.258 & 0.9993 & 0.0075 & 1.27\% & 0.97\% & 0.6057 & 1.8980 & $1.3111$ \\
        8 & S & 0.115 & 0.9997 & 0.0052 & 1.52\% & 0.80\% & 0.4516 & 1.0849 & $1.2569$ \\
        9 & Y & 0.255 & 0.9998 & 0.0048 & 1.09\% & 0.74\% & 0.2877 & 2.6238 & $0.0151$ \\
        10 & C(S) & 0.233 & 0.9994 & 0.0077 & 3.76\% & 0.98\% & 0.8950 & 1.7194 & $1.3375 - 0.5069(2\rho^*_{eff} - 1)$ \\
        11 & C(Y) & 0.045 & 0.9999 & 0.0028 & 1.10\% & 0.41\% & 0.3651 & 1.1342 & $0.9726$ \\
        12 & L & 0.056 & 0.9997 & 0.0058 & 1.56\% & 0.95\% & 1.0877 & 1.0000 & $1.2146 + 0.5270(2\rho^*_{eff} - 1) + 3.4932(2\rho^*_{eff} - 1)^{2}$ \\
        13 & K & 0.429 & 0.9997 & 0.0055 & 0.76\% & 0.68\% & 0.6353 & 1.8164 & $1.3723$ \\
        14 & PN & 0.153 & 0.9995 & 0.0067 & 0.87\% & 0.84\% & 0.0000 & 3.4264 & $0.1744 - 1.9305(2\rho^*_{eff} - 1) - 3.1520(2\rho^*_{eff} - 1)^{2}$ \\
        15 & $\pm$Y & 0.342 & 0.9997 & 0.0047 & 0.66\% & 0.61\% & 0.6703 & 2.0524 & $1.6904$ \\
        16 & W & 0.461 & 0.9999 & 0.0017 & 0.14\% & 0.14\% & 1.3535 & 1.1099 & $4.0338$ \\
        17 & F & 0.489 & 0.9999 & 0.0029 & 0.33\% & 0.34\% & 1.1783 & 1.0000 & $4.4165$ \\
        18 & C(D) & 0.360 & 0.9997 & 0.0049 & 0.64\% & 0.57\% & 1.3091 & 1.8094 & $2.6710$ \\
        19 & C(G) & 0.100 & 0.9998 & 0.0053 & 6.56\% & 0.92\% & 0.3237 & 8.4229 & $-4.2069 - 7.3150(2\rho^*_{eff} - 1) - 5.2656(2\rho^*_{eff} - 1)^{2} - 2.1480(2\rho^*_{eff} - 1)^{3}$ \\
        20 & C(I$_{2}$-Y**) & 0.000 & 0.9998 & 0.0046 & 2.75\% & 0.76\% & 0.0000 & 1.0000 & $0.7377 + 1.3329(2\rho^*_{eff} - 1) - 2.3393(2\rho^*_{eff} - 1)^{2} + 0.0568(2\rho^*_{eff} - 1)^{3} + 3.6525(2\rho^*_{eff} - 1)^{4}$ \\
        21 & C($\pm$Y) & 0.064 & 1.0000 & 0.0017 & 0.77\% & 0.29\% & 0.3219 & 1.0237 & $1.1142$ \\
        22 & G' & 0.072 & 0.9997 & 0.0067 & 1.84\% & 0.95\% & 0.0000 & 1.0000 & $0.3652 + 1.9717(2\rho^*_{eff} - 1) + 0.2046(2\rho^*_{eff} - 1)^{2} - 5.3214(2\rho^*_{eff} - 1)^{3} + 0.3166(2\rho^*_{eff} - 1)^{4} + 5.4804(2\rho^*_{eff} - 1)^{5}$ \\
        23 & G'$_{2}$ & 0.121 & 0.9997 & 0.0052 & 2.69\% & 0.94\% & 0.7107 & 1.0000 & $1.4859$ \\
        24 & D' & 0.076 & 0.9999 & 0.0036 & 0.94\% & 0.62\% & 0.3741 & 1.7207 & $0.9762$ \\
        25 & P2-DG & 0.053 & 0.9998 & 0.0044 & 2.16\% & 0.83\% & 0.4029 & 1.2703 & $0.7714$ \\
        26 & W$_{z}$I--W$_{xx}$ & 0.081 & 0.9999 & 0.0029 & 0.78\% & 0.41\% & 0.7665 & 2.5567 & $0.4323 - 2.0356(2\rho^*_{eff} - 1)$ \\
        \hline
    \end{tabular}}}}
    \end{footnotesize}
\end{table}

\Cref{tab: Fit Network,tab: Fit sheet,tab: Fit RevNetwork} show that \Cref{eq: k*} fits the FEA data of all $78$ architectures closely, with $R^2 \ge 0.9993$, $\text{RMSE} \le 0.0077$ and $\text{wMAPE} \le 0.98\%$. Selecting $p$ via Substep 2c keeps the expressions compact. Setting $p = 0$ already achieves $\text{wMAPE} \le 1\%$ for $56$ of the $78$ architectures, requiring two coefficients for $16$ Sheet lattices and three for most skeletal lattices. Order $p = 1$ suffices for $12$ architectures, while $p \ge 2$ is needed for $10$ architectures, up to $p = 5$ (eight coefficients) for Reverse-network $\text{G}'$. The bounds $a \ge 0$ and $b \ge 1$ are active in $17$ fits, mostly with $b = 1$. The lowest $R^2$ and highest RMSE occur for Reverse-network $\text{FRD}$ ($R^2 = 0.9993$, $\text{RMSE} = 0.0075$) and $\text{C(S)}$ ($0.9994$, $0.0077$). Larger MAPE values, reaching $6.56\%$ for Network and Reverse-network $\text{C(G)}$, stem from tiny conductivities just above $\rho^*_{crit}$ where small absolute errors yield high relative errors. Even there, the corresponding wMAPE stays at $0.92\%$. For the Sheet lattices ($\rho^*_{crit} = 0$), every fit has $R^2 \ge 0.9996$ and $\text{RMSE} \le 0.0061$. Because $\theta \le 1$, no curve exceeds the HS bound and all curves reach $k^* = 1$ at full density (\labelcref{appx: homo_figures}).

\begin{figure}[!ht]
    \centering
    \includegraphics[width=0.82\linewidth]{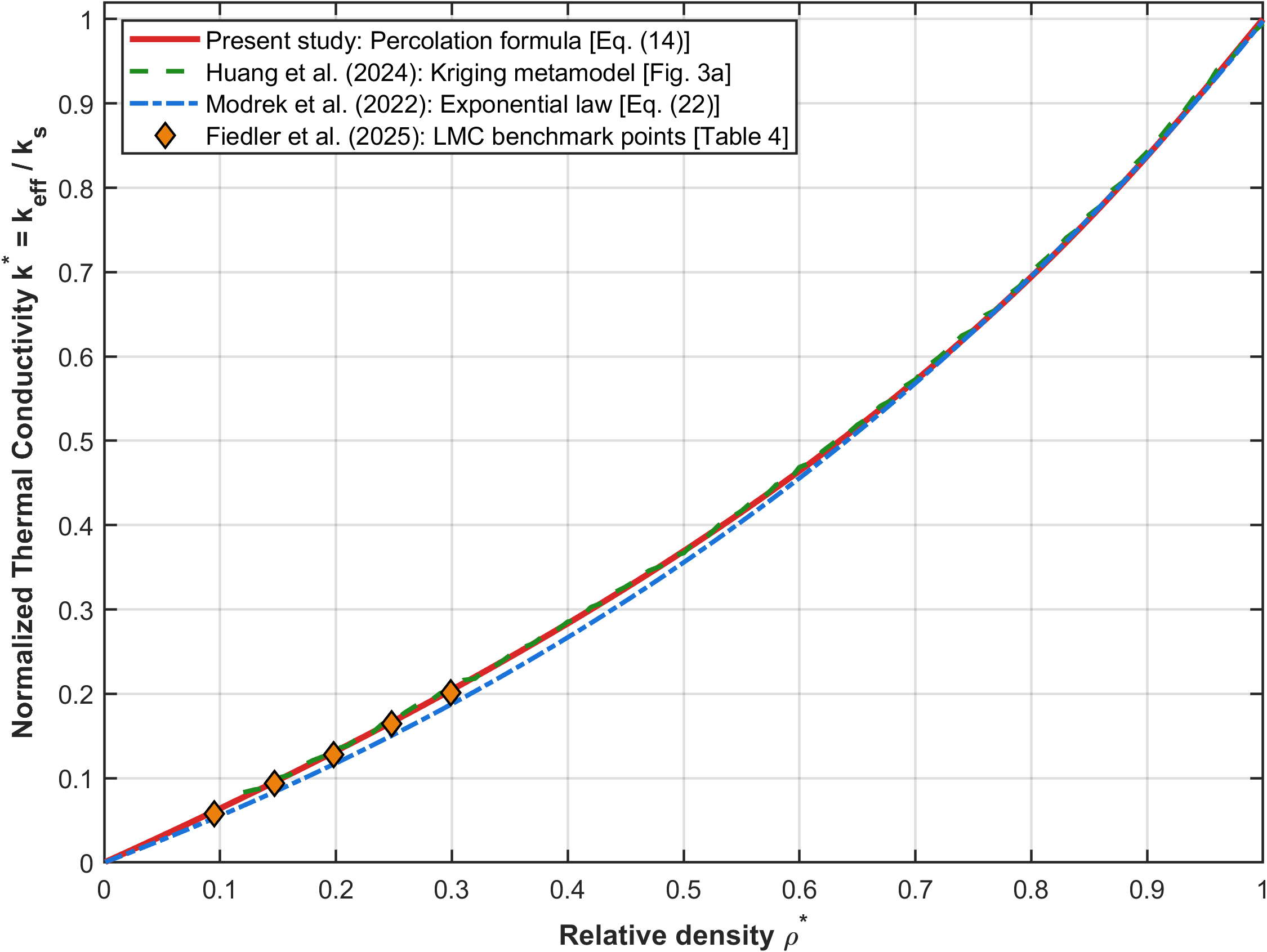}
    \caption{Normalized effective conductivity $k^* = k_{\text{eff}} / k_s$ of the Sheet Gyroid: present formula (\Cref{eq: k*}), Kriging metamodel (\citet{Huang24_MultiscaleTopology}), exponential law by \citet{Modrek22_OptimizationPorous} and lattice Monte Carlo (LMC) results by \citet{Fiedler25_LatticeMonteCarlo}.}
    \label{fig:lit_comparison_gyroid}
\end{figure}

\Cref{fig:lit_comparison_gyroid} compares \Cref{eq: k*} for the Sheet Gyroid over the whole density range with three independent studies based on different methods. \citet{Huang24_MultiscaleTopology} computed the conductivity by unit-cell finite element homogenization in COMSOL and fitted a Kriging metamodel for multiscale topology optimization, whereas \citet{Modrek22_OptimizationPorous} computed it by unit-cell homogenization in Abaqus and fitted the exponential law
\begin{equation}
\label{eq:modrek_scaling}
    k^*(\rho^*) = a_1 \left( e^{a_2 \rho^*} - 1 \right), \quad \text{with } a_1 = 0.442, \; a_2 = 1.181.
\end{equation}
\citet{Fiedler25_LatticeMonteCarlo} computed discrete conductivities by lattice Monte Carlo (LMC) random-walk simulations for $\rho^* \in [0.095, 0.299]$. In addition, \Cref{tab:gyroid_scaling_comparison} compares the dimensional conductivity $k_{\text{eff}}$ for a parent conductivity $k_s = 120.0$\,W/(m$\cdot$K) with the unit-cell homogenization and the pore-resolved COMSOL simulations reported in Table~1 by \citet{Huang24_MultiscaleTopology}.

\begin{table}[!ht]
    \centering
    \caption{Effective conductivity $k_{\text{eff}}$ [W/(m$\cdot$K)] of the Sheet Gyroid for $k_s = 120.0$\,W/(m$\cdot$K): pore-resolved COMSOL simulation and homogenization of \citet{Huang24_MultiscaleTopology} and present formula.}
    \label{tab:gyroid_scaling_comparison}
    \begin{small}
    {\renewcommand\arraystretch{1.3}
    {\tabcolsep = 3.2mm
    \begin{tabular}{cccc}
        \hline
        {$\rho^*$} & COMSOL simulation by Huang \citep{Huang24_MultiscaleTopology} & Homogenization by Huang \citep{Huang24_MultiscaleTopology} & Present study \\
        \hline
        $0.12$ & $10.243$ & $9.821$ & $9.276$ \\
        $0.31$ & $25.898$ & $26.832$ & $25.492$ \\
        \hline
    \end{tabular}}}
    \end{small}
\end{table}

For $\rho^* \le 0.31$, \Cref{eq: k*} closely follows the Kriging curve of \citet{Huang24_MultiscaleTopology}, the exponential law of \citet{Modrek22_OptimizationPorous} and the LMC results of \citet{Fiedler25_LatticeMonteCarlo}, which rise from $k^* = 0.0576$ at $\rho^* = 0.095$ to $0.2015$ at $\rho^* = 0.299$ (\Cref{fig:lit_comparison_gyroid}). At $\rho^* = 0.31$, our value $k_{\text{eff}} = 25.492$\, W / (m$\cdot$K) differs by $1.57\%$ from the pore-resolved COMSOL result ($25.898$\, W / (m $\cdot$ K)) and by $4.99\%$ from homogenization of \citet{Huang24_MultiscaleTopology} ($26.832$\, W / (m $\cdot$ K)). At $\rho^* = 0.12$, our prediction ($9.276$\,W/(m$\cdot$K)) differs by $5.55\%$ from their homogenization ($9.821$\,W/(m$\cdot$K)) and by $9.44\%$ from their pore-resolved simulation ($10.243$\,W/(m$\cdot$K)) (\Cref{tab:gyroid_scaling_comparison}). Above $\rho^* = 0.35$, the linear law $k^* \approx 0.7012 \rho^*$ of \citet{Fiedler25_LatticeMonteCarlo} gradually separates from our results. As the walls thicken, the conduction paths become less tortuous and $k^*(\rho^*)$ curves upward toward $k^*(1) = 1$, which a slope line $0.7012$ cannot match. Unlike fits limited to a narrow range or numerical Kriging surrogates \citep{Huang24_MultiscaleTopology}, \Cref{eq: k*} yields $k^* = 0$ at $\rho^*_{crit}$ and $k^* = 1$ at full density. It also stays below the HS bound and remains continuously differentiable above $\rho^*_{crit}$, making it suitable for gradient-based multiscale design.

\subsubsection{Effective thermal diffusivity and effusivity}
\label{subsec: eff_diffusivity_effusivity}

Whereas the effective conductivity governs steady conduction, the transient response also depends on how fast heat spreads inside the material and how readily it is absorbed at a heated surface. These are measured by the effective thermal diffusivity $\alpha_{\mathrm{eff}}$ and the effective thermal effusivity $e_{\mathrm{eff}}$, respectively:
\begin{equation}
    \alpha_{\mathrm{eff}}
    = \frac{k_{\mathrm{eff}}}{(\rho c_p)_{\mathrm{eff}}},
    \qquad
    e_{\mathrm{eff}}
    = \sqrt{k_{\mathrm{eff}}(\rho c_p)_{\mathrm{eff}}}.
    \label{eq:alpha_e_def}
\end{equation}
With the heat capacity of \Cref{eq:effective_heat_capacity_approx}, $(\rho c_p)_{\mathrm{eff}} = \rho^* \rho_s c_{p,s}$ and the conductivity $k_{\mathrm{eff}} = k_s k^*(\rho^*)$ of \Cref{eq: k*}, the normalized diffusivity $\alpha^*$ and effusivity $e^*$ follow in closed form:
\begin{equation}
    \alpha^*(\rho^*)
    = \frac{\alpha_{\mathrm{eff}}}{\alpha_s}
    = \frac{k^*(\rho^*)}{\rho^*},
    \qquad
    e^*(\rho^*)
    = \frac{e_{\mathrm{eff}}}{e_s}
    = \sqrt{\rho^* k^*(\rho^*)},
    \label{eq:alpha_e_norm}
\end{equation}
where $\alpha_s = k_s/(\rho_s c_{p,s})$ and $e_s = \sqrt{k_s \rho_s c_{p,s}}$ are the diffusivity and effusivity of the parent material. \Cref{eq:alpha_e_norm} gives both descriptors for the $78$ architectures directly from the formulas of \Cref{tab: Fit Network,tab: Fit sheet,tab: Fit RevNetwork}, without further simulations or fitted coefficients.

For a two-phase material with an isotropic effective conductivity, which includes all cubic-symmetric cells and non-conducting voids, the HS upper bound \citep{Hashin62_VariationalApproach} limits all three descriptors:
\begin{equation}
    k^*(\rho^*) \le \frac{2\rho^*}{3-\rho^*},
    \qquad
    \alpha^*(\rho^*) \le \frac{2}{3-\rho^*},
    \qquad
    e^*(\rho^*) \le \rho^*\sqrt{\frac{2}{3-\rho^*}}.
    \label{eq:HS_alpha_e}
\end{equation}

If the conductivity of a lattice that remains connected follows a power law $k^*(\rho^*) \sim C(\rho^*)^n$ as $\rho^* \to 0$, the two descriptors behave as
\begin{equation}
    \alpha^*(\rho^*) \sim C(\rho^*)^{n-1},
    \qquad
    e^*(\rho^*) \sim \sqrt{C}\,(\rho^*)^{(n+1)/2}.
    \label{eq:asymp_alpha_e}
\end{equation}

\begin{figure}[!ht]
    \centering
    \includegraphics[width=0.82\textwidth]{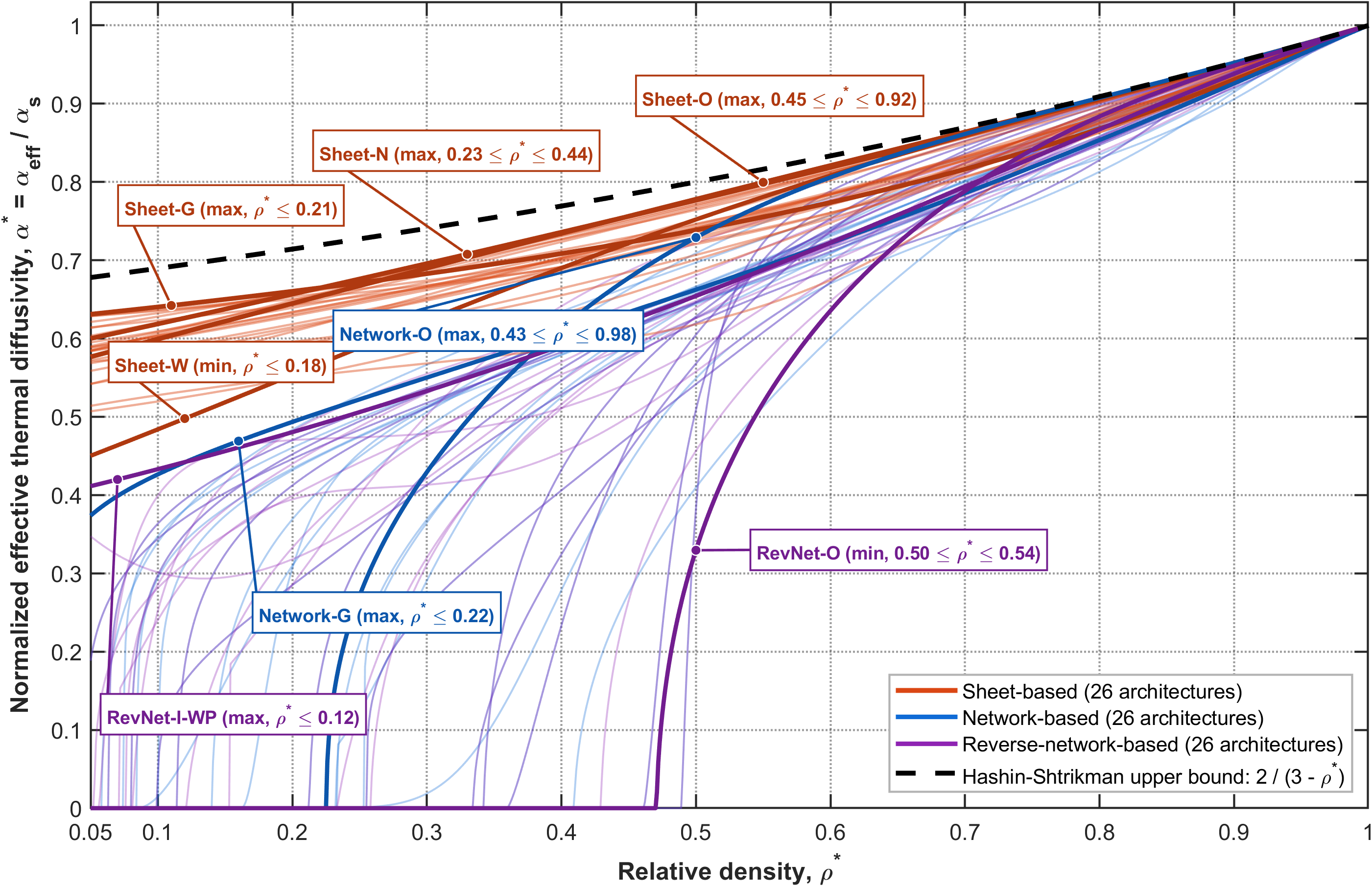}
    \caption{Normalized effective diffusivity $\alpha^* = \alpha_{\mathrm{eff}}/\alpha_s = k^*/\rho^*$ of the $78$ TPMS architectures over $\rho^* \in [0.05, 1]$, compared with the HS upper bound $2/(3 - \rho^*)$.}
    \label{fig:tpms_78_diffusivity}
\end{figure}

\begin{figure}[!ht]
    \centering
    \includegraphics[width=0.82\textwidth]{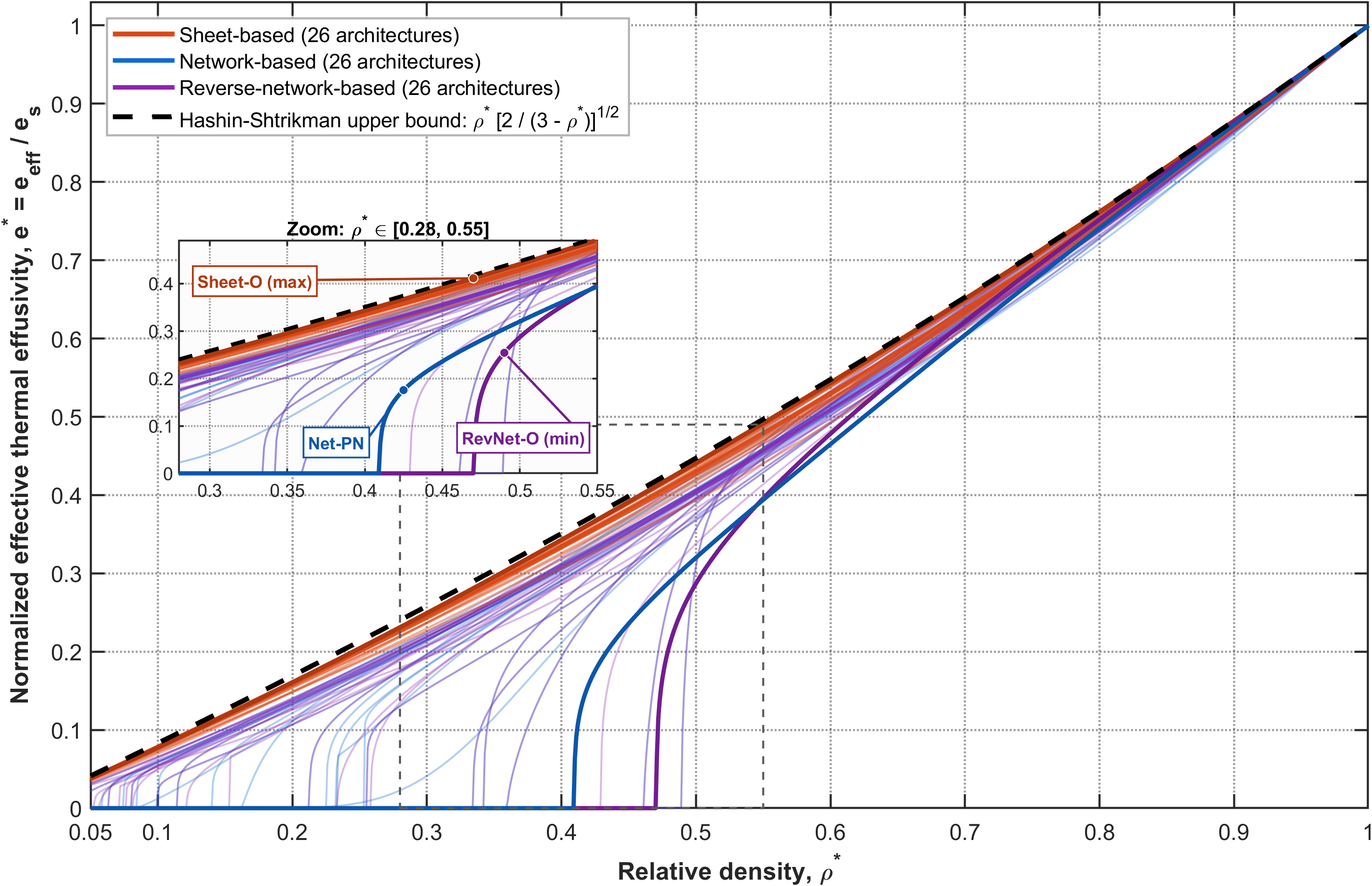}
    \caption{Normalized effective effusivity $e^* = e_{\mathrm{eff}}/e_s = \sqrt{\rho^* k^*}$ of the $78$ TPMS architectures over $\rho^* \in [0.05, 1]$, compared with the HS upper bound $\rho^*\sqrt{2/(3 - \rho^*)}$; the inset magnifies $\rho^* \in [0.28, 0.55]$.}
    \label{fig:tpms_78_effusivity}
\end{figure}

\Cref{fig:tpms_78_diffusivity,fig:tpms_78_effusivity} evaluate \Cref{eq:alpha_e_norm} for the $78$ architectures over $\rho^* \in [0.05, 1]$, together with the HS bounds of \Cref{eq:HS_alpha_e}. Since $\rho^*_{crit} = 0$ and $a = 0$ for the Sheet lattices (\Cref{tab: Fit sheet}), \Cref{eq: k*} gives a conductivity proportional to the density at low density, $k^* \approx \tfrac{2}{3}\,\theta(0)\,\rho^*$, i.e., $n = 1$ in \Cref{eq:asymp_alpha_e}, so that their diffusivity remains high as $\rho^*$ decreases (\Cref{fig:tpms_78_diffusivity}). At $\rho^* = 0.05$, the Sheet lattices range from $\alpha^* = 0.4502$ for $\text{W}$, the lowest Sheet value for $\rho^* \le 0.18$, to $\alpha^* = 0.6311$ for the Gyroid. The diffusivity of the Sheet Gyroid varies only from $0.6311$ to $0.6713$ for $\rho^* \le 0.25$, i.e., $92\%$--$93\%$ of the HS bound ($0.6780$--$0.7273$) and is the highest among the Sheet lattices for $\rho^* \le 0.21$. The Sheet Neovius ($\text{N}$) has the highest diffusivity for $0.23 \le \rho^* \le 0.44$ and the Sheet OCTO ($\text{O}$) for $0.45 \le \rho^* \le 0.92$, with $\alpha^* = 0.7780$ at $\rho^* = 0.50$, i.e., $97.3\%$ of $\alpha^*_{\mathrm{HS+}} = 0.8000$, closely followed by $\text{N}$ ($0.7768$) and the Tripleplane $\text{F}$ ($0.7728$). The Network and Reverse-network lattices have $\alpha^* = 0$ below their critical densities, which reach $0.489$ for $\text{F}$ (\Cref{tab: Fit Network,tab: Fit RevNetwork}). Among the Network lattices, $\text{G}$ ($\rho^*_{crit} = 0.016$) has the highest diffusivity for $\rho^* \le 0.22$ ($\alpha^* = 0.3737$ at $\rho^* = 0.05$ and $0.4935$ at $\rho^* = 0.20$) and $\text{O}$ ($\rho^*_{crit} = 0.225$) for $0.43 \le \rho^* \le 0.98$ ($\alpha^* = 0.7291$ at $\rho^* = 0.50$). Among the Reverse-network lattices, $\text{I-WP}$ ($\rho^*_{crit} = 0$) has the highest diffusivity for $\rho^* \le 0.12$ ($\alpha^* = 0.4114$ at $\rho^* = 0.05$), whereas $\text{O}$ ($\rho^*_{crit} = 0.471$) has the lowest value of all connected lattices for $0.50 \le \rho^* \le 0.54$ ($\alpha^* = 0.3296$ at $\rho^* = 0.50$). At $\rho^* = 0.80$, the three groups lie within $\alpha^* = 0.81$--$0.91$ and all curves reach $\alpha^* = 1$ at $\rho^* = 1$. Since $\theta \le 1$ in \Cref{eq: k*}, no curve exceeds the HS bound. The effusivity $e^*$ of the Sheet lattices (\Cref{fig:tpms_78_effusivity}) increases nearly linearly from $0.0335$--$0.0397$ at $\rho^* = 0.05$ to $0.3931$--$0.4410$ at $\rho^* = 0.50$, where Sheet $\text{O}$ reaches $98.6\%$ of $e^*_{\mathrm{HS+}} = 0.4472$. Skeletal lattices near their critical density remain much lower, as shown in the inset for $\rho^* \in [0.28, 0.55]$ (e.g., $e^* = 0.3201$ for Network $\text{PN}$ and $0.2870$ for Reverse-network $\text{O}$ at $\rho^* = 0.50$). Together, $\alpha^*$ and $e^*$ quantify the trade-off between rapid heat spreading (high $\alpha^*$, low-density Sheet lattices) and thermal buffering (low $\alpha^*$ and $e^*$, near-threshold skeletal lattices).

\subsection{Verification of the 3D isogeometric thermal solver and multiscale framework}
\label{sec: IGA_Verification}

Trivariate NURBS-based IGA connects the homogenized formulas to component-scale bodies. It captures curved geometries exactly, provides $C^{p-1}$ temperature continuity inside each patch and avoids meshing the pores. Before evaluating the $78$ architectures, the solver is verified on three benchmarks: steady conduction and mesh convergence (\Cref{subsec: res_iga_steady}), transient diffusion in a cube (\Cref{subsec: res_iga_transient}) and steady and transient pore-resolved literature data (\Cref{subsec: gyroid_scaling_benchmark}).

\subsubsection{3D steady-state analytical verification and mesh convergence}
\label{subsec: res_iga_steady}
\begin{figure}[htbp]
\centering
\begin{subfigure}[b]{0.32\textwidth}
    \centering
    \includegraphics[width=\textwidth]{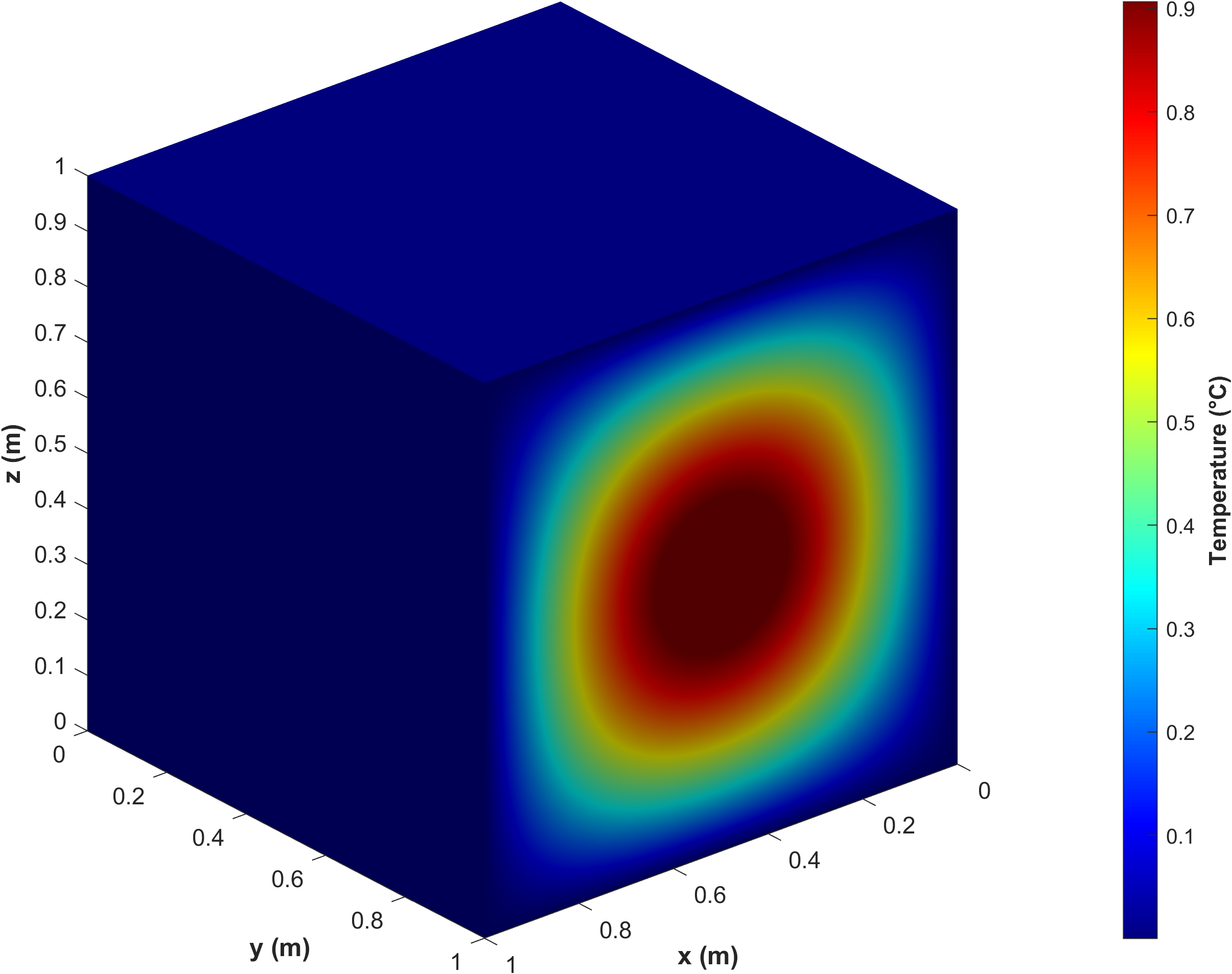}
    \caption{}
    \label{fig:steady_3d_temp}
\end{subfigure}
\hfill
\begin{subfigure}[b]{0.32\textwidth}
    \centering
    \includegraphics[width=\textwidth]{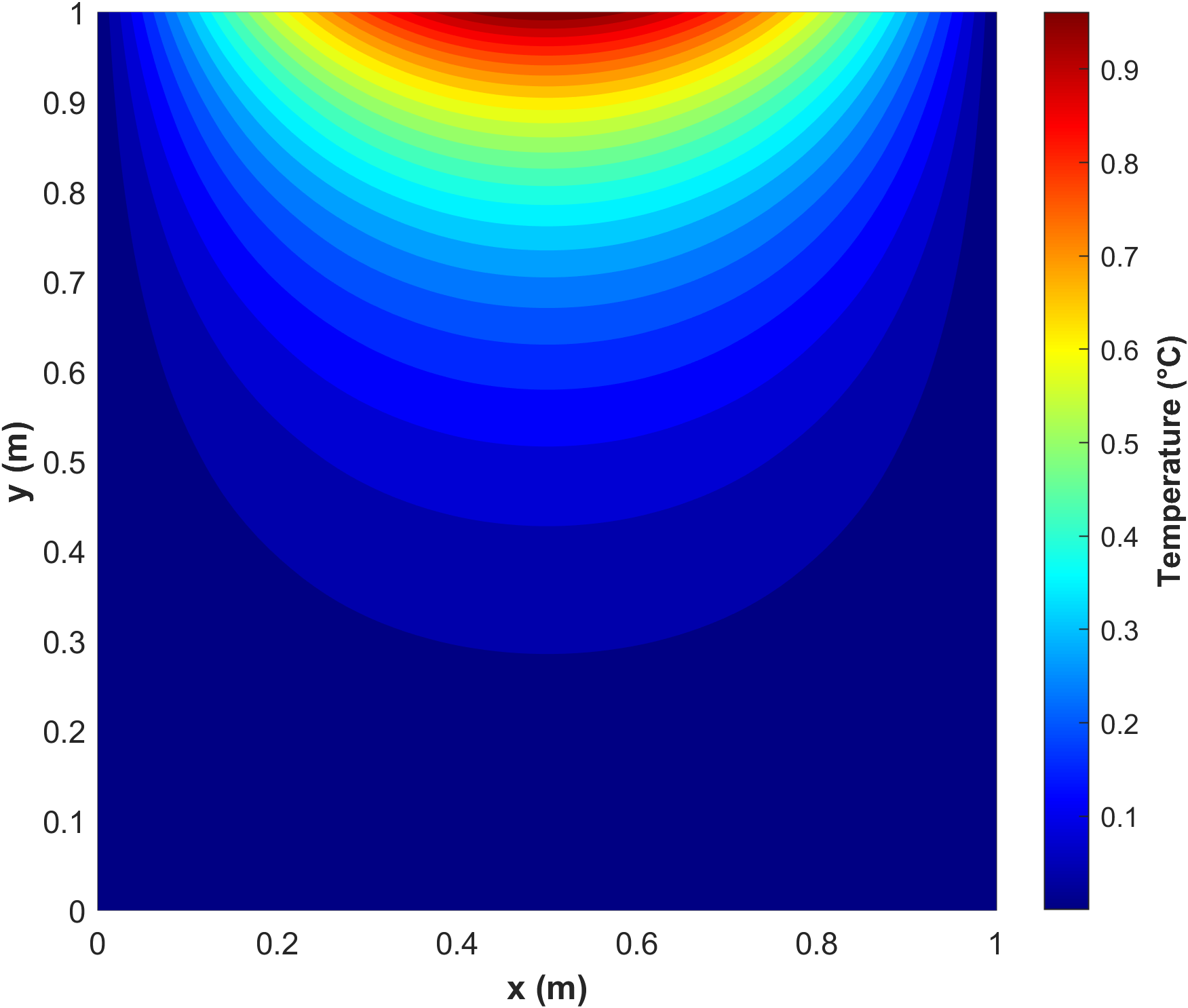}
    \caption{}
    \label{fig:steady_slice}
\end{subfigure}
\hfill
\begin{subfigure}[b]{0.32\textwidth}
    \centering
    \includegraphics[width=\textwidth]{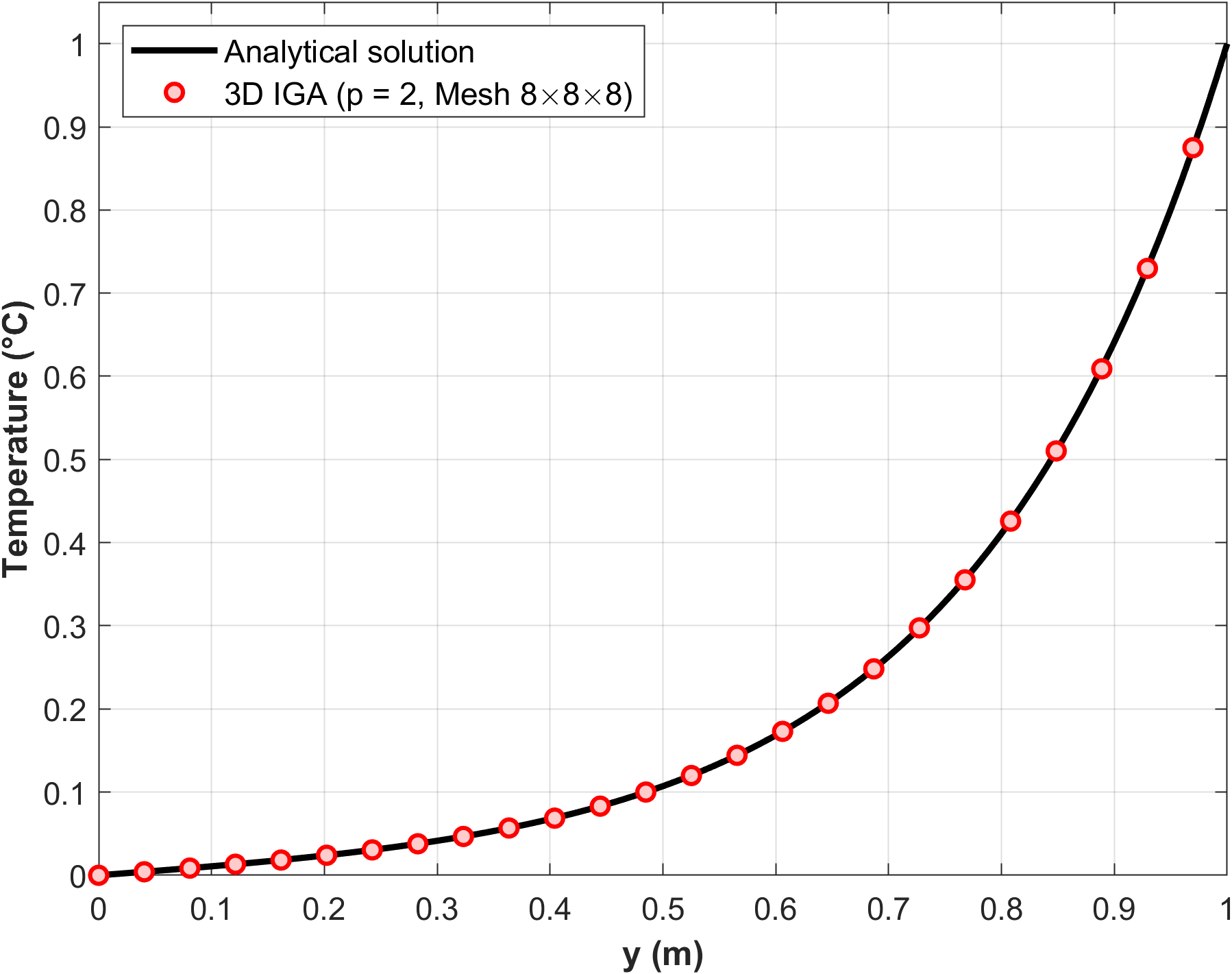}
    \caption{}
    \label{fig:steady_centerline}
\end{subfigure}
\caption{3D steady-state heat conduction verification in a unit cube: (a) trivariate NURBS temperature field, (b) 2D temperature contour at the mid-plane $z = 0.5\text{ m}$ and (c) temperature profile along the vertical centerline $(x=0.5, z=0.5, y \in [0, 1])$ compared with the exact analytical solution.}
\label{fig:steady_verification_composite}
\end{figure}

The first test examines steady conduction in the unit cube $\Omega = [0, 1]^3$\,m$^3$ satisfying $\nabla \cdot (\kappa \nabla T) = 0$ with $\kappa = 1.0$\,W/(m$\cdot^\circ$C) and no heat source ($Q = 0$). Five faces are fixed at zero temperature ($x = 0$, $x = 1$, $y = 0$, $z = 0$ and $z = 1$), while $T(x, 1, z) = \sin(\pi x) \sin(\pi z)$ is prescribed on $y = 1$. Separation of variables yields the exact solution
\begin{equation}
    T_{\text{exact}}(x, y, z) = \frac{\sinh(\sqrt{2}\pi y)}{\sinh(\sqrt{2}\pi)} \sin(\pi x) \sin(\pi z)
    \label{eq:steady_exact_sol}
\end{equation}
where the wavenumber $\sqrt{2}\pi \approx 4.44288$ follows from $\nabla^2 T = 0$. At the centroid $P(0.5, 0.5, 0.5)$, $T_{\text{exact}} = \sinh(\sqrt{2}\pi/2)/\sinh(\sqrt{2}\pi) \approx 0.107192^\circ$C. The cube is discretized with trivariate NURBS of degree $p = 1$, $2$ and $3$ on meshes from $4 \times 4 \times 4$ to $16 \times 16 \times 16$ elements built by knot insertion ($h$-refinement). Since B-spline basis functions of degree $p \ge 2$ do not interpolate control values directly, the sinusoidal boundary condition is enforced via Greville abscissa interpolation. For the unit cube, the relative $L_2$ error decays at nearly the optimal rate $O(h^{p+1})$ (\Cref{tab:steady_iga_convergence}). From the $8^3$ to the $16^3$ mesh, the error drops by factors of about $4.0$, $7.9$ and $14$ for $p = 1$, $2$ and $3$, corresponding to convergence orders of $2.0$, $3.0$ and $3.8$. With $p = 2$ and $8 \times 8 \times 8$ elements, the centre temperature is $0.107111^\circ$C ($0.076\%$ error) and the $L_2$ error is $0.115\%$. Refining to $16 \times 16 \times 16$ elements improves these to $0.107187^\circ$C and under $0.014\%$. With $p = 3$, the $L_2$ error falls from $0.010\%$ on the $8^3$ mesh to $0.0007\%$ on the $16^3$ mesh, confirming better accuracy per degree of freedom at higher polynomial degrees. The mid-plane field at $z = 0.5$\,m is smooth and non-oscillatory (\Cref{fig:steady_verification_composite}b) and the vertical centreline profile $(x = 0.5, z = 0.5)$ matches the exact curve across the full height (\Cref{fig:steady_verification_composite}c).

To examine mesh convergence on a curved domain, the same $h$-refinement sequence is tested on the circular cylinder of \Cref{subsec: cylinder_78_tpms_survey} ($R = 15.0$\,mm, $H = 30.0$\,mm, $\kappa = 1.0$\,W/(m$\cdot^\circ$C)). While the circular cross-section keeps quadratic NURBS geometry at $p = 1$ (degrees $2, 2, 1$), all directions are elevated to $p = 2$ and $p = 3$ and refined uniformly from $4 \times 4 \times 4$ to $16 \times 16 \times 16$ elements. Zero temperature is fixed on the bottom face ($z = 0$) and curved lateral wall ($r = R$). On the top disk ($z = H$), a smooth radial profile $T(x, y, H) = J_0(\lambda_1 r / R)$ is prescribed via Greville abscissa interpolation, where $J_0$ is the zeroth-order Bessel function of the first kind and $\lambda_1$ is its first positive zero giving $T = 0$ on the rim ($r = R$). As shown in \Cref{tab:steady_iga_convergence}, the cylinder centre temperature $T_{\text{center}}$ at $(0, 0, H/2)$ converges to $0.089552^\circ$C on the finest $16^3$ cubic mesh ($p = 3$). Taking this finest-mesh value as the reference, the relative difference at $p = 1$ decreases from $17.02\%$ ($4^3$) to $3.73\%$ ($8^3$) and $0.90\%$ ($16^3$). For $p = 2$, the difference drops from $1.36\%$ at $4^3$ elements ($0.088333^\circ$C) to $0.13\%$ at $8^3$ elements ($0.089438^\circ$C) and $0.009\%$ at $16^3$ elements ($0.089544^\circ$C). For $p = 3$, even the $8^3$ and $10^3$ meshes already lie within $0.020\%$ and $0.007\%$ of the $16^3$ value, confirming rapid mesh convergence on curved NURBS geometries.

\begin{table}[htbp]
\centering
\caption{Mesh convergence of the centre temperature $T_{\text{center}}$ ($^\circ$C) in 3D steady-state heat conduction for the unit cube and circular cylinder ($p = 1, 2, 3$).}
\label{tab:steady_iga_convergence}
\small
\begin{tabular}{llcc}
\toprule
\multirow{2}{*}{\textbf{Discretization}} & \multirow{2}{*}{\textbf{Mesh (elements)}} & \multicolumn{2}{c}{\textbf{Model}} \\
\cmidrule(lr){3-4}
 & & \textbf{Cube} & \textbf{Cylinder} \\
\midrule
\multirow{4}{*}{IGA-linear ($p=1$)} 
 & $4 \times 4 \times 4$   & 0.087931 & 0.074308 \\
 & $8 \times 8 \times 8$   & 0.102632 & 0.086212 \\
 & $10 \times 10 \times 10$ & 0.104291 & 0.087449 \\
 & $16 \times 16 \times 16$ & 0.106066 & 0.088744 \\
\midrule
\multirow{4}{*}{IGA-quadratic ($p=2$)} 
 & $4 \times 4 \times 4$   & 0.106458 & 0.088333 \\
 & $8 \times 8 \times 8$   & 0.107111 & 0.089438 \\
 & $10 \times 10 \times 10$ & 0.107157 & 0.089503 \\
 & $16 \times 16 \times 16$ & 0.107187 & 0.089544 \\
\midrule
\multirow{4}{*}{IGA-cubic ($p=3$)} 
 & $4 \times 4 \times 4$   & 0.107379 & 0.089764 \\
 & $8 \times 8 \times 8$   & 0.107206 & 0.089570 \\
 & $10 \times 10 \times 10$ & 0.107197 & 0.089558 \\
 & $16 \times 16 \times 16$ & 0.107193 & 0.089552 \\
\bottomrule
\end{tabular}
\end{table}

\subsubsection{3D transient analytical verification in a cubic domain}
\label{subsec: res_iga_transient}
\begin{figure}[htbp]
\centering
\begin{subfigure}[b]{0.48\textwidth}
    \centering
    \includegraphics[width=\textwidth]{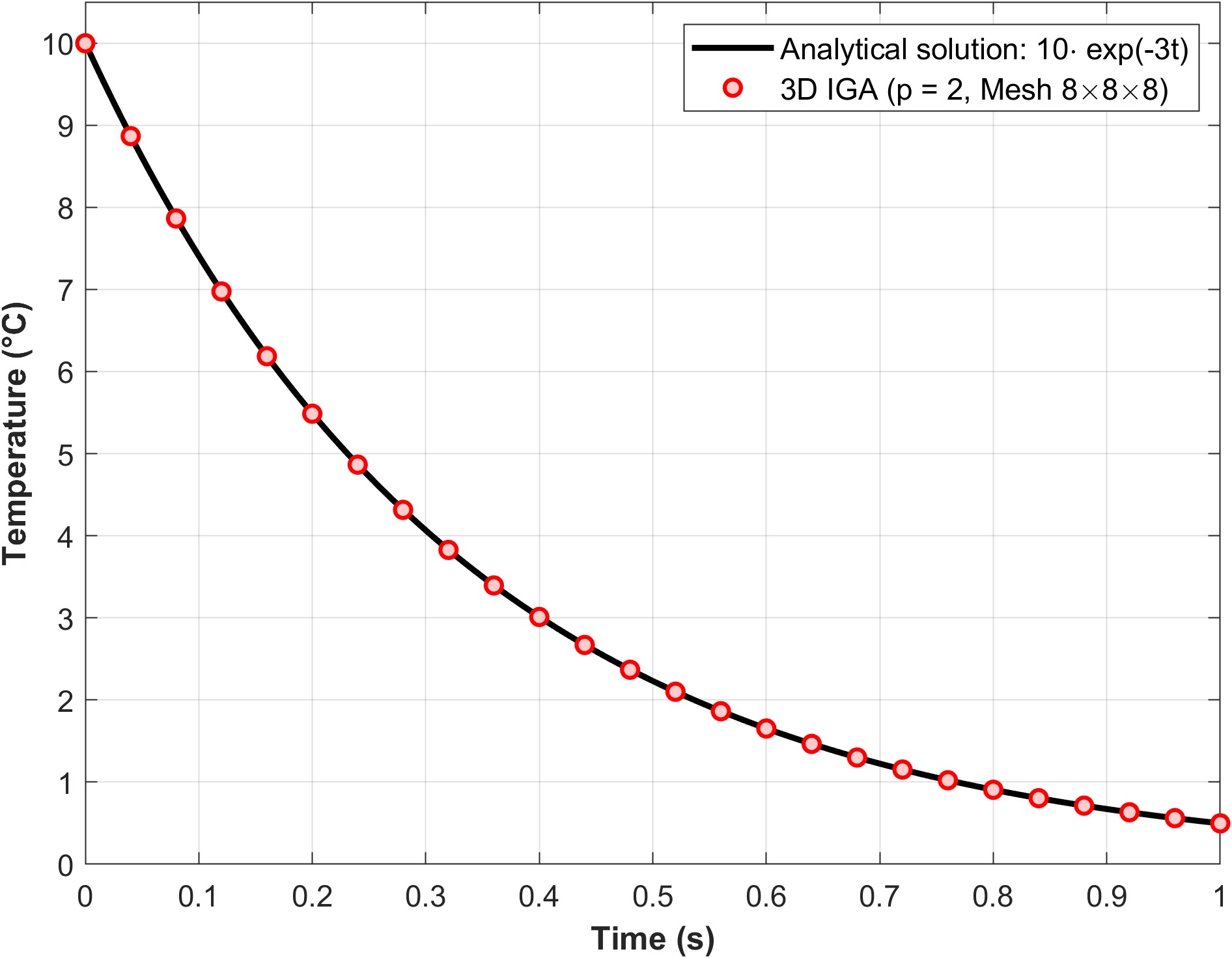}
    \caption{}
    \label{fig:transient_history}
\end{subfigure}
\hfill
\begin{subfigure}[b]{0.48\textwidth}
    \centering
    \includegraphics[width=\textwidth]{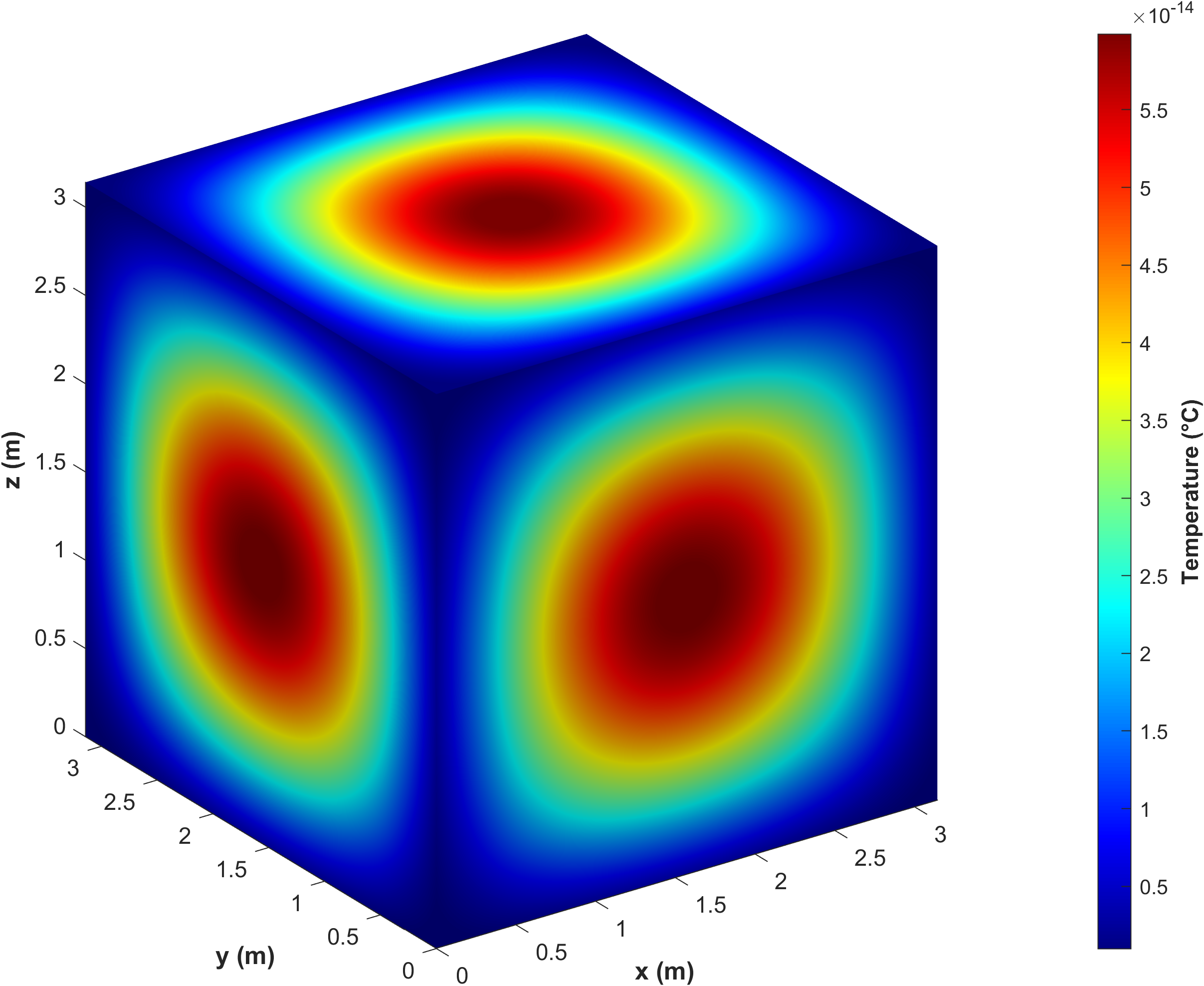}
    \caption{}
    \label{fig:transient_3d_final}
\end{subfigure}
\caption{3D transient heat conduction verification in domain $[0, \pi]^3\text{ m}^3$: (a) temporal decay of temperature at the center point $P(\pi/2, \pi/2, \pi/2)$ comparing triquadratic 3D IGA ($8 \times 8 \times 8$ mesh, $\Delta t = 0.01\text{ s}$) against the exact analytical solution $10e^{-3t}$ and (b) volumetric temperature contour at $t = 1.0\text{ s}$.}
\label{fig:transient_verification_composite}
\end{figure}

The second test considers transient diffusion in the cube $\Omega = [0, \pi]^3$\,m$^3$ with $\kappa = 1.0$\,W/(m$\cdot^\circ$C) and $\rho c_p = 1.0$\,J/(m$^3\cdot^\circ$C), i.e., a unit diffusivity $\alpha = 1.0$\,m$^2$/s. The initial temperature is $T(x, y, z, 0) = 10 \sin x \sin y \sin z$ and all six faces are kept at $T = 0$ for $t > 0$. Since $\nabla^2 (\sin x \sin y \sin z) = -3 \sin x \sin y \sin z$, the solution of $(\rho c_p)\, \partial T / \partial t = \nabla \cdot (\kappa \nabla T)$ is
\begin{equation}
    T_{\text{exact}}(x, y, z, t) = 10 e^{-3t} \sin(x) \sin(y) \sin(z)
    \label{eq:transient_exact_sol}
\end{equation}
which decays at the rate $\lambda = 3\alpha = 3.0$\,s$^{-1}$. The cube is discretized with triquadratic NURBS ($p = 2$) on an $8 \times 8 \times 8$ mesh ($1000$ DOFs) and integrated in time with the Crank--Nicolson scheme ($\beta = 0.5$) and $\Delta t = 0.01$\,s up to $t = 1.0$\,s ($100$ steps). At the centre $P(\pi/2, \pi/2, \pi/2)$, the temperature decreases from $10.0^\circ$C to $5.486104^\circ$C at $t = 0.20$\,s (exact $5.488116^\circ$C, error $0.0367\%$), $2.230264^\circ$C at $t = 0.50$\,s (exact $2.231302^\circ$C, $0.0465\%$) and $0.497558^\circ$C at $t = 1.00$\,s (exact $0.497871^\circ$C, $0.0629\%$). The computed history matches the exact curve ($R^2 > 0.9999$, \Cref{fig:transient_verification_composite}a) and the field at $t = 1.0$\,s preserves full problem symmetry (\Cref{fig:transient_verification_composite}b). This verifies both the capacity matrix $\mathbf{M}$ and the time integration. For TPMS cores, $\mathbf{M}$ is assembled identically using the volume-averaged capacity $(\rho c_p)_{\text{eff}} = \rho^* \rho_s c_{p,s}$ of \Cref{eq:effective_heat_capacity_approx}.

\subsubsection{Multiscale steady and transient benchmark against pore-resolved literature data}
\label{subsec: gyroid_scaling_benchmark}

The third test couples \Cref{eq: k*} with IGA and compares the results with pore-resolved simulations. \Cref{tab:huang_table4_benchmark} reports the steady temperatures $T_{\text{bottom}}$, $T_{\text{top}}$ and $\Delta T$ for a $30 \times 30 \times 30$\,mm$^3$ Ti-6Al-4V block ($k_s = 7.955$\,W/(m$\cdot$K)) containing a Sheet Gyroid core at $\rho^* = 0.50$ ($k_{\text{eff}} = 2.937$\,W/(m$\cdot$K)). The block is heated from below ($P = 1.50$\,W, $q = 1666.67$\,W/m$^2$) and cooled by top convection ($h = 12.0$\,W/(m$^2\cdot$K), $T_\infty = 20.0^\circ$C), matching Table~4 by \citet{Huang24_MultiscaleTopology}. Since $k_{\text{eff}}$ is an input to the IGA model, only the predicted temperatures are compared.

\begin{table}[!ht]
    \centering
    \caption{Steady temperatures $T_{\text{bottom}}$, $T_{\text{top}}$ and $\Delta T$ of the solid and Sheet Gyroid ($\rho^* = 0.50$) blocks heated from below ($P = 1.50$\,W) and cooled by convection on top ($h = 12.0$\,W/(m$^2\cdot$K)), compared with \citet{Huang24_MultiscaleTopology}.}
    \label{tab:huang_table4_benchmark}
    \begin{small}
    {\renewcommand\arraystretch{1.3}
    {\tabcolsep = 4.5mm
    \begin{tabular}{lccc}
        \hline
        Structure / Case & $T_{\text{bottom}}$ ($^\circ$C) & $T_{\text{top}}$ ($^\circ$C) & $\Delta T$ ($^\circ$C) \\
        \hline
        Solid \citep{Huang24_MultiscaleTopology} & $165.38$ & $158.89$ & $6.49$ \\
        {Sheet-Gyroid ($\rho^* = 0.50$)} \citep{Huang24_MultiscaleTopology} & $176.60$ & $158.89$ & $17.71$ \\
        {Sheet-Gyroid ($\rho^* = 0.50$), present} & $175.91$ & $158.89$ & $17.02$ \\
        \hline
    \end{tabular}}}
    \end{small}
\end{table}

With $512$ DOFs, the homogenized IGA model gives $T_{\text{bottom}} = 175.91^\circ$C, $T_{\text{top}} = 158.89^\circ$C and $\Delta T = 17.02^\circ$C, against $176.60^\circ$C and $17.71^\circ$C in the pore-resolved COMSOL model by \citet{Huang24_MultiscaleTopology}, i.e., differences of $0.39\%$ ($0.69^\circ$C) in $T_{\text{bottom}}$ and $3.88\%$ in $\Delta T$. In both models, the top temperature matches the convective equilibrium value $T_\infty + q/h = 158.89^\circ$C. Compared with the solid block (\citet{Huang24_MultiscaleTopology}) ($T_{\text{bottom}} = 165.38^\circ$C, $\Delta T = 6.49^\circ$C), the Sheet Gyroid lattice at $\rho^* = 0.50$ increases the temperature drop by $10.53^\circ$C, because its effective conductivity is lower ($2.937$ vs.\ $7.955$\,W/(m$\cdot$K)). The homogenized model thus captures the steady thermal resistance of the pore-resolved lattice without meshing it.

\begin{figure}[!ht]
    \centering
    \includegraphics[width=0.78\linewidth]{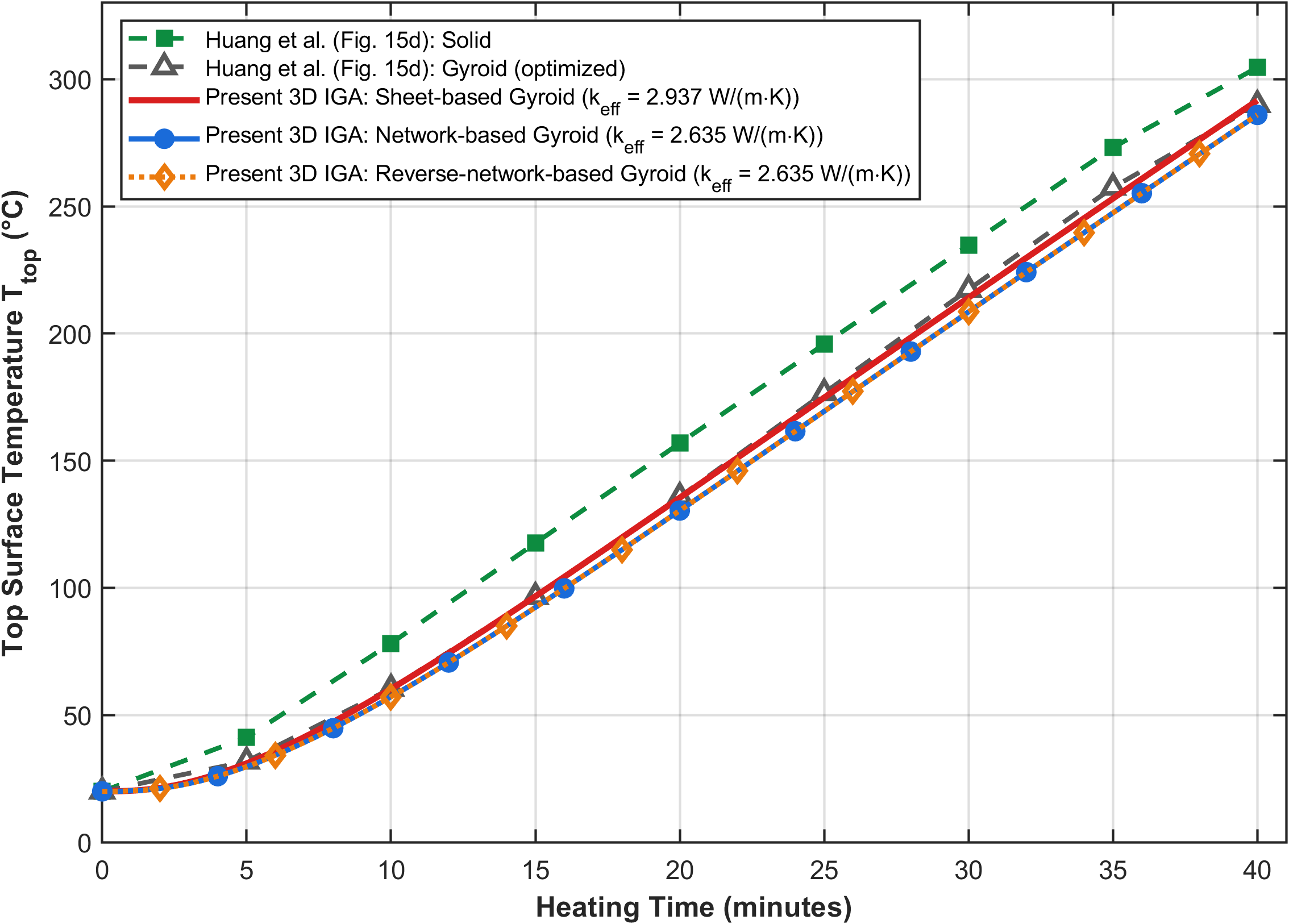}
    \caption{Top temperature $T_{\text{top}}(t)$ of the $60$\,mm copper--core--copper sandwich during $40$\,min of heating ($h = 6.0$\,W/(m$^2\cdot$K)): solid and Gyroid curves by \citet{Huang24_MultiscaleTopology} (their Figure~15d) and present IGA results for the Sheet, Network and Reverse-network Gyroid cores ($\rho^* = 0.50$).}
    \label{fig:huang_transient_top}
\end{figure}

For the transient case, \Cref{fig:huang_transient_top} compares the top temperature $T_{\text{top}}(t)$ over $40$\,min of heating with results reported by \citet{Huang24_MultiscaleTopology} (their Figure~15d). The domain is a $60$\,mm three-patch sandwich consisting of two $15$\,mm copper plates bounding a $30$\,mm Ti-6Al-4V core ($1024$ DOFs, $h = 6.0$\,W/(m$^2\cdot$K), $T_\infty = 20.0^\circ$C). Under $q = 20.65$\,kW/m$^2$, the uniform Sheet Gyroid core ($k_{\text{eff}} = 2.937$\,W/(m$\cdot$K)) reaches $T_{\text{top}} = 135.44^\circ$C at $20$\,min and $291.61^\circ$C at $40$\,min. The topology-optimized Gyroid structure reported by  \citet{Huang24_MultiscaleTopology} reaches $135.8^\circ$C and $289.9^\circ$C at the same times, corresponding to differences of $0.27\%$ and $0.59\%$ ($1.71^\circ$C). Because conduction is purely 1D with insulated sides and no pore convection, spatial density grading at fixed volume fraction ($\rho^* = 0.50$) offers little gain over a uniform core. The Network and Reverse-network Gyroid cores ($k_{\text{eff}} = 2.635$\,W/(m$\cdot$K)) give lower top temperatures of $130.40^\circ$C at $20$\,min and $285.93^\circ$C at $40$\,min. Their core temperature drop is also larger ($\Delta T = 125.88^\circ$C vs.\ $113.37^\circ$C for the Sheet), while all three cores remain cooler on top than a solid Ti-6Al-4V core ($304.6^\circ$C at $40$\,min). Since all three lattice cores share the same density and heat capacity $(\rho c_p)_{\text{eff}} = \rho^* (\rho c_p)_s$, this gap comes strictly from conductivity. At $40$\,min, switching from Network to Sheet raises $T_{\text{top}}$ by $5.68^\circ$C without topology optimization. Moreover, the Network and Reverse-network curves coincide because the Gyroid is balanced ($f(-\mathbf{x}) = -f(\mathbf{x})$), making its two skeletal forms congruent. These checks verify that \Cref{eq: k*} and the volume-averaged capacity predict the transient response of the multi-patch assembly accurately.

\subsection{Multiscale thermal conduction survey across 78 TPMS architectures in a 3D cylinder}
\label{subsec: cylinder_78_tpms_all}

\subsubsection{Steady-state heat conduction across multi-density regimes}
\label{subsec: cylinder_78_tpms_survey}

To evaluate curved bodies and compare all homogenized architectures, steady conduction is computed in a solid circular cylinder of height $H = 30.0$\,mm and radius $R = 15.0$\,mm. The cross-sectional area is $A = 706.86$\,mm$^2$, modeled exactly with quadratic NURBS ($p = 2$, $6 \times 6 \times 6$ elements, $512$ DOFs) for Ti-6Al-4V ($k_s = 7.955$\,W/(m$\cdot$K)). As in the cubic benchmark, a heat input $P = 1.50$\,W ($q = P/A = 2122.07$\,W/m$^2$) enters the bottom face ($z = 0$), convection acts on the top face ($z = H$, $h = 12.0$\,W/(m$^2\cdot$K), $T_\infty = 20.0^\circ$C) and the curved wall is insulated.

\begin{figure}[!ht]
    \centering
    \includegraphics[width=0.78\linewidth]{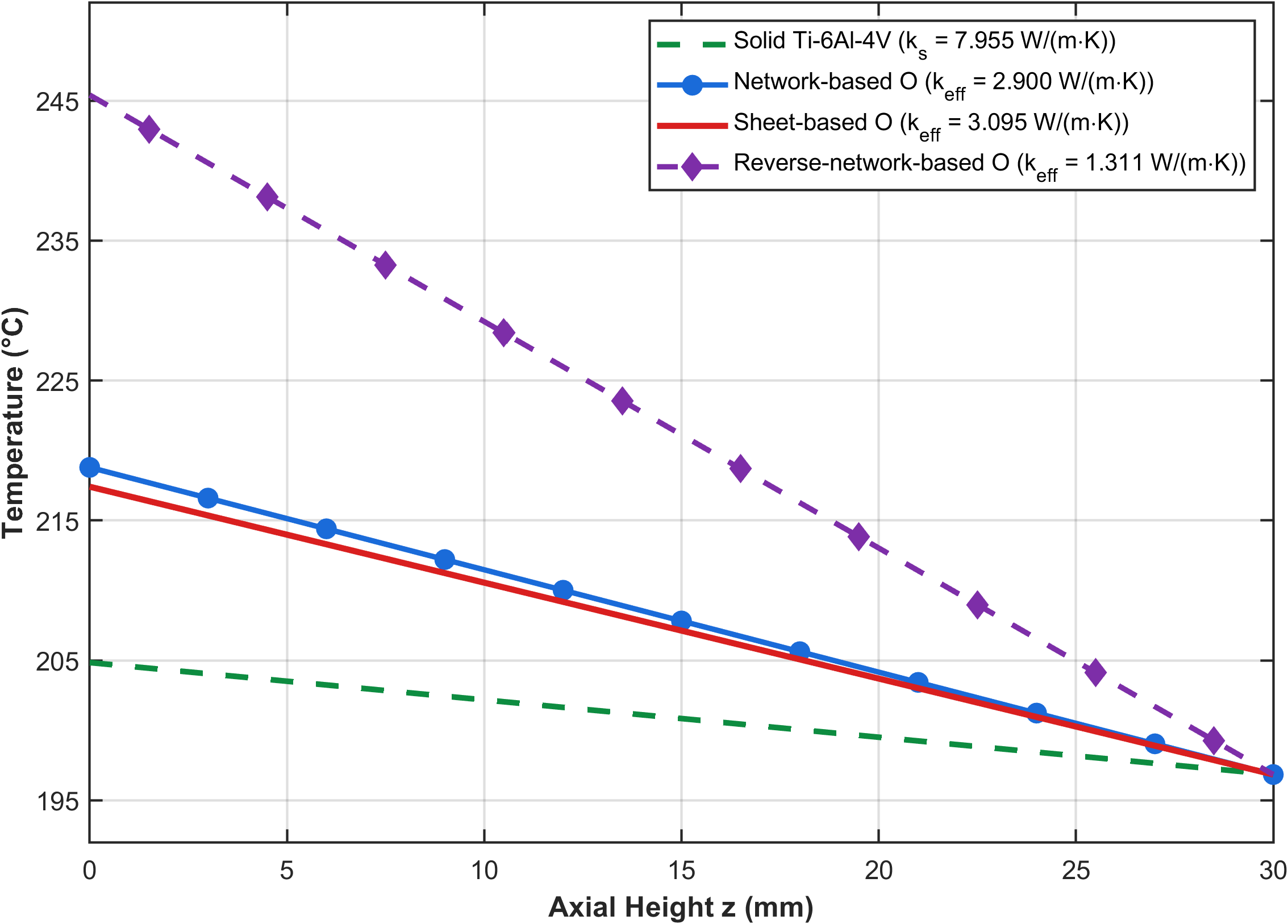}
    \caption{Steady axial temperature profiles $T(z)$ in the Ti-6Al-4V cylinder ($R = 15.0$\,mm, $H = 30.0$\,mm, $P = 1.50$\,W, $h = 12.0$\,W/(m$^2\cdot$K)): solid cylinder ($k_s = 7.955$\,W/(m$\cdot$K)) and Network, Sheet and Reverse-network OCTO ($\text{O}$) lattices at $\rho^* = 0.50$.}
    \label{fig:cyl_octo_profiles}
\end{figure}

\begin{figure}[!ht]
    \centering
    \includegraphics[width=0.98\linewidth]{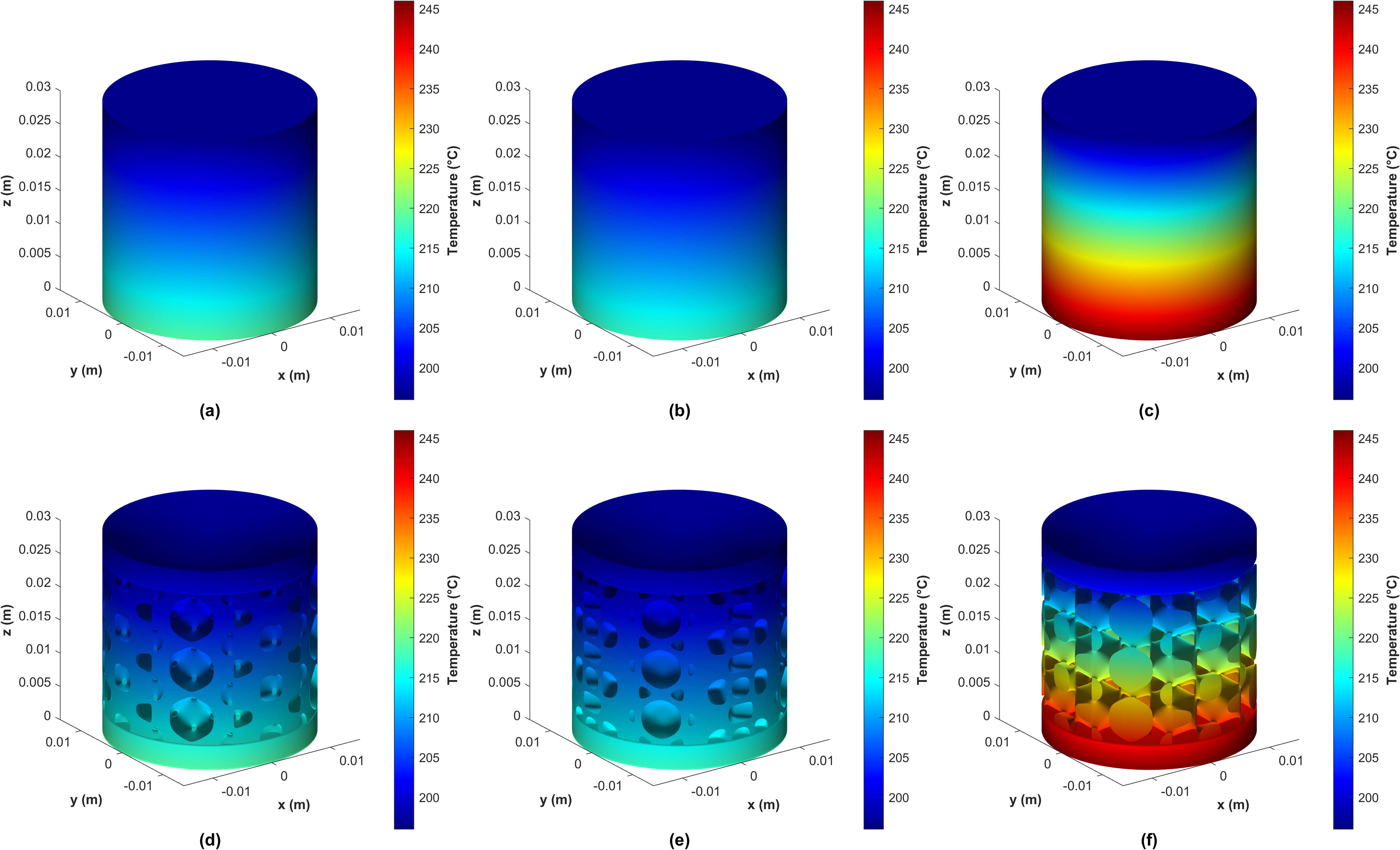}
    \caption{Steady temperature fields in the OCTO ($\text{O}$) cylinder ($R = 15.0$\,mm, $H = 30.0$\,mm, $\rho^* = 0.50$, common scale $[196.0, 246.0]^\circ$C): (a--c) homogenized IGA models of the Network ($k_{\text{eff}} = 2.900$\,W/(m$\cdot$K)), Sheet ($3.095$\,W/(m$\cdot$K)) and Reverse-network ($1.311$\,W/(m$\cdot$K)) lattices; (d--f) the same fields mapped onto the lattice geometry ($3.75$\,mm solid end caps, $22.5$\,mm core, $7.50$\,mm cells).}
    \label{fig:cyl_octo_3d}
\end{figure}

\Cref{fig:cyl_octo_profiles,fig:cyl_octo_3d} first compare the three OCTO ($\text{O}$) lattices at $\rho^* = 0.50$ against the solid Ti-6Al-4V cylinder. OCTO is unbalanced and its three constructions show the largest spread among the types in \Cref{fig:tpms_78_diffusivity,fig:tpms_78_effusivity}. Unlike the balanced Gyroid of \Cref{subsec: gyroid_scaling_benchmark} whose Network and Reverse-network forms coincide, \Cref{eq: k*} gives three separate conductivities for OCTO. Specifically, $k_{\text{eff}} = 3.095$\,W/(m$\cdot$K) for Sheet ($\rho^*_{crit} = 0$), $2.900$\,W/(m$\cdot$K) for Network ($\rho^*_{crit} = 0.225$) and $1.311$\,W/(m$\cdot$K) for Reverse-network, which sits close to its critical density $\rho^*_{crit} = 0.471$. Across all four cylinders (\Cref{fig:cyl_octo_profiles}), the top face reaches the convective equilibrium $T_{\text{top}} = T_\infty + q/h = 196.84^\circ$C. Radial temperature differences between the axis and the rim remain below $4.53 \times 10^{-6\,\circ}$C, confirming that exact NURBS boundaries avoid faceting errors on curved insulated walls. However, the axial drop $\Delta T = T_{\text{bottom}} - T_{\text{top}}$ varies widely. Sheet $\text{O}$ ($T_{\text{bottom}} = 217.41^\circ$C, $\Delta T = 20.57^\circ$C) and Network $\text{O}$ ($T_{\text{bottom}} = 218.79^\circ$C, $\Delta T = 21.95^\circ$C) differ by only $1.38^\circ$C at the base and sit moderately above the solid cylinder ($T_{\text{bottom}} = 204.84^\circ$C, $\Delta T = 8.00^\circ$C). By contrast, Reverse-network $\text{O}$ reaches $T_{\text{bottom}} = 245.41^\circ$C ($\Delta T = 48.57^\circ$C). Relative to Reverse-network $\text{O}$, Sheet and Network $\text{O}$ cut $\Delta T$ by $57.6\%$ ($28.00^\circ$C) and $54.8\%$ ($26.62^\circ$C), respectively, while Network conductivity is $2.21$ times that of its Reverse-network counterpart. \Cref{fig:cyl_octo_3d} displays these temperature fields on a shared scale ($[196.0, 246.0]^\circ$C) for both the homogenized NURBS cylinders (\Cref{fig:cyl_octo_3d}a--c) and the mapped lattice geometries (\Cref{fig:cyl_octo_3d}d--f, comprising a $22.5$\,mm core of $7.50$\,mm cells between $3.75$\,mm solid end caps). The geometry explains the thermal gap. Continuous walls in Sheet $\text{O}$ and thick struts in Network $\text{O}$ provide direct axial paths, whereas Reverse-network $\text{O}$ forms bulky lobes linked by thin throats near pinch-off that trap heat near the base.

\begin{figure}[!ht]
    \centering
    \begin{subfigure}[b]{0.485\textwidth}
        \centering
        \includegraphics[width=\textwidth]{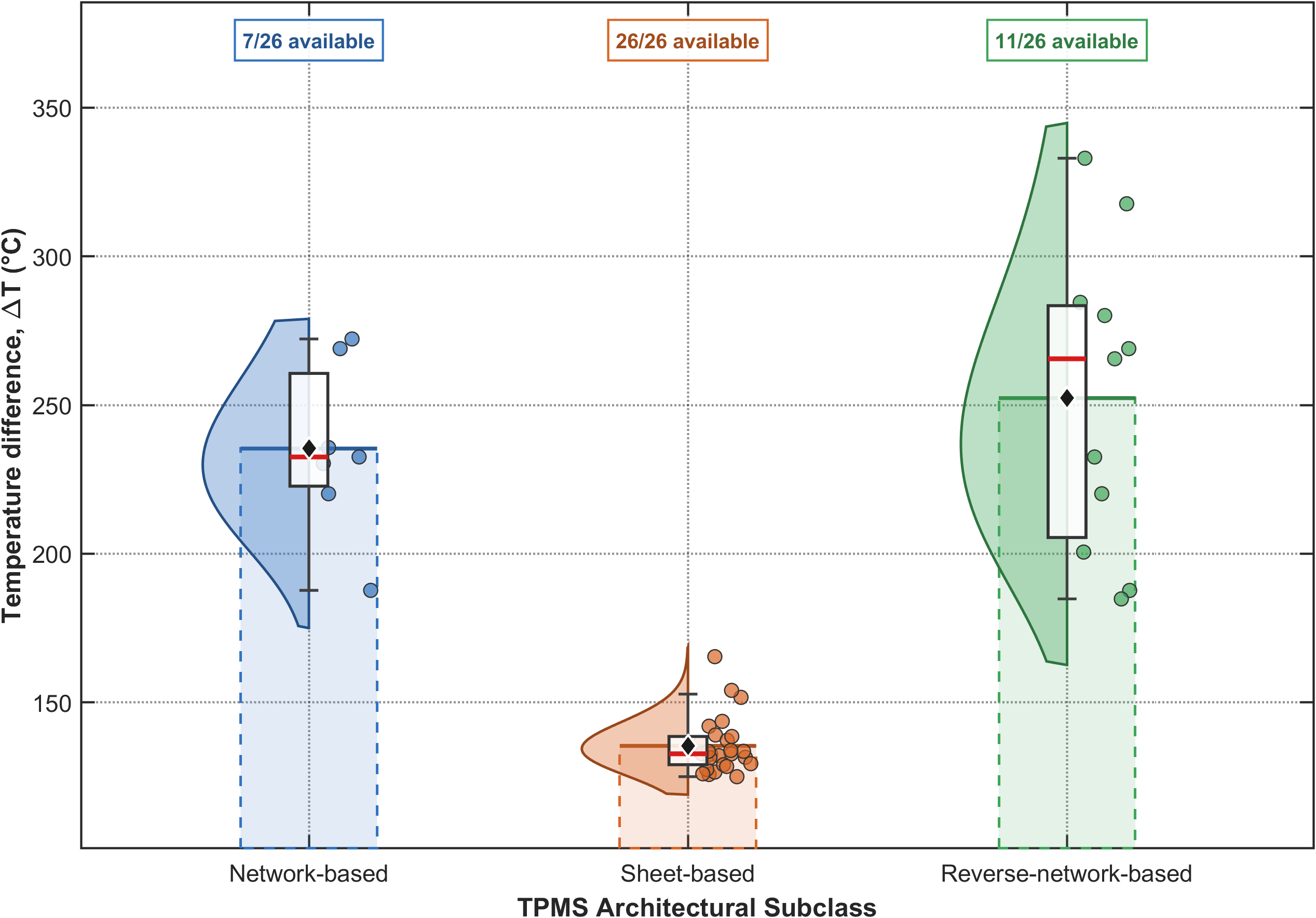}
        \caption{$\rho^* = 0.1$}
        \label{fig:cyl_raincloud_rho01}
    \end{subfigure}
    \hfill
    \begin{subfigure}[b]{0.485\textwidth}
        \centering
        \includegraphics[width=\textwidth]{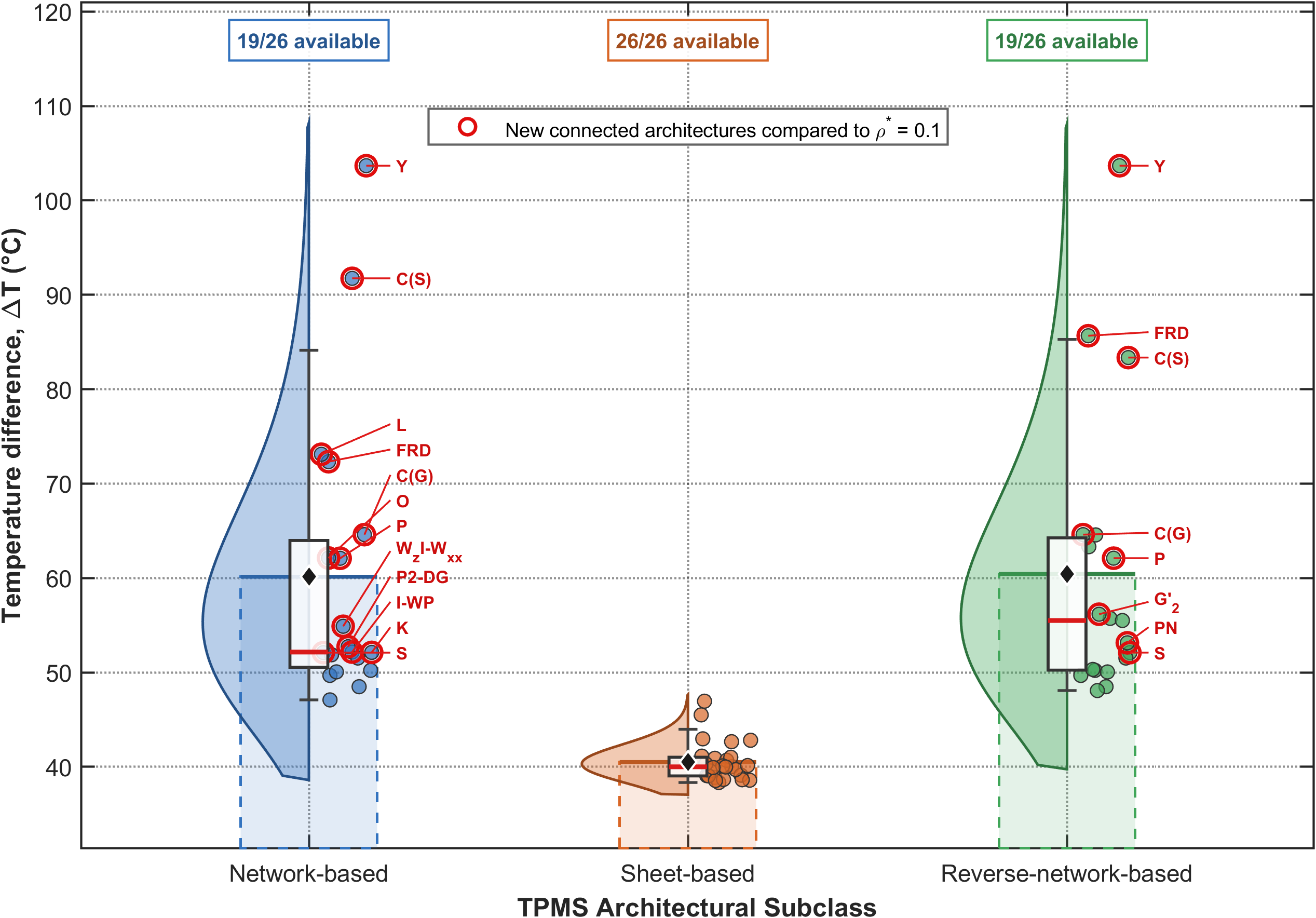}
        \caption{$\rho^* = 0.3$}
        \label{fig:cyl_raincloud_rho03}
    \end{subfigure}
    \\[2mm]
    \begin{subfigure}[b]{0.485\textwidth}
        \centering
        \includegraphics[width=\textwidth]{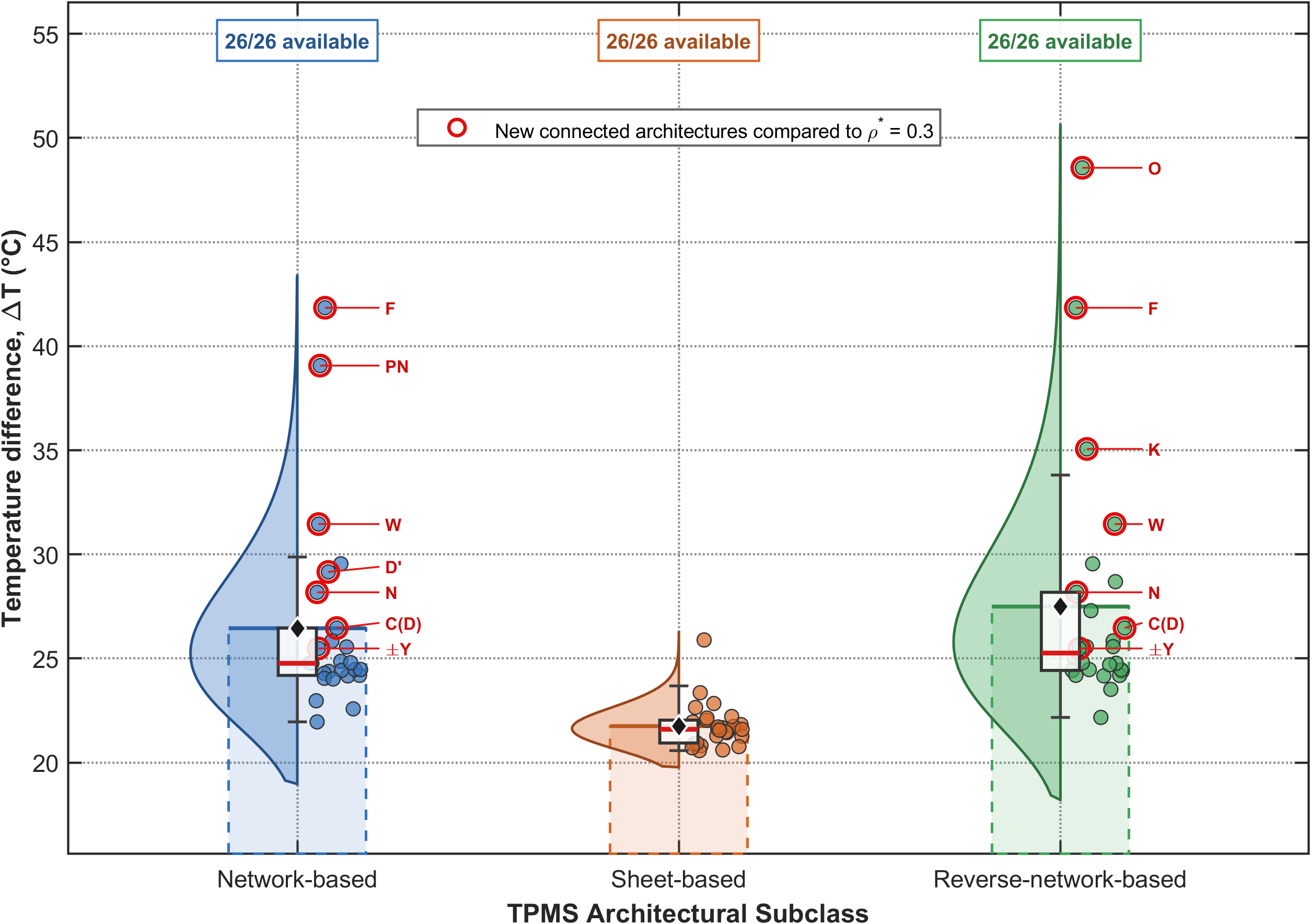}
        \caption{$\rho^* = 0.5$}
        \label{fig:cyl_raincloud_rho05}
    \end{subfigure}
    \hfill
    \begin{subfigure}[b]{0.485\textwidth}
        \centering
        \includegraphics[width=\textwidth]{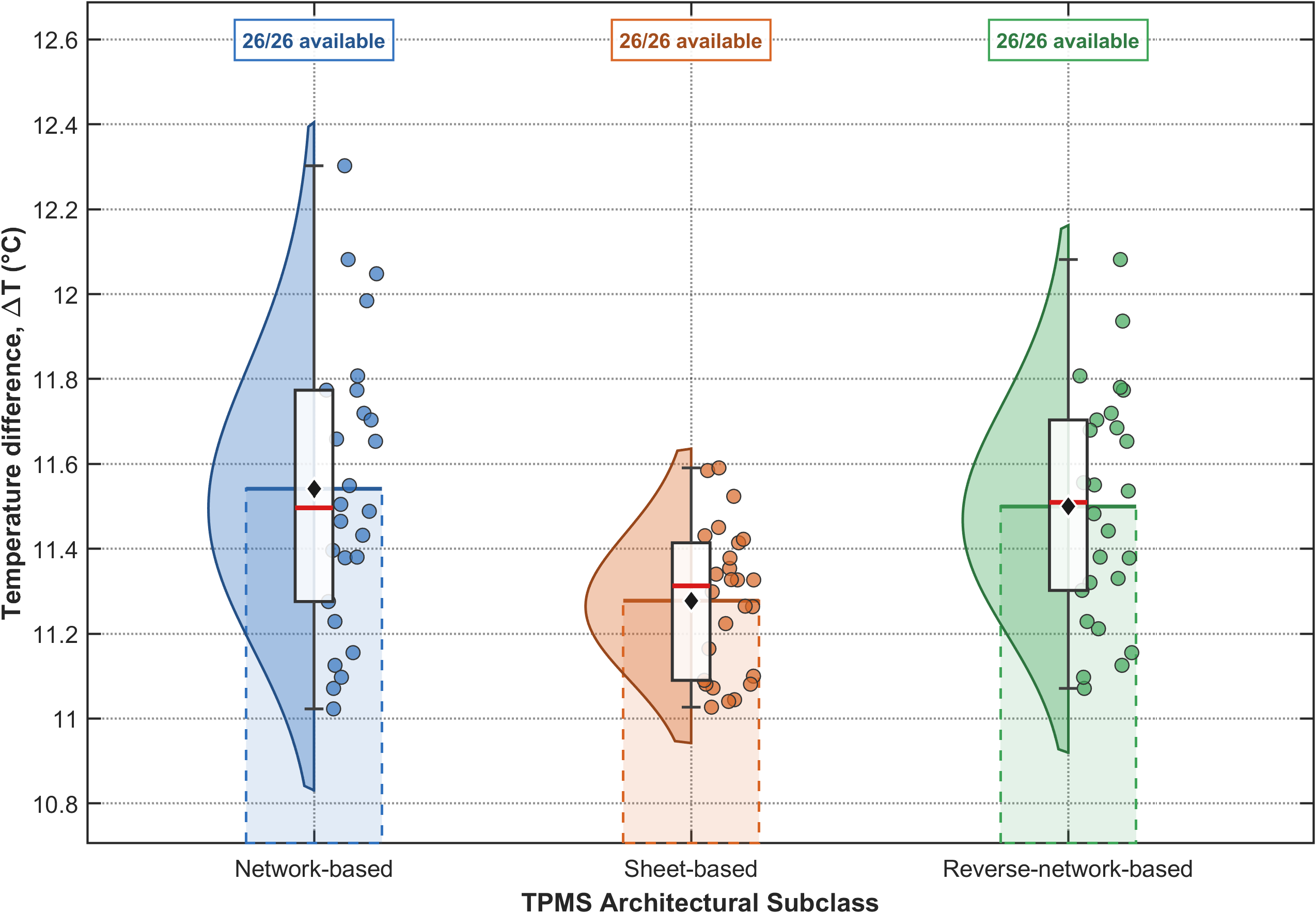}
        \caption{$\rho^* = 0.8$}
        \label{fig:cyl_raincloud_rho08}
    \end{subfigure}
    \caption{Distributions of the steady axial temperature drop $\Delta T$ of the $78$ TPMS architectures ($26$ types $\times$ $3$ solid constructions) in the NURBS cylinder ($R = 15.0$\,mm, $H = 30.0$\,mm, $P = 1.50$\,W, $h = 12.0$\,W/(m$^2\cdot$K)) at (a) $\rho^* = 0.1$, (b) $\rho^* = 0.3$, (c) $\rho^* = 0.5$ and (d) $\rho^* = 0.8$. Each group shows the mean (bar and diamond), a half-violin density curve (shifted lognormal), the individual architectures and a box plot; the number of connected architectures is given at the top and architectures that become connected at that density are circled in red.}
    \label{fig:cyl_78_tpms_raincloud}
\end{figure}

\Cref{fig:cyl_78_tpms_raincloud} extends the comparison to all $78$ architectures at four densities, $\rho^* \in \{0.1, 0.3, 0.5, 0.8\}$. Disconnected cases ($\rho^* \le \rho^*_{crit}$) are excluded and the connected count is shown above each column. Architectures newly connected at each density are circled in red. Three clear trends emerge. First, Sheet lattices perform best and show the smallest scatter. With no critical density, all $26$ Sheet lattices conduct at every density, yielding mean drops of $135.33$, $40.51$, $21.75$ and $11.28^\circ$C from $\rho^* = 0.1$ to $0.8$ with low standard deviations ($\text{SD} = 9.55^\circ$C at $\rho^* = 0.1$ and $1.09^\circ$C at $\rho^* = 0.5$). Skeletal groups lose most members at low density. Only $7$ of the $26$ Network and $11$ of the $26$ Reverse-network lattices conduct at $\rho^* = 0.1$, rising to $19$ in both groups at $\rho^* = 0.3$ and all $26$ at $\rho^* = 0.5$. Second, individual TPMS types differ widely within the same construction due to path tortuosity and proximity to $\rho^*_{crit}$ in \Cref{eq: k*}. At $\rho^* = 0.1$, $\Delta T$ spans $[187.65, 272.22]^\circ$C for Network lattices (from $\text{G}$ to $\text{C(I}_2\text{-Y}^{**})$), $[184.77, 333.01]^\circ$C for Reverse-network lattices (from $\text{I-WP}$ to $\text{G}'$) and $[124.98, 165.35]^\circ$C for Sheet lattices (from $\text{G}$ to $\text{W}$). Near-threshold lattices create long upper tails, up to $103.68^\circ$C for both Network and Reverse-network $\text{Y}$ at $\rho^* = 0.3$ and $48.57^\circ$C for Reverse-network $\text{O}$ at $\rho^* = 0.5$. Third, complementary skeletal lattices of unbalanced types behave very differently. At $\rho^* = 0.5$, OCTO gives the lowest Network drop ($21.95^\circ$C) yet the highest Reverse-network drop ($48.57^\circ$C), whereas $\text{PN}$ reverses that order ($39.07^\circ$C vs.\ $22.17^\circ$C). Meanwhile, Sheet $\text{O}$ ($20.57^\circ$C) and $\text{F}$ ($20.71^\circ$C) sit below the means of both skeletal groups. At $\rho^* = 0.8$, thick walls cause all $78$ architectures to approach the solid cylinder ($\Delta T_{\text{solid}} = 8.00^\circ$C), giving group means of $11.28$--$11.54^\circ$C with $\text{SD} \le 0.34^\circ$C. These results extend prior Gyroid studies \citep{Modrek22_OptimizationPorous, Huang24_MultiscaleTopology} across all $78$ architectures. For $\rho^* \le 0.5$, Sheet lattices provide the highest and most consistent conduction, whereas solid fraction controls conduction near full density.

\subsubsection{Transient heating response and spatiotemporal 3D temperature fields}
\label{subsec: cylinder_78_tpms_transient}

\begin{figure}[!ht]
    \centering
    \begin{subfigure}[b]{0.485\textwidth}
        \centering
        \includegraphics[width=\textwidth]{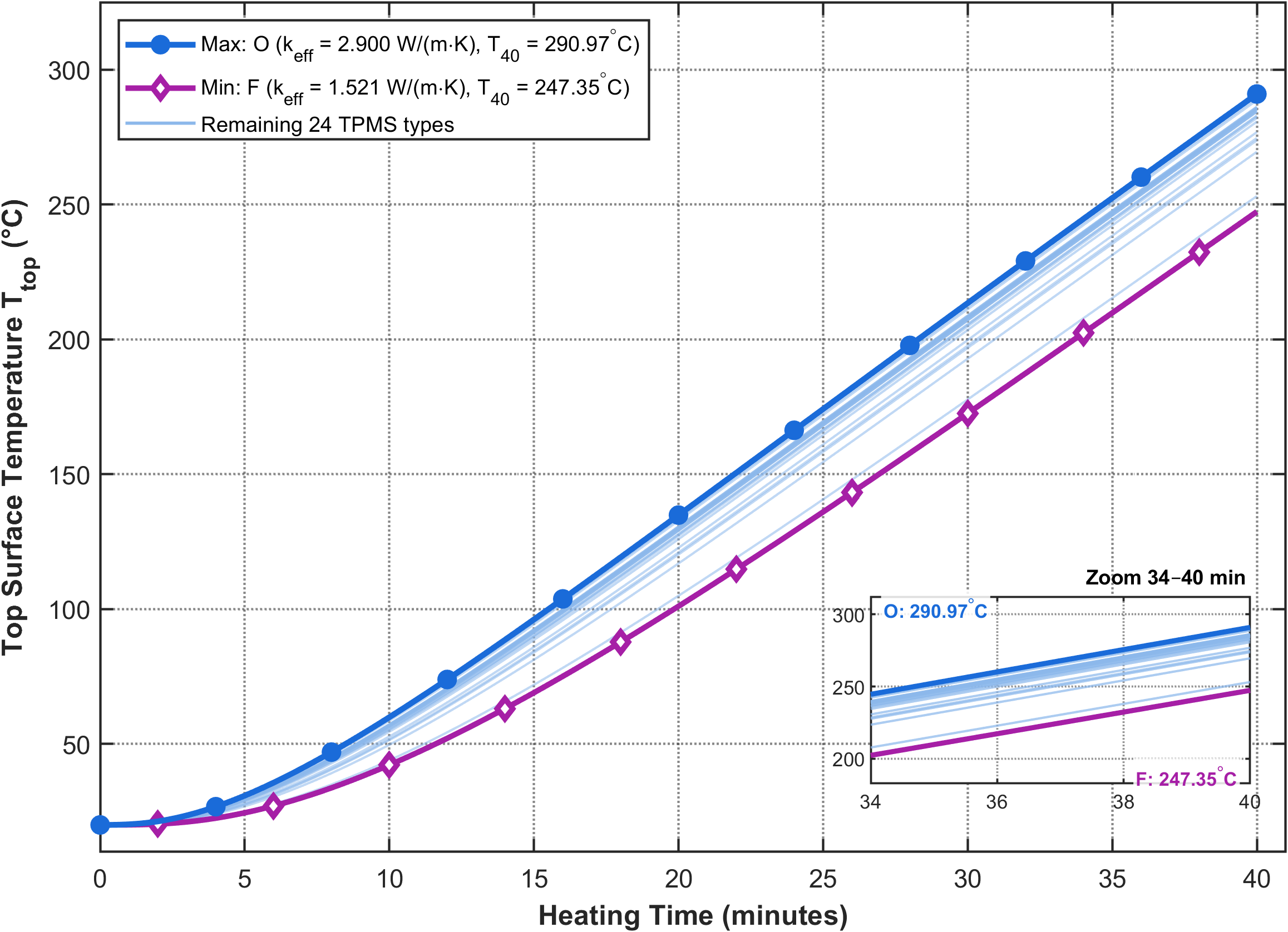}
        \caption{Network-based TPMS ($26$ types)}
        \label{fig:cyl_trans_network}
    \end{subfigure}
    \hfill
    \begin{subfigure}[b]{0.485\textwidth}
        \centering
        \includegraphics[width=\textwidth]{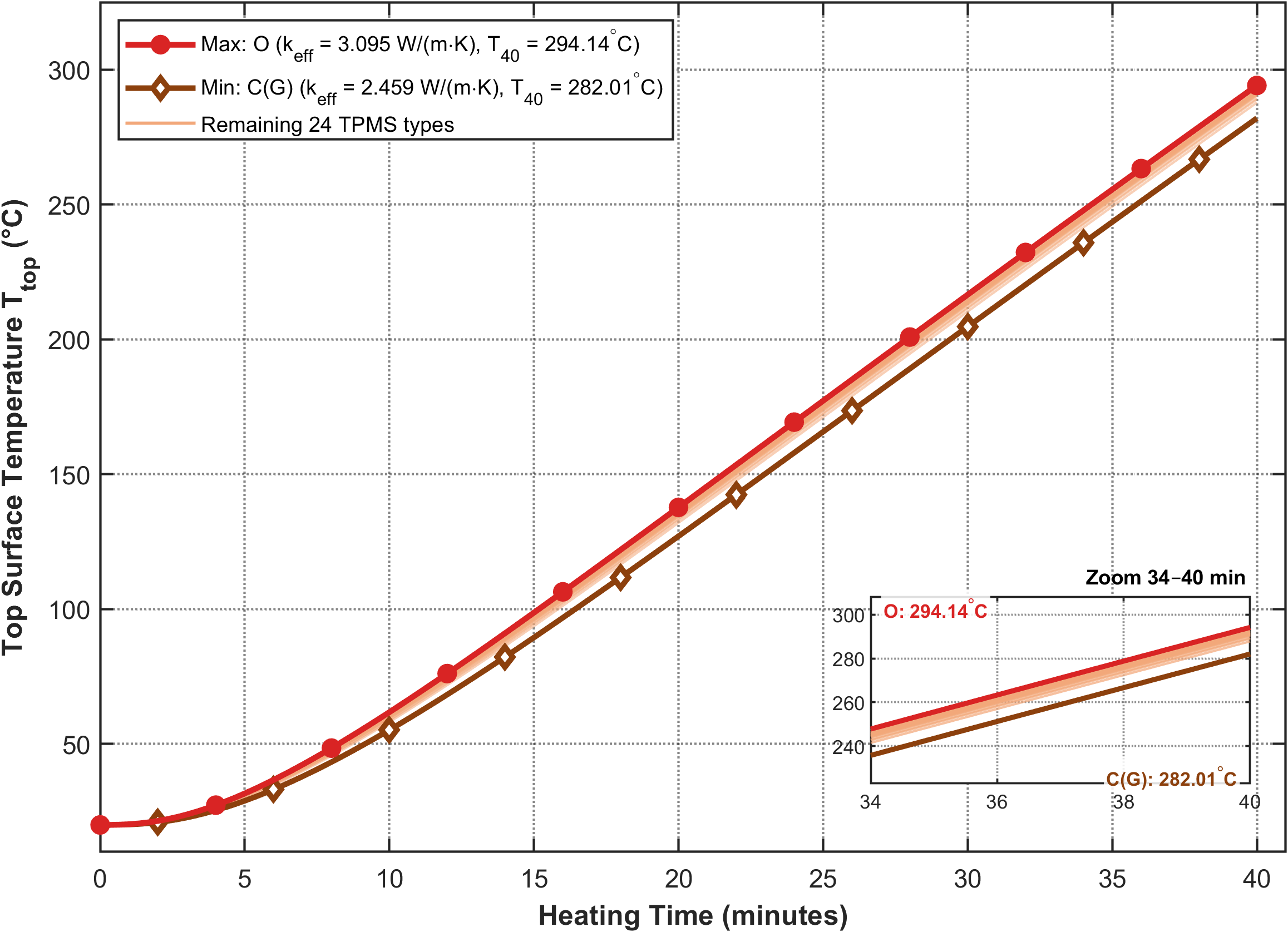}
        \caption{Sheet-based TPMS ($26$ types)}
        \label{fig:cyl_trans_sheet}
    \end{subfigure}
    \\[2mm]
    \begin{subfigure}[b]{0.485\textwidth}
        \centering
        \includegraphics[width=\textwidth]{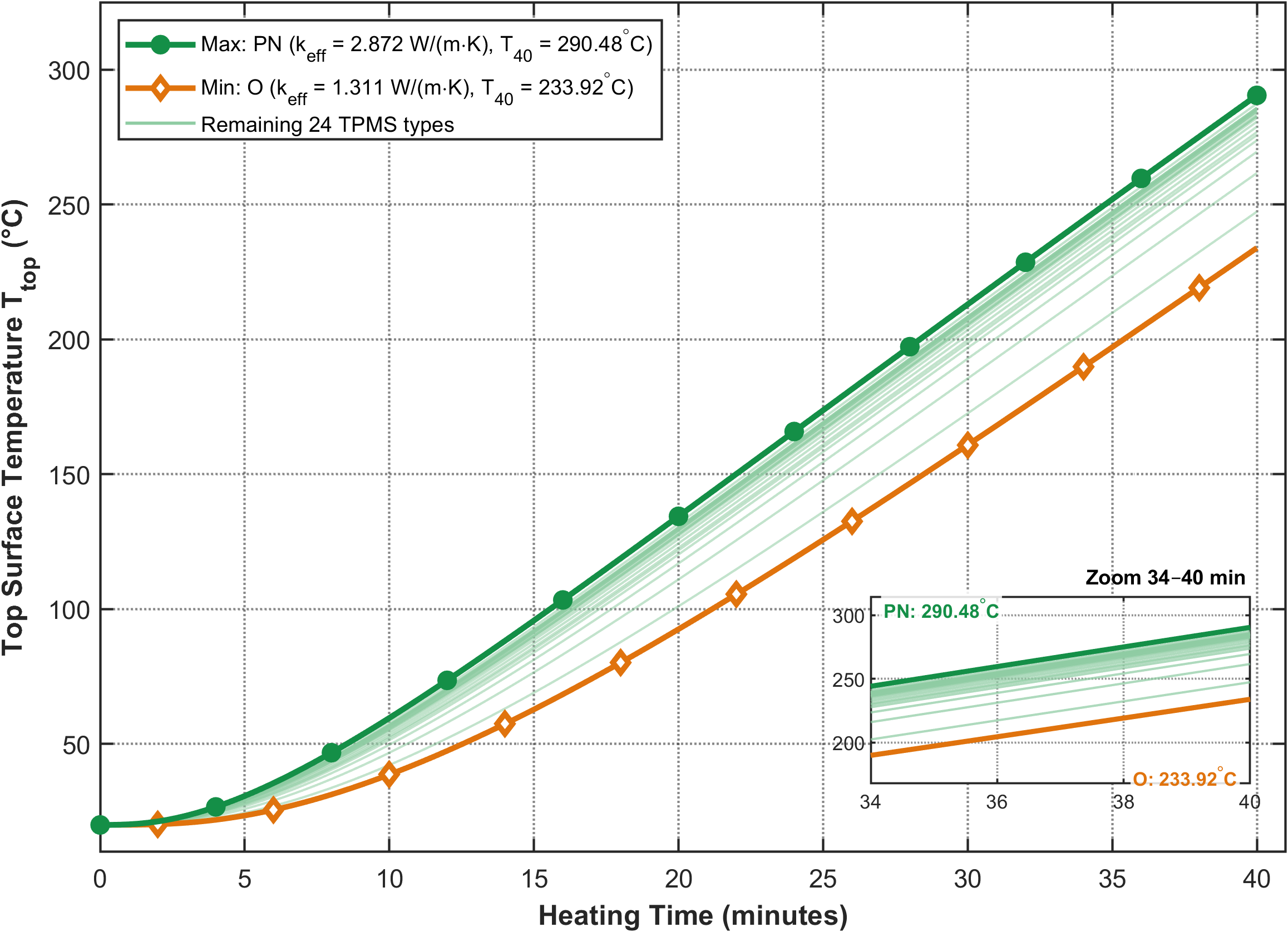}
        \caption{Reverse-network-based TPMS ($26$ types)}
        \label{fig:cyl_trans_revnet}
    \end{subfigure}
    \caption{Top temperature $T_{\text{top}}(t)$ of the three-patch copper--core--copper cylinder ($R = 15.0$\,mm, $H = 60.0$\,mm, $\rho^* = 0.50$, $q = 20.65$\,kW/m$^2$, $h = 6.0$\,W/(m$^2\cdot$K)) for all $78$ cores: (a) Network, (b) Sheet and (c) Reverse-network lattices. The extreme types are highlighted and the insets magnify $34$--$40$\,min.}
    \label{fig:cyl_78_tpms_transient}
\end{figure}

\Cref{fig:cyl_78_tpms_transient} plots the top temperature $T_{\text{top}}(t)$ during $40$\,min of heating in a three-patch sandwich cylinder ($R = 15.0$\,mm, quadratic NURBS, $1024$ DOFs). Each core is $30.0$\,mm of Ti-6Al-4V at $\rho^* = 0.50$ bounded by two $15.0$\,mm copper plates ($k_{\text{Cu}} = 400.0$\,W/(m$\cdot$K), $\rho_{\text{Cu}}c_{p,\text{Cu}} = 3.471 \times 10^6$\,J/(m$^3\cdot$K)). The bottom face receives $q = 20.65$\,kW/m$^2$, the top face has convection cooling ($h = 6.0$\,W/(m$^2\cdot$K), $T_\infty = T_0 = 20.0^\circ$C) and time stepping uses backward Euler ($\Delta t = 20$\,s, $120$ steps). Because all $78$ cores share the same heat capacity $(\rho c_p)_{\text{eff}} = \rho^* (\rho c_p)_s$, their curves never cross and follow the ordering of $k_{\text{eff}}$ in \Cref{eq: k*} (or effective diffusivity in \Cref{subsec: eff_diffusivity_effusivity}). The Sheet group (\Cref{fig:cyl_trans_sheet}) heats the top plate fastest and most uniformly, reaching a mean $T_{\text{top}}(40\text{ min}) = 291.44^\circ$C ($\text{SD} = 2.50^\circ$C). Its full band is only $12.13^\circ$C wide, bounded by OCTO ($\text{O}$, $294.14^\circ$C, $k_{\text{eff}} = 3.095$\,W/(m$\cdot$K)) and $\text{C(G)}$ ($282.01^\circ$C, $k_{\text{eff}} = 2.459$\,W/(m$\cdot$K)). By comparison, the skeletal groups spread $3.6$ and $4.7$ times wider. Network lattices (\Cref{fig:cyl_trans_network}) span $43.62^\circ$C (mean $280.85^\circ$C, $\text{SD} = 10.27^\circ$C) between $\text{O}$ ($290.97^\circ$C, $k_{\text{eff}} = 2.900$\,W/(m$\cdot$K)) and Tripleplane $\text{F}$ ($247.35^\circ$C, $k_{\text{eff}} = 1.521$\,W/(m$\cdot$K)). Reverse-network lattices (\Cref{fig:cyl_trans_revnet}) span $56.56^\circ$C (mean $278.59^\circ$C, $\text{SD} = 12.87^\circ$C) between $\text{PN}$ ($290.48^\circ$C, $k_{\text{eff}} = 2.872$\,W/(m$\cdot$K)) and $\text{O}$ ($233.92^\circ$C, $k_{\text{eff}} = 1.311$\,W/(m$\cdot$K)). Within the OCTO ($\text{O}$) family, the Network form leads its group ($290.97^\circ$C) while its complementary Reverse-network drops to last overall ($233.92^\circ$C). Level-set asymmetry alone, at equal mass and boundary conditions, strongly controls transient heat spreading across the core.

\begin{figure}[p]
    \centering
    \begin{subfigure}[b]{0.185\textwidth}
        \centering
        \includegraphics[width=\textwidth]{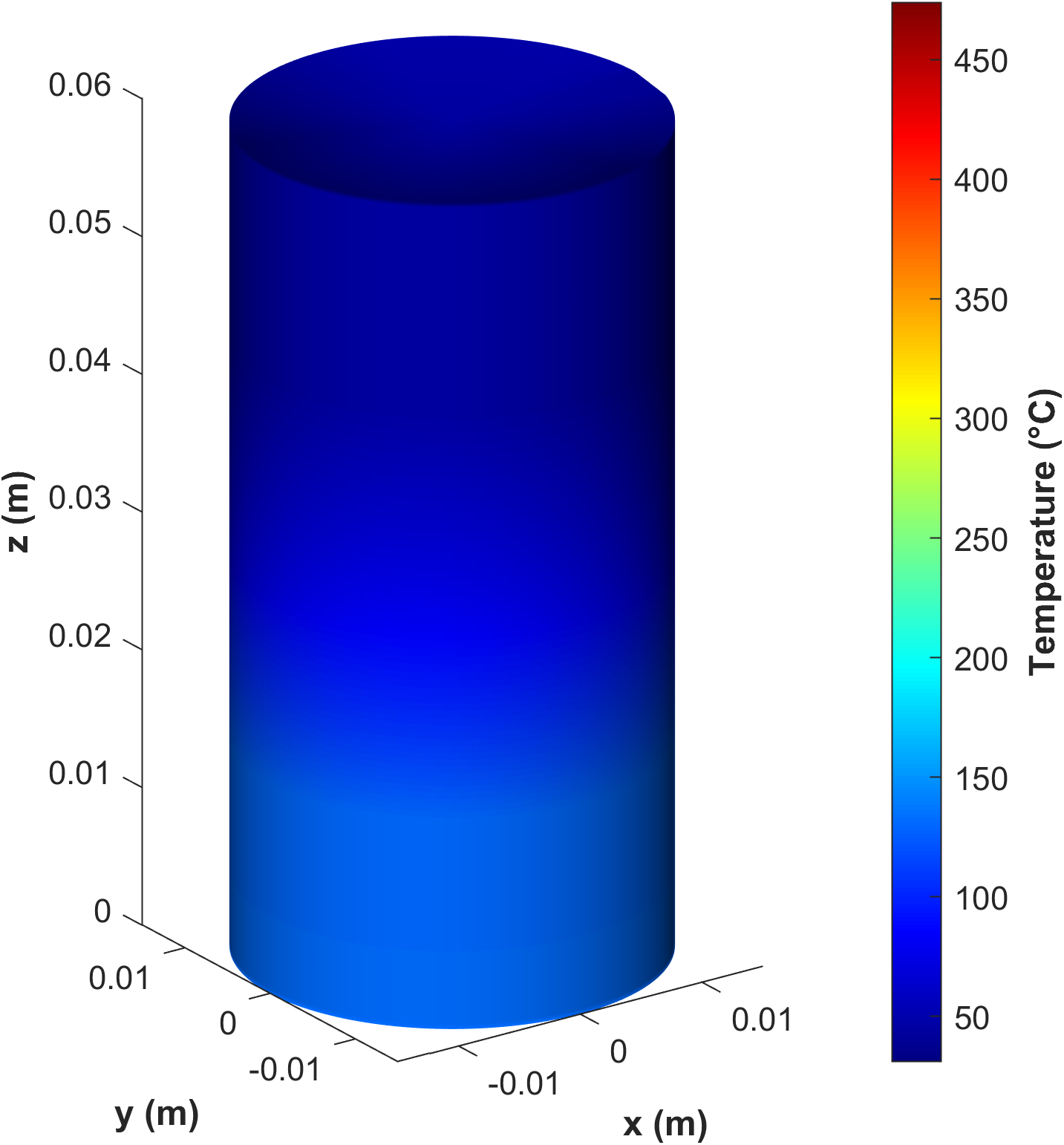}
        \caption{$\text{PN}$ (homog.), $8$\,min}
        \label{fig:cyl_3d_pn_8}
    \end{subfigure}
    \hfill
    \begin{subfigure}[b]{0.185\textwidth}
        \centering
        \includegraphics[width=\textwidth]{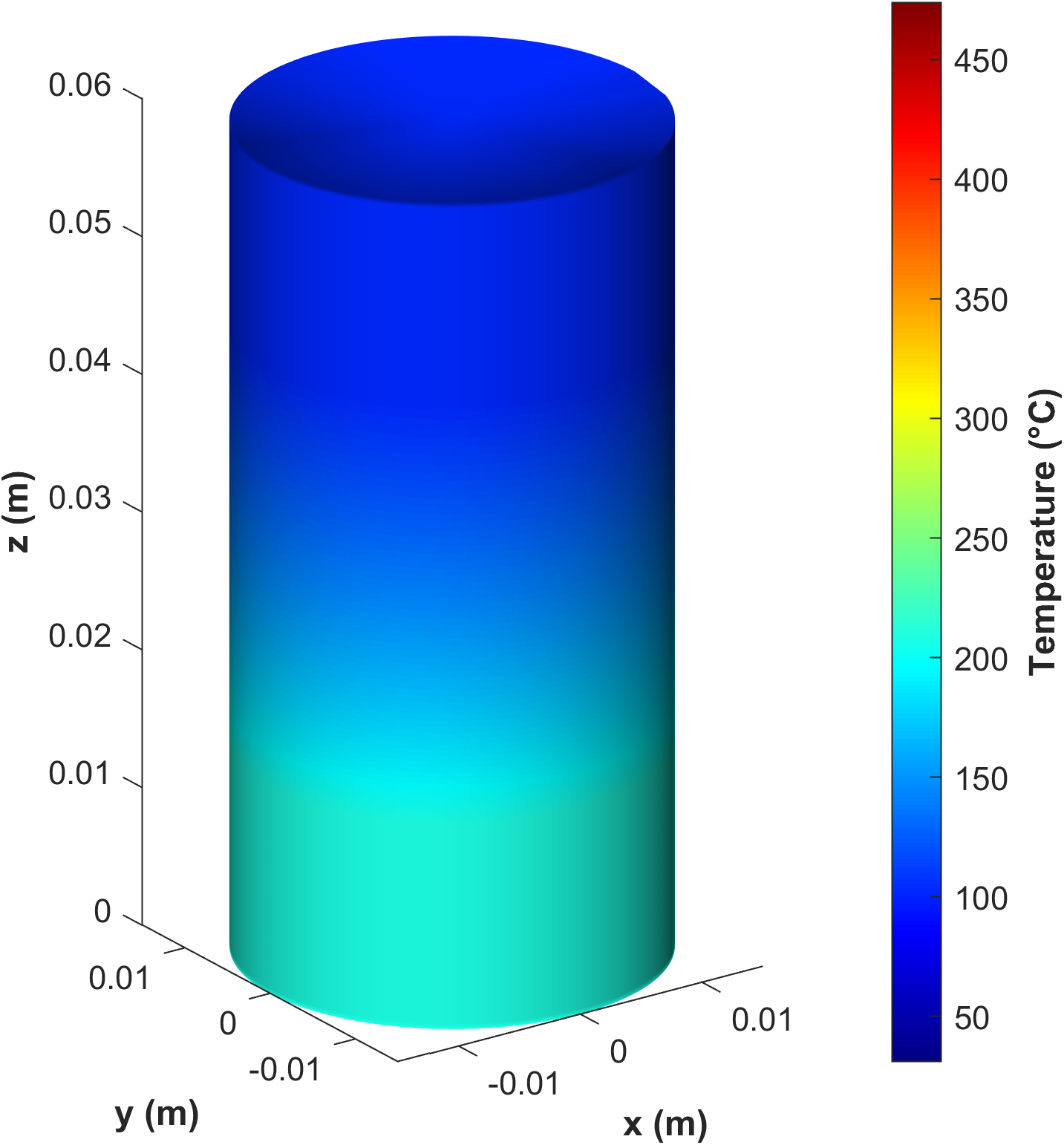}
        \caption{$\text{PN}$ (homog.), $16$\,min}
        \label{fig:cyl_3d_pn_16}
    \end{subfigure}
    \hfill
    \begin{subfigure}[b]{0.185\textwidth}
        \centering
        \includegraphics[width=\textwidth]{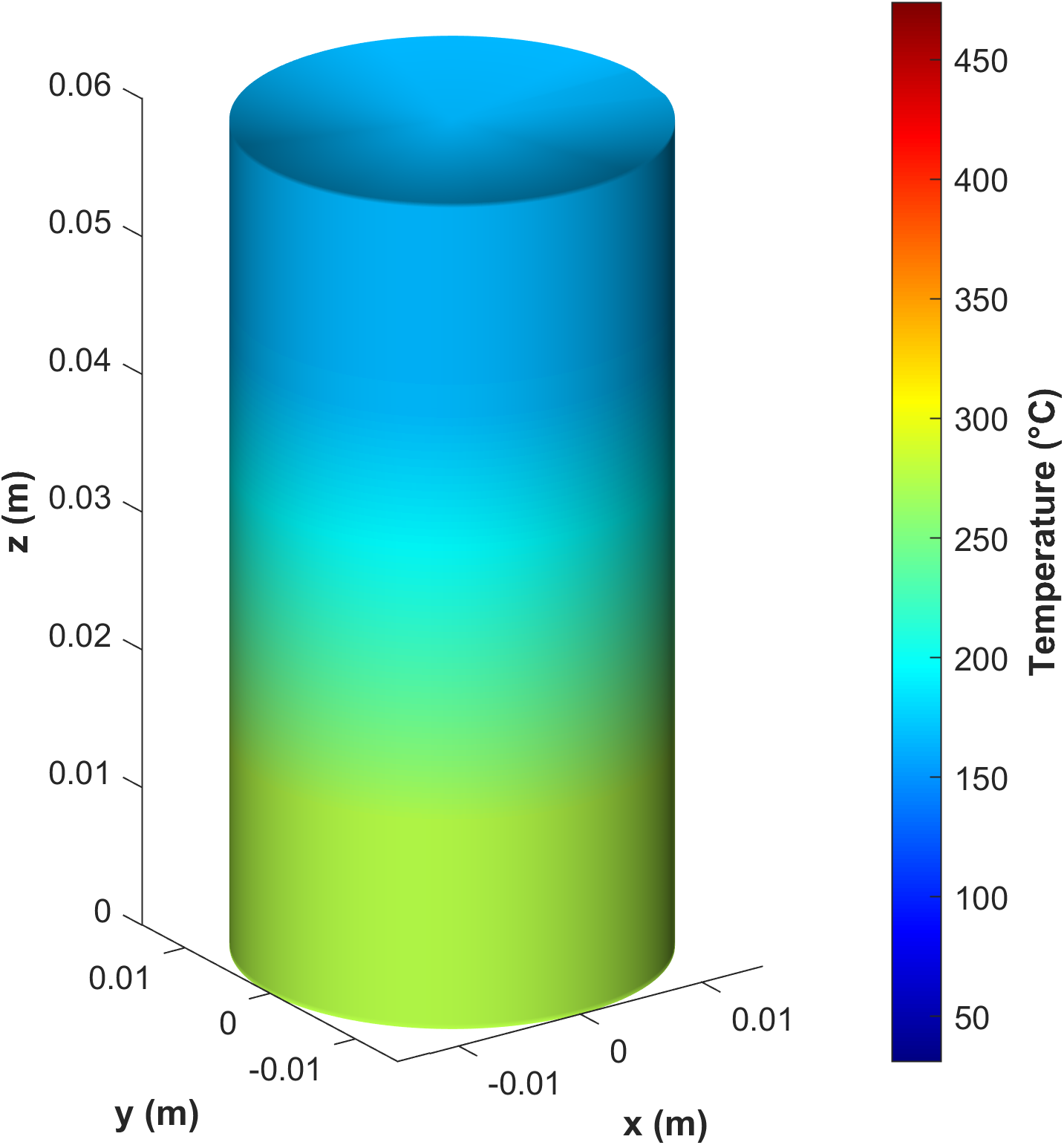}
        \caption{$\text{PN}$ (homog.), $24$\,min}
        \label{fig:cyl_3d_pn_24}
    \end{subfigure}
    \hfill
    \begin{subfigure}[b]{0.185\textwidth}
        \centering
        \includegraphics[width=\textwidth]{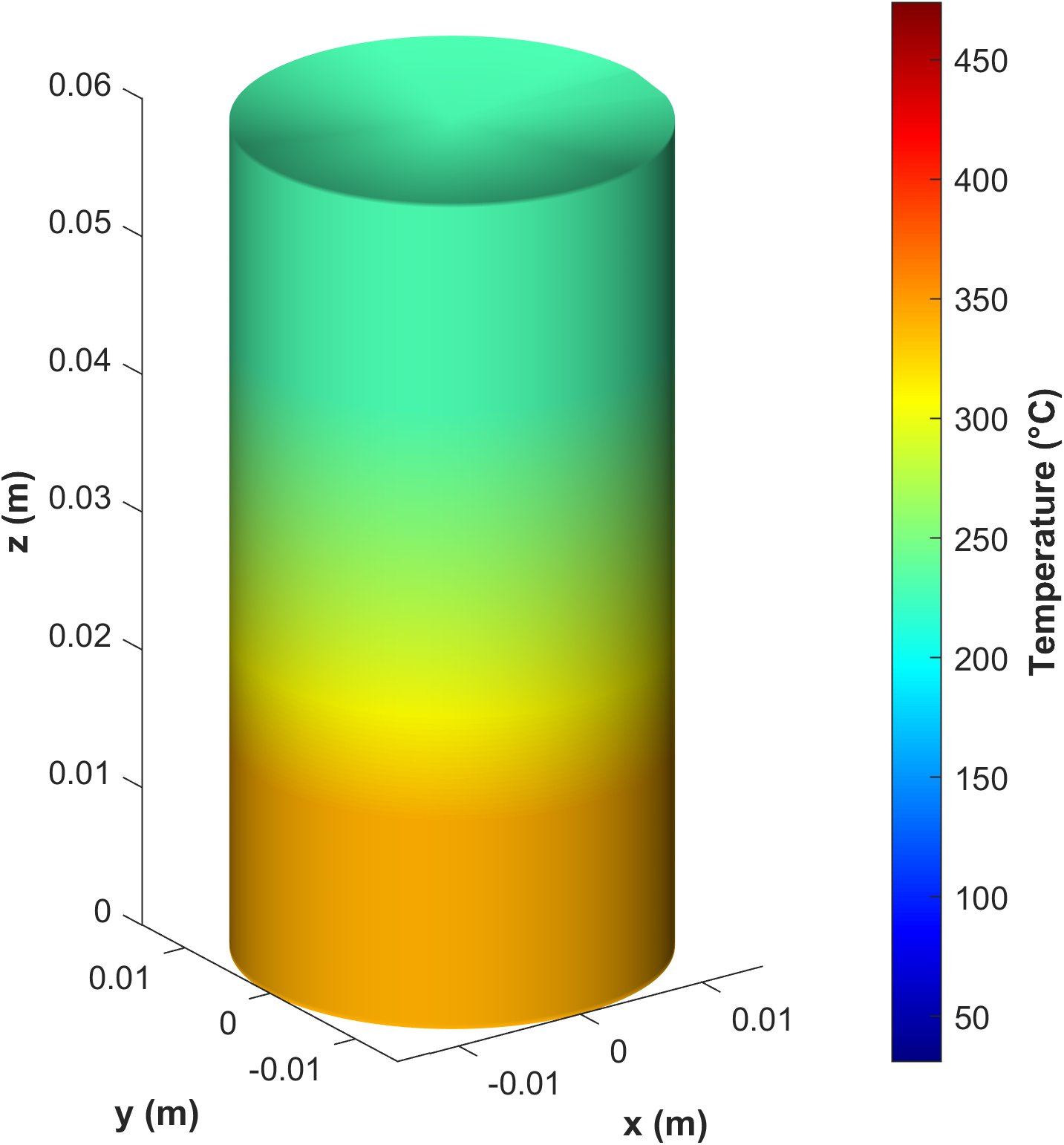}
        \caption{$\text{PN}$ (homog.), $32$\,min}
        \label{fig:cyl_3d_pn_32}
    \end{subfigure}
    \hfill
    \begin{subfigure}[b]{0.185\textwidth}
        \centering
        \includegraphics[width=\textwidth]{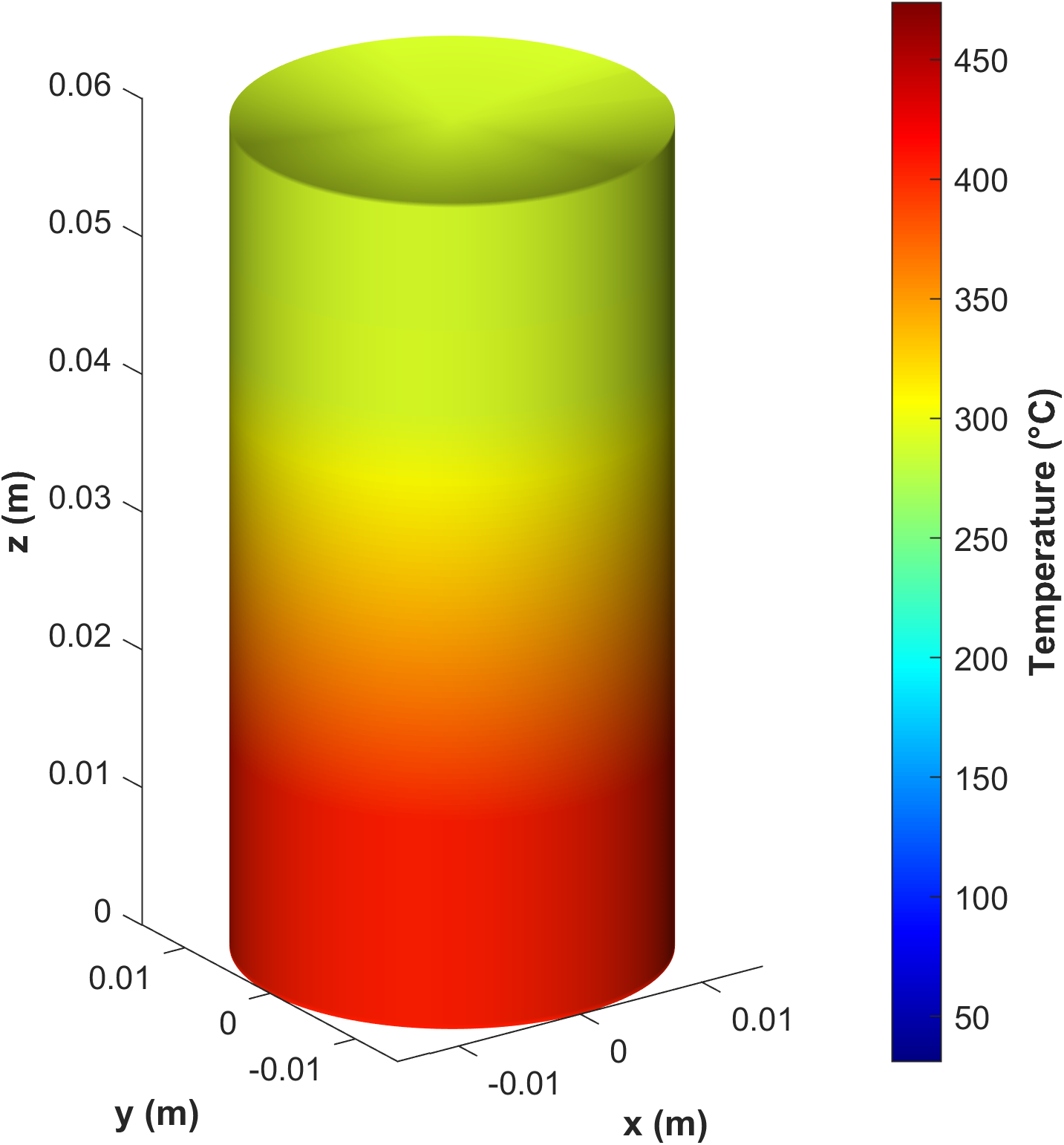}
        \caption{$\text{PN}$ (homog.), $40$\,min}
        \label{fig:cyl_3d_pn_40}
    \end{subfigure}
    \\[1.5mm]
    \begin{subfigure}[b]{0.185\textwidth}
        \centering
        \includegraphics[width=\textwidth]{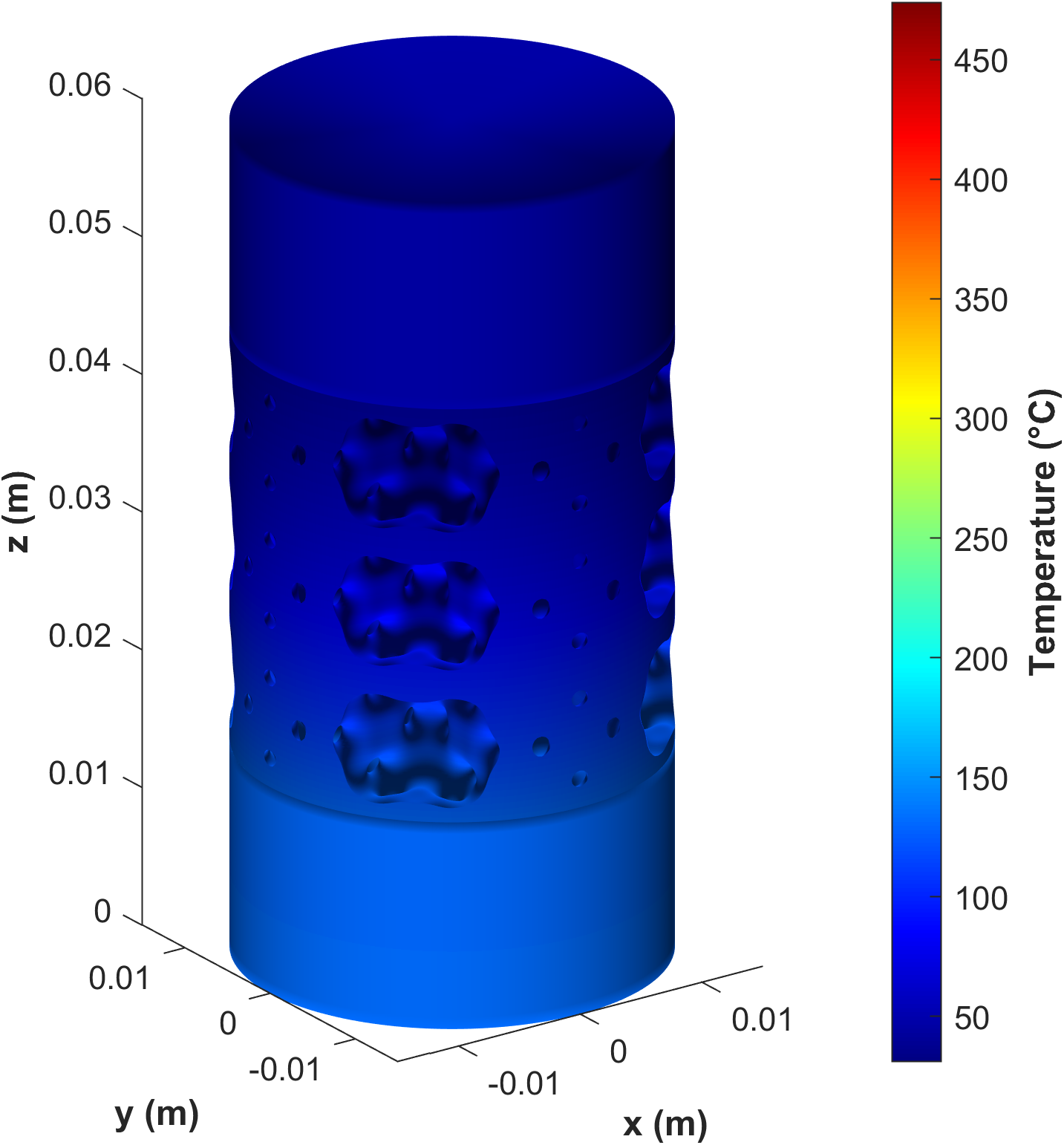}
        \caption{$\text{PN}$ (real), $8$\,min}
        \label{fig:cyl_3d_pn_real_8}
    \end{subfigure}
    \hfill
    \begin{subfigure}[b]{0.185\textwidth}
        \centering
        \includegraphics[width=\textwidth]{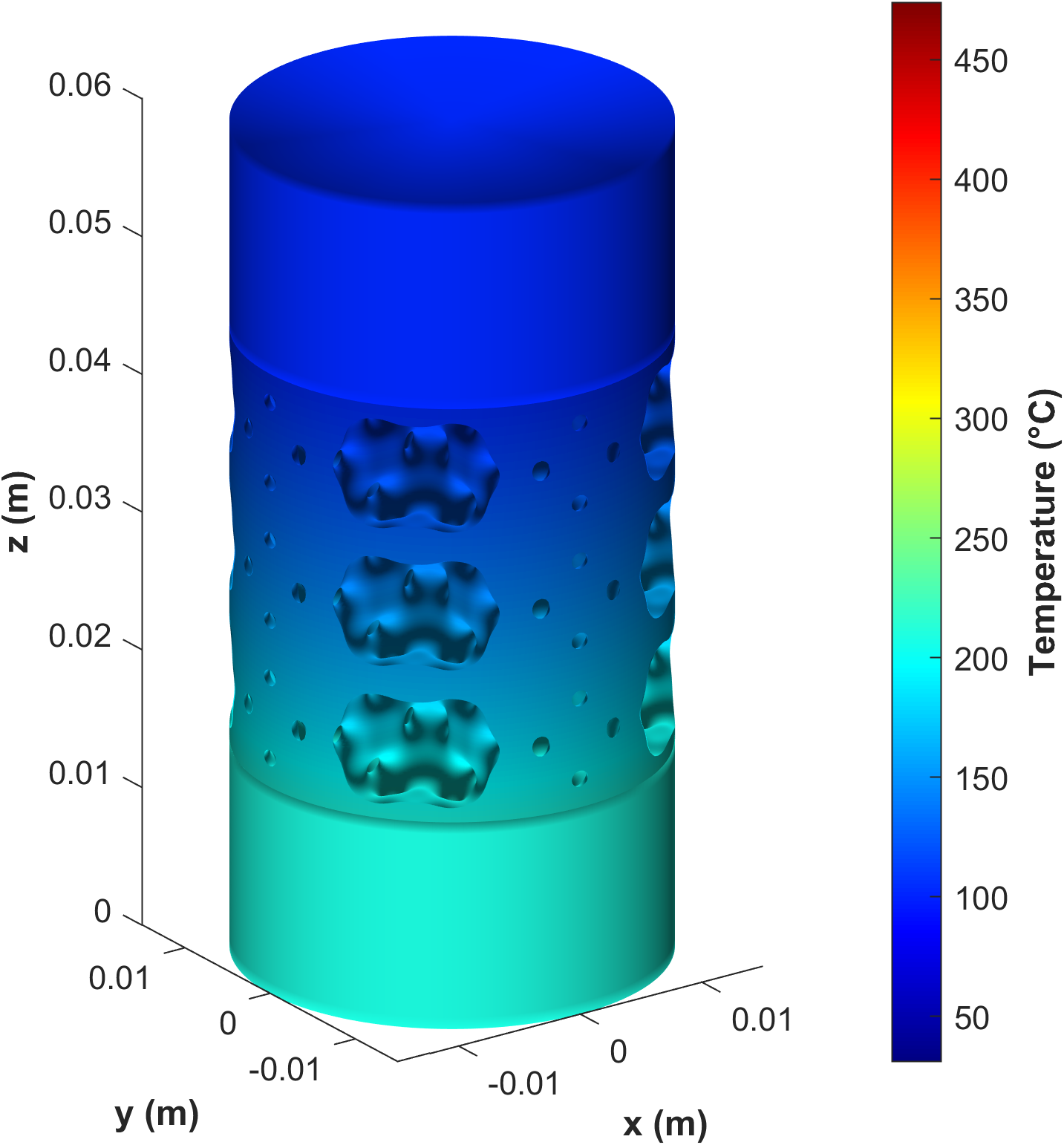}
        \caption{$\text{PN}$ (real), $16$\,min}
        \label{fig:cyl_3d_pn_real_16}
    \end{subfigure}
    \hfill
    \begin{subfigure}[b]{0.185\textwidth}
        \centering
        \includegraphics[width=\textwidth]{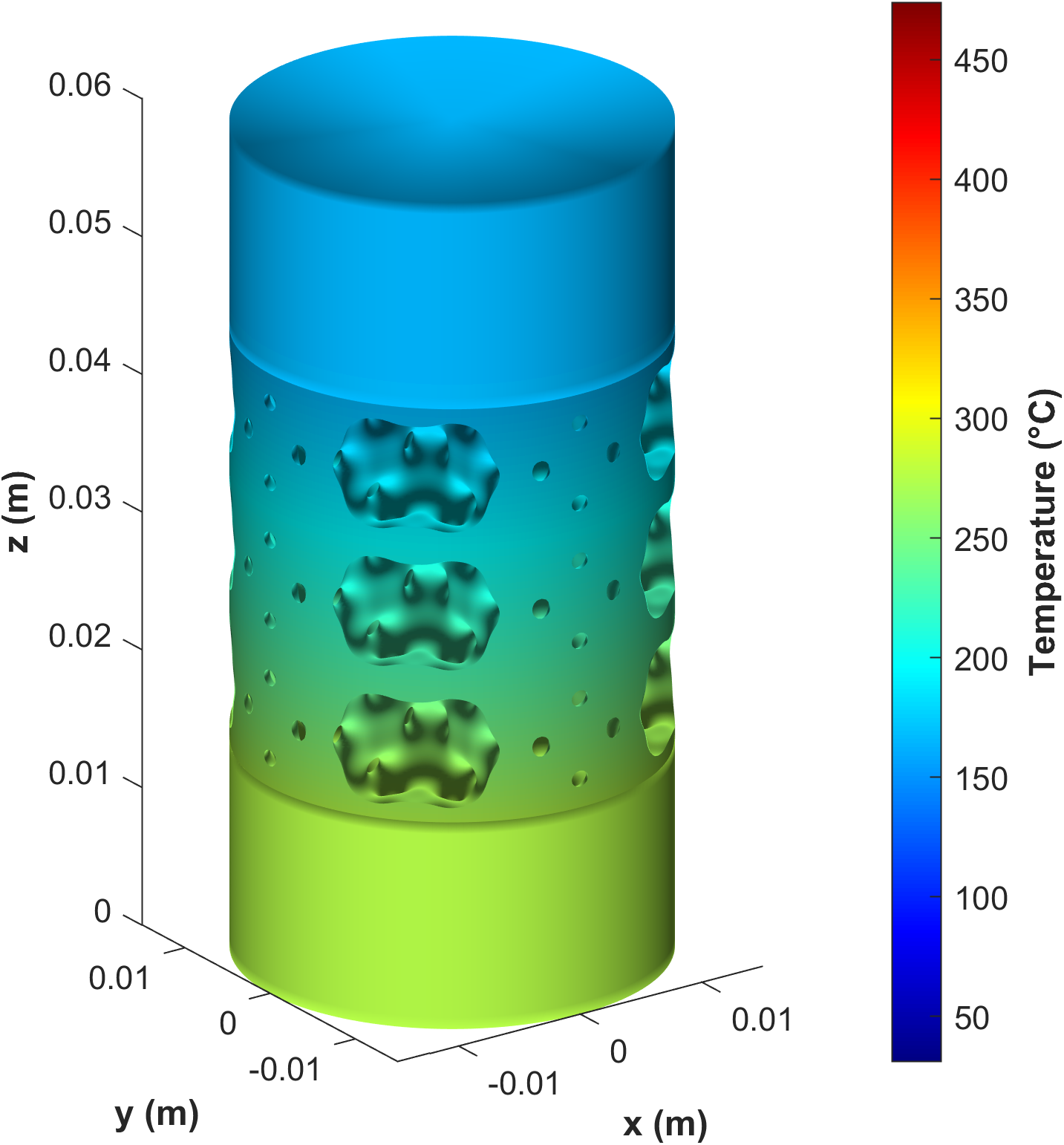}
        \caption{$\text{PN}$ (real), $24$\,min}
        \label{fig:cyl_3d_pn_real_24}
    \end{subfigure}
    \hfill
    \begin{subfigure}[b]{0.185\textwidth}
        \centering
        \includegraphics[width=\textwidth]{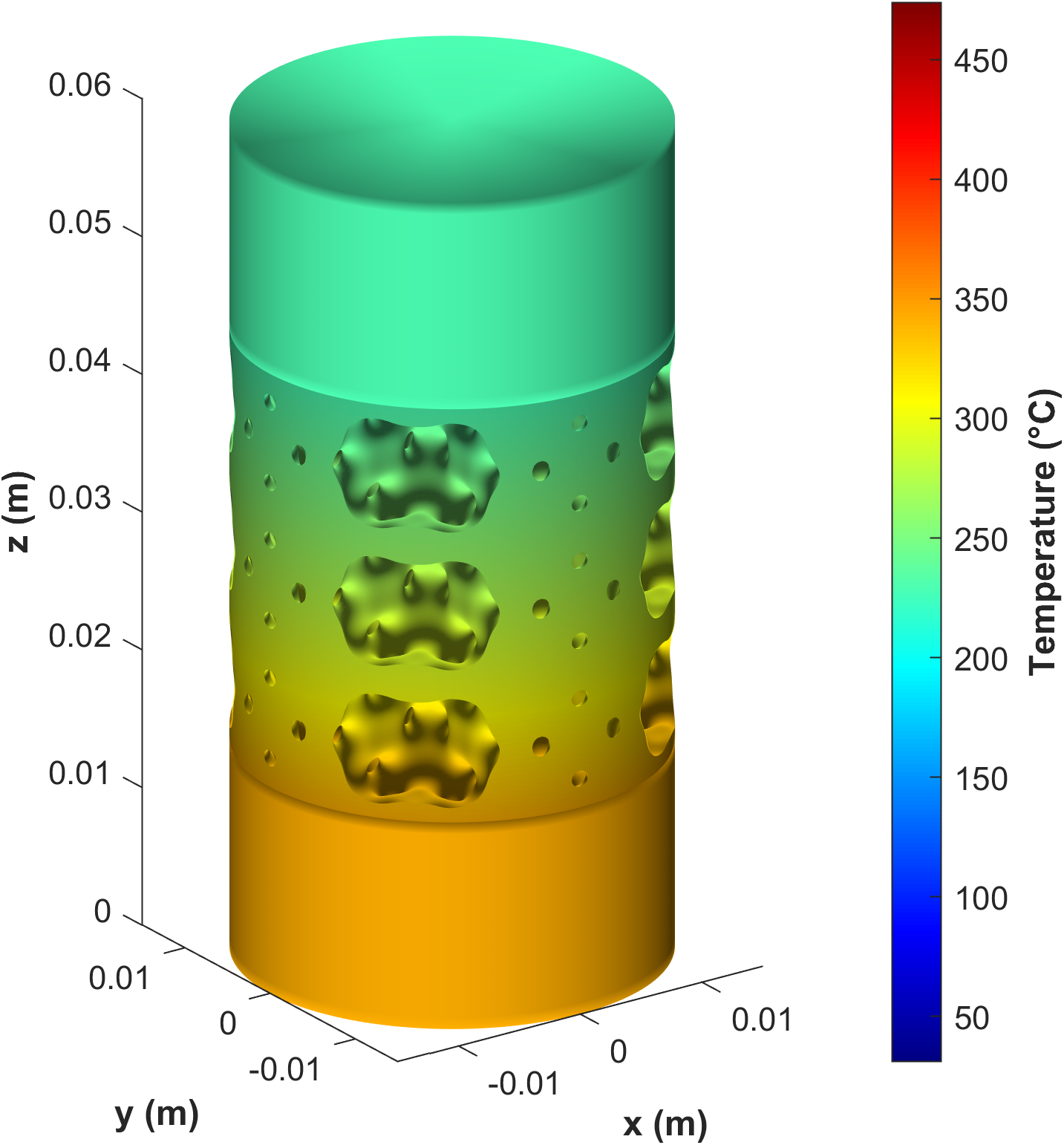}
        \caption{$\text{PN}$ (real), $32$\,min}
        \label{fig:cyl_3d_pn_real_32}
    \end{subfigure}
    \hfill
    \begin{subfigure}[b]{0.185\textwidth}
        \centering
        \includegraphics[width=\textwidth]{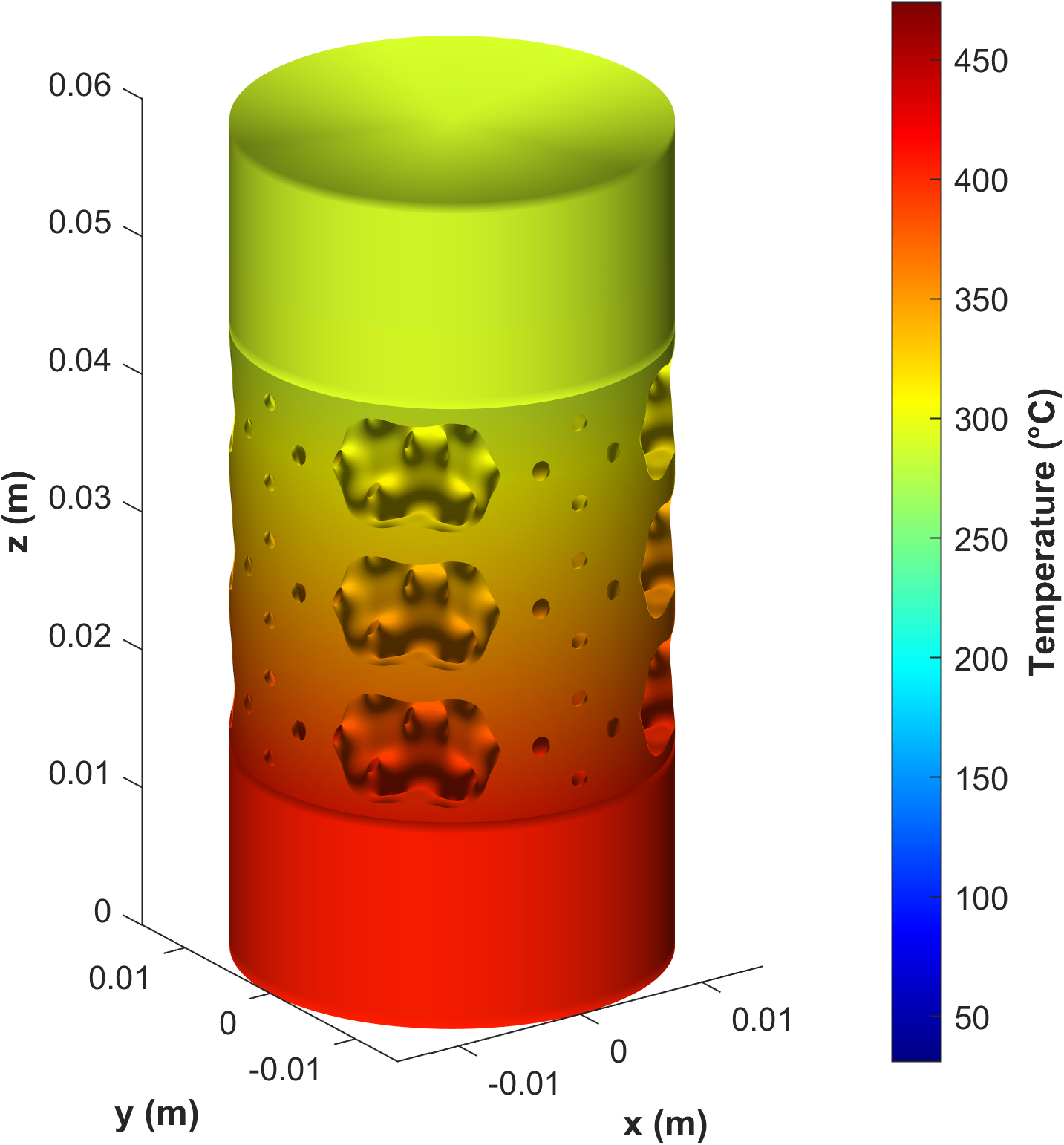}
        \caption{$\text{PN}$ (real), $40$\,min}
        \label{fig:cyl_3d_pn_real_40}
    \end{subfigure}
    \\[1.5mm]
    \begin{subfigure}[b]{0.185\textwidth}
        \centering
        \includegraphics[width=\textwidth]{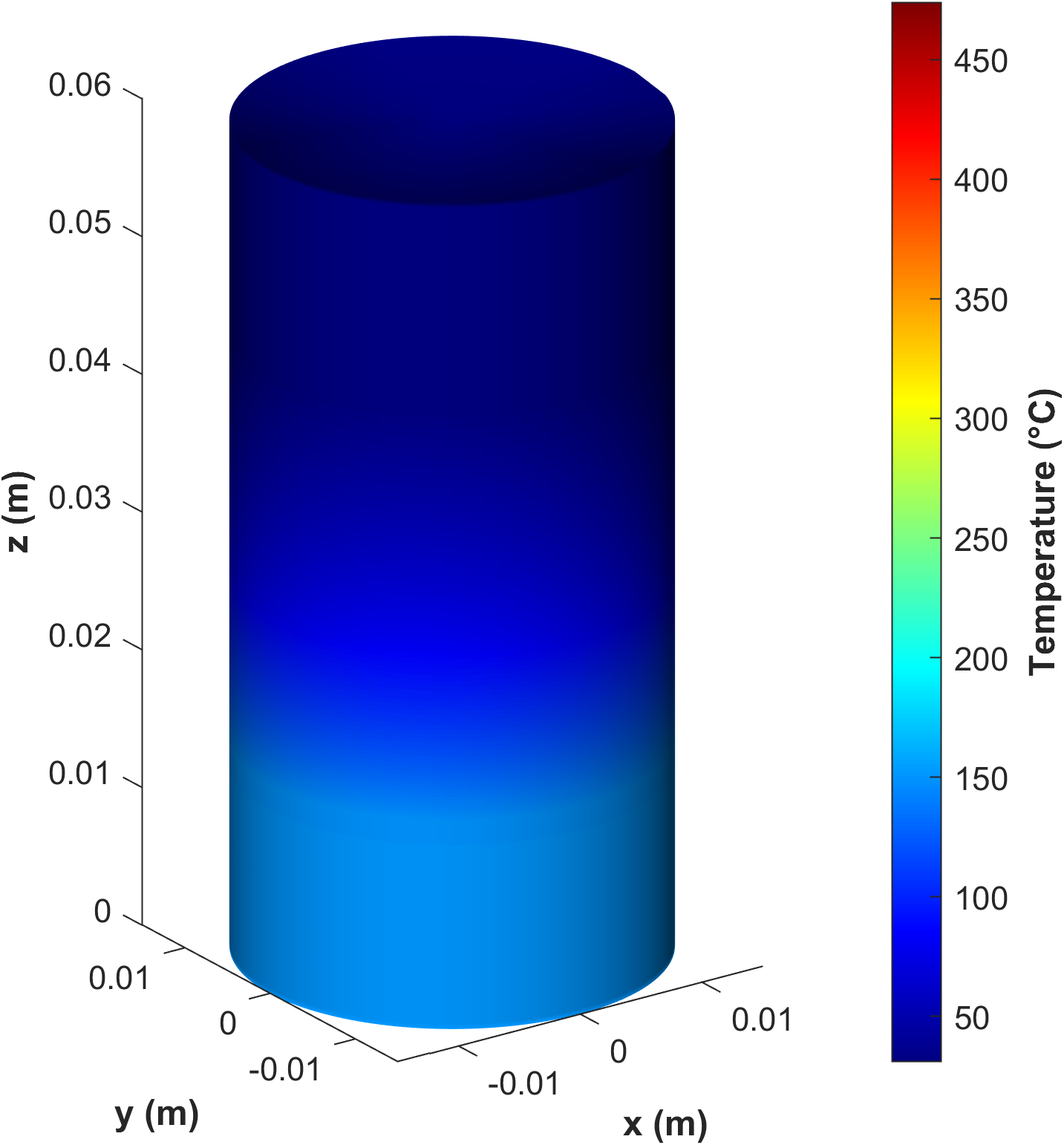}
        \caption{$\text{O}$ (homog.), $8$\,min}
        \label{fig:cyl_3d_o_8}
    \end{subfigure}
    \hfill
    \begin{subfigure}[b]{0.185\textwidth}
        \centering
        \includegraphics[width=\textwidth]{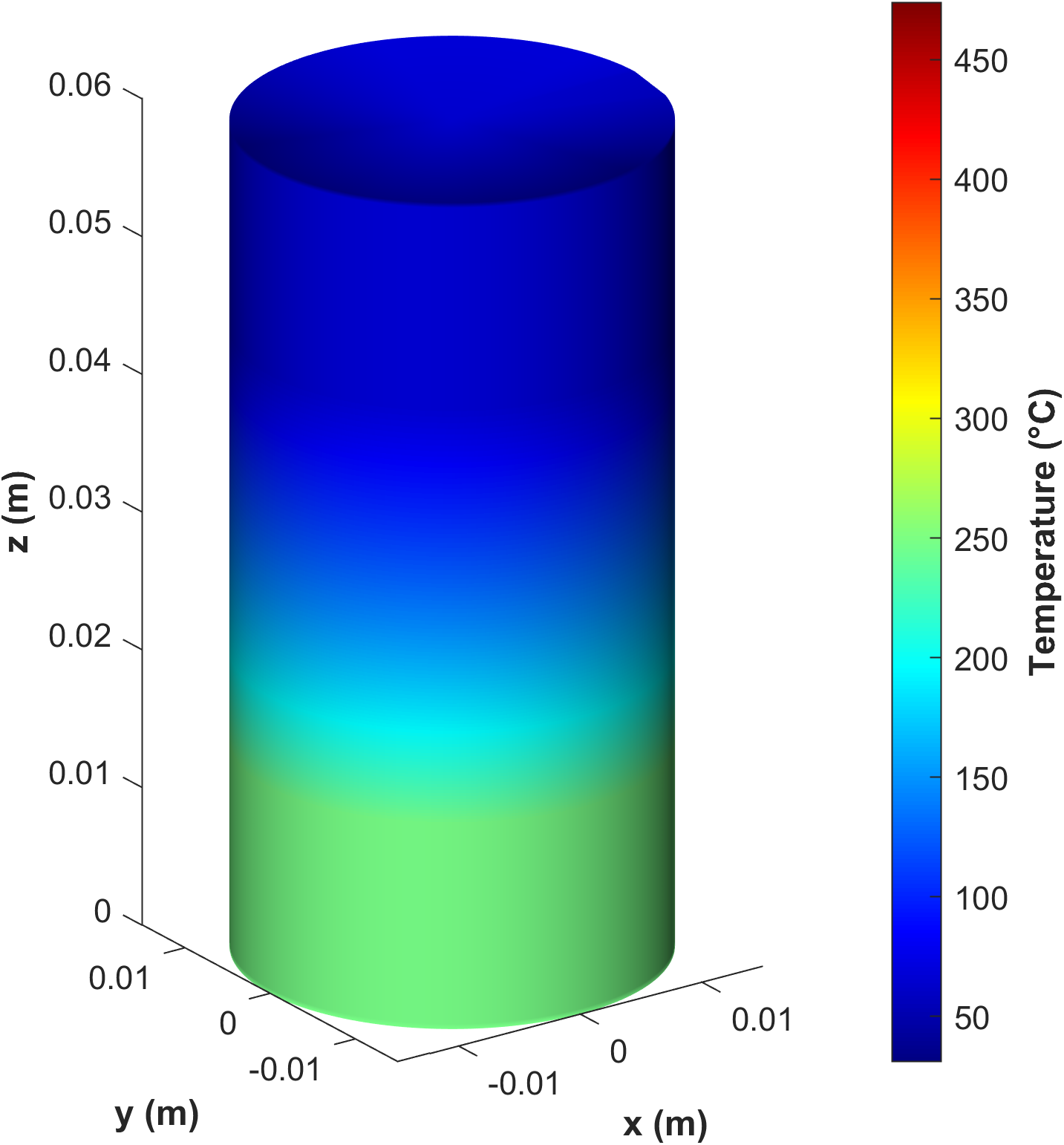}
        \caption{$\text{O}$ (homog.), $16$\,min}
        \label{fig:cyl_3d_o_16}
    \end{subfigure}
    \hfill
    \begin{subfigure}[b]{0.185\textwidth}
        \centering
        \includegraphics[width=\textwidth]{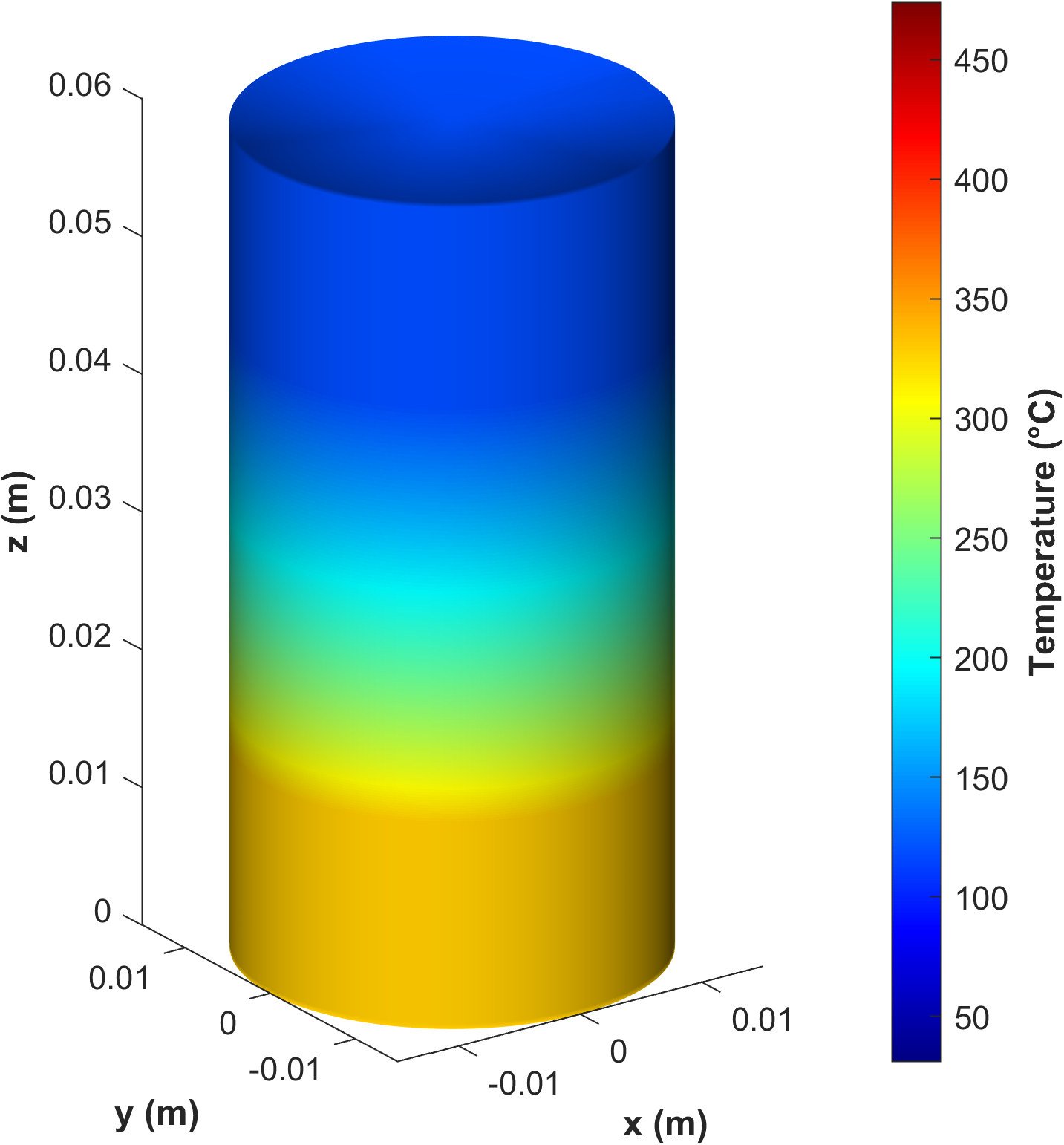}
        \caption{$\text{O}$ (homog.), $24$\,min}
        \label{fig:cyl_3d_o_24}
    \end{subfigure}
    \hfill
    \begin{subfigure}[b]{0.185\textwidth}
        \centering
        \includegraphics[width=\textwidth]{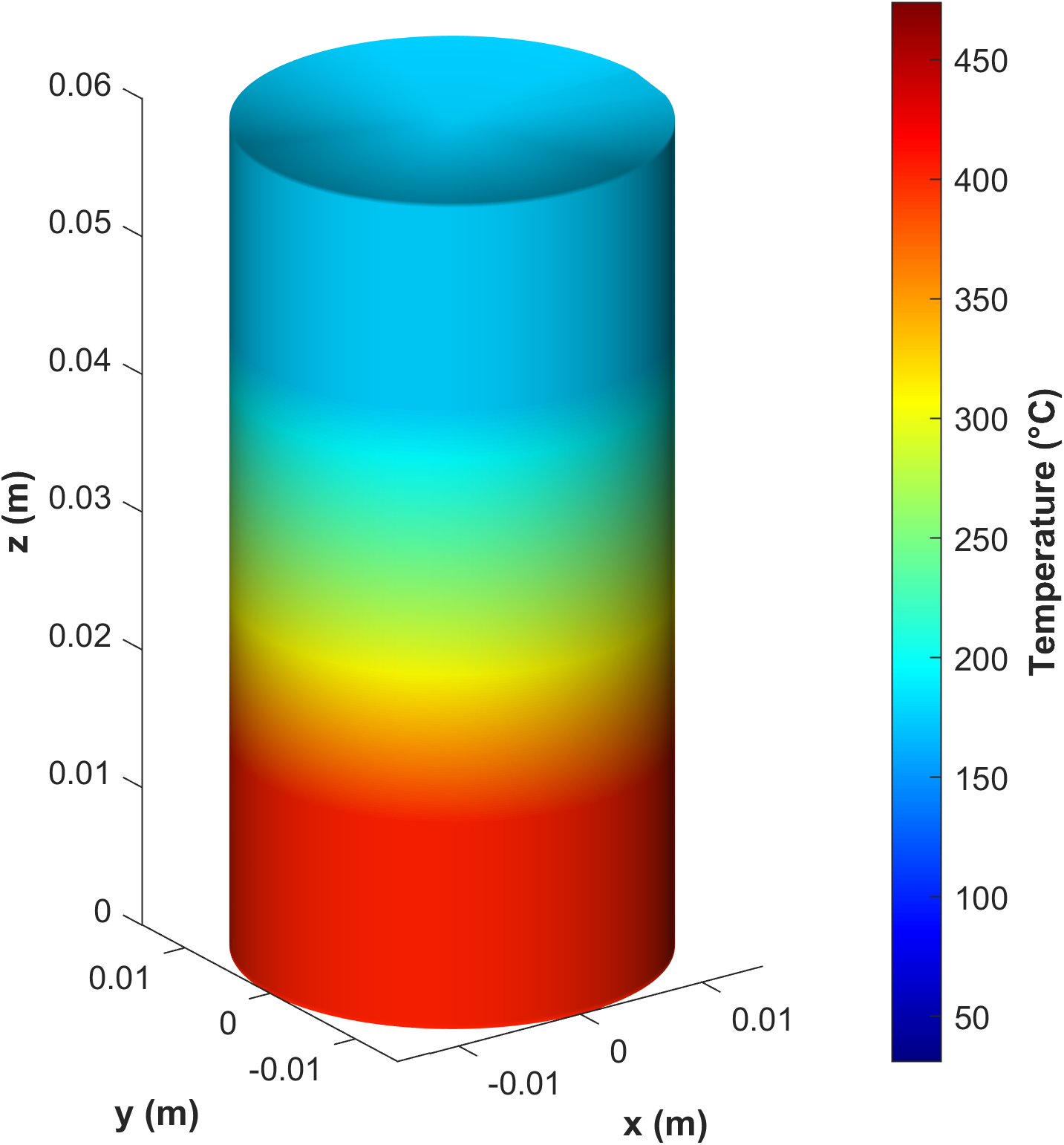}
        \caption{$\text{O}$ (homog.), $32$\,min}
        \label{fig:cyl_3d_o_32}
    \end{subfigure}
    \hfill
    \begin{subfigure}[b]{0.185\textwidth}
        \centering
        \includegraphics[width=\textwidth]{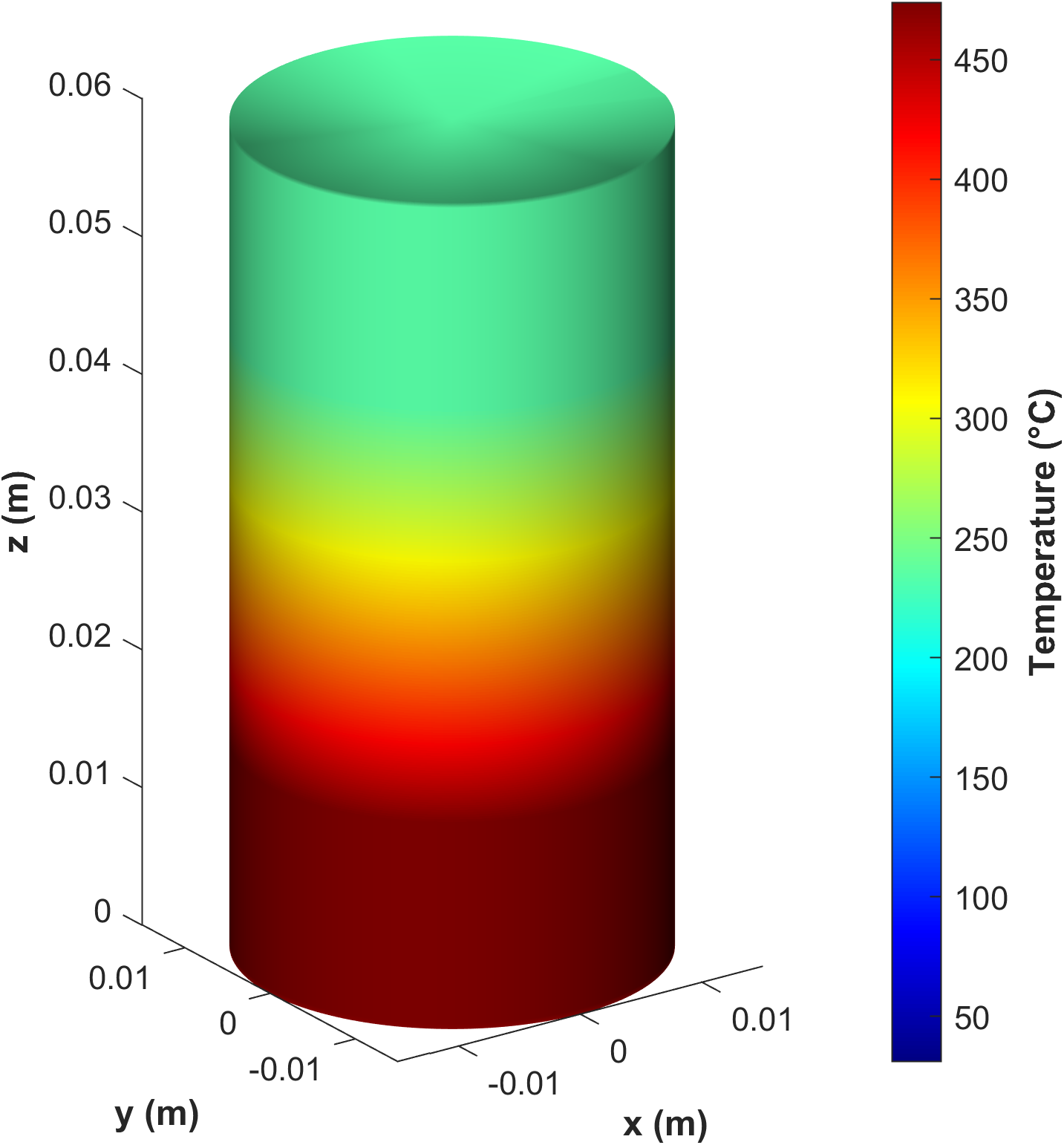}
        \caption{$\text{O}$ (homog.), $40$\,min}
        \label{fig:cyl_3d_o_40}
    \end{subfigure}
    \\[1.5mm]
    \begin{subfigure}[b]{0.185\textwidth}
        \centering
        \includegraphics[width=\textwidth]{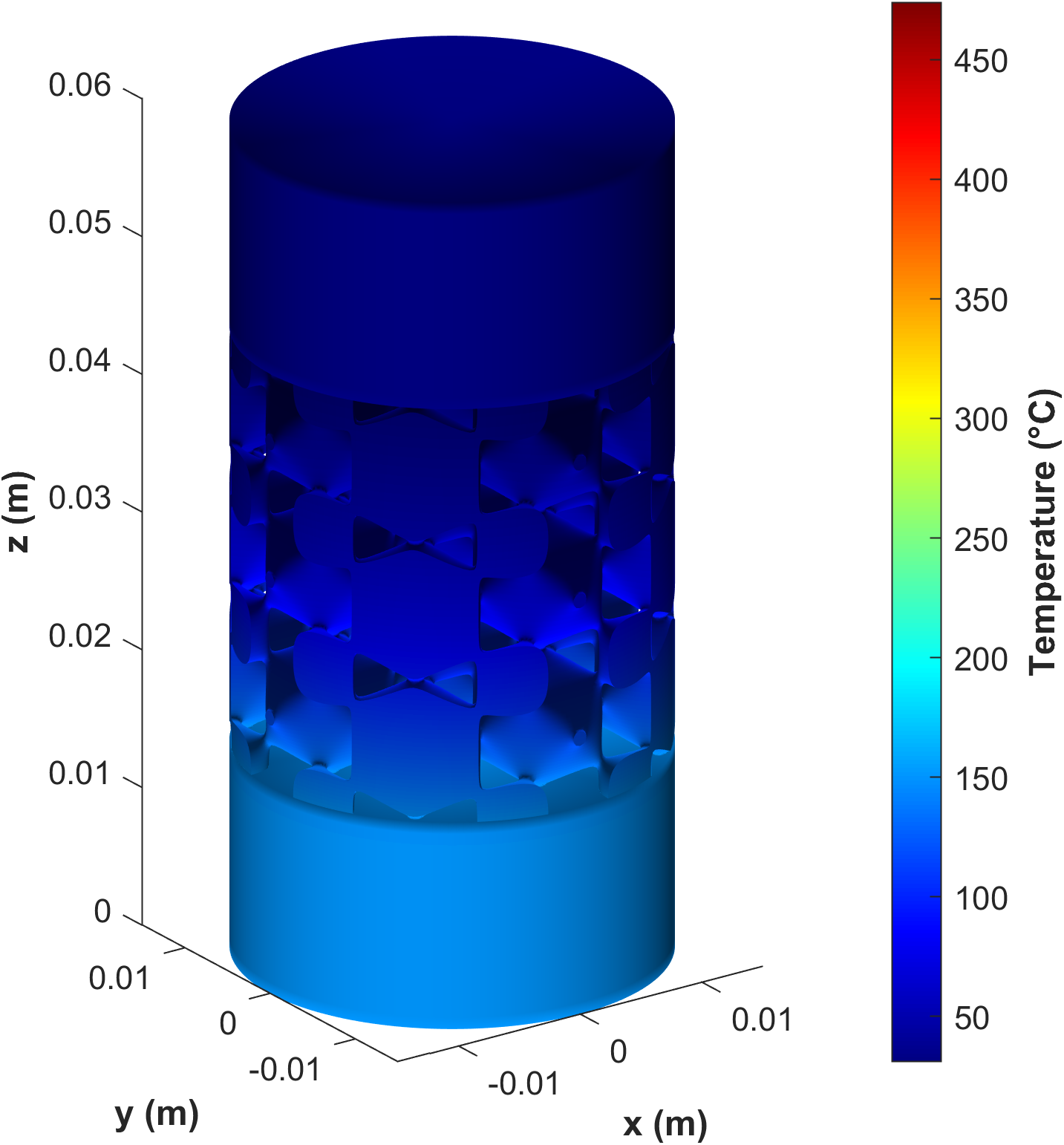}
        \caption{$\text{O}$ (real), $8$\,min}
        \label{fig:cyl_3d_o_real_8}
    \end{subfigure}
    \hfill
    \begin{subfigure}[b]{0.185\textwidth}
        \centering
        \includegraphics[width=\textwidth]{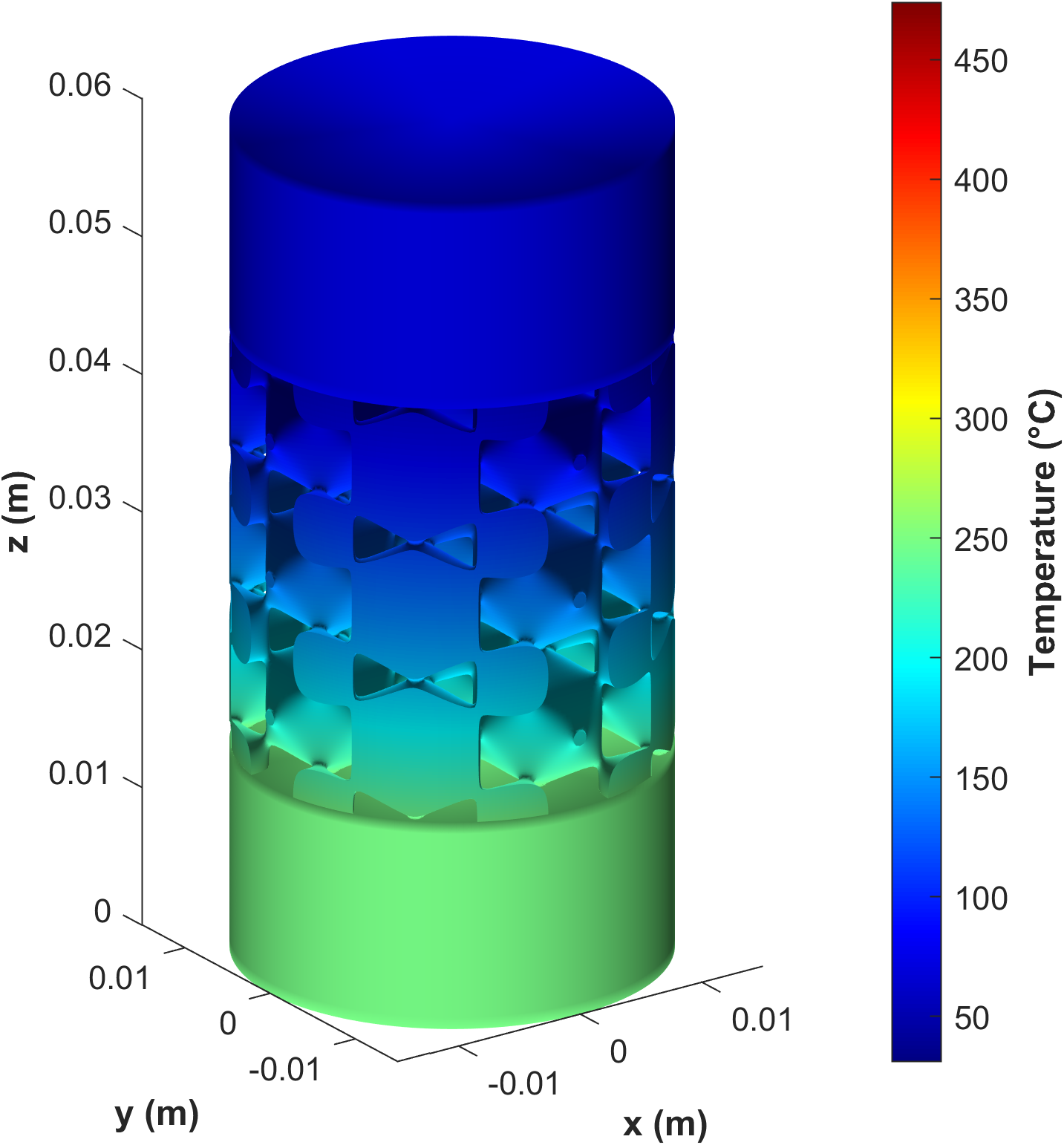}
        \caption{$\text{O}$ (real), $16$\,min}
        \label{fig:cyl_3d_o_real_16}
    \end{subfigure}
    \hfill
    \begin{subfigure}[b]{0.185\textwidth}
        \centering
        \includegraphics[width=\textwidth]{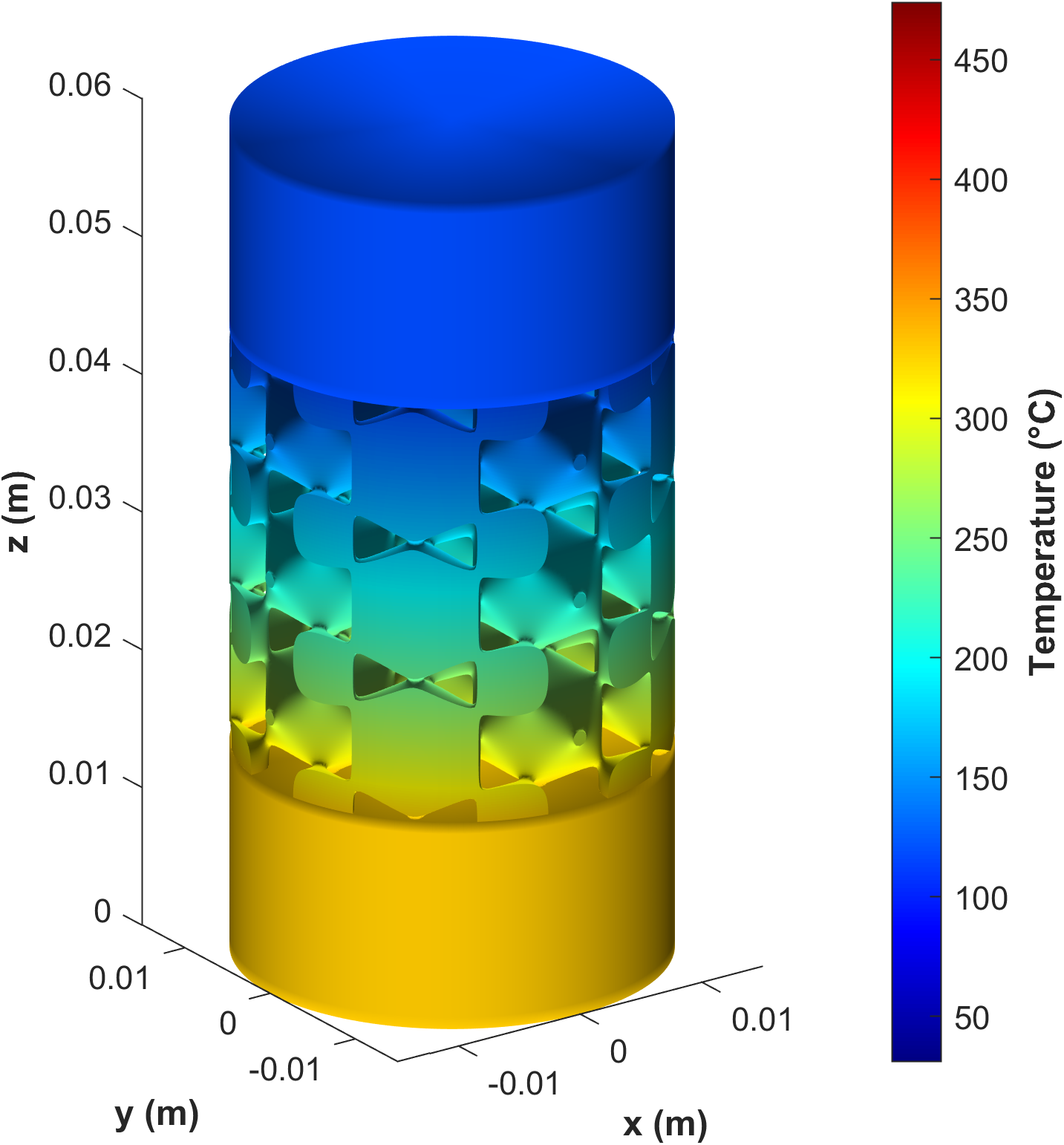}
        \caption{$\text{O}$ (real), $24$\,min}
        \label{fig:cyl_3d_o_real_24}
    \end{subfigure}
    \hfill
    \begin{subfigure}[b]{0.185\textwidth}
        \centering
        \includegraphics[width=\textwidth]{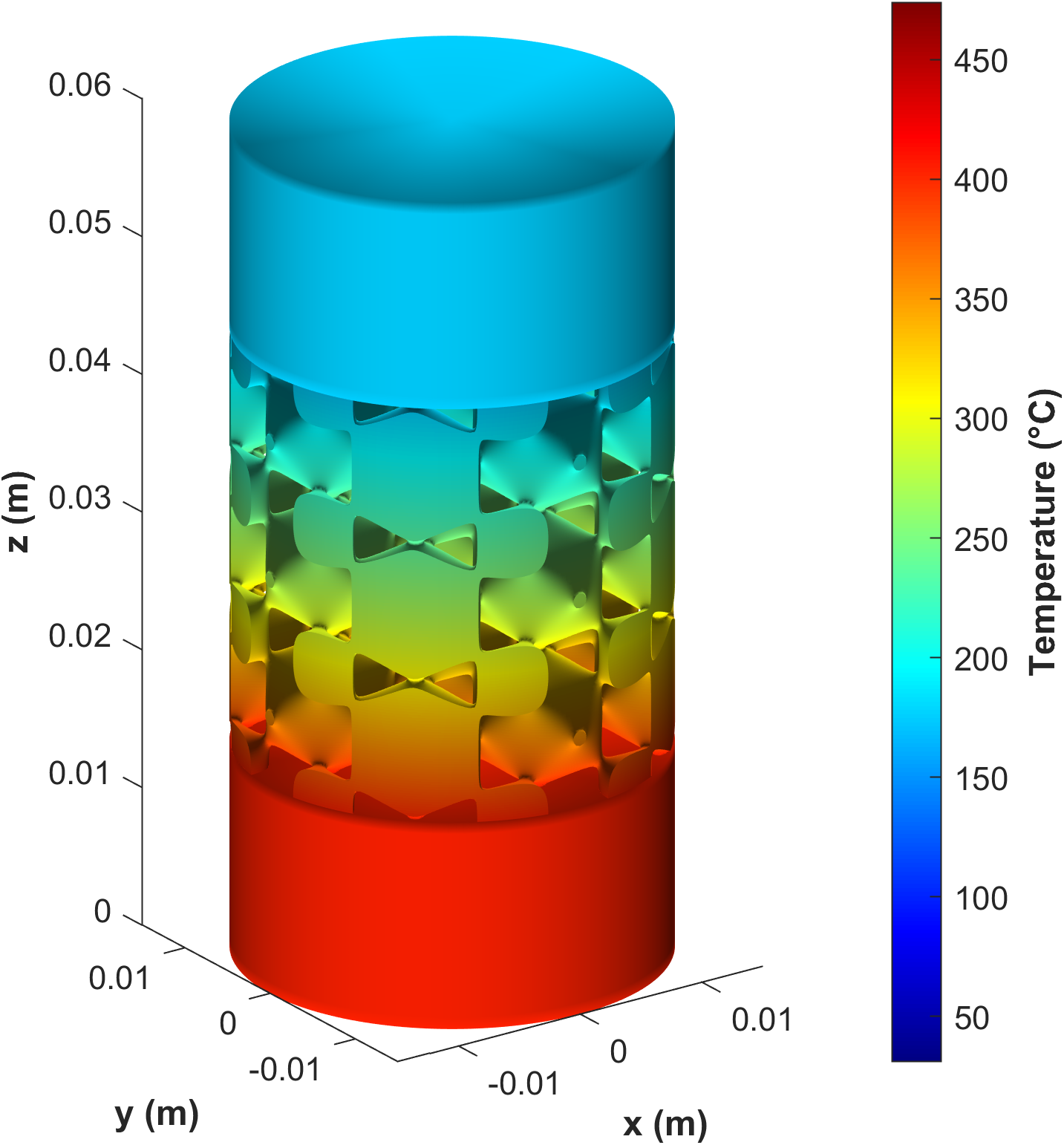}
        \caption{$\text{O}$ (real), $32$\,min}
        \label{fig:cyl_3d_o_real_32}
    \end{subfigure}
    \hfill
    \begin{subfigure}[b]{0.185\textwidth}
        \centering
        \includegraphics[width=\textwidth]{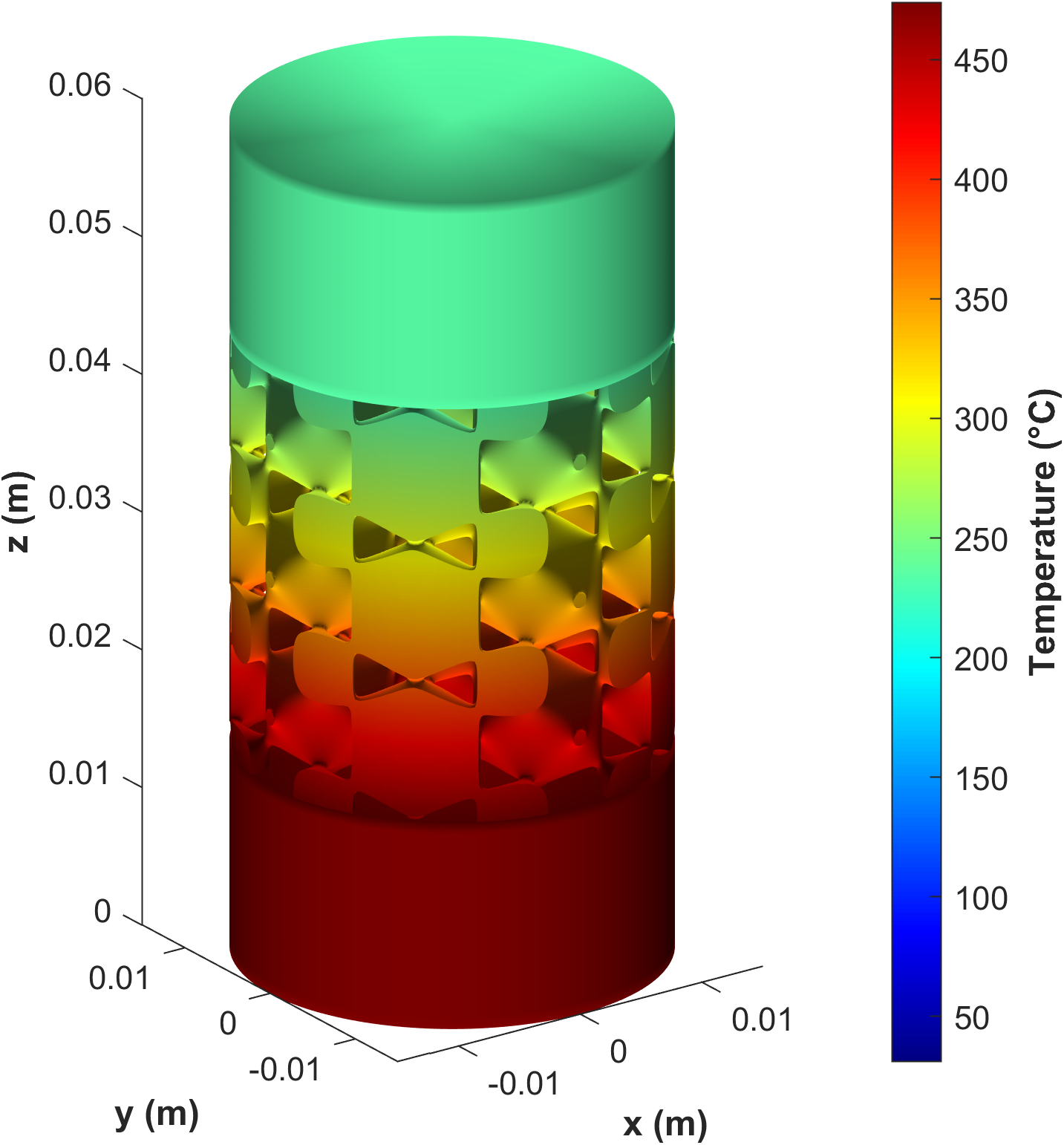}
        \caption{$\text{O}$ (real), $40$\,min}
        \label{fig:cyl_3d_o_real_40}
    \end{subfigure}
    \caption{Transient temperature fields in the three-patch cylinder ($\rho^* = 0.50$, common scale $[31.0, 474.0]^\circ$C) at $t = 8$, $16$, $24$, $32$ and $40$\,min for the extreme Reverse-network cores: $\text{PN}$ ($k_{\text{eff}} = 2.872$\,W/(m$\cdot$K)), (a--e) homogenized IGA model and (f--j) the same field mapped onto the copper--$\text{PN}$--copper geometry ($L_{\text{cell}} = 10.0$\,mm); $\text{O}$ ($k_{\text{eff}} = 1.311$\,W/(m$\cdot$K)), (k--o) homogenized IGA model and (p--t) the same field mapped onto the copper--$\text{O}$--copper geometry.}
    \label{fig:cyl_trans_3d_snapshots}
\end{figure}

\Cref{fig:cyl_trans_3d_snapshots} links these transient curves to the 3D temperature fields and real lattice geometry for the two extreme Reverse-network cores, $\text{PN}$ (highest conductivity, rows 1--2) and $\text{O}$ (lowest, rows 3--4). Snapshots are shown at $t = 8$, $16$, $24$, $32$ and $40$\,min on a common color scale ($[31.0, 474.0]^\circ$C). Each homogenized IGA field appears above the corresponding mapped physical assembly ($15.0$\,mm copper plates, $30.0$\,mm core, cell size $L_{\text{cell}} = 10.0$\,mm). At every time step, the copper plates ($400.0$\,W/(m$\cdot$K)) remain nearly isothermal, concentrating the temperature drop inside the core with $C^0$ continuity across patch interfaces. Because $\text{PN}$ has $2.19$ times higher conductivity ($2.872$ vs.\ $1.311$\,W/(m$\cdot$K)), thick continuous columns (\Cref{fig:cyl_3d_pn_real_8,fig:cyl_3d_pn_real_40}) and higher diffusivity, heat spreads rapidly upward and its gradient settles toward a steady value. Its drop $\Delta T$ equals $84.85^\circ$C at $8$\,min ($T_{\text{bot}} = 131.63^\circ$C, $T_{\text{top}} = 46.78^\circ$C), $104.85^\circ$C at $16$\,min ($208.25^\circ$C vs.\ $103.40^\circ$C) and $110.81^\circ$C at $24$\,min ($276.66^\circ$C vs.\ $165.85^\circ$C), reaching $113.69^\circ$C at $32$\,min ($342.29^\circ$C vs.\ $228.60^\circ$C) and $115.85^\circ$C at $40$\,min ($406.34^\circ$C vs.\ $290.48^\circ$C). In the $\text{O}$ core, narrow necks near $\rho^*_{crit} = 0.471$ and tortuous paths (\Cref{fig:cyl_3d_o_real_24,fig:cyl_3d_o_real_40}) delay upper-plate heating and trap thermal energy below. Its drop grows from $119.63^\circ$C at $8$\,min ($150.91^\circ$C vs.\ $31.29^\circ$C), $179.66^\circ$C at $16$\,min ($248.07^\circ$C vs.\ $68.41^\circ$C) and $211.15^\circ$C at $24$\,min ($330.05^\circ$C vs.\ $118.90^\circ$C) to $228.71^\circ$C at $32$\,min ($403.99^\circ$C vs.\ $175.28^\circ$C). By $40$\,min, $\Delta T$ reaches $239.46^\circ$C with a base temperature of $473.39^\circ$C ($T_{\text{top}} = 233.92^\circ$C), more than double that of $\text{PN}$. Under high transient heat flux, less tortuous paths reduce both cold-side lag and base overheating. The homogenized model with volume-averaged heat capacity captures these effects using only $1024$ DOFs.

\clearpage

\subsection{Steady-state and transient conduction in functionally graded TPMS (FG-TPMS) cylinders}
\label{subsec: fg_tpms}

\begin{figure}[!ht]
    \centering
    \begin{subfigure}[b]{0.485\textwidth}
        \centering
        \includegraphics[width=\textwidth]{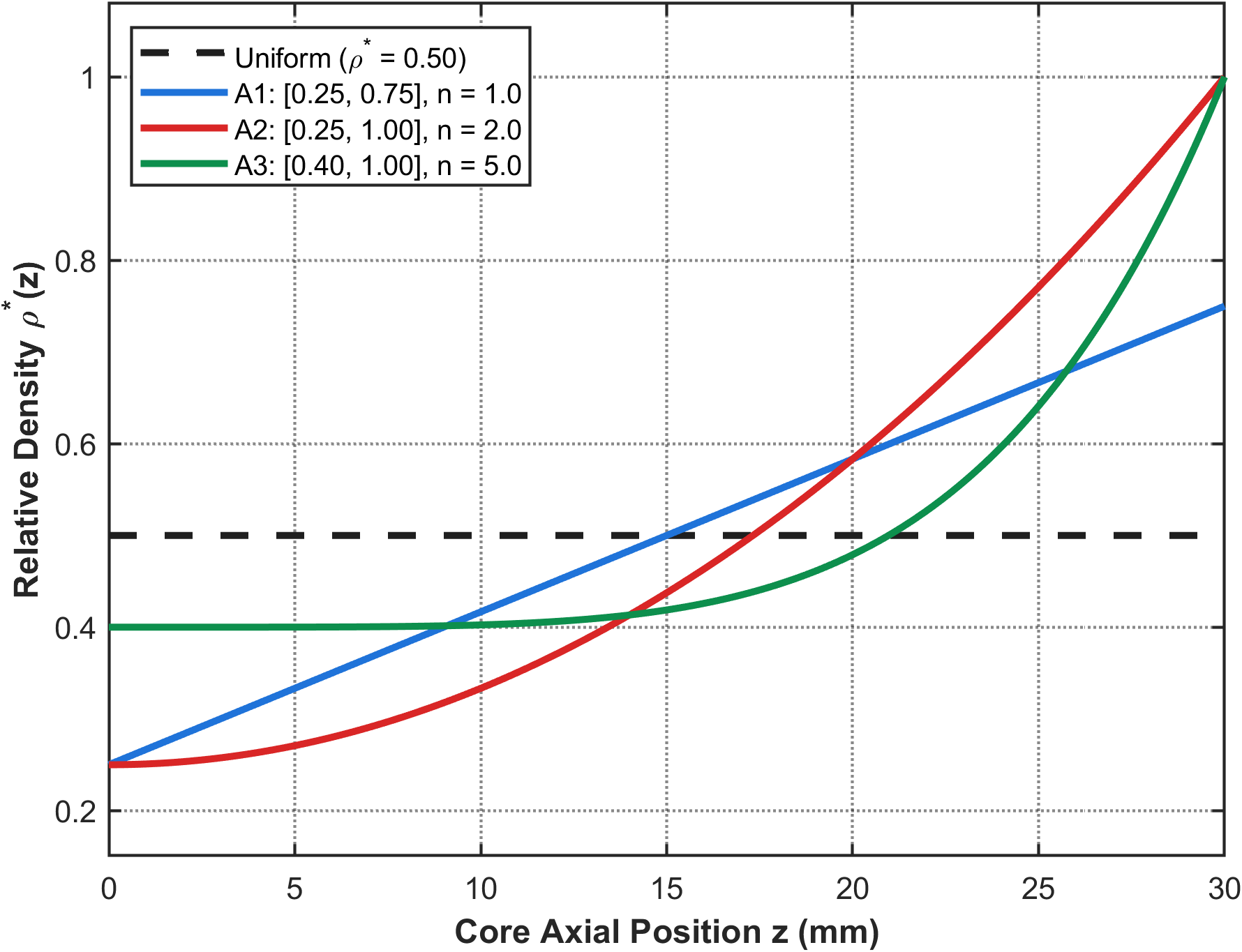}
        \caption{Relative density profiles $\rho^*(z)$ ($\bar{\rho}^* = 0.50$)}
        \label{fig:cyl_graded_steady_rho}
    \end{subfigure}
    \hfill
    \begin{subfigure}[b]{0.485\textwidth}
        \centering
        \includegraphics[width=\textwidth]{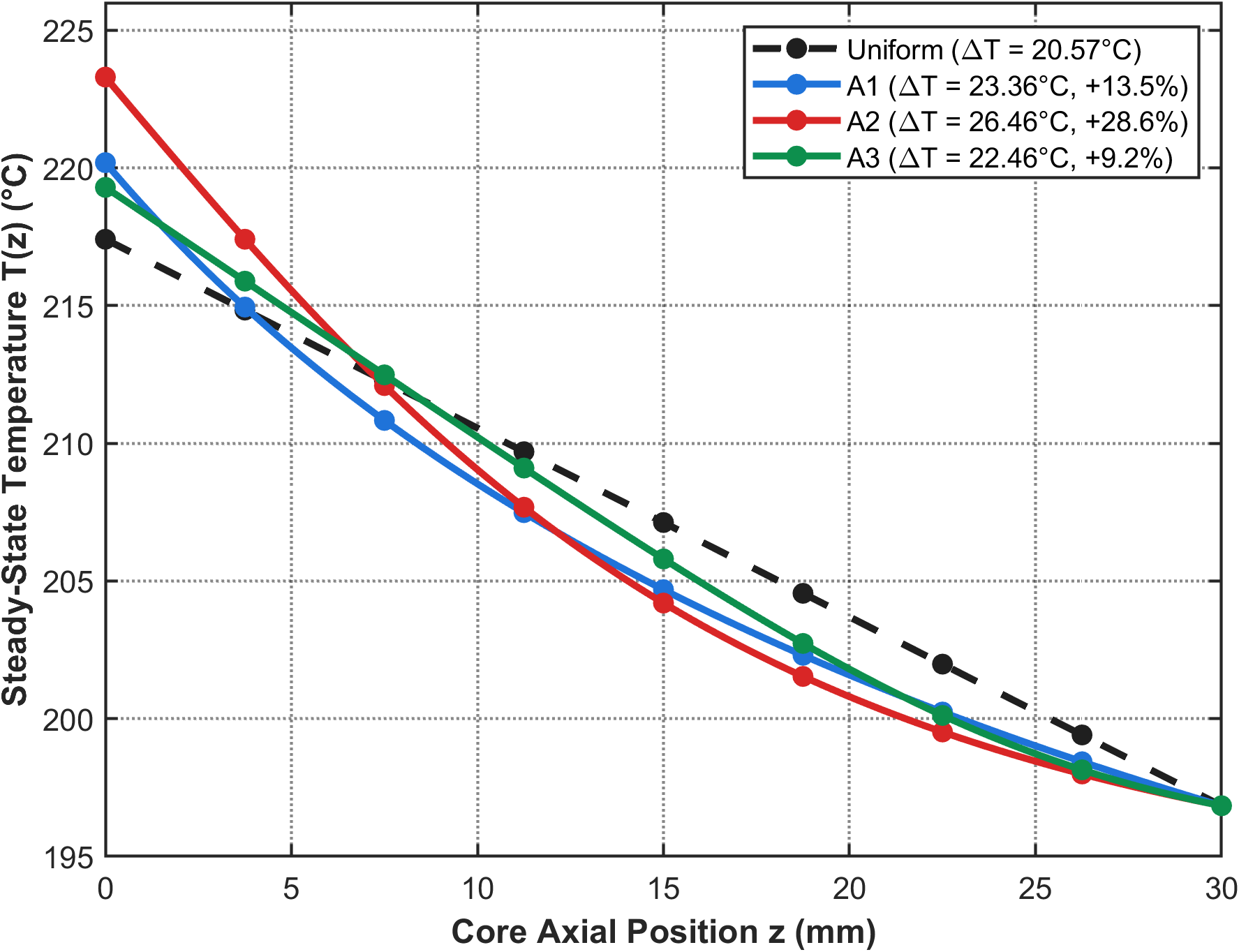}
        \caption{Steady-state temperature profiles $T(z)$}
        \label{fig:cyl_graded_steady_T}
    \end{subfigure}
    \caption{Equal-mass graded Sheet OCTO (Sheet-$\text{O}$) cylinders ($\bar{\rho}^* = 0.50$) under steady heating ($R = 15.0$\,mm, $H = 30.0$\,mm, $P = 1.50$\,W, $h = 12.0$\,W/(m$^2\cdot$K)): (a) density profiles $\rho^*(z)$ and (b) temperature profiles $T(z)$ of $\text{A1}$--$\text{A3}$ and of the uniform core ($\rho^* = 0.50$).}
    \label{fig:cyl_graded_steady}
\end{figure}

\begin{figure}[!ht]
    \centering
    \includegraphics[width=0.98\linewidth]{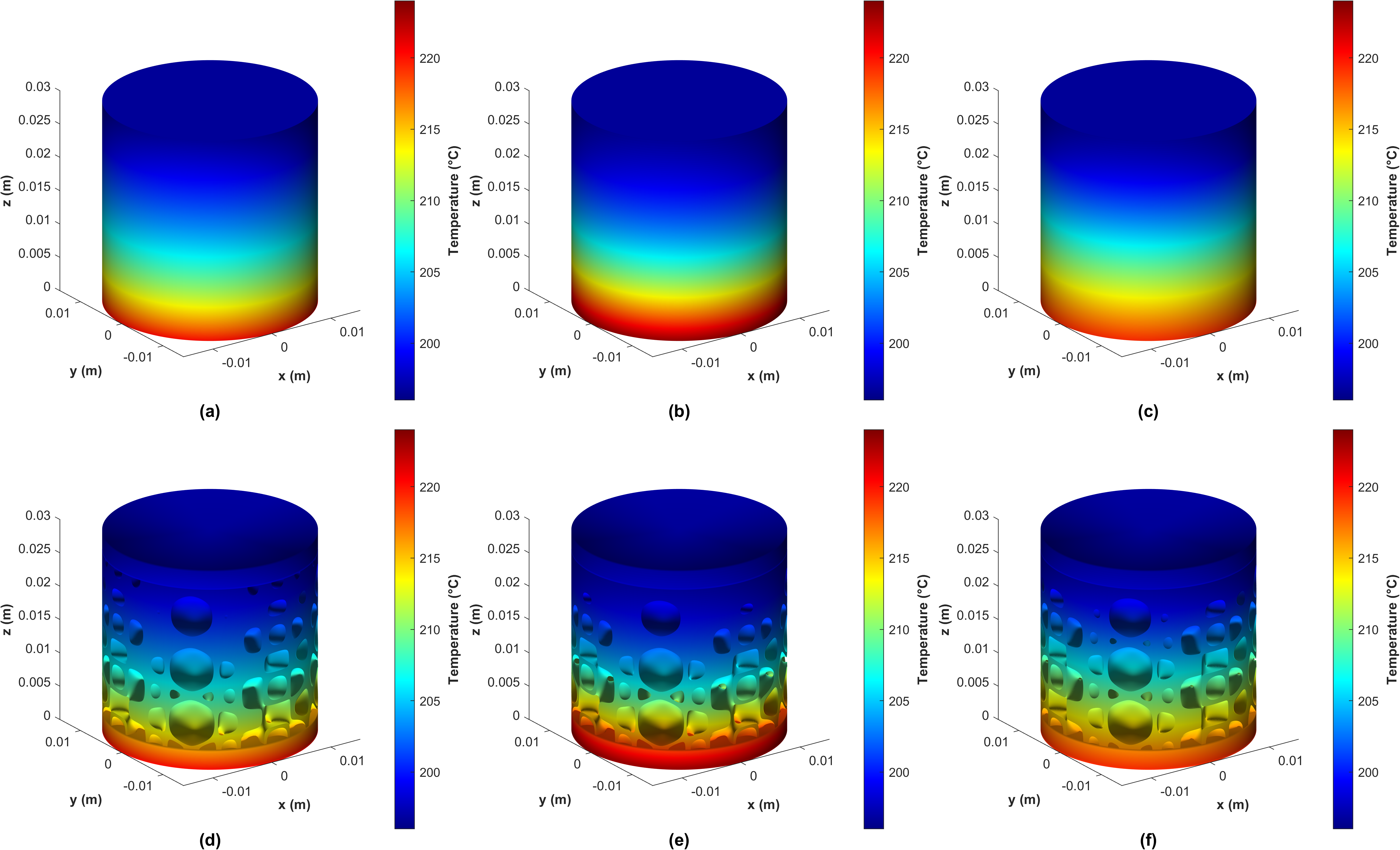}
    \caption{Steady temperature fields in the equal-mass graded Sheet-$\text{O}$ cylinders ($\bar{\rho}^* = 0.50$, $R = 15.0$\,mm, $H = 30.0$\,mm, common scale $[196.0, 224.0]^\circ$C): (a--c) homogenized IGA models of $\text{A1}$ ($[0.25, 0.75]$, $n = 1.0$), $\text{A2}$ ($[0.25, 1.00]$, $n = 2.0$) and $\text{A3}$ ($[0.40, 1.00]$, $n = 5.0$); (d--f) the same IGA fields mapped for visualization onto a graded Sheet-$\text{O}$ geometry with $3.0$\,mm solid end caps, a $24.0$\,mm core and $8.0$\,mm cells (without affecting the thermal solution).}
    \label{fig:cyl_graded_steady_3d}
\end{figure}

To examine whether axial density grading can tailor steady and transient conduction at fixed mass, we grade Sheet OCTO (Sheet-$\text{O}$, $\rho^*_{crit} = 0$), which achieves the highest diffusivity among all $78$ architectures at $\rho^* = 0.50$ and over $0.45 \le \rho^* \le 0.92$ (\Cref{subsec: eff_diffusivity_effusivity}). Its density follows the power-law profile adapted from \citet{NguyenXuan23_FGTPMS}:
\begin{equation}
    \rho^*(z) = \rho^*_{\min} + (\rho^*_{\max} - \rho^*_{\min}) \left( \frac{x_3}{H} + \frac{1}{2} \right)^{n} = \rho^*_{\min} + (\rho^*_{\max} - \rho^*_{\min}) \left( \frac{z - z_0}{H} \right)^{n},
    \label{eq:fgm_density_patterns}
\end{equation}
where $H = 30.0$\,mm is the core height, $z_0$ is the bottom axial coordinate of the core, $z_{\mathrm{mid}} = z_0 + H/2$ is its mid-plane, and $x_3 = z - z_{\mathrm{mid}} \in [-H/2, H/2]$. With the coordinate $z$ measured from the bottom of the domain in all plots and FE/IGA meshes, the steady cylinder has $z_0 = 0$ and $z_{\mathrm{mid}} = 15.0$\,mm ($z \in [0, 30]$\,mm), whereas the three-patch transient sandwich places the core above a $15.0$\,mm bottom plate so that $z_0 = 15.0$\,mm and $z_{\mathrm{mid}} = 30.0$\,mm ($z \in [15, 45]$\,mm). Three profiles with the same mean density $\bar{\rho}^* = 0.50$ are studied: $\text{A1}$ ($[0.25, 0.75]$, $n = 1.0$), $\text{A2}$ ($[0.25, 1.00]$, $n = 2.0$) and $\text{A3}$ ($[0.40, 1.00]$, $n = 5.0$). Reverse-network $\text{O}$ is excluded because its critical density of $0.471$ disconnects the porous layers ($\rho^*_{\min} \le 0.40$). Even uniform skeletal $\text{O}$ cores conduct less at $\rho^* = 0.50$, giving $k_{\text{eff}} = 2.900$\,W/(m$\cdot$K) ($\Delta T = 21.95^\circ$C) for Network $\text{O}$ and $1.311$\,W/(m$\cdot$K) ($\Delta T = 48.57^\circ$C) for Reverse-network $\text{O}$. The steady problem of \Cref{subsec: cylinder_78_tpms_survey} uses $4 \times 4 \times 18$ quadratic elements ($720$ DOFs). This FGM mesh reproduces the uniform scalar IGA solution within $7.36 \times 10^{-12}\,^\circ$C and the 1D series-resistance solution within $4.32 \times 10^{-6}\,^\circ$C. All graded cores reach the same top temperature ($196.84^\circ$C), yet yield a higher $\Delta T$ than the uniform core ($k_{\text{eff}} = 3.095$\,W/(m$\cdot$K), $\Delta T = 20.57^\circ$C, $T_{\text{bottom}} = 217.41^\circ$C). As shown in \Cref{fig:cyl_graded_steady}, $\Delta T$ increases to $22.46^\circ$C for $\text{A3}$ ($+9.2\%$, $T_{\text{bottom}} = 219.30^\circ$C), $23.36^\circ$C for $\text{A1}$ ($+13.5\%$, $T_{\text{bottom}} = 220.19^\circ$C) and $26.46^\circ$C for $\text{A2}$ ($+28.6\%$, $T_{\text{bottom}} = 223.30^\circ$C). This follows from the series thermal resistance $R_{\text{th}} \propto \int_0^H k_{\text{eff}}(\rho^*(z))^{-1}\,\mathrm{d}z$. Because $1/k_{\text{eff}}(\rho^*)$ from \Cref{eq: k*} is convex for $\rho^* \ge 0.25$, Jensen's inequality lowers the harmonic-mean conductivity of graded cores below the uniform value ($k_{\text{harm}} = 2.835$, $2.726$ and $2.406$\,W/(m$\cdot$K) for $\text{A3}$, $\text{A1}$ and $\text{A2}$). The porous zone near the heated base therefore dominates total resistance (\Cref{fig:cyl_graded_steady_T}). Under steady conduction at fixed mass, a uniform core yields minimum thermal resistance, while grading only alters the temperature curve. \Cref{fig:cyl_graded_steady_3d} compares the homogenized temperature fields (\Cref{fig:cyl_graded_steady_3d}a--c) with the mapped graded Sheet-$\text{O}$ cylinders (\Cref{fig:cyl_graded_steady_3d}d--f) on a common scale ($[196.0, 224.0]^\circ$C). For clean 3D visualization, panels (d--f) show a $24.0$\,mm graded core ($L_{\text{cell}} = 8.0$\,mm) between two $3.0$\,mm solid end caps onto which the homogenized IGA field is mapped directly without altering the thermal solution. Profile $\text{A1}$ keeps open pores up to the upper cap ($\rho^* \to 0.75$), whereas $\text{A2}$ and $\text{A3}$ close into solid walls below it ($\rho^* \to 1.00$). In $\text{A2}$, thin base walls ($\rho^*_{\min} = 0.25$) combined with a quadratic profile ($n = 2.0$) concentrate thermal resistance near the heated face ($223.30^\circ$C). By contrast, thicker lower layers in $\text{A3}$ ($\rho^*_{\min} = 0.40$, $n = 5.0$) hold the base temperature down to $219.30^\circ$C.

\begin{figure}[!ht]
    \centering
    \begin{subfigure}[b]{0.485\textwidth}
        \centering
        \includegraphics[width=\textwidth]{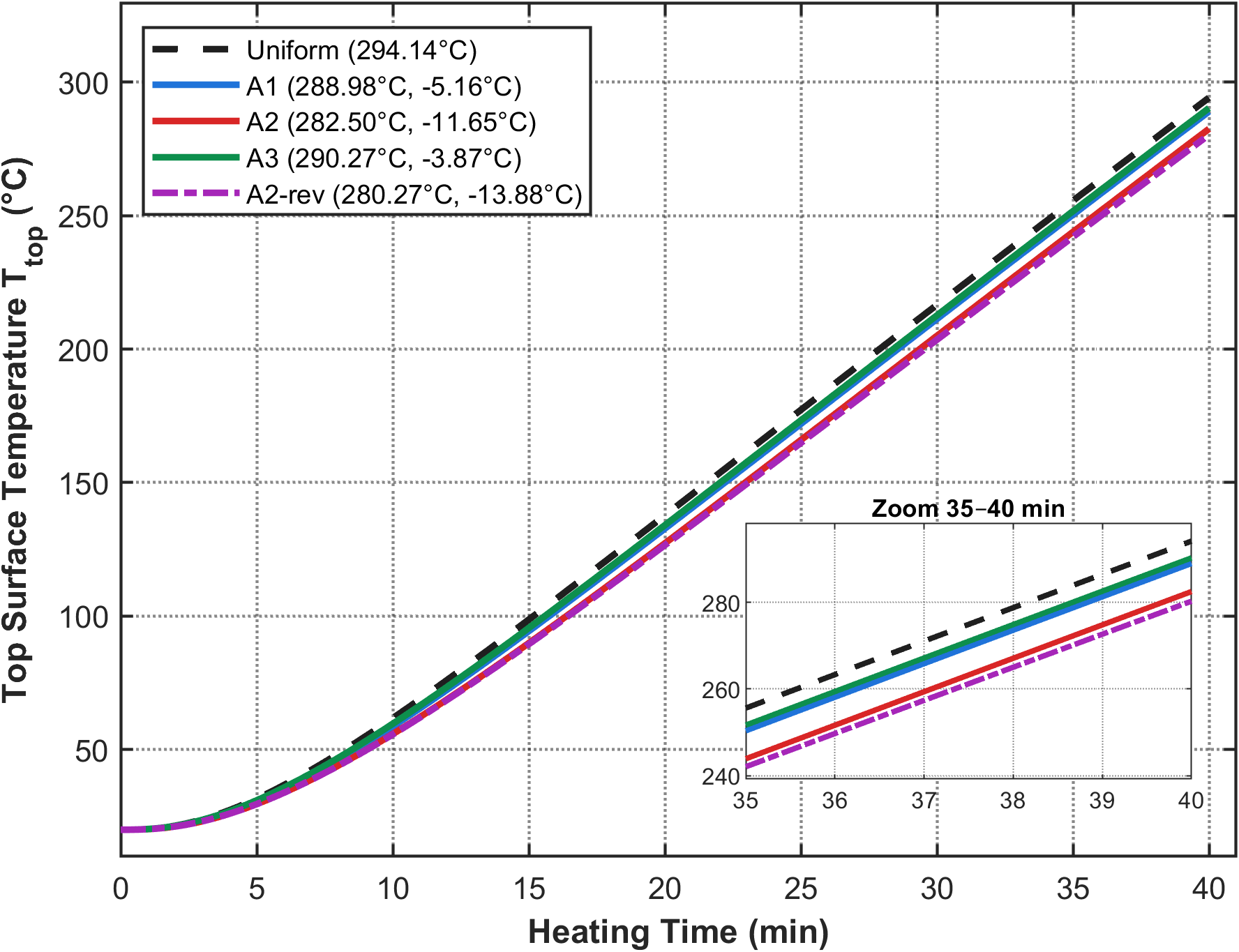}
        \caption{Cold-side response $T_{\text{top}}(t)$}
        \label{fig:cyl_graded_transient_top}
    \end{subfigure}
    \hfill
    \begin{subfigure}[b]{0.485\textwidth}
        \centering
        \includegraphics[width=\textwidth]{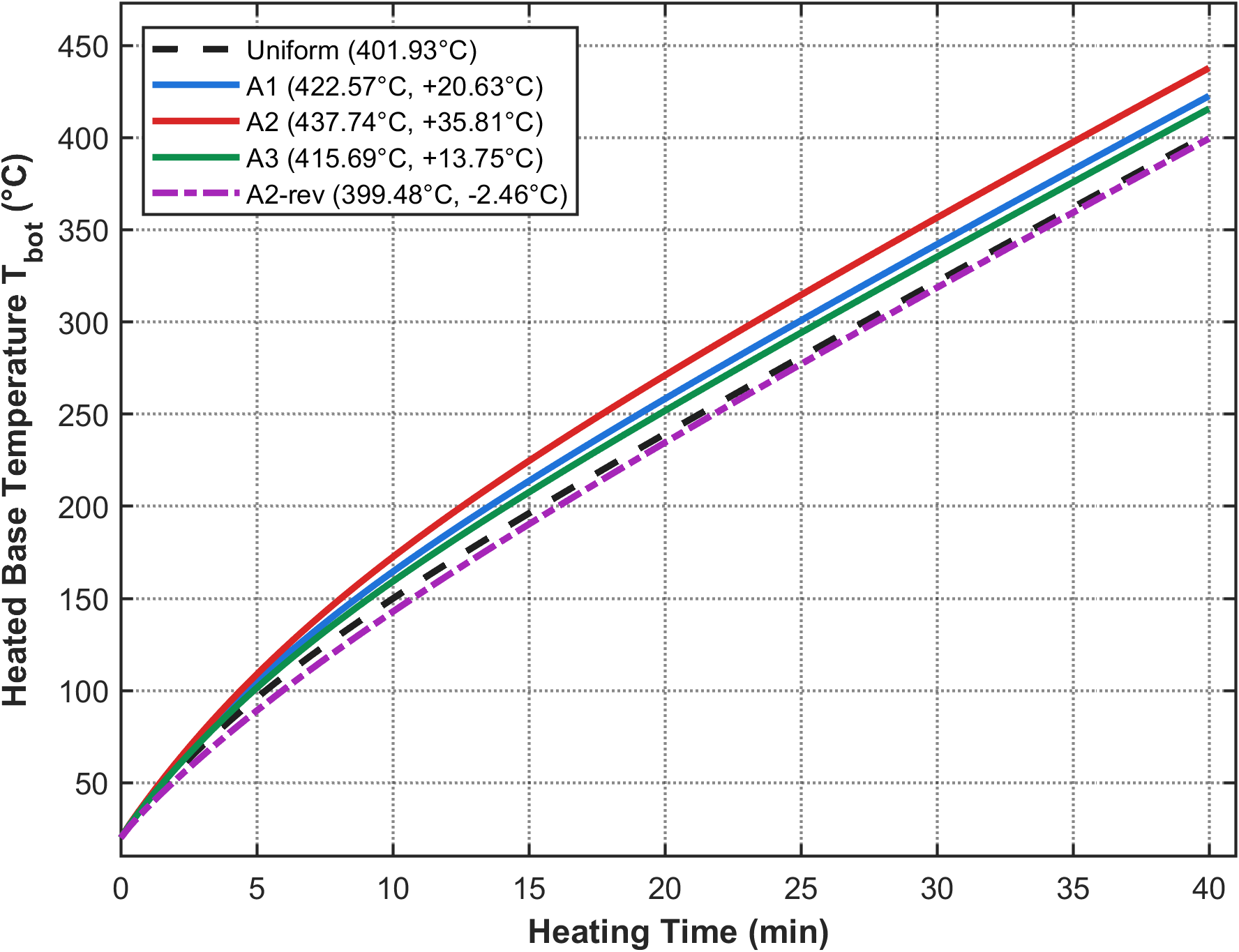}
        \caption{Hot-side response $T_{\text{bot}}(t)$}
        \label{fig:cyl_graded_transient_bot}
    \end{subfigure}
    \caption{Equal-mass graded Sheet-$\text{O}$ cores ($\bar{\rho}^* = 0.50$) in the three-patch cylinder under transient heating ($q = 20.65$\,kW/m$^2$, $h = 6.0$\,W/(m$^2\cdot$K), $40$\,min): (a) top temperature $T_{\text{top}}(t)$, with an inset magnifying $35$--$40$\,min and (b) base temperature $T_{\text{bot}}(t)$, showing the effect of the gradient direction ($\text{A2}$ vs.\ $\text{A2-rev}$).}
    \label{fig:cyl_graded_transient}
\end{figure}

\begin{figure}[!ht]
    \centering
    \includegraphics[width=0.72\linewidth]{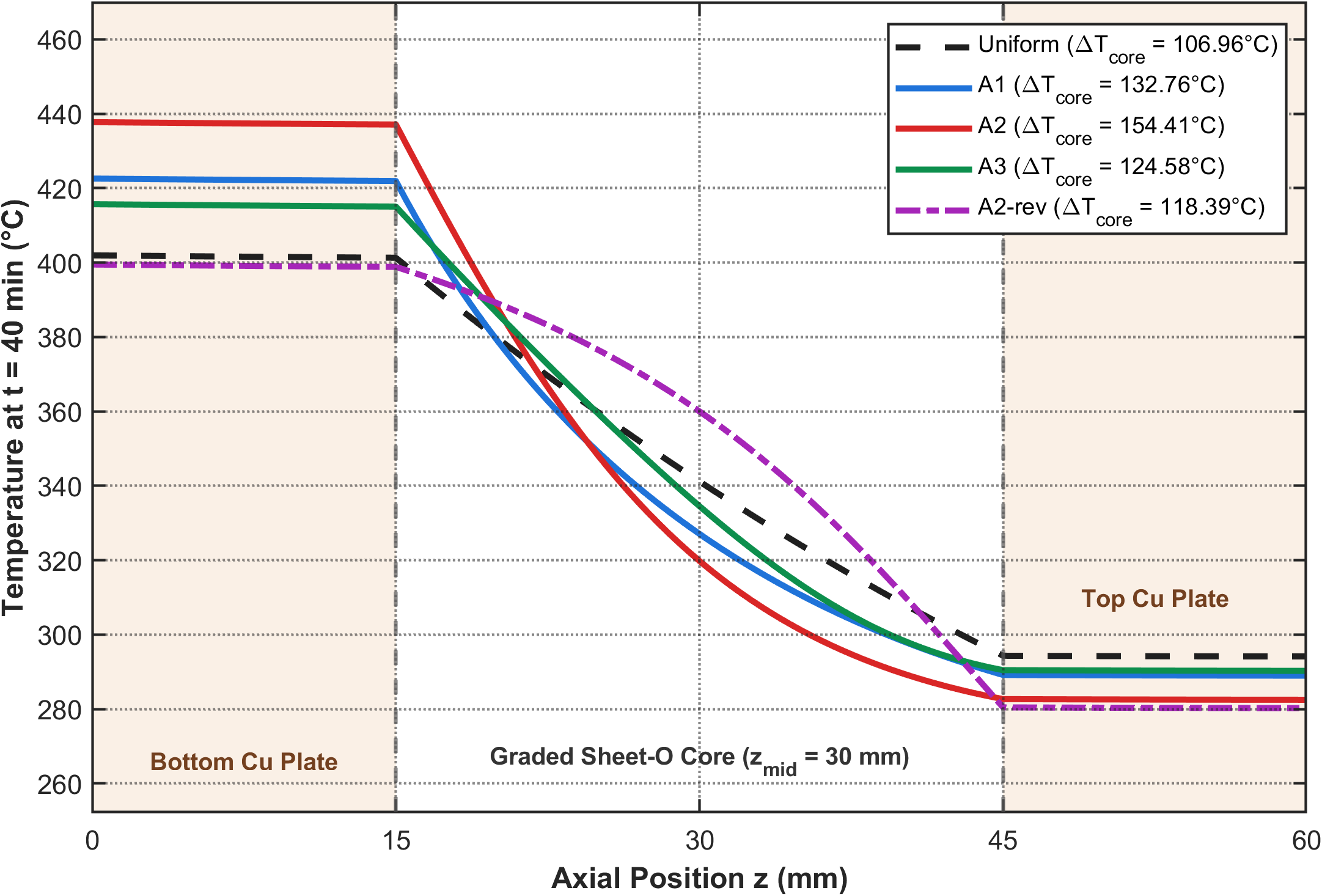}
    \caption{Axial temperature profiles $T(z)$ at $t = 40$\,min in the $60.0$\,mm copper--Sheet-$\text{O}$--copper cylinder ($\bar{\rho}^* = 0.50$) for the uniform core and profiles $\text{A1}$--$\text{A3}$ and $\text{A2-rev}$, showing the three regions along $z$: bottom copper plate ($0$--$15$\,mm), graded Sheet-$\text{O}$ core ($15$--$45$\,mm, $z_{\mathrm{mid}} = 30.0$\,mm), and top copper plate ($45$--$60$\,mm).}
    \label{fig:cyl_graded_transient_axial}
\end{figure}

\begin{figure}[!ht]
    \centering
    \includegraphics[width=0.98\linewidth]{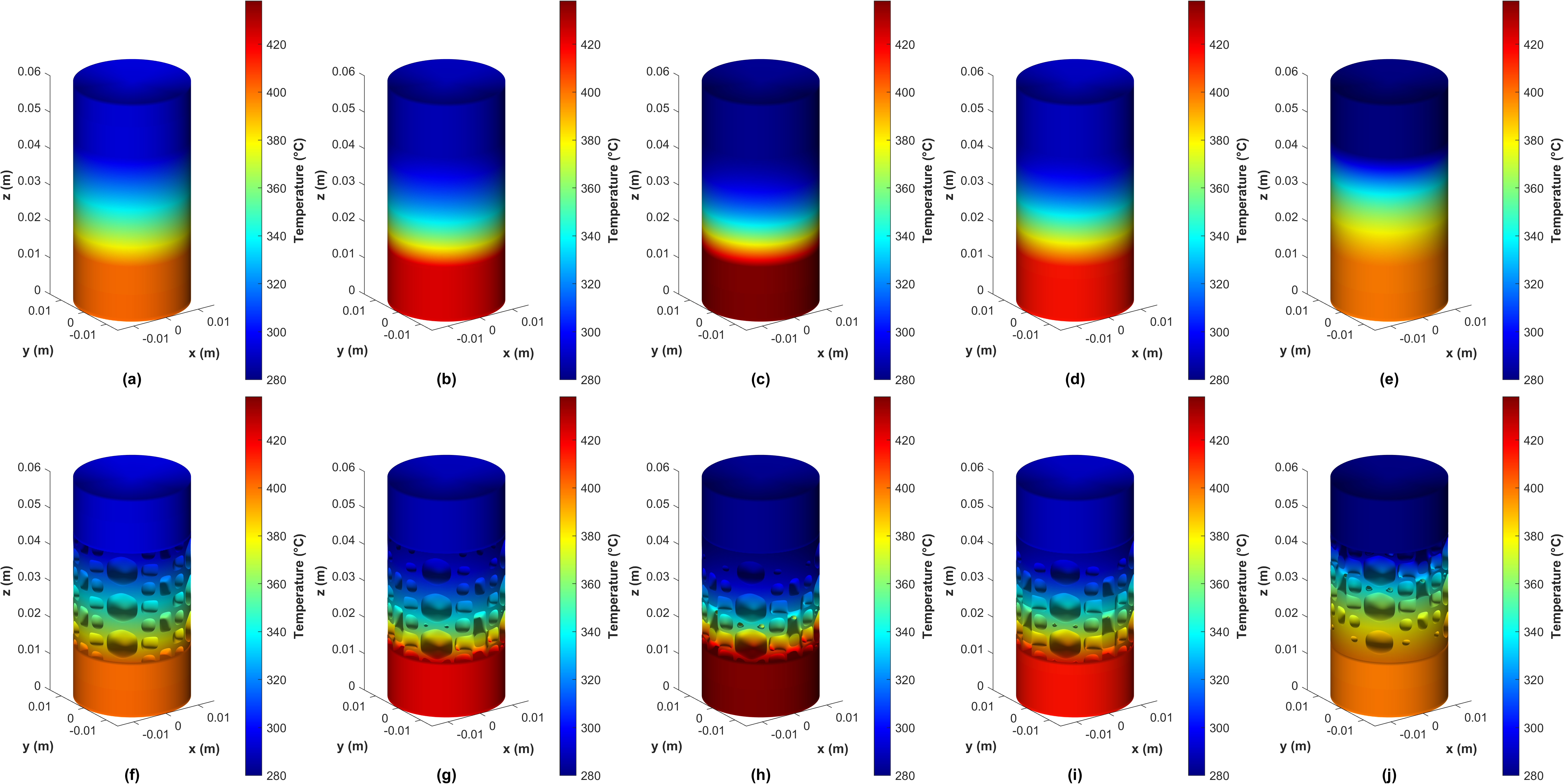}
    \caption{Temperature fields at $t = 40$\,min in the $60.0$\,mm copper--Sheet-$\text{O}$--copper cylinder ($\bar{\rho}^* = 0.50$, common scale $[280.0, 438.0]^\circ$C) for the uniform core, $\text{A1}$--$\text{A3}$ and $\text{A2-rev}$: (a--e) homogenized IGA models; (f--j) the same solved IGA fields mapped for visualization onto the physical copper--Sheet-$\text{O}$--copper geometry ($L_{\text{cell}} = 10.0$\,mm, without modifying the numerical solution).}
    \label{fig:cyl_graded_transient_3d}
\end{figure}

The same profiles (uniform and $\text{A1}$--$\text{A3}$) and the reversed profile $\text{A2-rev}$ ($\rho^*$ decreasing from $1.00$ to $0.25$, placing the dense side at $z_0 = 15.0$\,mm) are then tested in the $60.0$\,mm three-patch copper--Sheet-$\text{O}$--copper sandwich of \Cref{subsec: cylinder_78_tpms_transient}. Following \Cref{subsec: gyroid_scaling_benchmark} and \Cref{subsec: cylinder_78_tpms_transient}, the two $15.0$\,mm copper end blocks ($z \in [0, 15]$\,mm and $[45, 60]$\,mm) serve as high-conductivity heat spreaders ($k_{\text{Cu}} = 400.0$\,W/(m$\cdot$K)), keeping the end plates nearly isothermal while the graded core ($z \in [15, 45]$\,mm, centered at $z_{\mathrm{mid}} = 30.0$\,mm) governs the internal temperature drop. The transient model uses $1008$ DOFs, $q = 20.65$\,kW/m$^2$ and $h = 6.0$\,W/(m$^2\cdot$K) over $40$\,min. Total core heat capacity $\int_{\Omega_{\text{core}}} (\rho c_p)_{\text{eff}}(z)\,\mathrm{d}V$ agrees across all profiles within a relative error of $3.34 \times 10^{-8}$ and the uniform FGM case matches the scalar IGA solver within $9.21 \times 10^{-12}\,^\circ$C. \Cref{fig:cyl_graded_transient,fig:cyl_graded_transient_axial,fig:cyl_graded_transient_3d} reveal distinct effects on the cold and hot faces. On the cooled top plate (\Cref{fig:cyl_graded_transient_top}), every graded core delays heating compared with the uniform core ($T_{\text{top}}(40\text{ min}) = 294.14^\circ$C). Grading lowers $T_{\text{top}}(40\text{ min})$ by $3.87^\circ$C for $\text{A3}$ ($290.27^\circ$C), $5.16^\circ$C for $\text{A1}$ ($288.98^\circ$C), $11.65^\circ$C for $\text{A2}$ ($282.50^\circ$C) and $13.88^\circ$C for $\text{A2-rev}$ ($280.27^\circ$C). On the heated base (\Cref{fig:cyl_graded_transient_bot,fig:cyl_graded_transient_axial,fig:cyl_graded_transient_3d}), gradient direction changes the outcome strongly. Although $\text{A2}$ and $\text{A2-rev}$ share identical mass and steady resistance ($\Delta T_{\text{steady}} = 26.46^\circ$C), their $40$\,min base temperatures differ by $38.26^\circ$C. Placing the porous end ($\rho^*_{\min} = 0.25$) at $z = 15.0$\,mm drives the $\text{A2}$ base up to $437.74^\circ$C, which is $35.81^\circ$C above the uniform core ($401.93^\circ$C) with $\Delta T_{\text{core}} = 154.41^\circ$C. Under the same orientation, $\text{A1}$ and $\text{A3}$ reach $422.57^\circ$C and $415.69^\circ$C. Conversely, placing the solid end ($\rho^* = 1.00$) against the heated interface in $\text{A2-rev}$ holds the base down to $399.48^\circ$C. That is $2.46^\circ$C below the uniform core ($\Delta T_{\text{core}} = 118.39^\circ$C vs.\ $106.96^\circ$C). This asymmetry reflects the two transient descriptors from \Cref{subsec: eff_diffusivity_effusivity}. Cold-side temperature $T_{\text{top}}(t)$ follows overall series resistance and diffusion delay, so 1D grading offers no pure-conduction benefit over a uniform core, consistent with \Cref{subsec: gyroid_scaling_benchmark} and \citet{Huang24_MultiscaleTopology}. Base temperature instead tracks the local effusivity $e_{\mathrm{eff}}(z) = \sqrt{k_{\mathrm{eff}}(\rho c_p)_{\mathrm{eff}}}$ adjacent to the heat source. In $\text{A2-rev}$, the dense base layer ($e_{\mathrm{eff}} \to e_s$) absorbs incoming heat before it reaches the porous zone. As a result, the lower copper plate stays cooler, the slope near $z = 15.0$\,mm flattens and $T(z)$ falls below $\text{A2}$ through the core interior where $|\partial T/\partial z| \propto 1/k_{\mathrm{eff}}(z)$ (\Cref{fig:cyl_graded_transient_axial}). By contrast, heat accumulates beneath the thin porous base of $\text{A2}$ (\Cref{fig:cyl_graded_transient_3d}h vs.\ j). In \Cref{fig:cyl_graded_transient_3d}(f--j), mapping the converged 3-patch temperature field onto the physical lattice assembly serves only for 3D visualization and does not alter the IGA results. Orienting the dense layers of an FG-TPMS core toward a transient heat source therefore curbs substrate overheating at zero extra mass.

\section{Conclusions}
\label{sec: Conclusion}

This study adapted the unified homogenization framework of \citet{Tran26_UnifiedHomogenization} to heat conduction across $78$ TPMS architectures ($26$ types in Sheet, Network and Reverse-network forms) over $\rho^* \in [0.05, 1]$. Reusing the geometric pre-processing step from that framework, a voxel-based homogenization step with automated density, cubic-symmetry and convergence checks yields effective conductivities under uniform criteria. A subsequent formulation step fits an HS-bounded percolation formula using critical densities extracted directly from geometry, selecting the lowest polynomial order satisfying $\text{wMAPE} \le 1\%$. The resulting fits use two to eight coefficients and achieve $R^2 \ge 0.9993$ and $\text{wMAPE} \le 0.98\%$. Thermal conductivity depends as much on solid continuity as on solid fraction. All Sheet lattices remain connected down to low density, whereas Network and Reverse-network lattices stop conducting below critical densities up to $0.489$, with nonlinear scaling up to the solid limit.

Normalized thermal diffusivity and effusivity follow directly in closed form without extra fitting. Sheet lattices retain high diffusivity at low density, with $\alpha^* = 0.6311$ for Sheet Gyroid at $\rho^* = 0.05$. At $\rho^* = 0.50$, Sheet OCTO reaches $97.3\%$ of the HS bound on $\alpha^*$ and $98.6\%$ on $e^*$. Complementary skeletal forms of unbalanced types can behave in opposite ways. At $\rho^* = 0.50$, OCTO produces a steady drop of $21.95^\circ$C and a $40$\,min top temperature of $290.97^\circ$C in Network form, compared with $48.57^\circ$C and $233.92^\circ$C in Reverse-network form.

Coupled with trivariate NURBS-based IGA, the closed-form laws match pore-resolved literature temperatures within $0.60\%$ using $512$--$1024$ DOFs. In a heated cylinder at $\rho^* = 0.1$, all $26$ Sheet cores conduct with a mean drop $\Delta T = 135.33^\circ$C. Only $7$ Network and $11$ Reverse-network cores conduct at this density, reaching drops up to $333.01^\circ$C. After $40$\,min of transient heating at $\rho^* = 0.50$, Sheet cores vary within $12.13^\circ$C ($\text{SD} = 2.50^\circ$C), whereas Reverse-network cores span $56.56^\circ$C from $\text{PN}$ down to $\text{O}$ (base $473.39^\circ$C). For equal-mass graded Sheet-$\text{O}$ cores ($\bar{\rho}^* = 0.50$), axial grading increases steady $\Delta T$ by up to $28.6\%$ ($26.46^\circ$C vs.\ $20.57^\circ$C for $\text{A2}$) and delays cold-side heating by $3.87$--$13.88^\circ$C. Placing the dense end ($\rho^* = 1.00$) against the heated base ($\text{A2-rev}$) lowers the $40$\,min base temperature by $38.26^\circ$C relative to $\text{A2}$ ($399.48^\circ$C vs.\ $437.74^\circ$C) and by $2.46^\circ$C relative to the uniform core without adding mass.

Nevertheless, this study has four main limitations. First, heat transfer includes only solid conduction. Voids neither conduct nor store heat, parent properties are temperature-independent and pore convection, radiation and conjugate cooling are excluded. Second, periodic homogenization assumes scale separation. It cannot resolve boundary layers across few-cell thicknesses or as-built defects such as surface roughness, wall-thickness variation and residual porosity. Third, effective conductivities are evaluated on voxel grids matching target densities within Step 1 tolerances, which leaves minor staircase discretization errors relative to extra-smooth surfaces. Fourth, thermo-mechanical coupling is outside the present scope.

Future work will incorporate pore fluid flow, convection and radiation, temperature-dependent material properties and coupled thermoelastic analysis. Experimental validation on laser-powder-bed-fused FG-TPMS parts, including as-built geometry effects, is also planned. Combined with exact NURBS geometries, these closed-form scaling laws provide a fast solid-conduction screening tool and building block before conjugate heat transfer or full thermal device simulations are performed.

\section*{Acknowledgments}
This work was supported by the project entitled VUNI.2526.CAIR.11 -- ``BioDroneX: AI-Enhanced Bio-Inspired Drone for Adaptive Multi-Environment Missions'' at the Center for AI Research, VinUniversity.

\section*{Appendices}
\label{sec: Appendix}
\begin{appendix}
\renewcommand\thesubsection{Appendix \Alph{subsection}}
\renewcommand\theequation{\Alph{subsection}.\arabic{equation}}
\renewcommand\thefigure{\Alph{subsection}.\arabic{figure}}
\renewcommand\thetable{\Alph{subsection}.\arabic{table}}

\subsection{Mathematical definitions and level-set implicit functions of 26 TPMS architectures}
\label{appx: TPMS_formulas}
\setcounter{equation}{0}
\setcounter{figure}{0}
\setcounter{table}{0}

\Cref{tab:master_tpms_database} lists the names, abbreviations and implicit functions $f(X,Y,Z)$ of all $26$ TPMS types, with $X = 2\pi x/a$, $Y = 2\pi y/a$ and $Z = 2\pi z/a$ in a cubic cell of side $a$. It also displays the corresponding Sheet unit cells at $\rho^* = 0.35$, generated by triangulating the isosurfaces $|f(X,Y,Z)| = t$ and capping them on the cell faces. The fitted coefficients and error metrics of all $78$ architectures appear in \Cref{tab: Fit Network,tab: Fit sheet,tab: Fit RevNetwork} of \Cref{subsec: res_regression}.

\small
\setlength{\tabcolsep}{5pt}
\begin{longtable}{@{} >{\centering\arraybackslash}m{0.04\textwidth} >{\raggedright\arraybackslash}m{0.20\textwidth} >{\raggedright\arraybackslash}m{0.49\textwidth} >{\centering\arraybackslash}m{0.16\textwidth} @{}}
\caption{Names, implicit functions $f(X,Y,Z)$ and Sheet unit cells ($\rho^* = 0.35$) of the $26$ TPMS types.} \label{tab:master_tpms_database} \\
\toprule
\textbf{No.} & \textbf{TPMS Architecture} & \textbf{Level-Set Implicit Function $f(X,Y,Z)$} & \textbf{Sheet Geometry ({$\rho^* = 0.35$})} \\
\midrule
\endfirsthead
\multicolumn{4}{c}%
{{\bfseries Table \thetable\ continued from previous page}} \\
\toprule
\textbf{No.} & \textbf{TPMS Architecture} & \textbf{Level-Set Implicit Function $f(X,Y,Z)$} & \textbf{Sheet Geometry ($\rho^* = 0.35$}) \\
\midrule
\endhead
\midrule
\multicolumn{4}{r}{{Continued on next page}} \\
\bottomrule
\endfoot
\bottomrule
\endlastfoot

1 & \textbf{Primitive (P)} & $\cos X + \cos Y + \cos Z$ & \includegraphics[width=2.1cm]{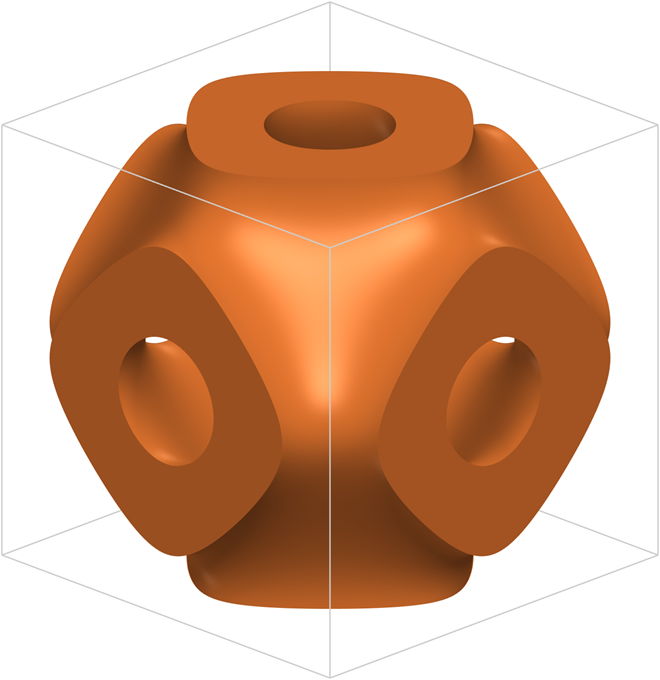} \\ \midrule
2 & \textbf{Diamond (D)} & $\sin X\sin Y\sin Z + \sin X\cos Y\cos Z + \cos X\sin Y\cos Z + \cos X\cos Y\sin Z$ & \includegraphics[width=2.1cm]{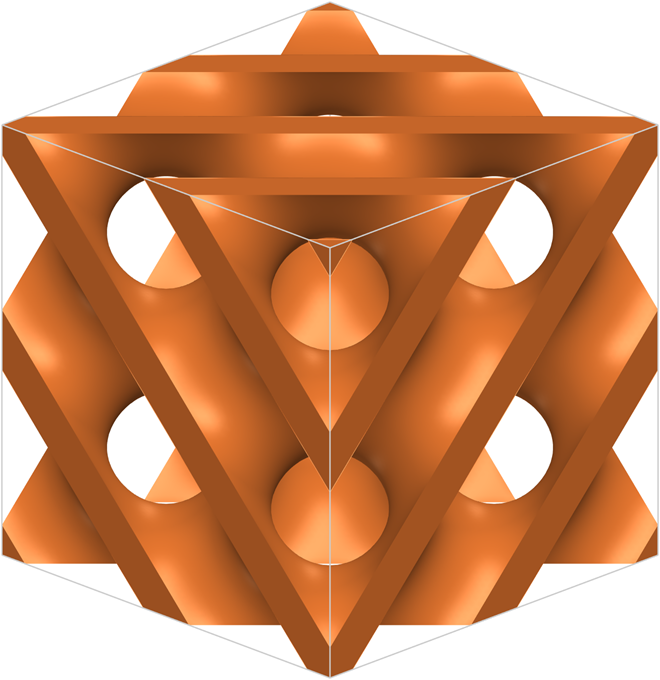} \\ \midrule
3 & \textbf{Gyroid (G)} & $\sin X\cos Y + \sin Y\cos Z + \sin Z\cos X$ & \includegraphics[width=2.1cm]{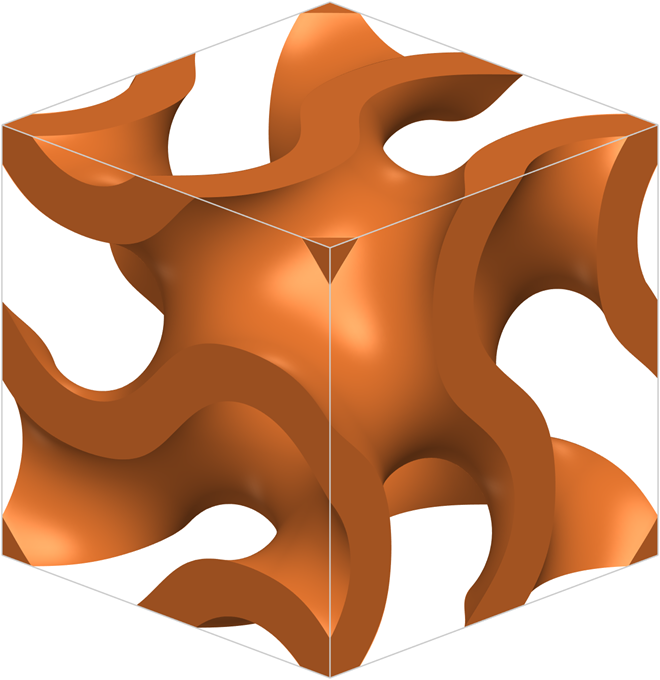} \\ \midrule
4 & \textbf{I-WP (IWP)} & $2(\cos X\cos Y + \cos Y\cos Z + \cos Z\cos X) - (\cos 2X + \cos 2Y + \cos 2Z)$ & \includegraphics[width=2.1cm]{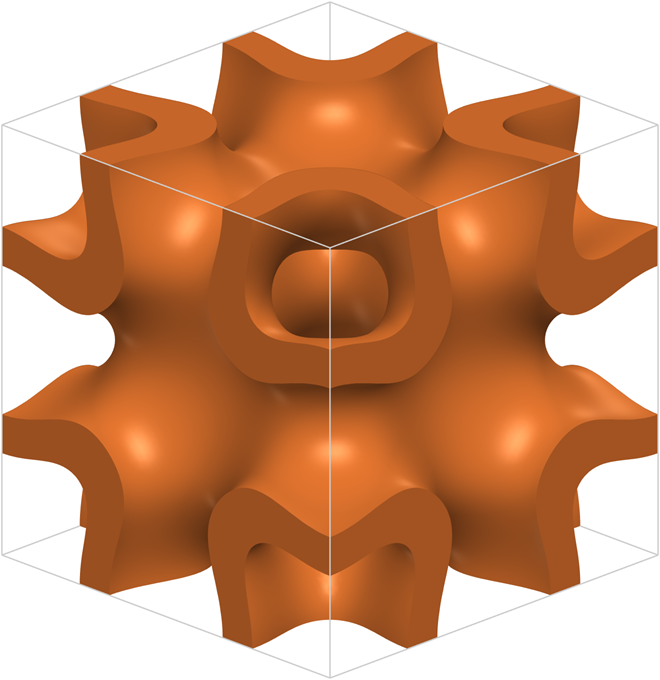} \\ \midrule
5 & \textbf{Neovius (N)} & $3(\cos X + \cos Y + \cos Z) + 4\cos X\cos Y\cos Z$ & \includegraphics[width=2.1cm]{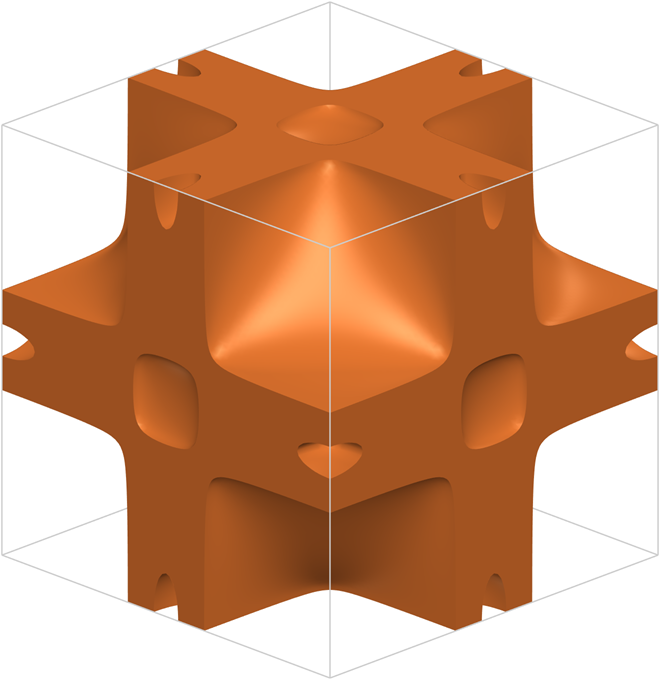} \\ \midrule
6 & \textbf{OCTO (O)} & $0.6(\cos X\cos Y + \cos Y\cos Z + \cos Z\cos X) - 0.4(\cos X + \cos Y + \cos Z) + 0.25$ & \includegraphics[width=2.1cm]{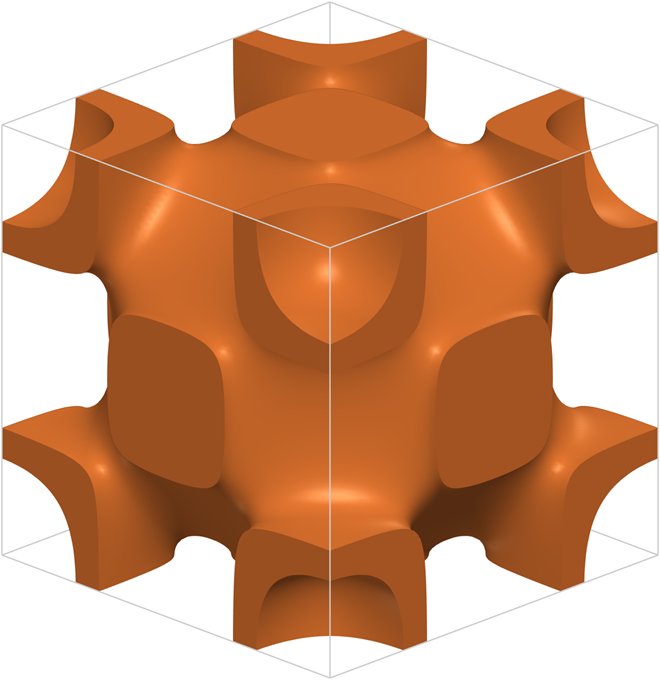} \\ \midrule
7 & \textbf{FRD} & $8\cos X\cos Y\cos Z + \cos 2X\cos 2Y\cos 2Z - (\cos 2X\cos 2Y + \cos 2Y\cos 2Z + \cos 2Z\cos 2X)$ & \includegraphics[width=2.1cm]{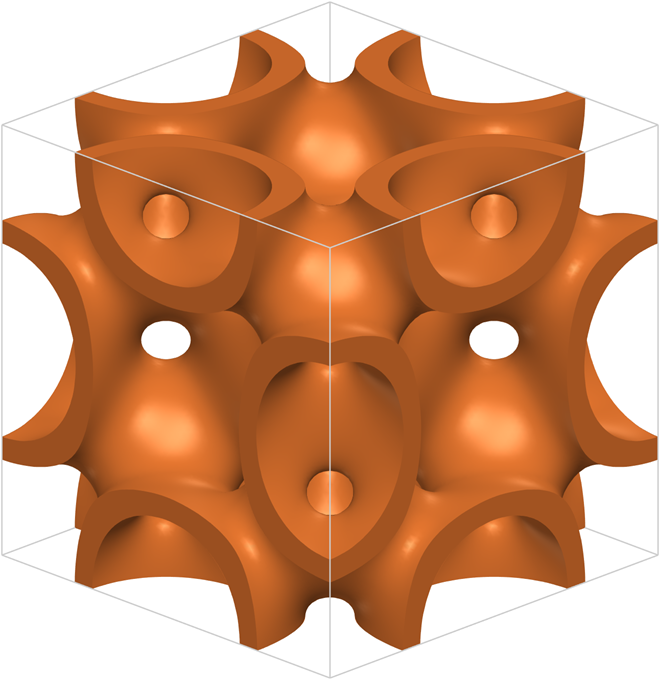} \\ \midrule
8 & \textbf{Fischer-Koch S (S)} & $\cos 2X\sin Y\cos Z + \cos X\cos 2Y\sin Z + \sin X\cos Y\cos 2Z$ & \includegraphics[width=2.1cm]{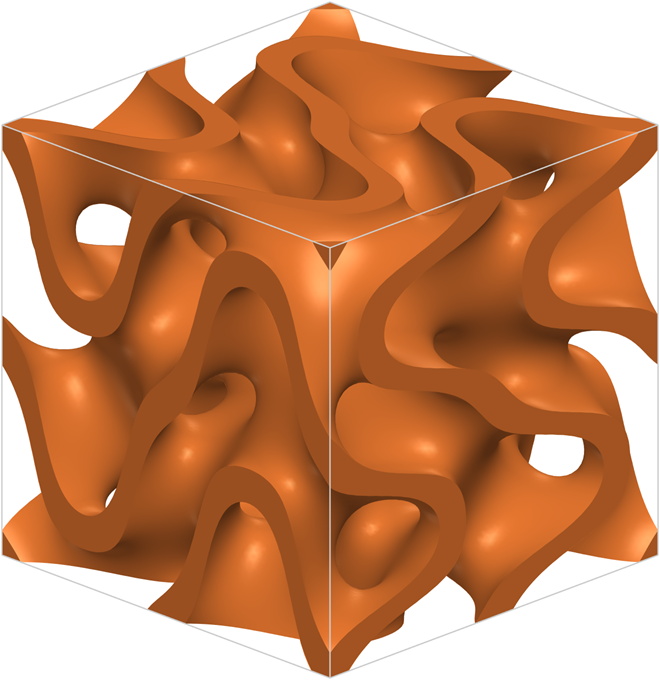} \\ \midrule
9 & \textbf{Fischer-Koch Y (Y)} & $\cos X\cos Y\cos Z + \sin X\sin Y\sin Z + \sin 2X\sin Y + \sin 2Y\sin Z + \sin X\sin 2Z + \cos X\sin 2Y + \cos Y\sin 2Z + \sin 2X\cos Z$ & \includegraphics[width=2.1cm]{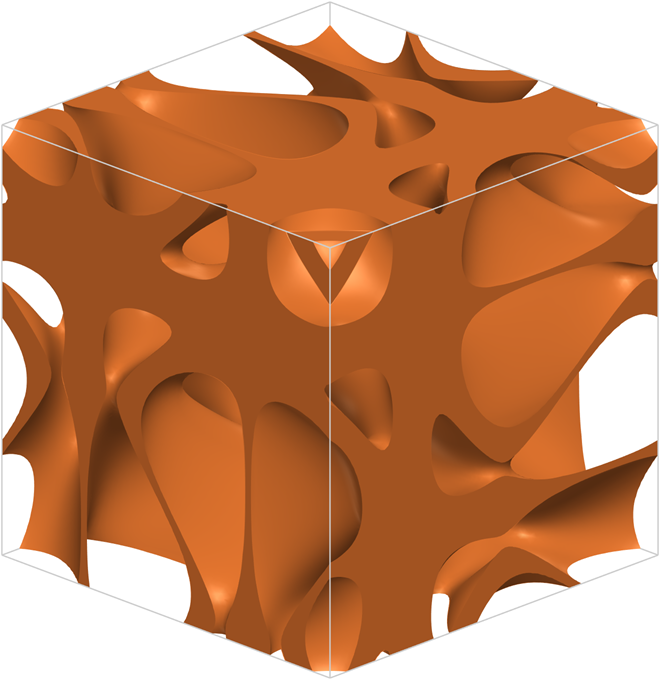} \\ \midrule
10 & \textbf{Fischer-Koch C(S)} & $(\cos 2X + \cos 2Y + \cos 2Z) + 2(\sin 3X\sin 2Y\cos Z + \cos X\sin 3Y\sin 2Z + \sin 2X\cos Y\sin 3Z) + 2(\sin 2X\cos 3Y\sin Z + \sin X\sin 2Y\cos 3Z + \cos 3X\sin Y\sin 2Z)$ & \includegraphics[width=2.1cm]{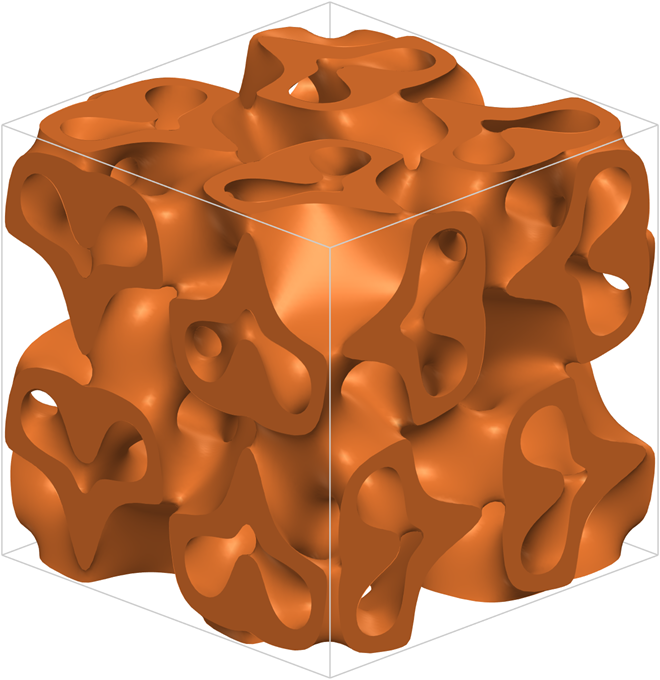} \\ \midrule
11 & \textbf{Fischer-Koch C(Y)} & $-\cos X\cos Y\cos Z - \sin X\sin Y\sin Z + \sin 2X\sin Y + \sin 2Y\sin Z + \sin 2Z\sin X + \cos X\sin 2Y + \cos Y\sin 2Z + \cos Z\sin 2X$ & \includegraphics[width=2.1cm]{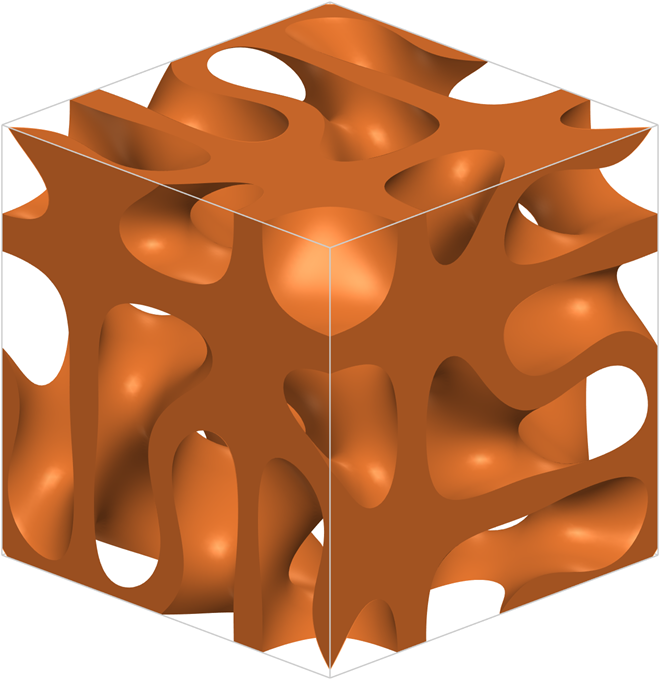} \\ \midrule
12 & \textbf{Lidinoid (L)} & $\sin 2X\cos Y\sin Z + \sin 2Y\cos Z\sin X + \sin 2Z\cos X\sin Y - \cos 2X\cos 2Y - \cos 2Y\cos 2Z - \cos 2Z\cos 2X + 0.3$ & \includegraphics[width=2.1cm]{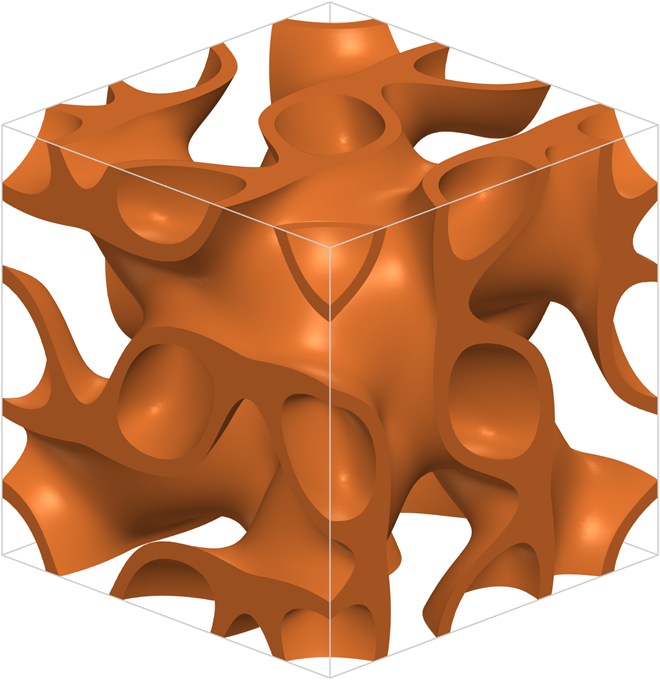} \\ \midrule
13 & \textbf{Karcher (K)} & $0.3(\cos X + \cos Y + \cos Z) + 0.3(\cos X\cos Y + \cos Y\cos Z + \cos Z\cos X) - 0.4(\cos 2X + \cos 2Y + \cos 2Z) + 0.2$ & \includegraphics[width=2.1cm]{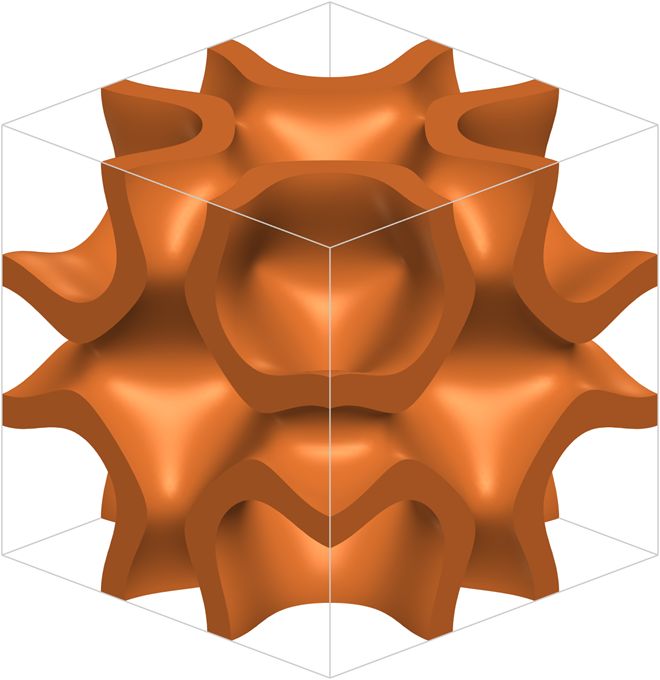} \\ \midrule
14 & \textbf{Karcher P+C(P) (PN)} & $0.3\cos X\cos Y\cos Z + 0.2(\cos X + \cos Y + \cos Z) + 0.1\cos 2X\cos 2Y\cos 2Z + 0.1(\cos 2X + \cos 2Y + \cos 2Z) + 0.05(\cos 3X + \cos 3Y + \cos 3Z) + 0.1(\cos X\cos Y + \cos Y\cos Z + \cos Z\cos X)$ & \includegraphics[width=2.1cm]{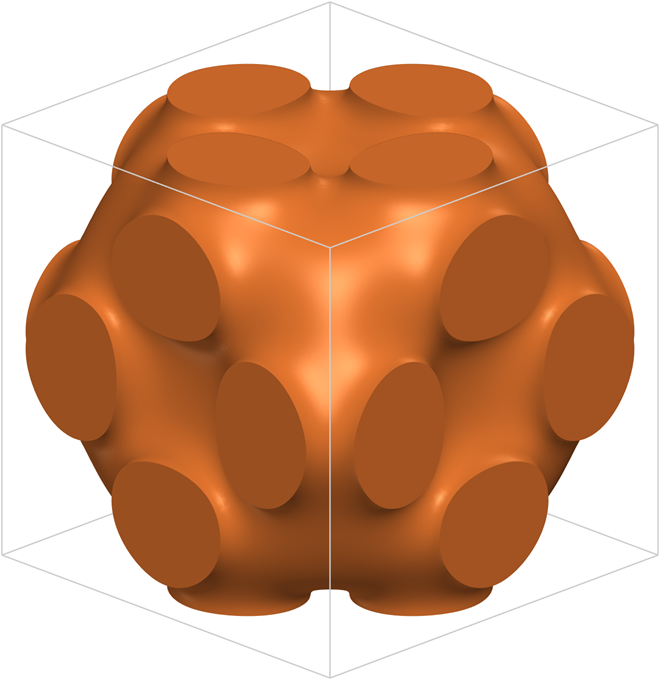} \\ \midrule
15 & \textbf{PMY ($\pm$Y)} & $2\cos X\cos Y\cos Z + \sin 2X\sin Y + \sin 2Y\sin Z + \sin X\sin 2Z$ & \includegraphics[width=2.1cm]{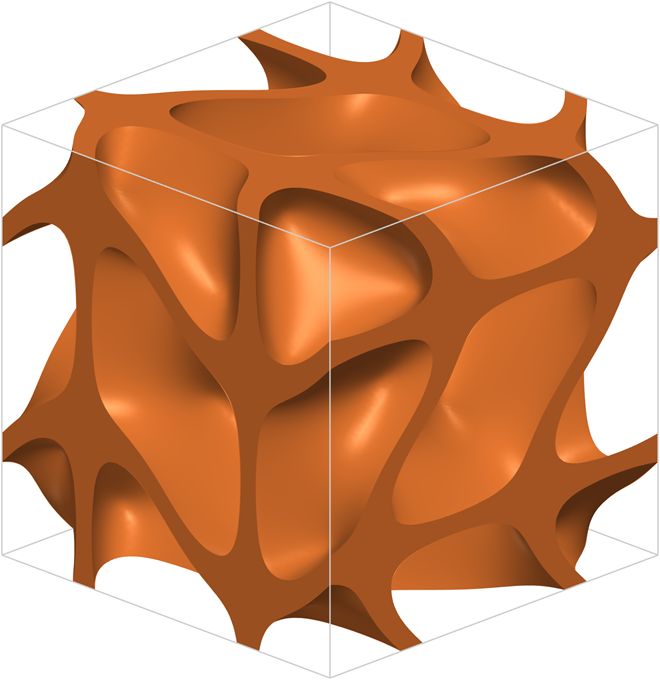} \\ \midrule
16 & \textbf{W* (W)} & $\cos 2X\cos Y + \cos 2Y\cos Z + \cos X\cos 2Z - \cos X\cos 2Y - \cos Y\cos 2Z - \cos 2X\cos Z$ & \includegraphics[width=2.1cm]{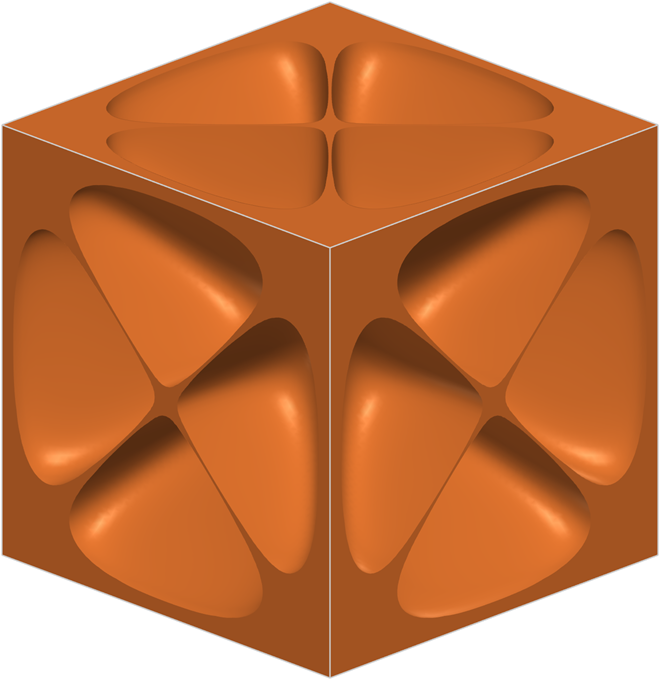} \\ \midrule
17 & \textbf{Tripleplane (F)} & $\cos X\cos Y\cos Z$ & \includegraphics[width=2.1cm]{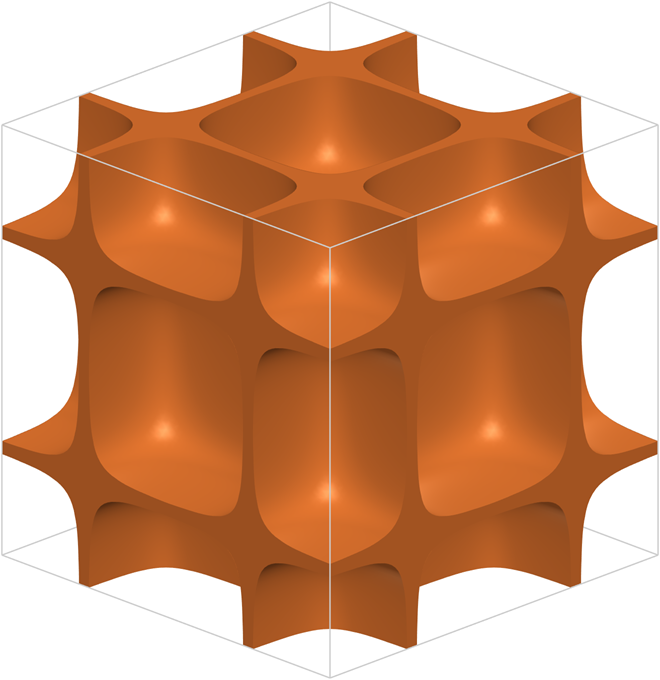} \\ \midrule
18 & \textbf{Complementary Diamond (C(D))} & $\cos(3X+Y)\cos Z - \sin(3X-Y)\sin Z + \cos(X+3Y)\cos Z + \sin(X-3Y)\sin Z + \cos(X-Y)\cos 3Z - \sin(X+Y)\sin 3Z$ & \includegraphics[width=2.1cm]{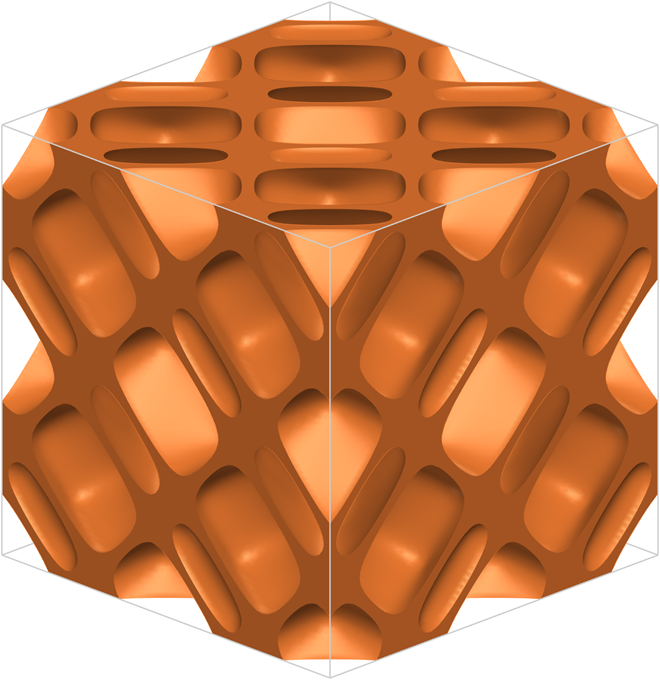} \\ \midrule
19 & \textbf{Complementary G (C(G))} & $3(\sin X\cos Y + \sin Y\cos Z + \cos X\sin Z) + 2(\sin 3X\cos Y + \sin 3Y\cos Z + \cos X\sin 3Z - \sin X\cos 3Y - \sin Y\cos 3Z - \cos 3X\sin Z)$ & \includegraphics[width=2.1cm]{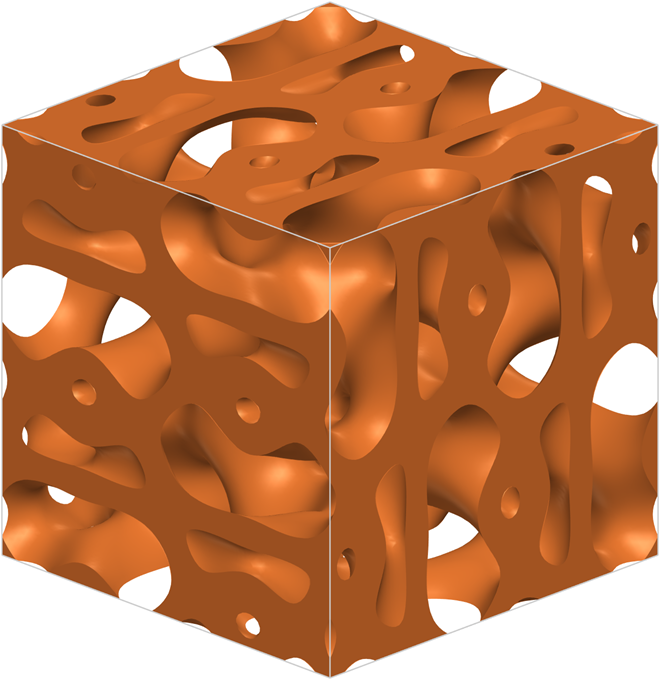} \\ \midrule
20 & \textbf{Complementary $I_2-Y^{**}$ (C(I$_2$-Y**))} & $2(\sin 2X\cos Y\sin Z + \sin 2Y\cos Z\sin X + \sin 2Z\cos X\sin Y) + \cos 2X\cos 2Y + \cos 2Y\cos 2Z + \cos 2Z\cos 2X$ & \includegraphics[width=2.1cm]{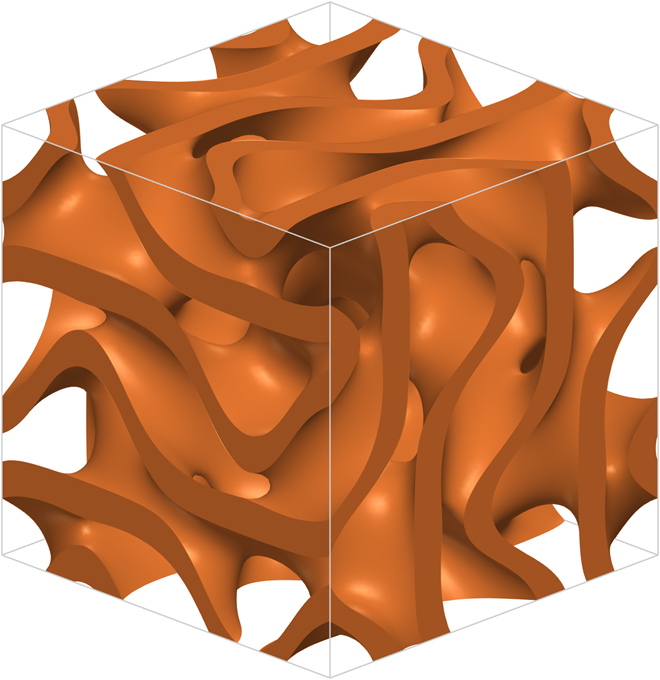} \\ \midrule
21 & \textbf{Complementary PMY (C($\pm$Y))} & $-2\cos X\cos Y\cos Z + \sin 2X\sin Y + \sin 2Y\sin Z + \sin X\sin 2Z$ & \includegraphics[width=2.1cm]{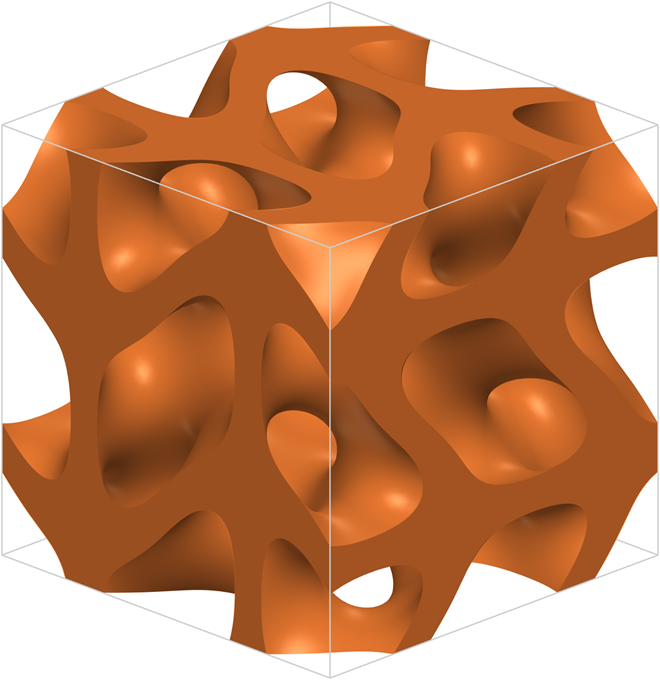} \\ \midrule
22 & \textbf{G' (G')} & $\sin 2X\cos Y\sin Z + \sin X\sin 2Y\cos Z + \cos X\sin Y\sin 2Z + 0.32$ & \includegraphics[width=2.1cm]{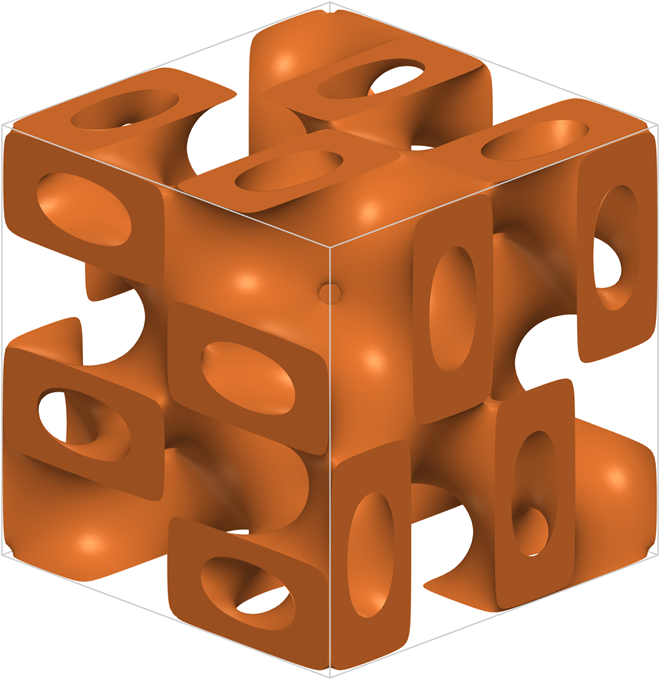} \\ \midrule
23 & \textbf{$G'_2$ ($G'_2$)} & $5(\sin 2X\cos Y\sin Z + \sin X\sin 2Y\cos Z + \cos X\sin Y\sin 2Z) + \cos 2X\cos 2Y + \cos 2Y\cos 2Z + \cos 2Z\cos 2X$ & \includegraphics[width=2.1cm]{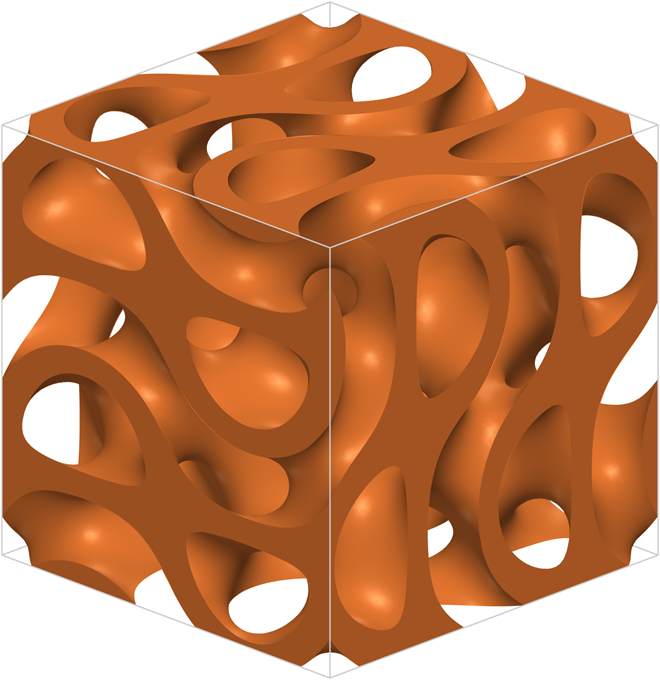} \\ \midrule
24 & \textbf{D' (D')} & $0.5(\cos X\cos Y\cos Z + \cos X\sin Y\sin Z + \sin X\cos Y\sin Z + \sin X\sin Y\cos Z) - 0.5(\sin 2X\sin 2Y + \sin 2Y\sin 2Z + \sin 2Z\sin 2X) - 0.2$ & \includegraphics[width=2.1cm]{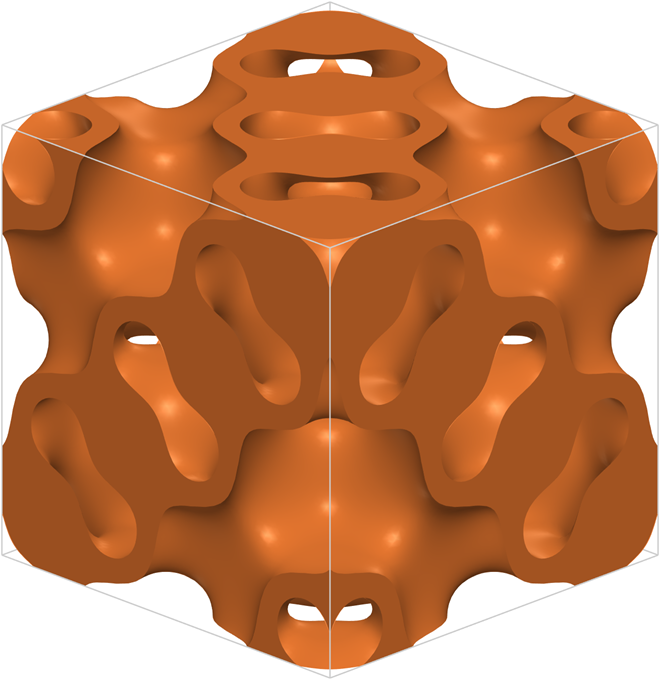} \\ \midrule
25 & \textbf{Split-P (P2-DG)} & $1.1(\sin 2X\cos Y\sin Z + \sin 2Y\cos Z\sin X + \sin 2Z\cos X\sin Y) - 0.2(\cos 2X\cos 2Y + \cos 2Y\cos 2Z + \cos 2Z\cos 2X) - 0.4(\cos 2X + \cos 2Y + \cos 2Z)$ & \includegraphics[width=2.1cm]{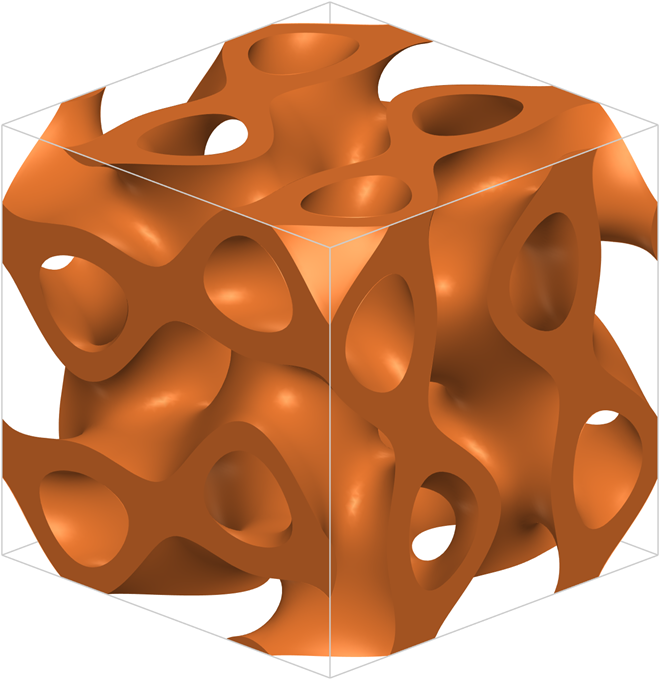} \\ \midrule
26 & \textbf{Slotted-P (W$_z$I--W$_{xx}$)} & $-2(\cos X\cos Y + \cos Y\cos Z + \cos X\cos Z) - 2(\cos 2X + \cos 2Y + \cos 2Z) + \cos 2X\cos Y + \cos 2Y\cos Z + \cos X\cos 2Z - \cos X\cos 2Y - \cos Y\cos 2Z - \cos 2X\cos Z$ & \includegraphics[width=2.1cm]{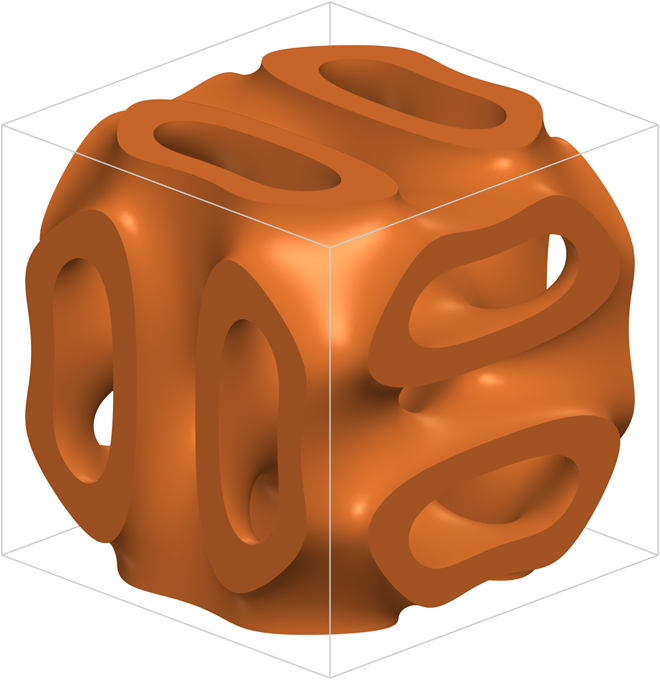} \\ \bottomrule
\end{longtable}

\normalsize
\subsection{Effective conductivity of the 78 TPMS architectures}
\label{appx: homo_figures}
\setcounter{equation}{0}
\setcounter{figure}{0}
\setcounter{table}{0}

\Cref{fig:appx_homo_1,fig:appx_homo_2,fig:appx_homo_3,fig:appx_homo_4} compare the FEA conductivities of Step 1 (markers) with the fitted formulas of Step 2 (dotted lines) for all $26$ TPMS types in Network, Sheet and Reverse-network forms. The corresponding coefficients and error metrics appear in \Cref{tab: Fit Network,tab: Fit sheet,tab: Fit RevNetwork}.

\newcommand{\appxlab}[1]{\raisebox{1.67cm}{\rotatebox[origin=c]{90}{\fontsize{5.6}{6.7}\selectfont #1}}}
\newcommand{\appxhead}{\fontsize{5.6}{6.7}\selectfont}

\begin{landscape}
\begin{figure}[p]
    \centering
    \setlength{\tabcolsep}{0.6pt}
    \begin{tabular}{@{}cccc@{\hspace{2.5mm}}cccc@{}}
     & \appxhead Network & \appxhead Sheet & \appxhead Reverse-network & & \appxhead Network & \appxhead Sheet & \appxhead Reverse-network \\
    \appxlab{(1) P}
      & \includegraphics[trim=0.1cm 0.1cm 1.1cm 0.8cm, clip=true, width=0.155\linewidth]{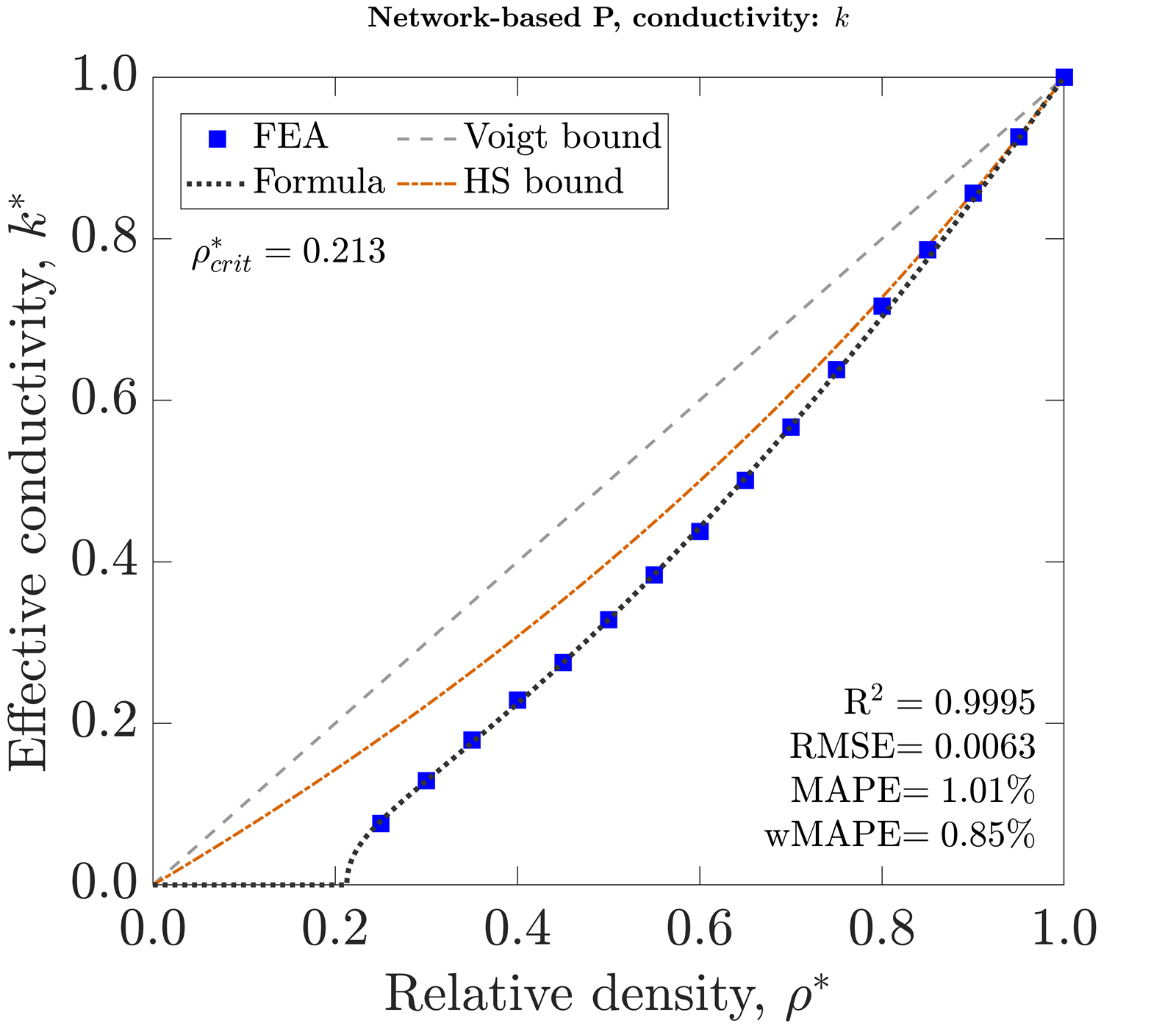}
      & \includegraphics[trim=0.1cm 0.1cm 1.1cm 0.8cm, clip=true, width=0.155\linewidth]{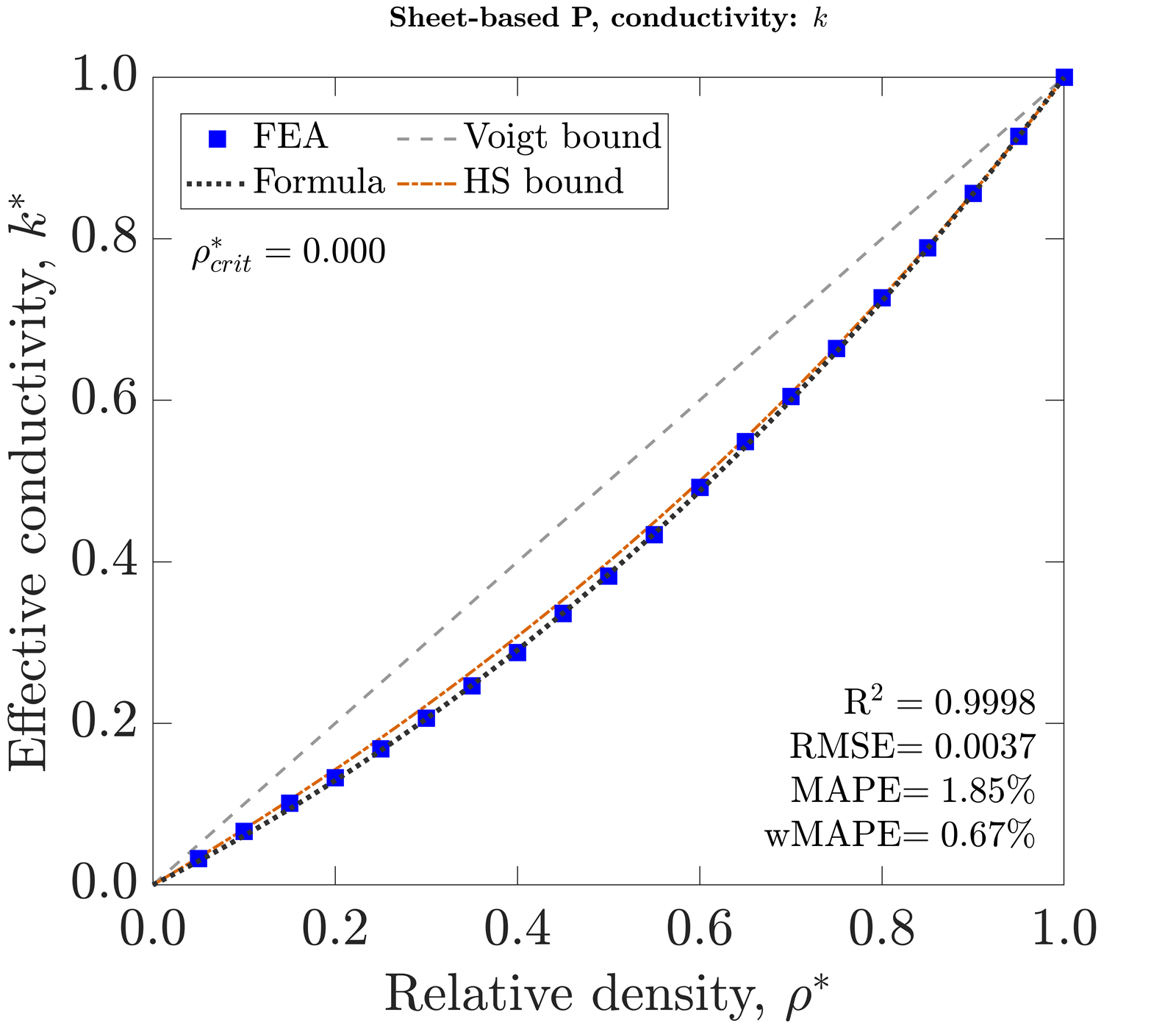}
      & \includegraphics[trim=0.1cm 0.1cm 1.1cm 0.8cm, clip=true, width=0.155\linewidth]{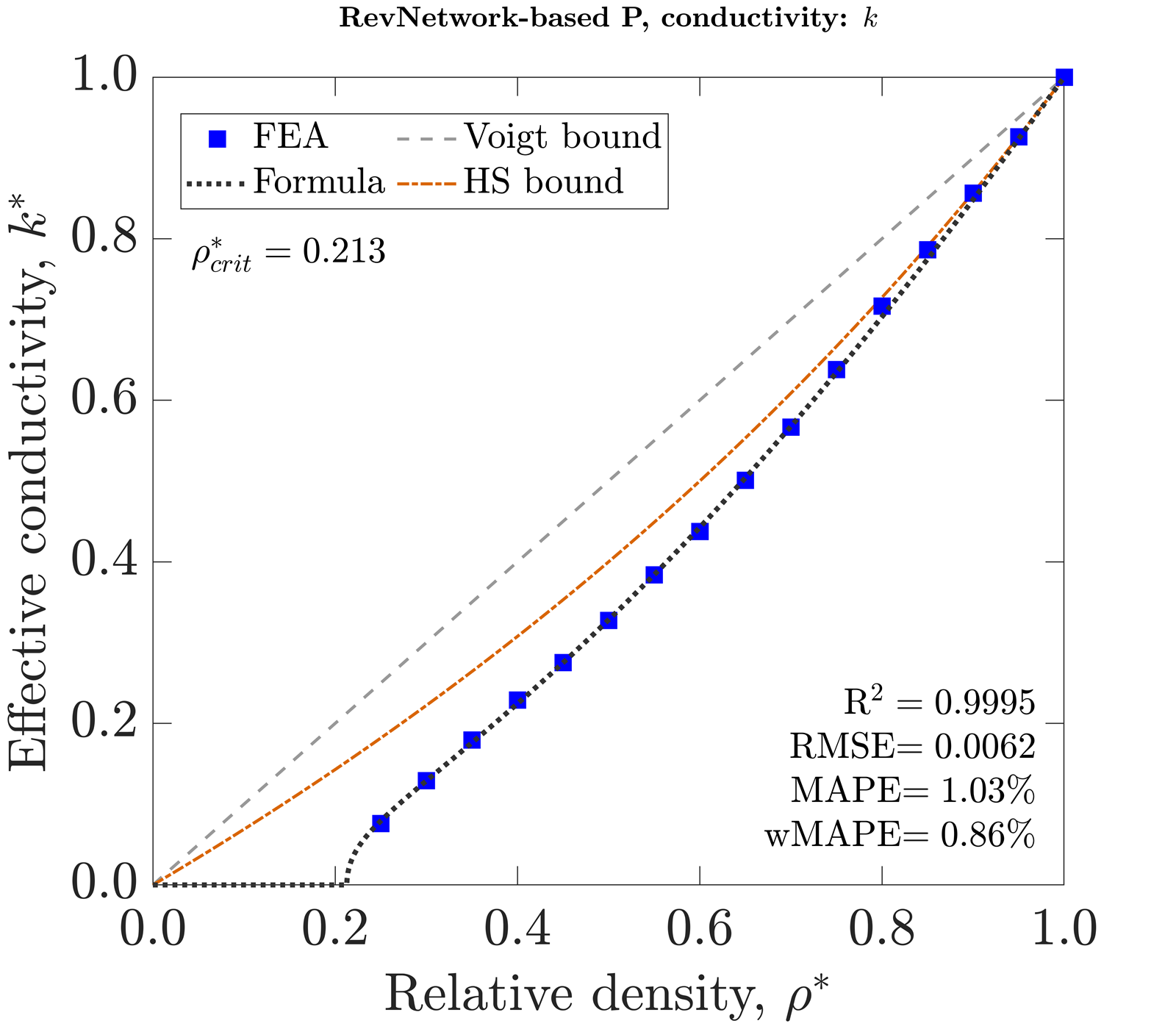} & \appxlab{(2) D}
      & \includegraphics[trim=0.1cm 0.1cm 1.1cm 0.8cm, clip=true, width=0.155\linewidth]{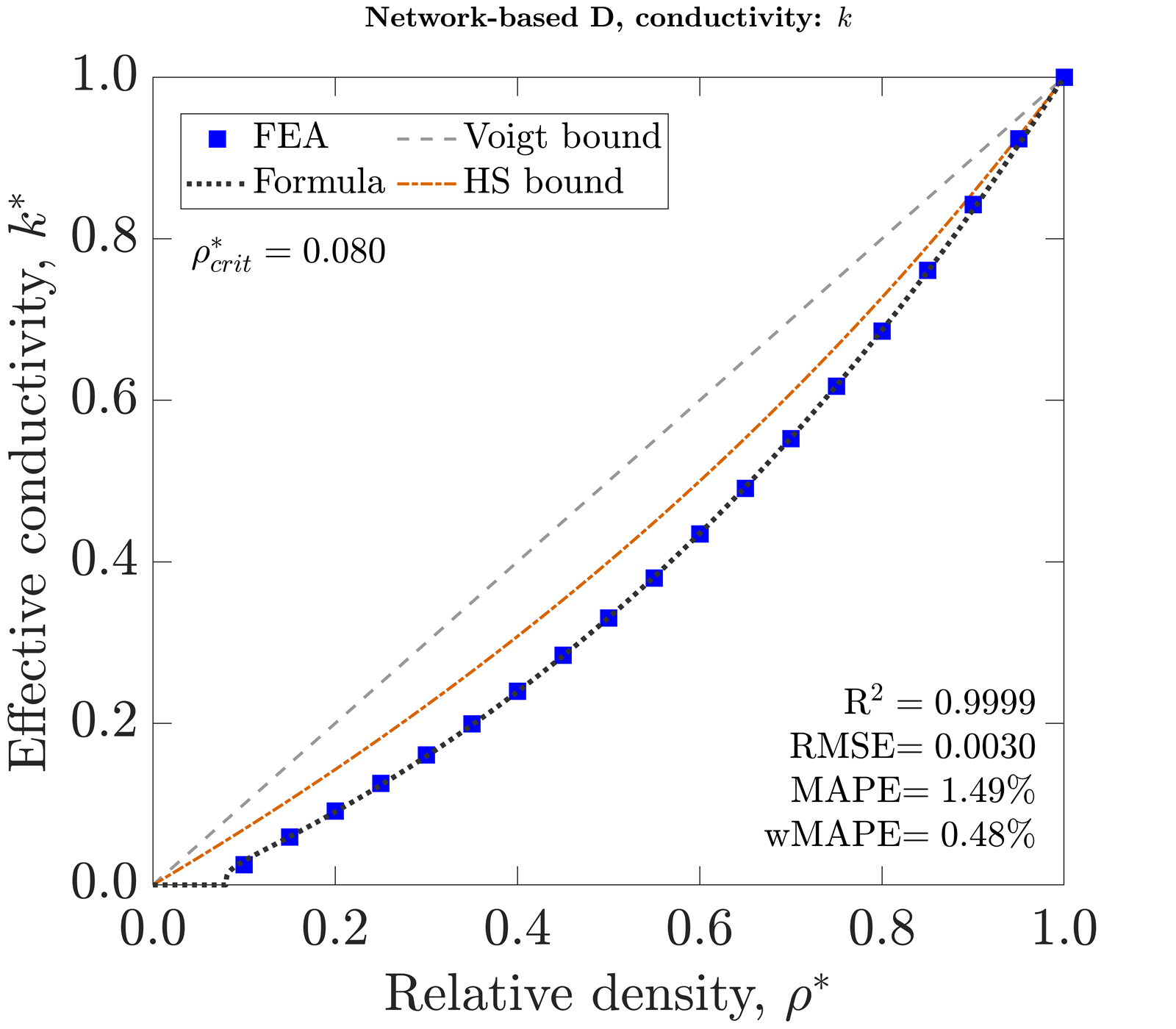}
      & \includegraphics[trim=0.1cm 0.1cm 1.1cm 0.8cm, clip=true, width=0.155\linewidth]{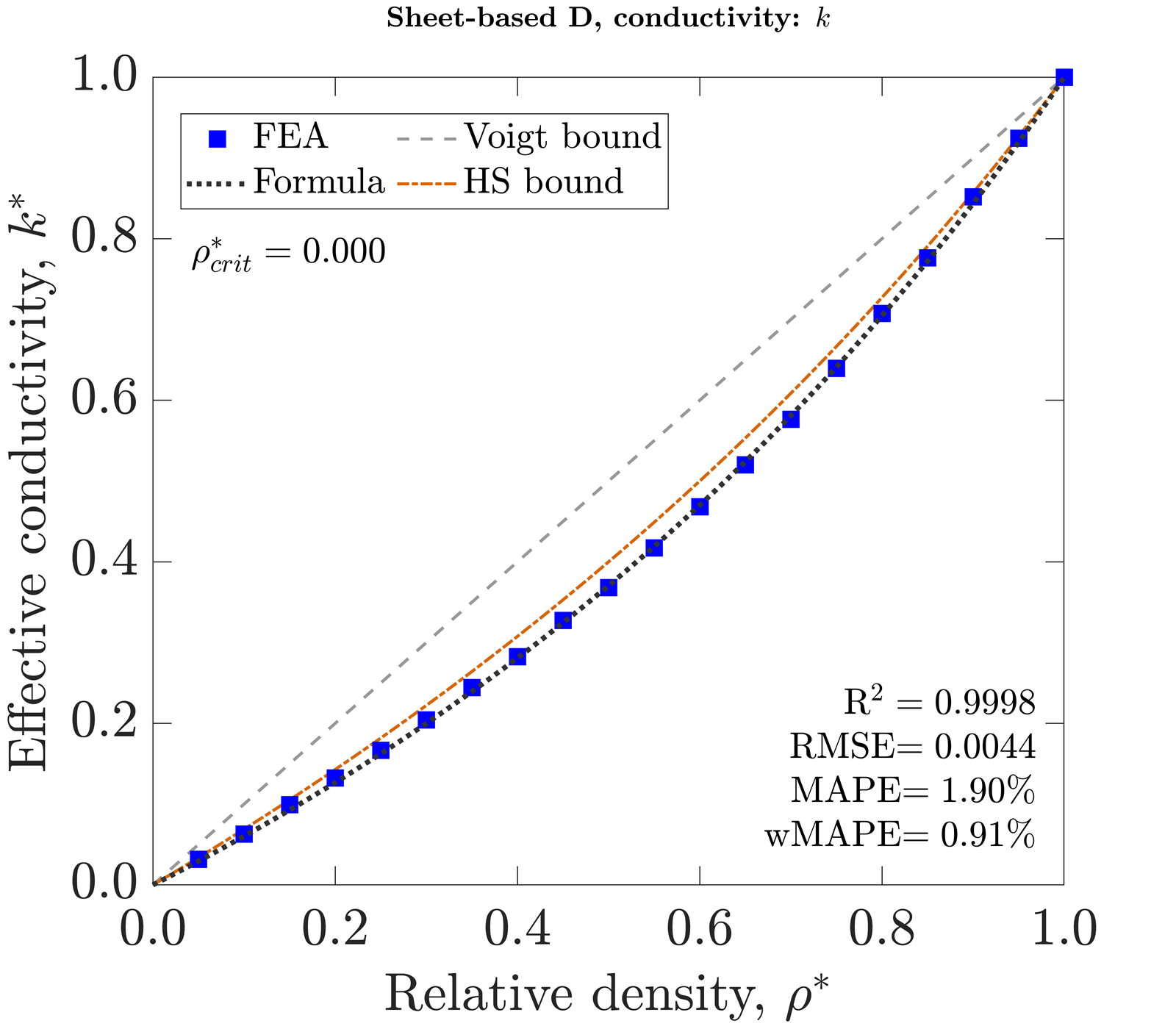}
      & \includegraphics[trim=0.1cm 0.1cm 1.1cm 0.8cm, clip=true, width=0.155\linewidth]{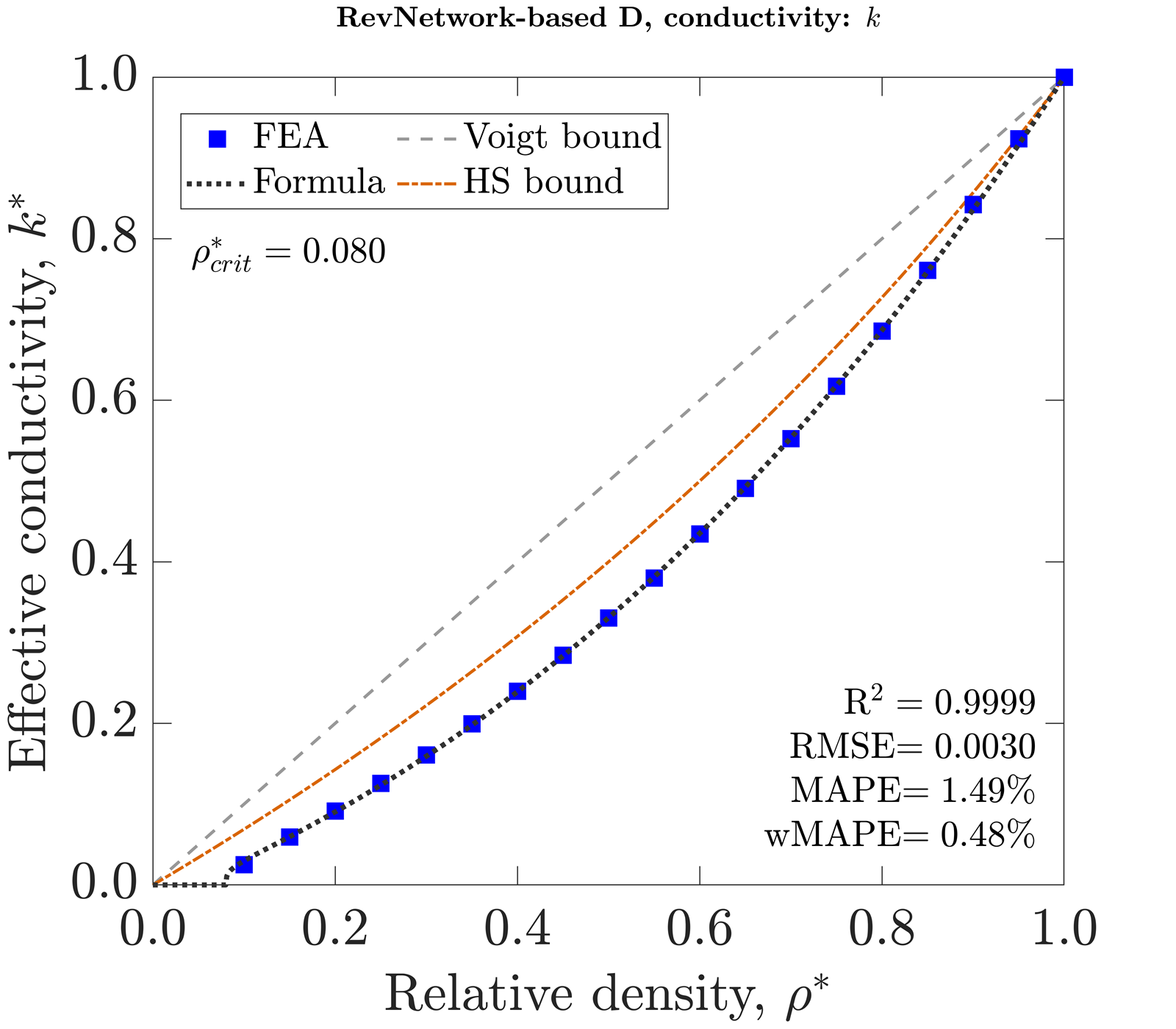} \\
    \appxlab{(3) G}
      & \includegraphics[trim=0.1cm 0.1cm 1.1cm 0.8cm, clip=true, width=0.155\linewidth]{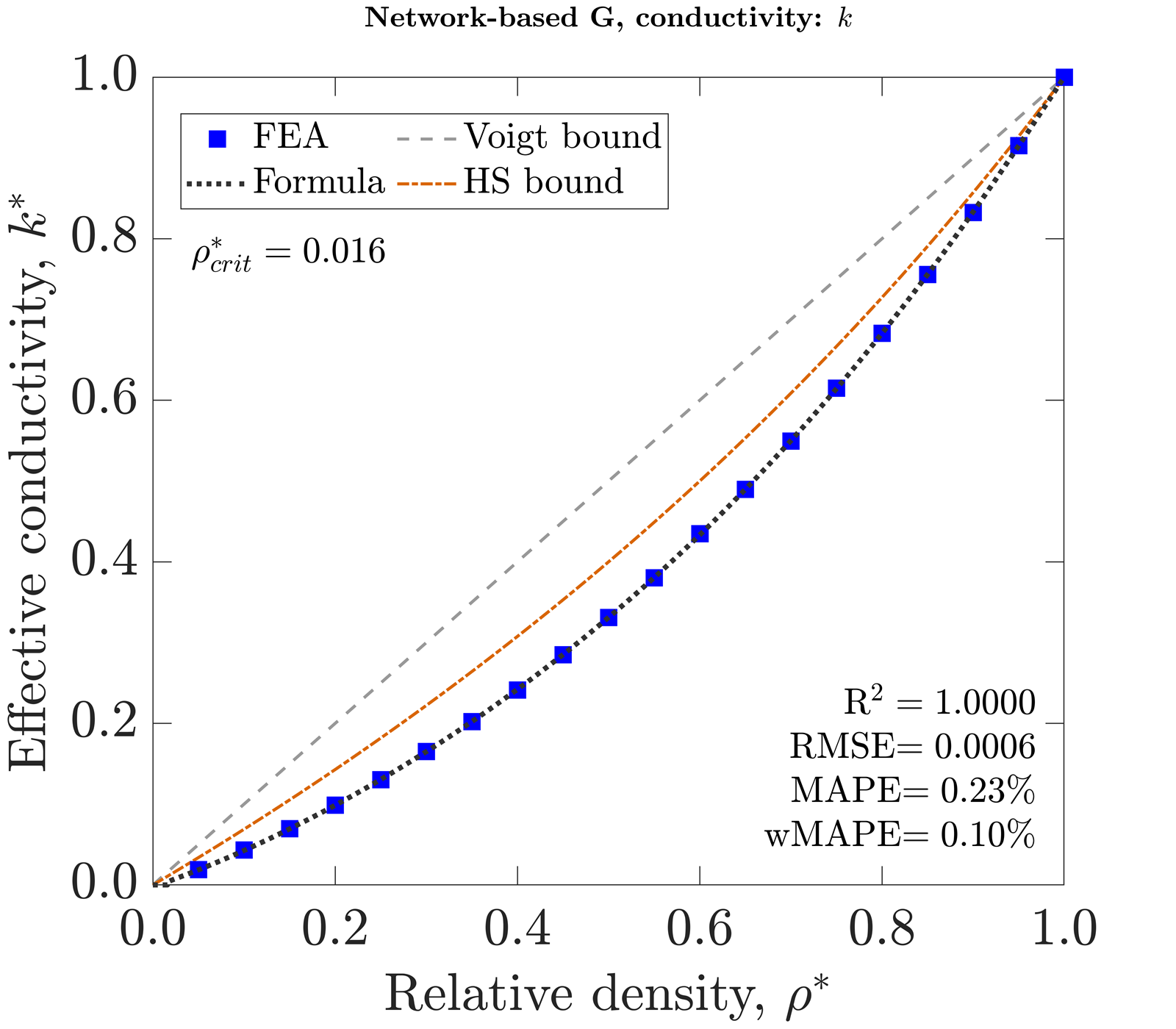}
      & \includegraphics[trim=0.1cm 0.1cm 1.1cm 0.8cm, clip=true, width=0.155\linewidth]{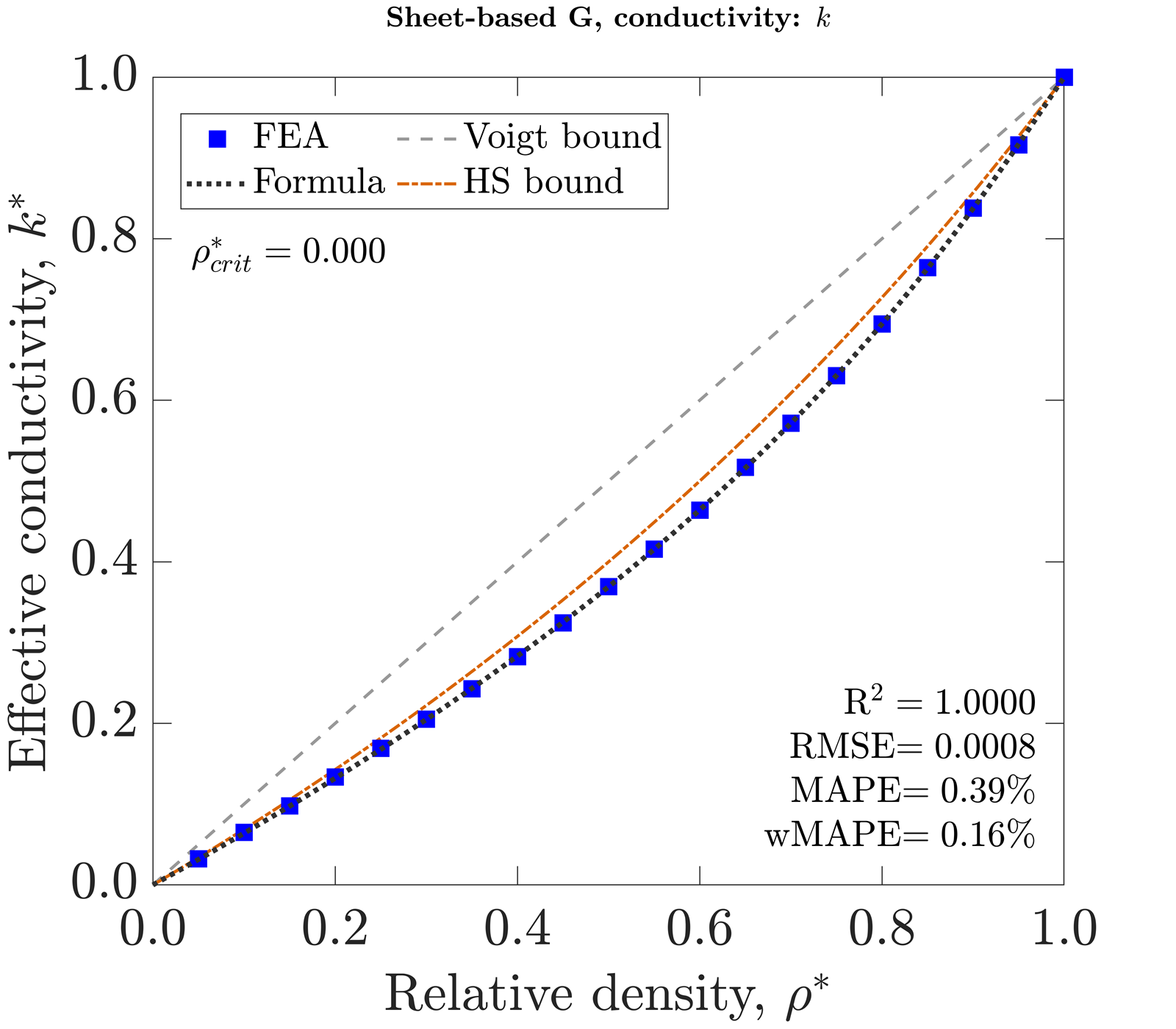}
      & \includegraphics[trim=0.1cm 0.1cm 1.1cm 0.8cm, clip=true, width=0.155\linewidth]{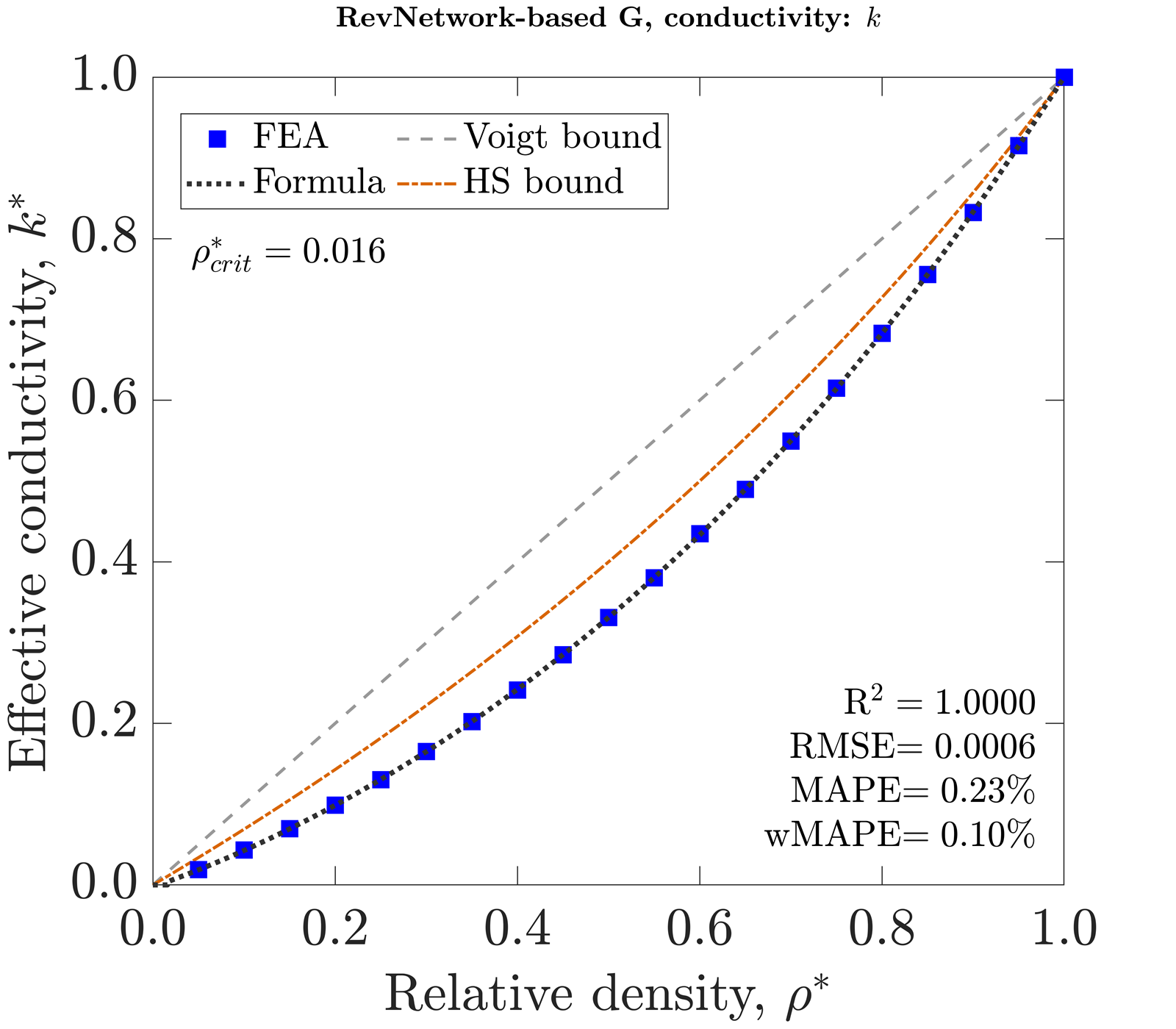} & \appxlab{(4) I-WP}
      & \includegraphics[trim=0.1cm 0.1cm 1.1cm 0.8cm, clip=true, width=0.155\linewidth]{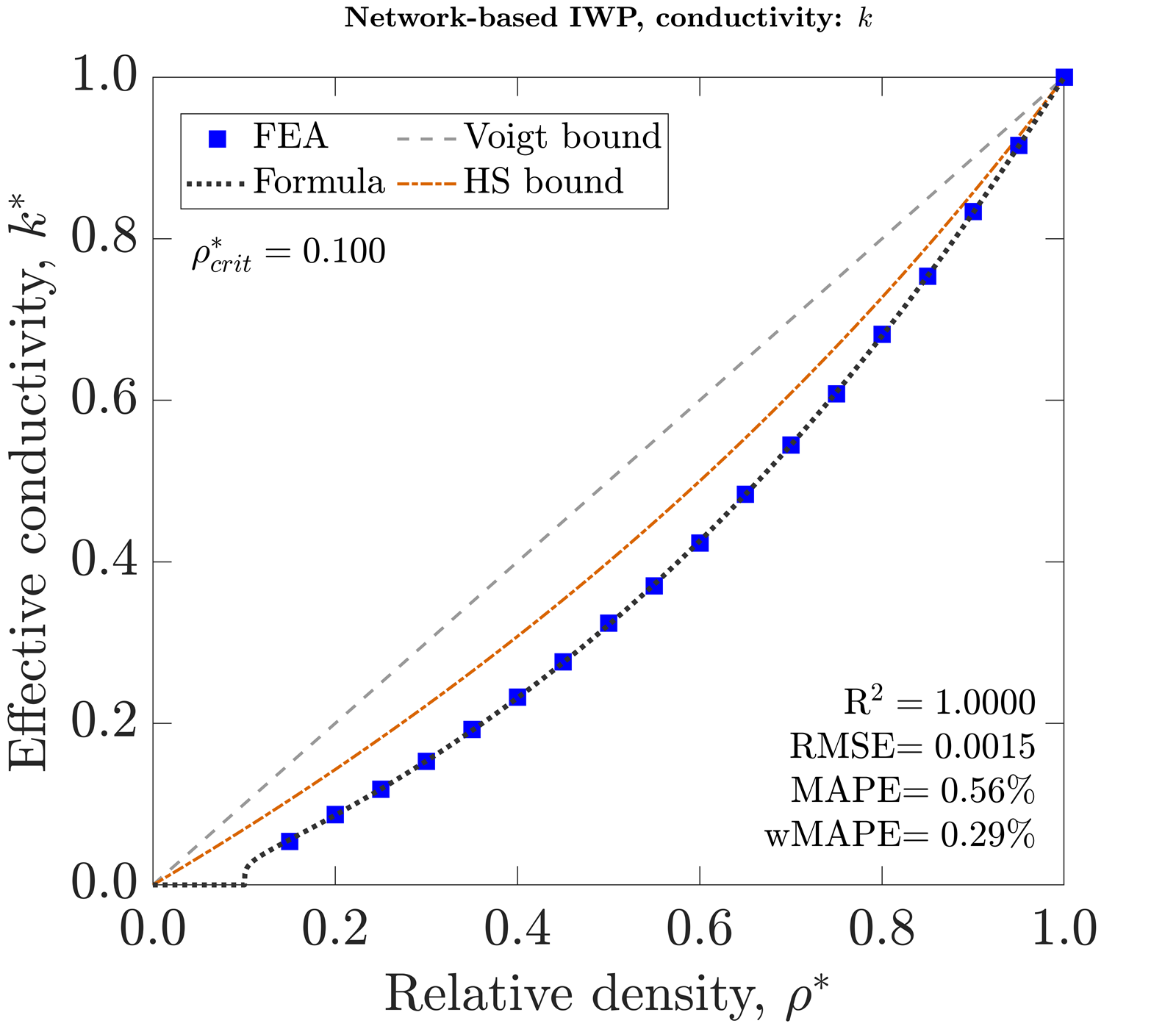}
      & \includegraphics[trim=0.1cm 0.1cm 1.1cm 0.8cm, clip=true, width=0.155\linewidth]{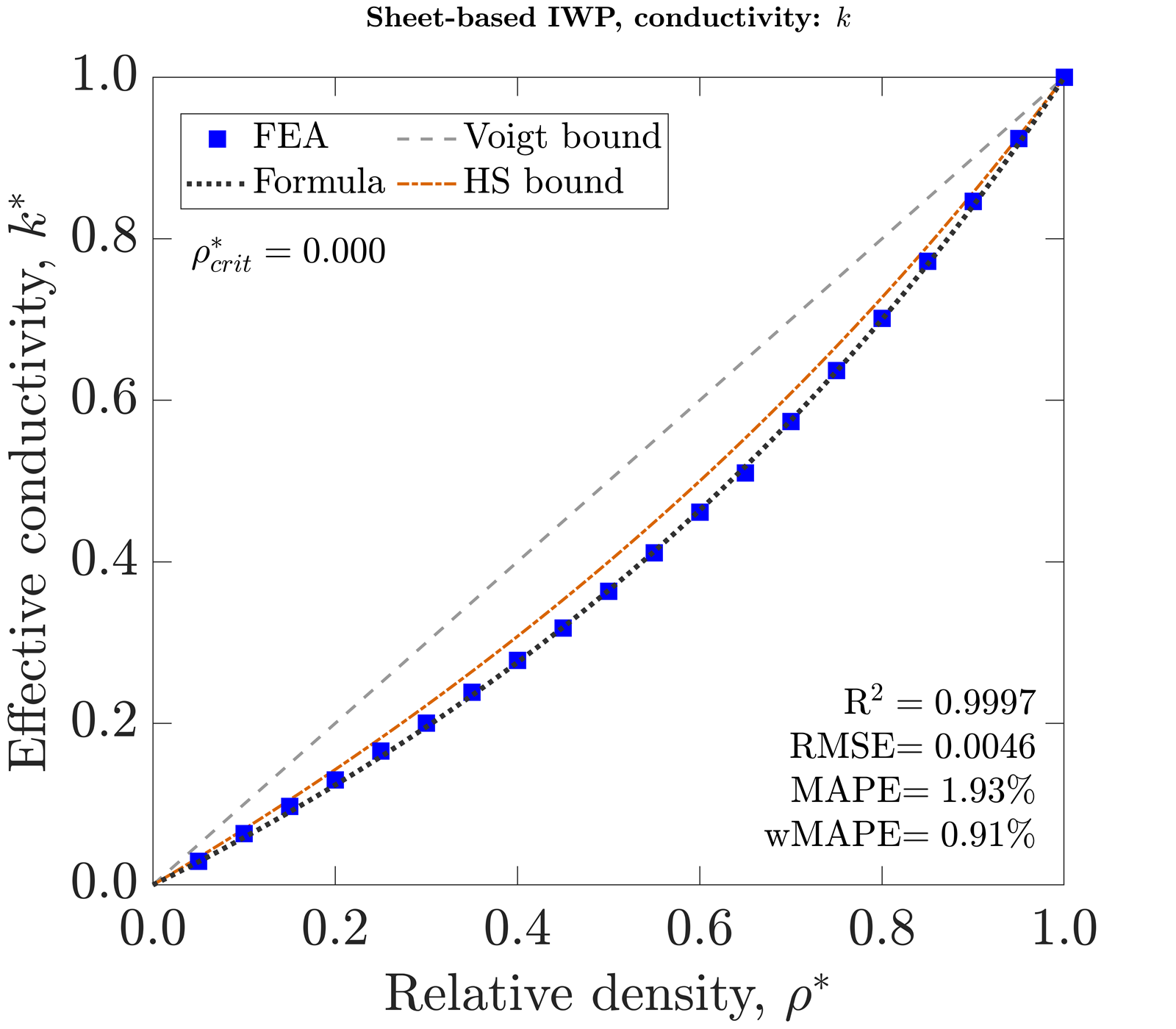}
      & \includegraphics[trim=0.1cm 0.1cm 1.1cm 0.8cm, clip=true, width=0.155\linewidth]{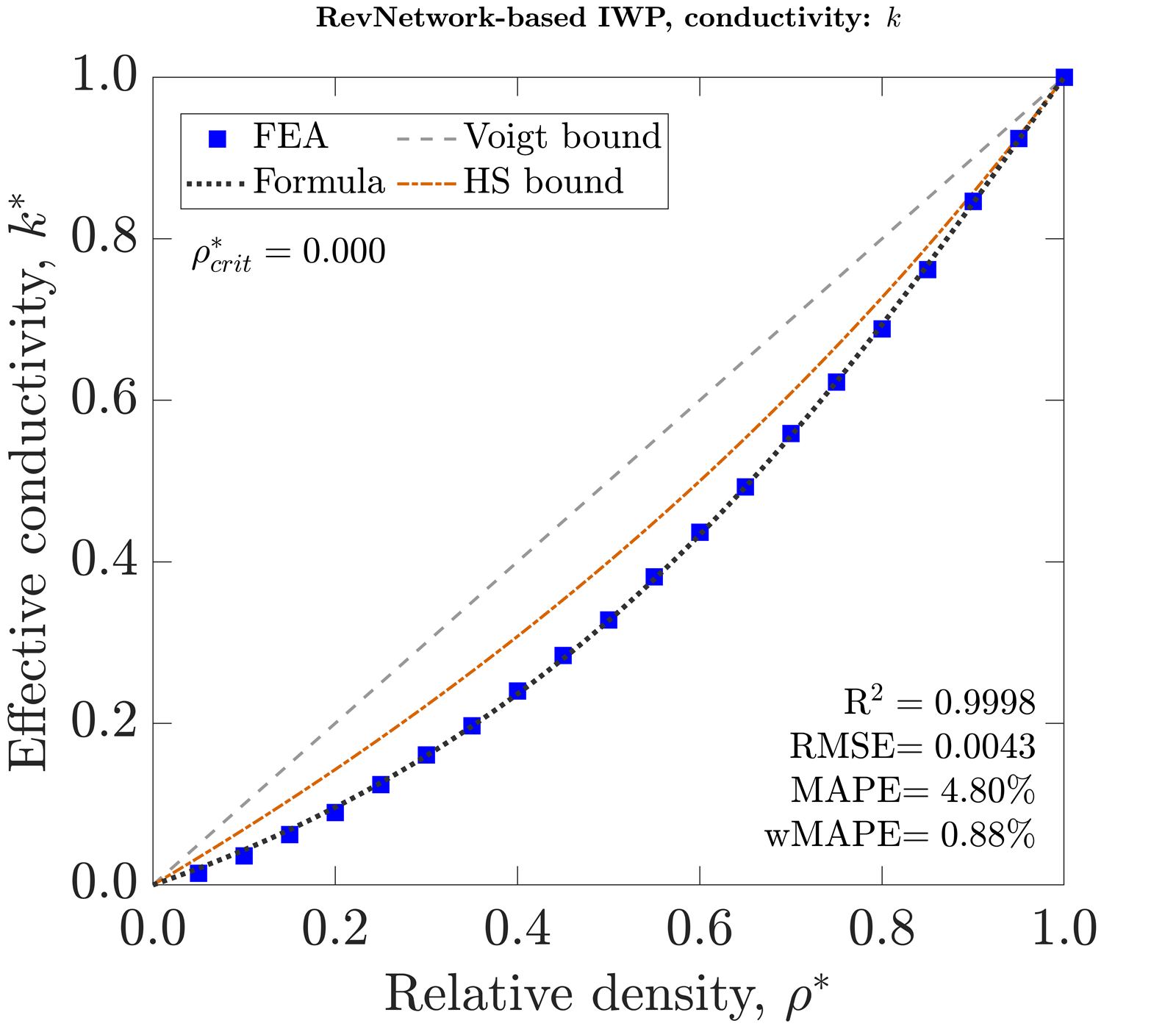} \\
    \appxlab{(5) N}
      & \includegraphics[trim=0.1cm 0.1cm 1.1cm 0.8cm, clip=true, width=0.155\linewidth]{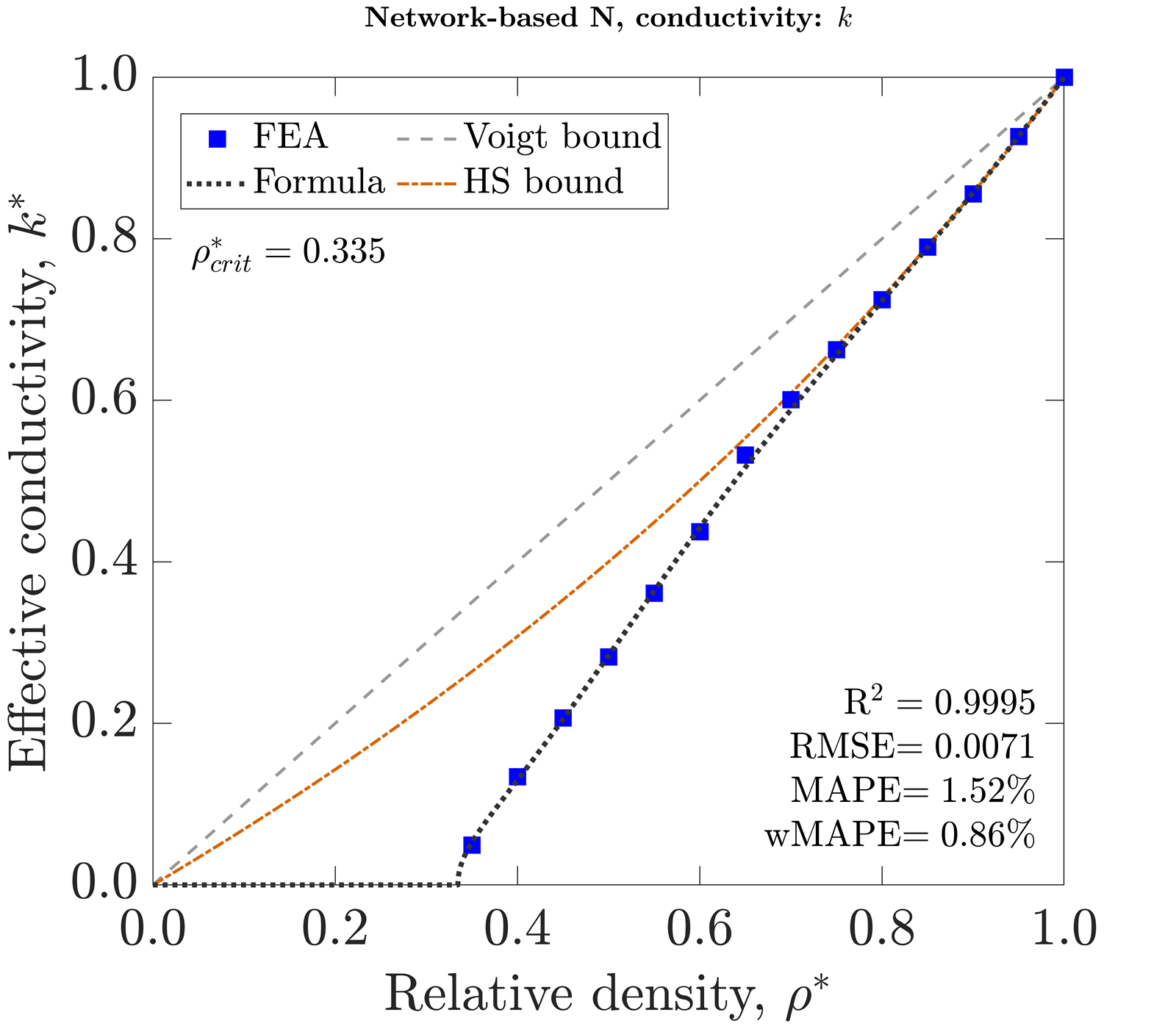}
      & \includegraphics[trim=0.1cm 0.1cm 1.1cm 0.8cm, clip=true, width=0.155\linewidth]{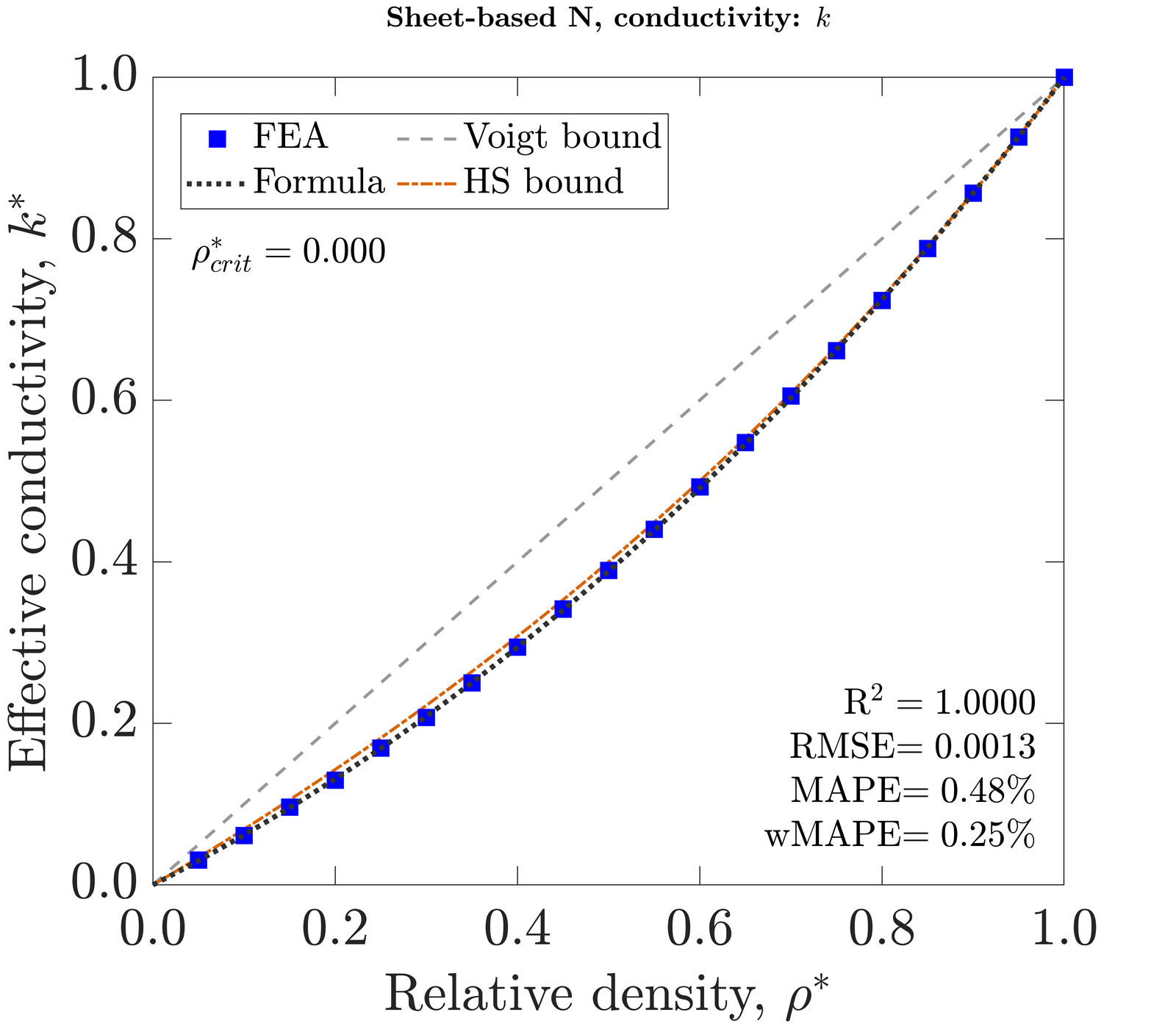}
      & \includegraphics[trim=0.1cm 0.1cm 1.1cm 0.8cm, clip=true, width=0.155\linewidth]{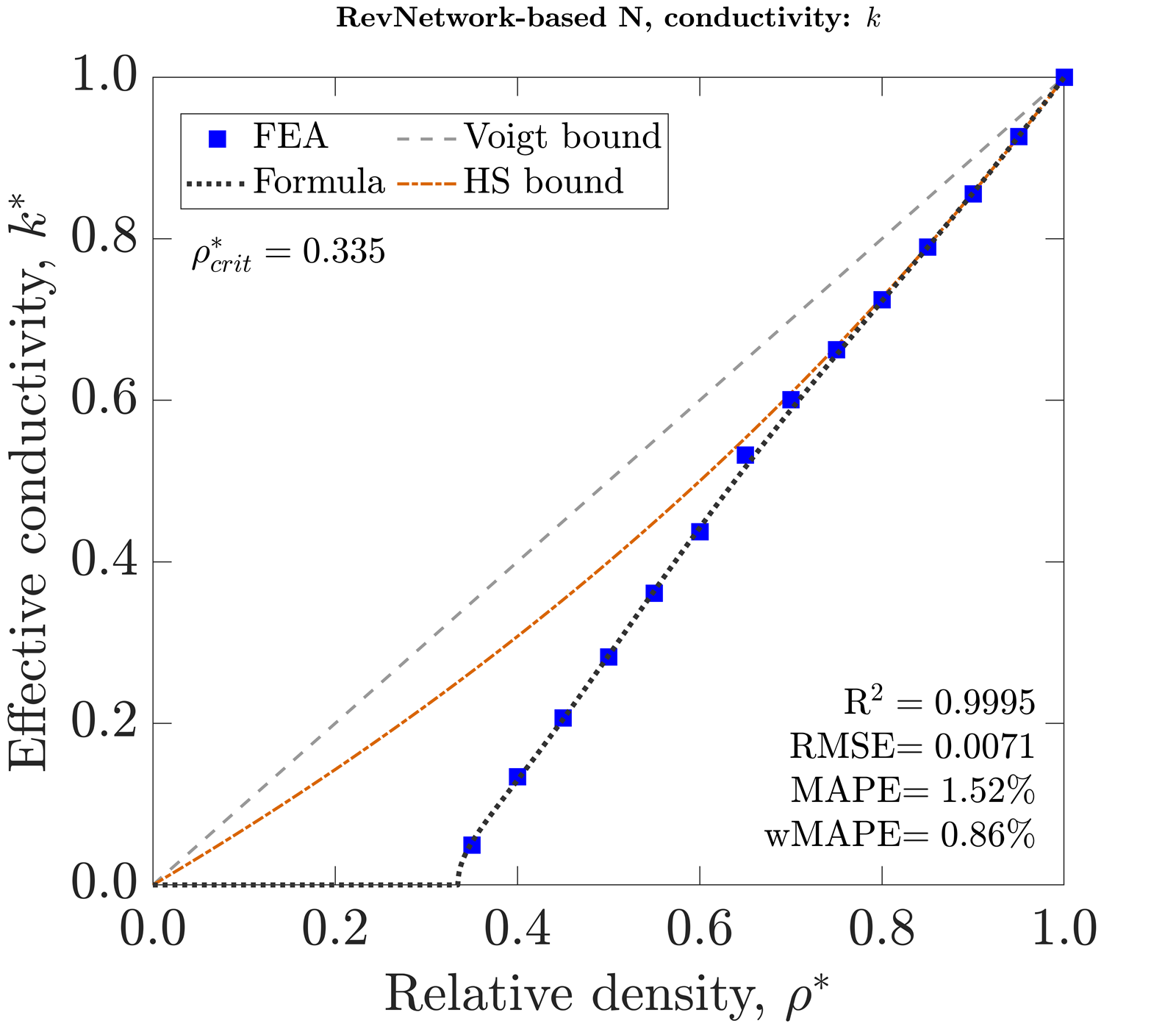} & \appxlab{(6) O}
      & \includegraphics[trim=0.1cm 0.1cm 1.1cm 0.8cm, clip=true, width=0.155\linewidth]{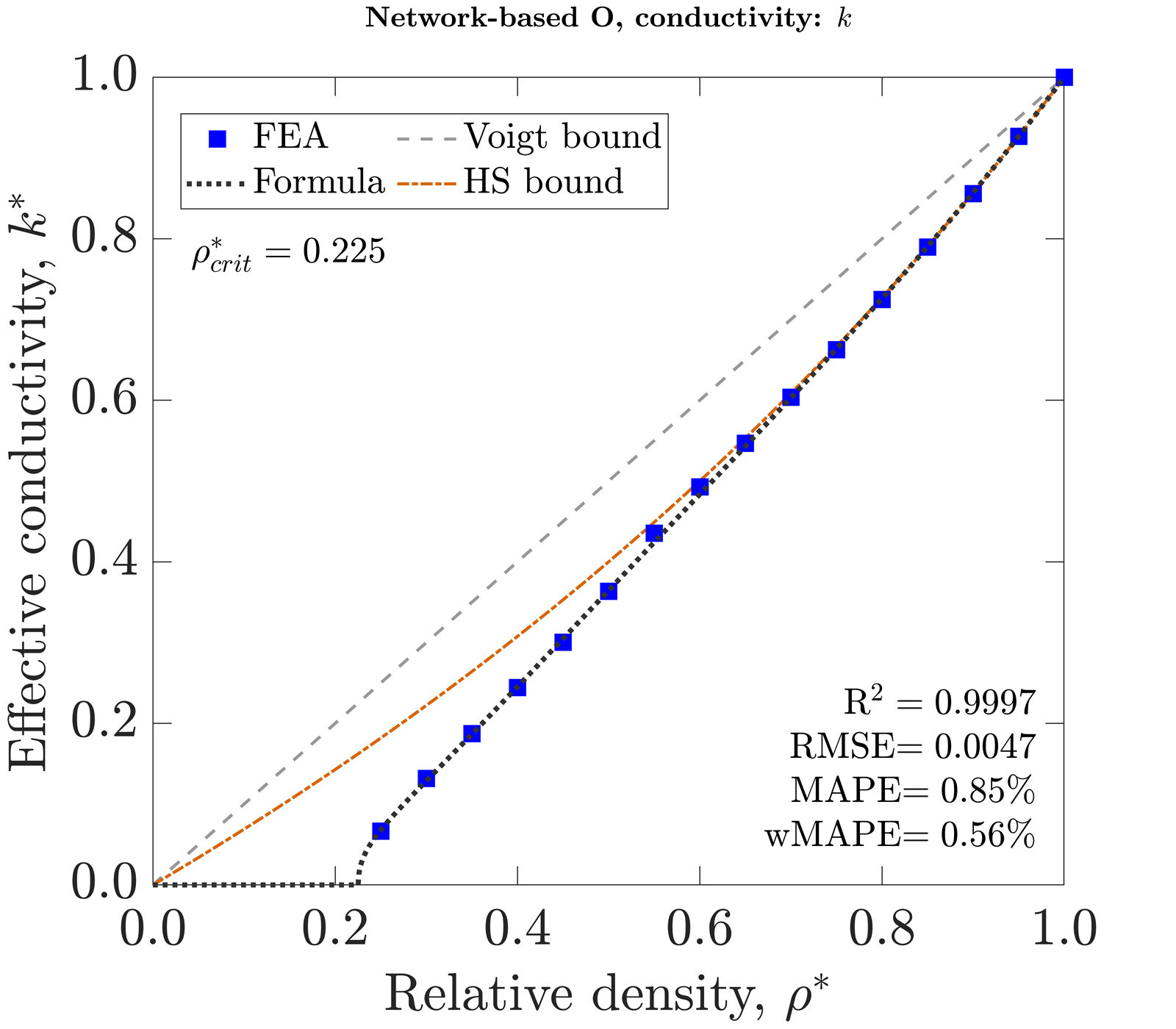}
      & \includegraphics[trim=0.1cm 0.1cm 1.1cm 0.8cm, clip=true, width=0.155\linewidth]{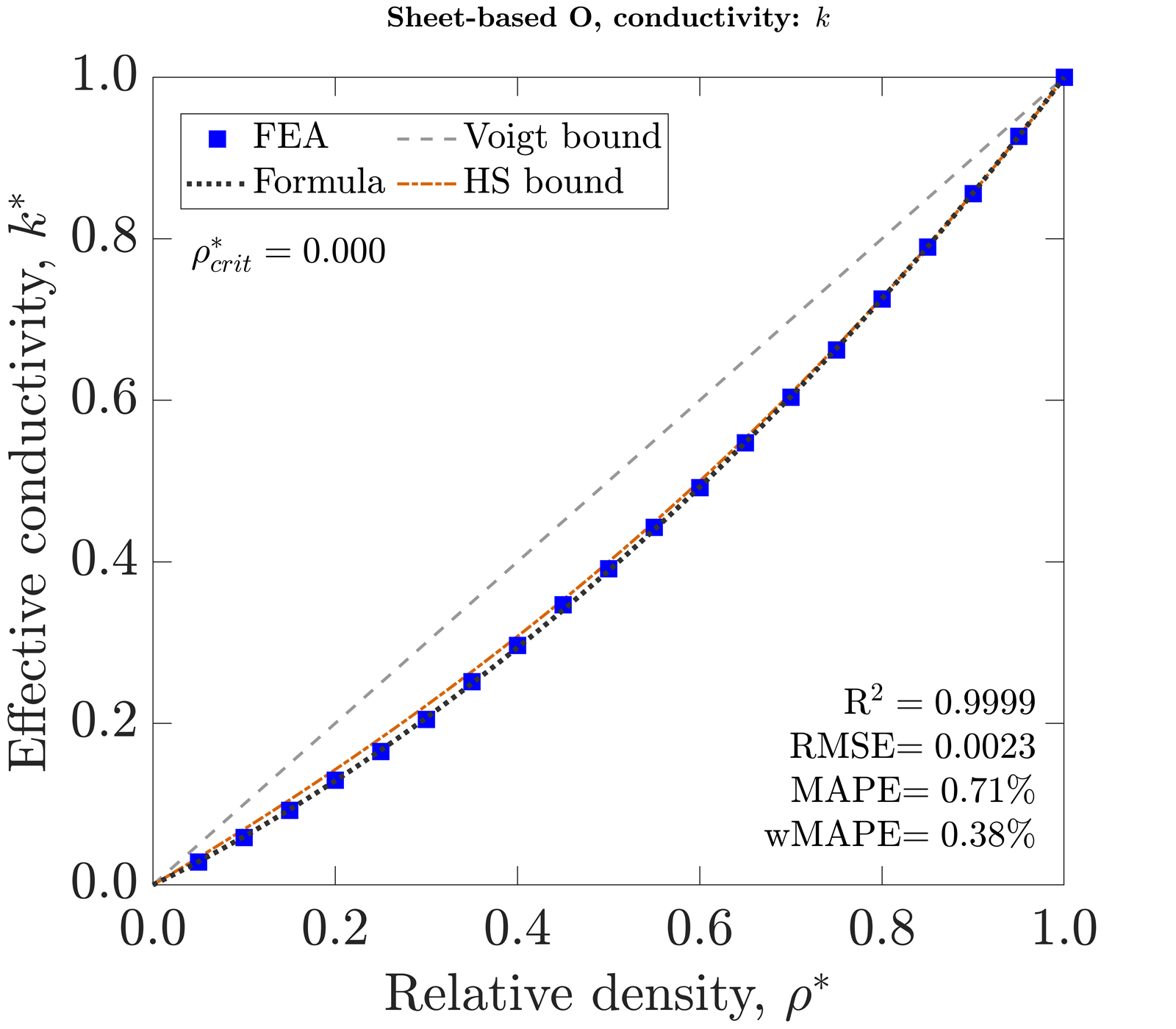}
      & \includegraphics[trim=0.1cm 0.1cm 1.1cm 0.8cm, clip=true, width=0.155\linewidth]{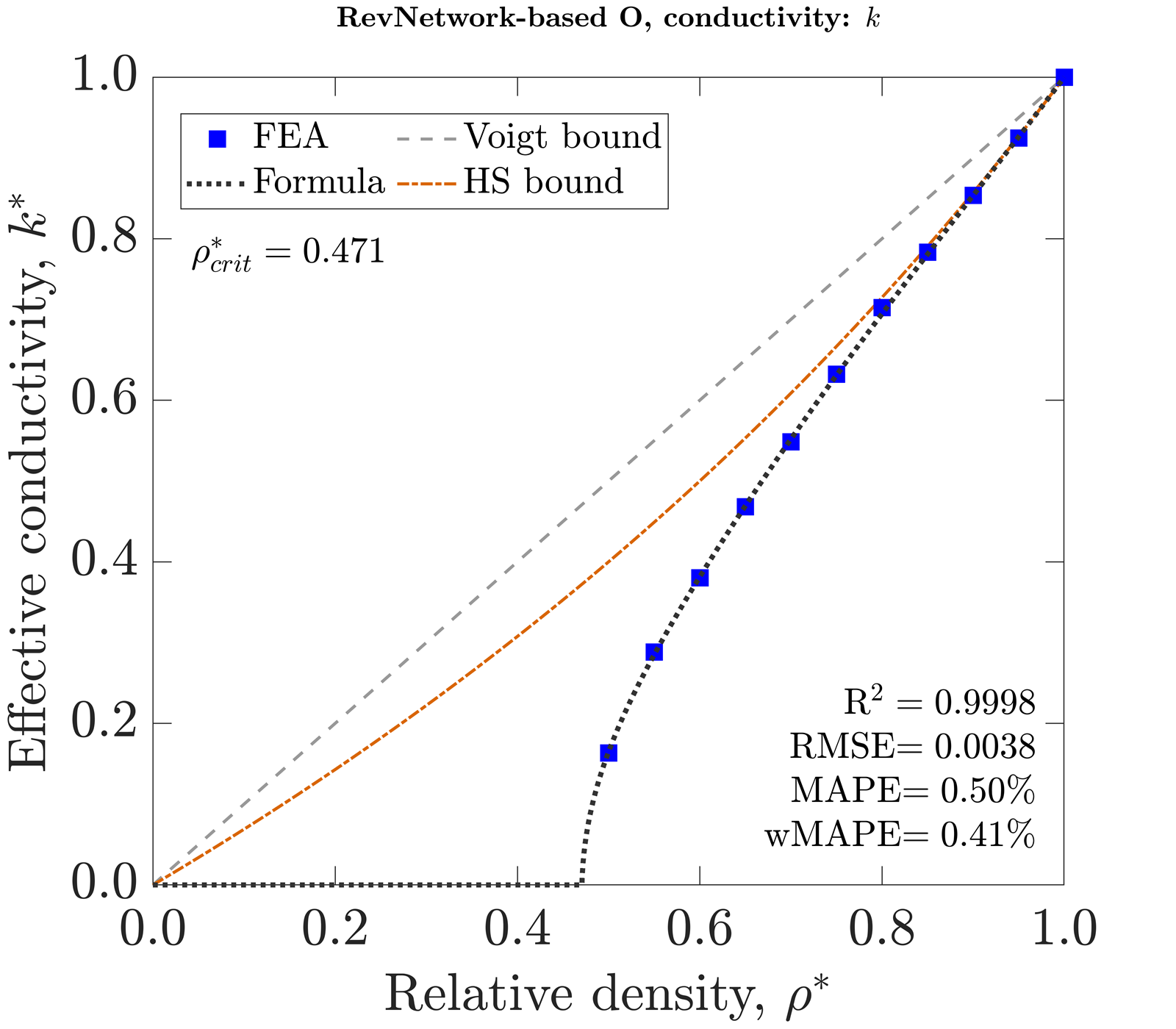} \\
    \appxlab{(7) FRD}
      & \includegraphics[trim=0.1cm 0.1cm 1.1cm 0.8cm, clip=true, width=0.155\linewidth]{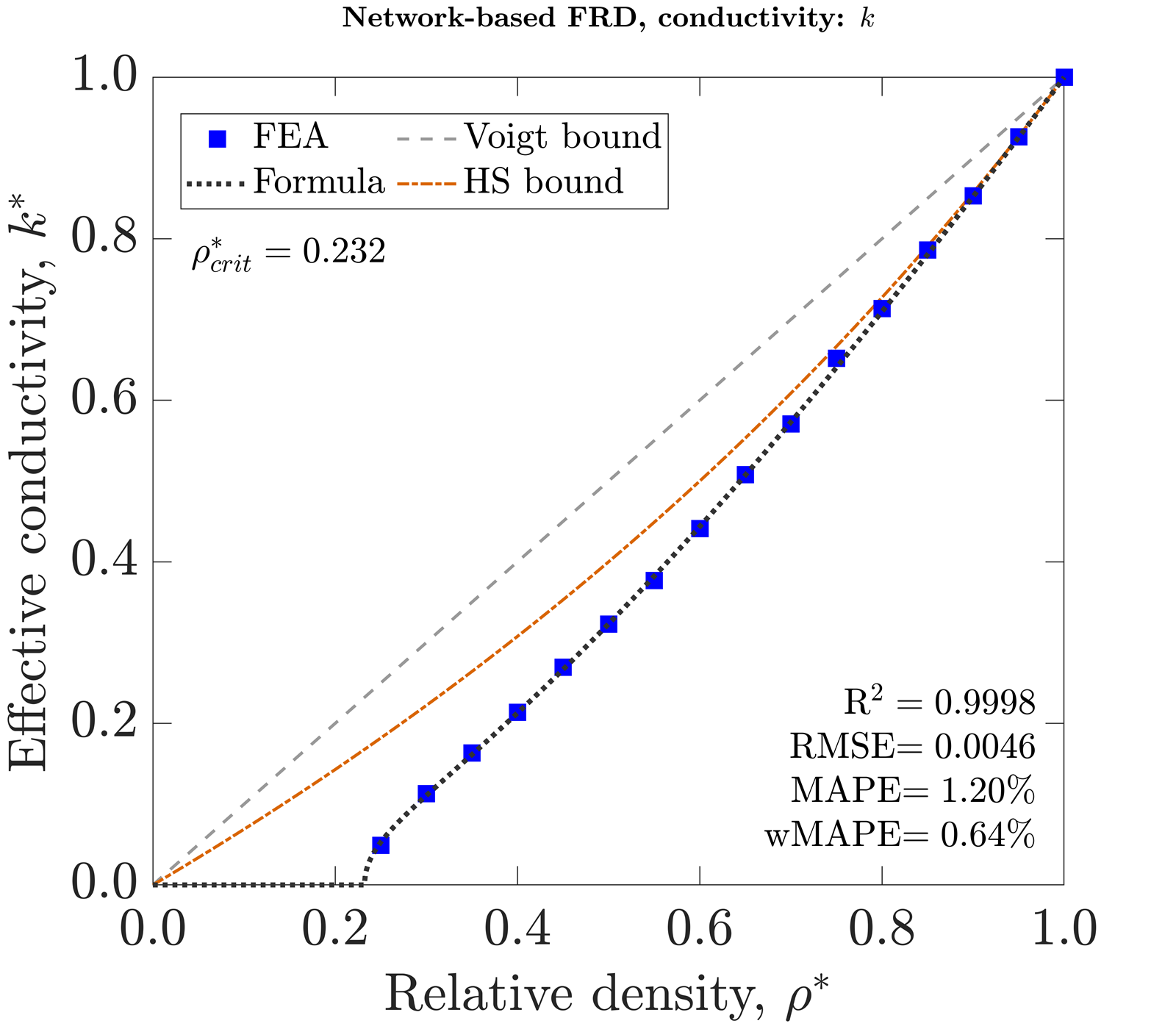}
      & \includegraphics[trim=0.1cm 0.1cm 1.1cm 0.8cm, clip=true, width=0.155\linewidth]{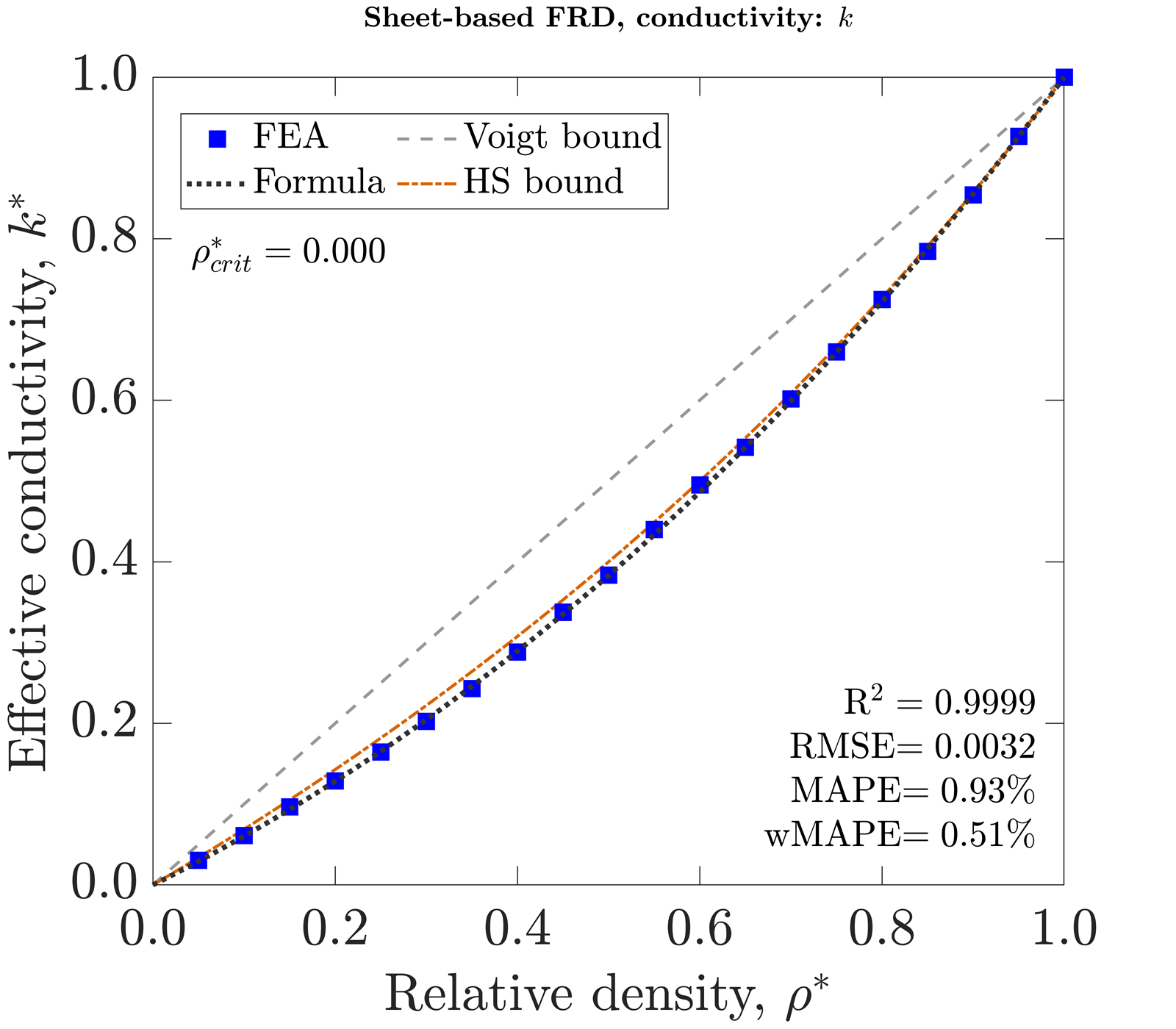}
      & \includegraphics[trim=0.1cm 0.1cm 1.1cm 0.8cm, clip=true, width=0.155\linewidth]{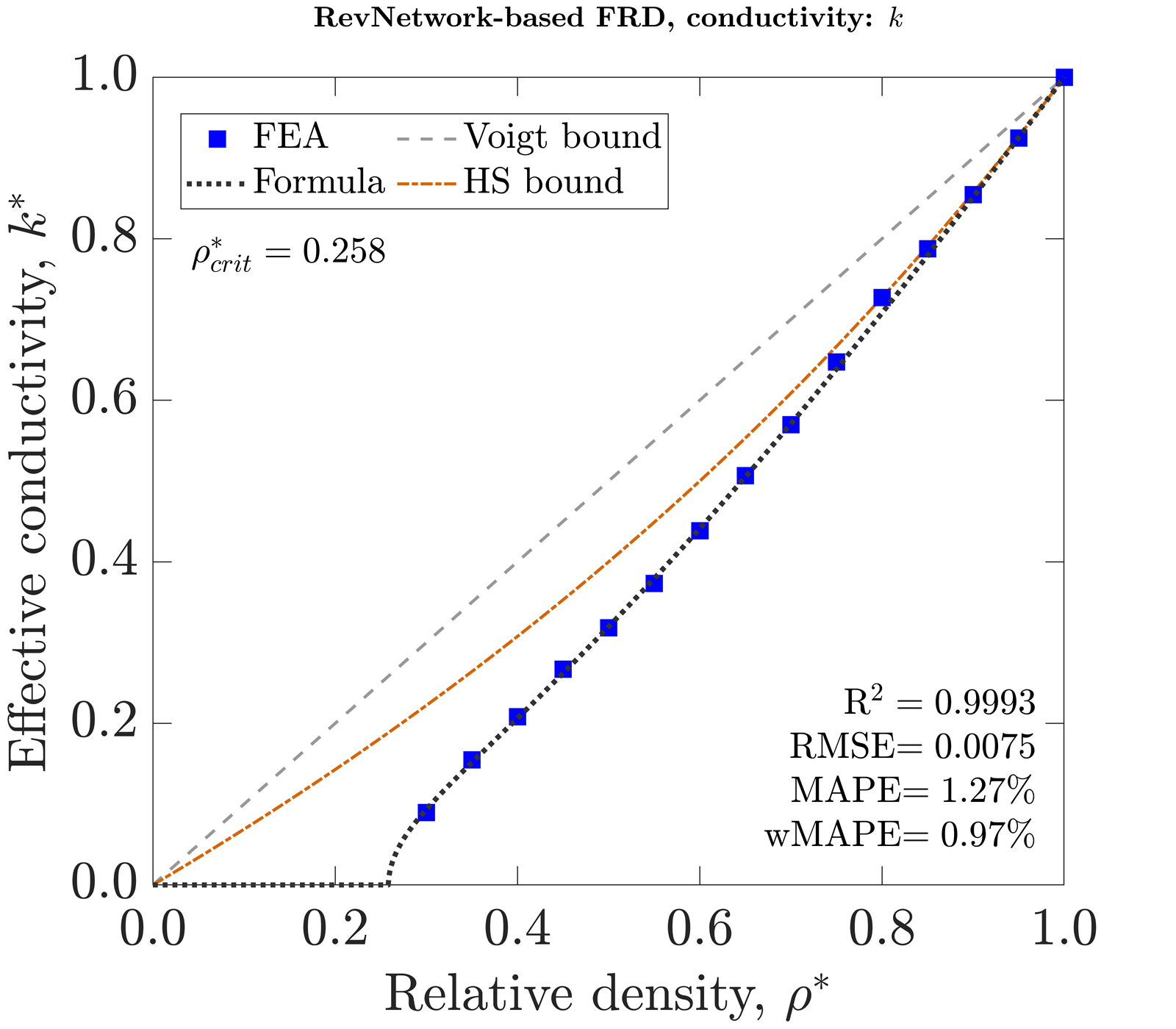} & \appxlab{(8) S}
      & \includegraphics[trim=0.1cm 0.1cm 1.1cm 0.8cm, clip=true, width=0.155\linewidth]{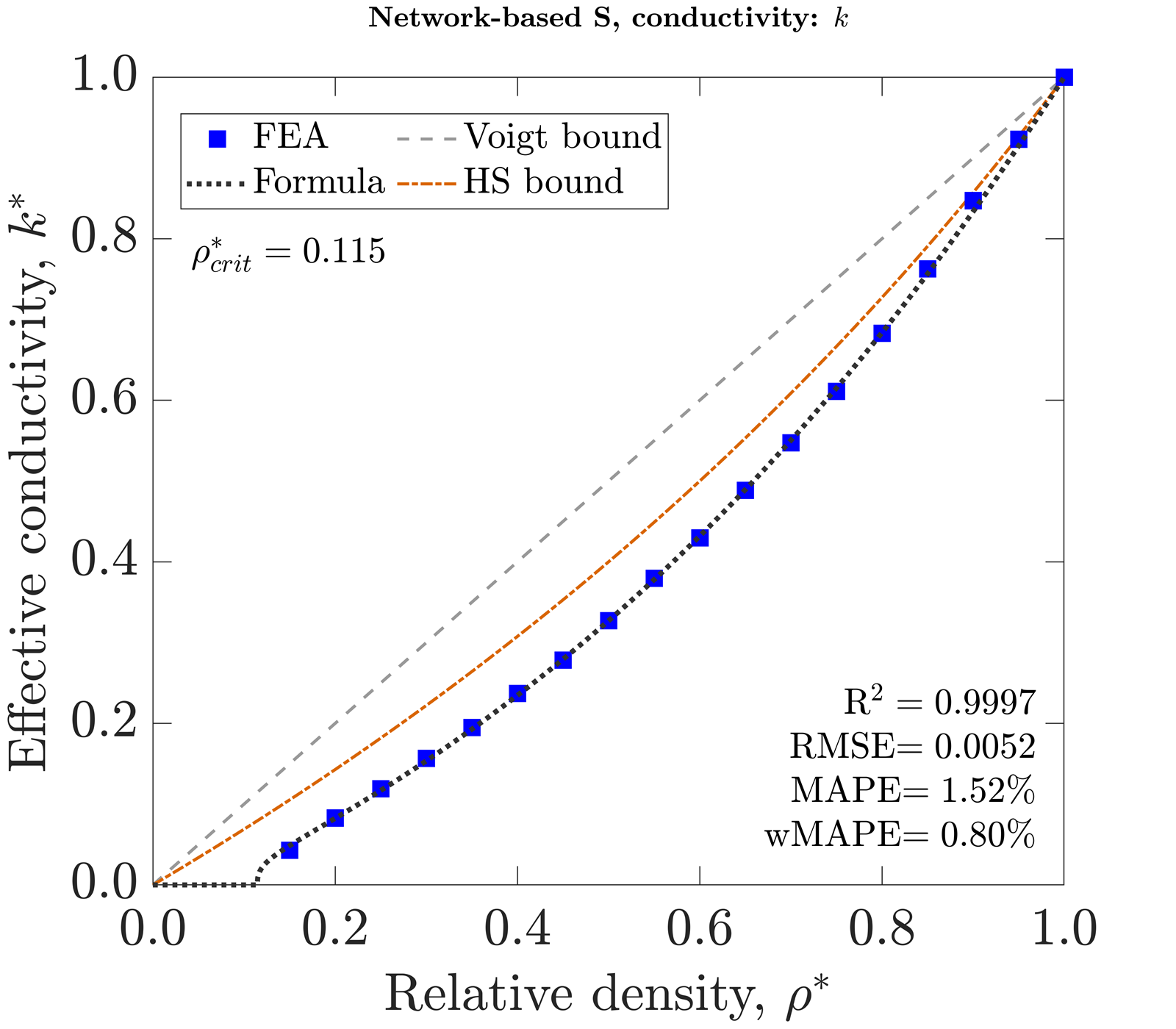}
      & \includegraphics[trim=0.1cm 0.1cm 1.1cm 0.8cm, clip=true, width=0.155\linewidth]{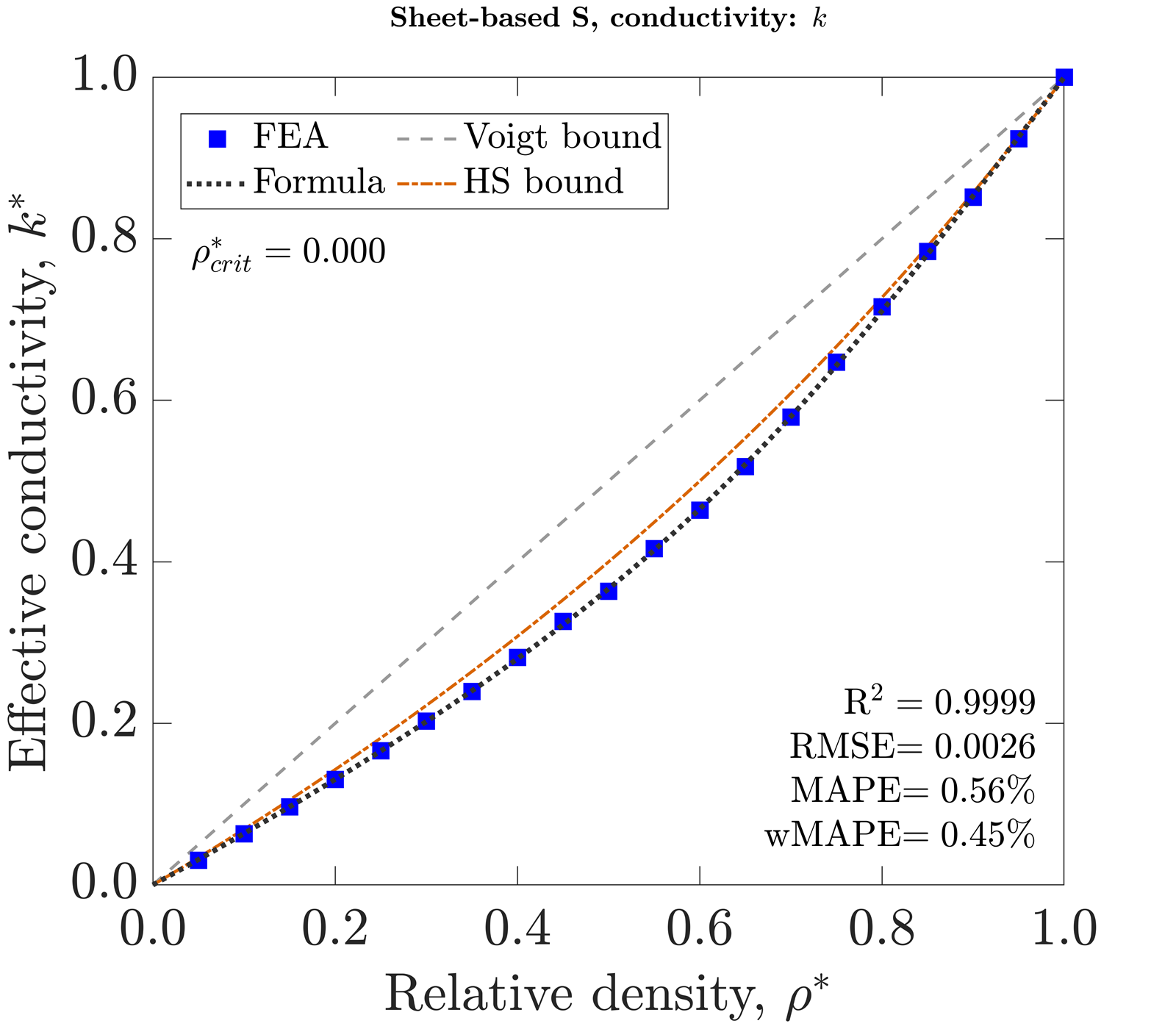}
      & \includegraphics[trim=0.1cm 0.1cm 1.1cm 0.8cm, clip=true, width=0.155\linewidth]{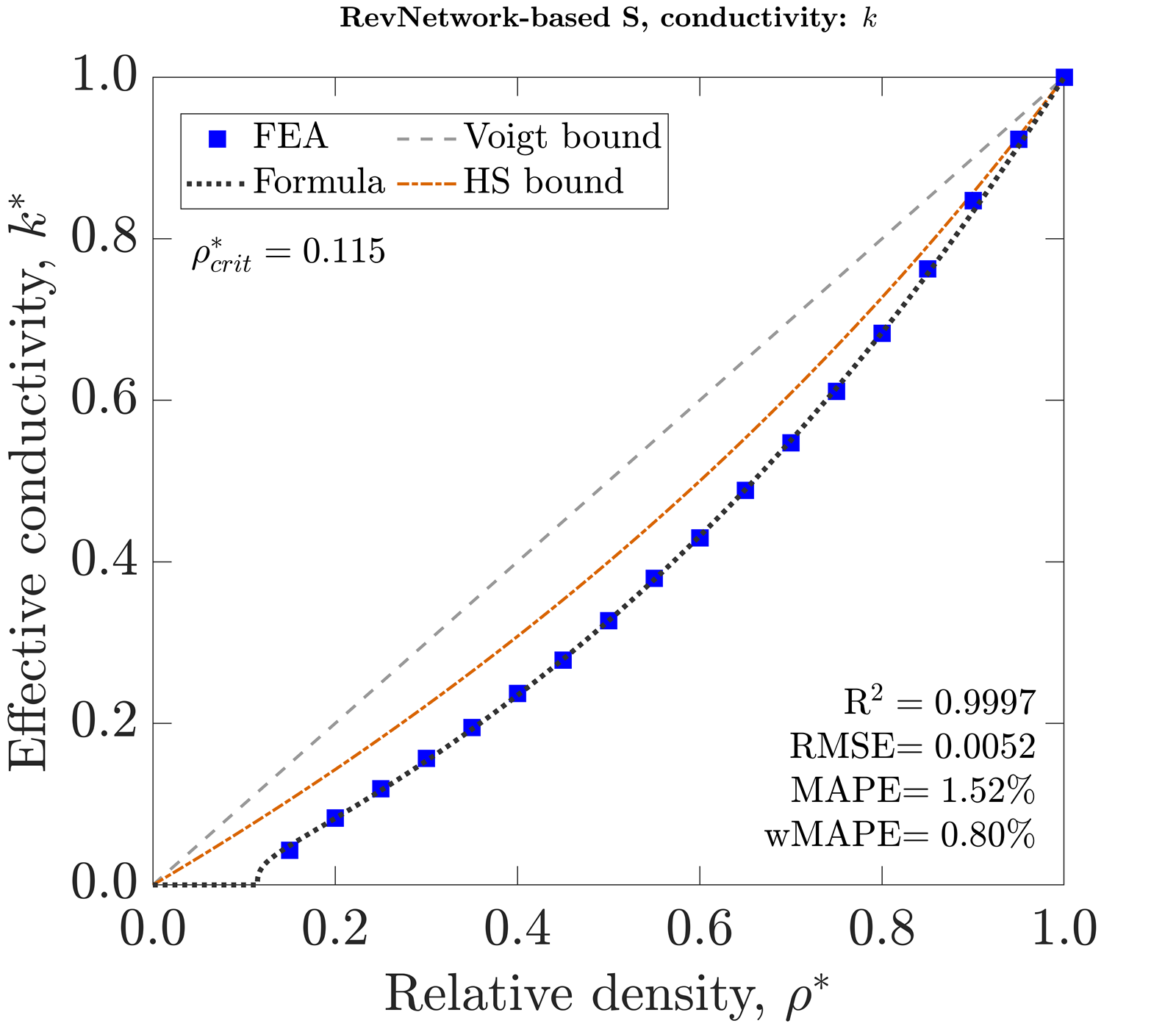} \\
    \end{tabular}
    \caption{Normalized effective conductivity $k^*$ versus relative density $\rho^*$ of the Network (left), Sheet (centre) and Reverse-network (right) lattices of TPMS types 1--8: FEA results of Step 1 (markers), formula of Step 2 (\Cref{eq: k*}, dotted lines) and the Voigt and HS upper bounds. FEA points below $\rho^*_{crit}$, where $k^* = 0$, are not shown.}
    \label{fig:appx_homo_1}
\end{figure}

\begin{figure}[p]
    \centering
    \setlength{\tabcolsep}{0.6pt}
    \begin{tabular}{@{}cccc@{\hspace{2.5mm}}cccc@{}}
     & \appxhead Network & \appxhead Sheet & \appxhead Reverse-network & & \appxhead Network & \appxhead Sheet & \appxhead Reverse-network \\
    \appxlab{(9) Y}
      & \includegraphics[trim=0.1cm 0.1cm 1.1cm 0.8cm, clip=true, width=0.155\linewidth]{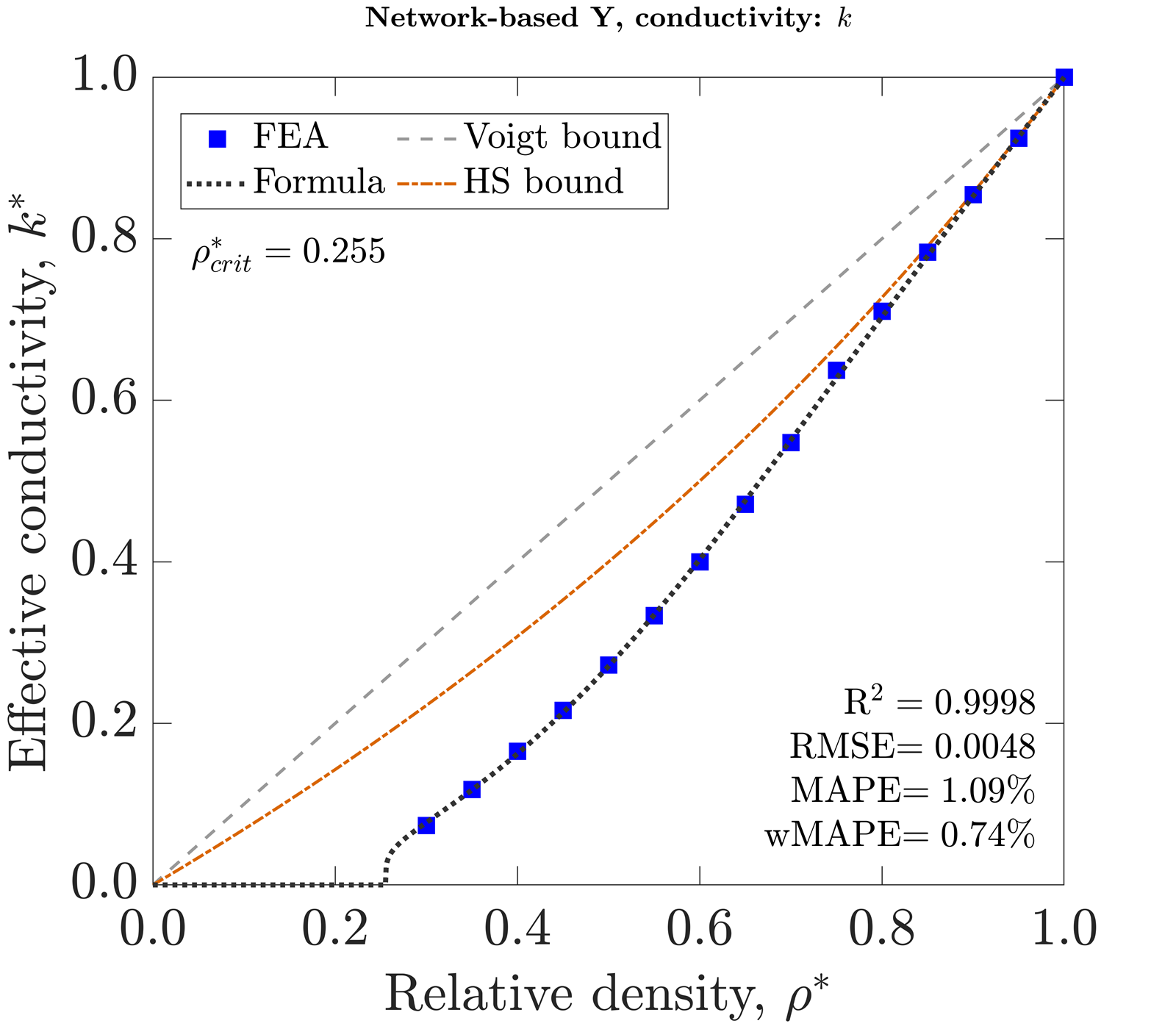}
      & \includegraphics[trim=0.1cm 0.1cm 1.1cm 0.8cm, clip=true, width=0.155\linewidth]{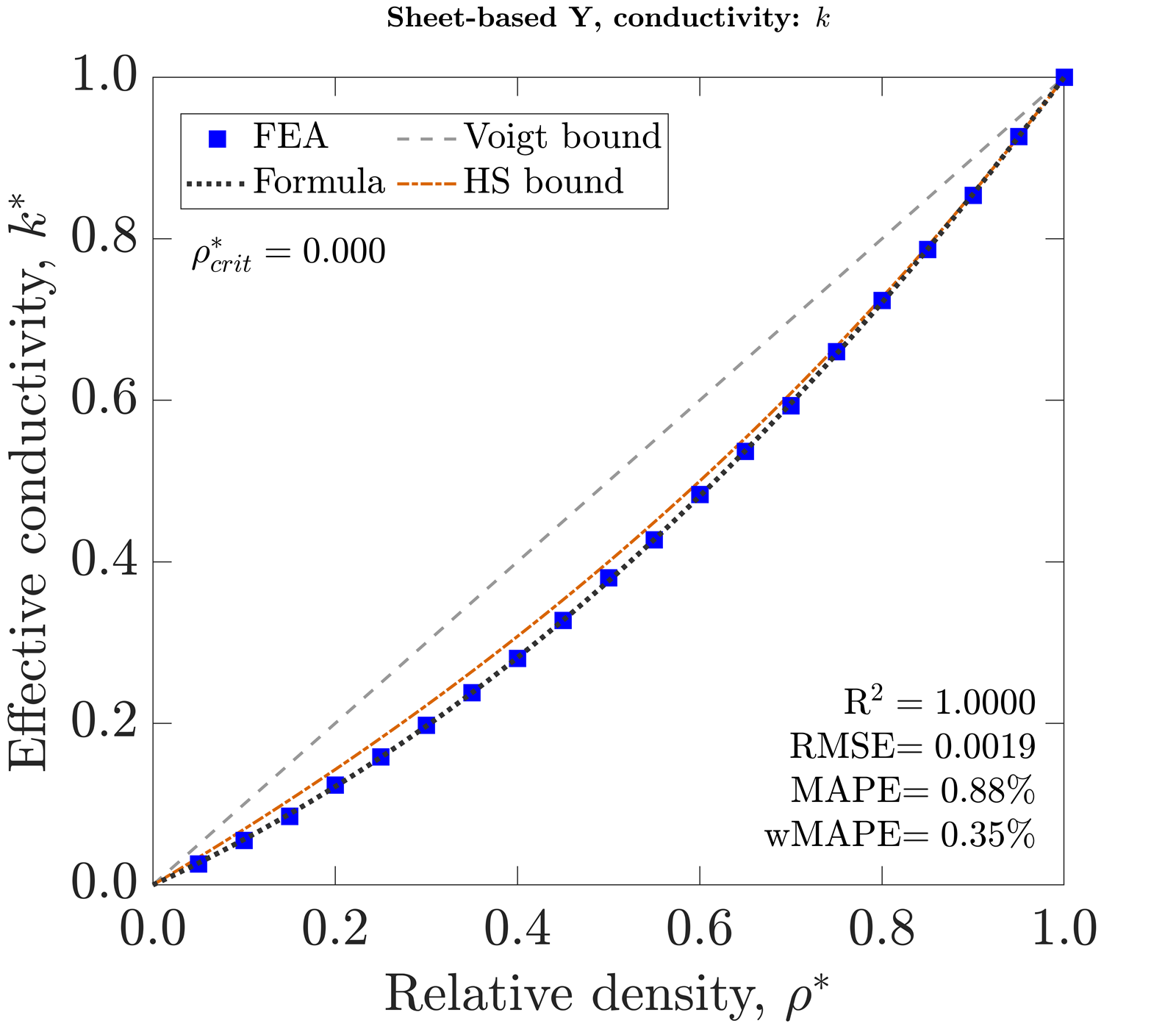}
      & \includegraphics[trim=0.1cm 0.1cm 1.1cm 0.8cm, clip=true, width=0.155\linewidth]{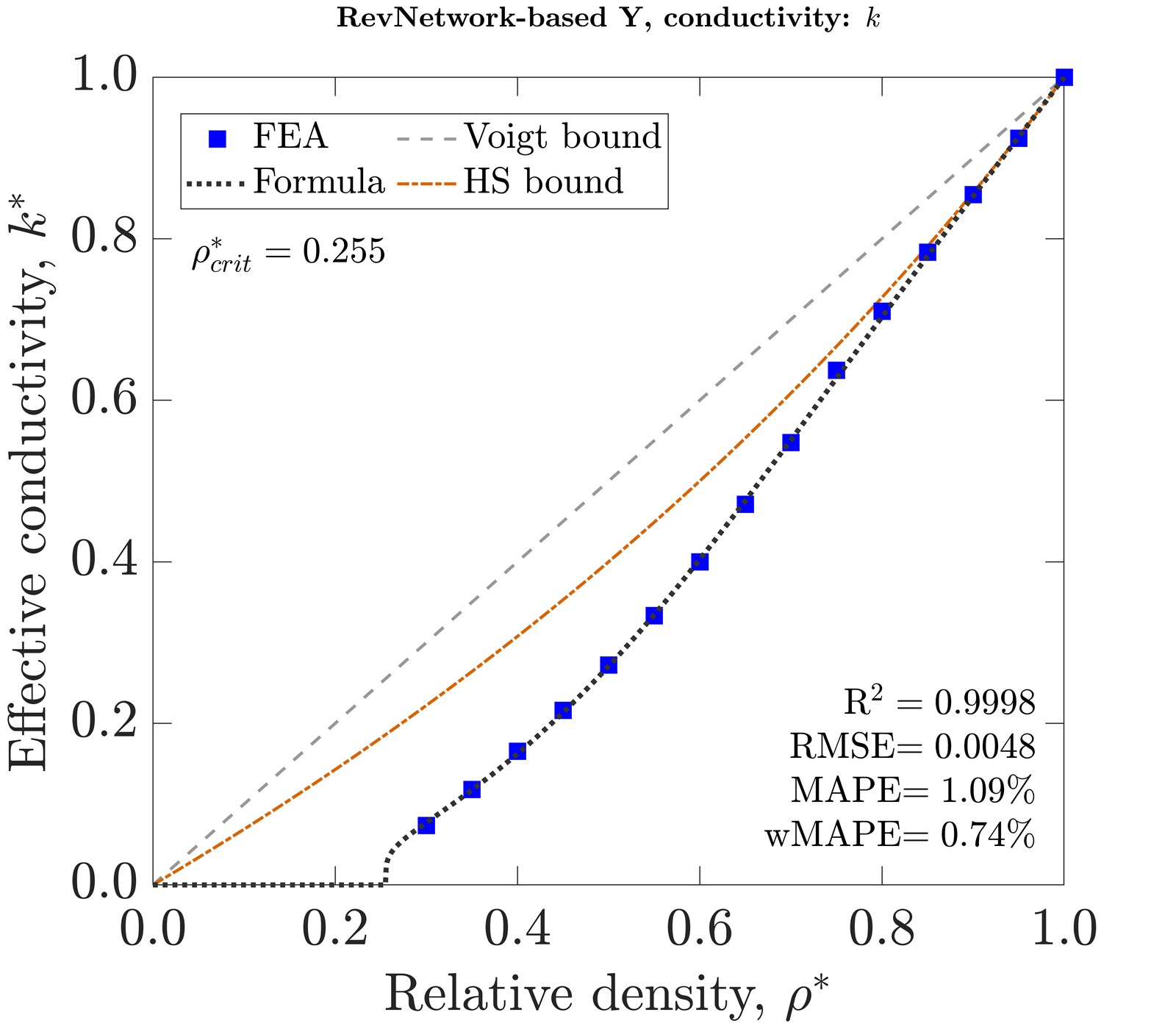} & \appxlab{(10) C(S)}
      & \includegraphics[trim=0.1cm 0.1cm 1.1cm 0.8cm, clip=true, width=0.155\linewidth]{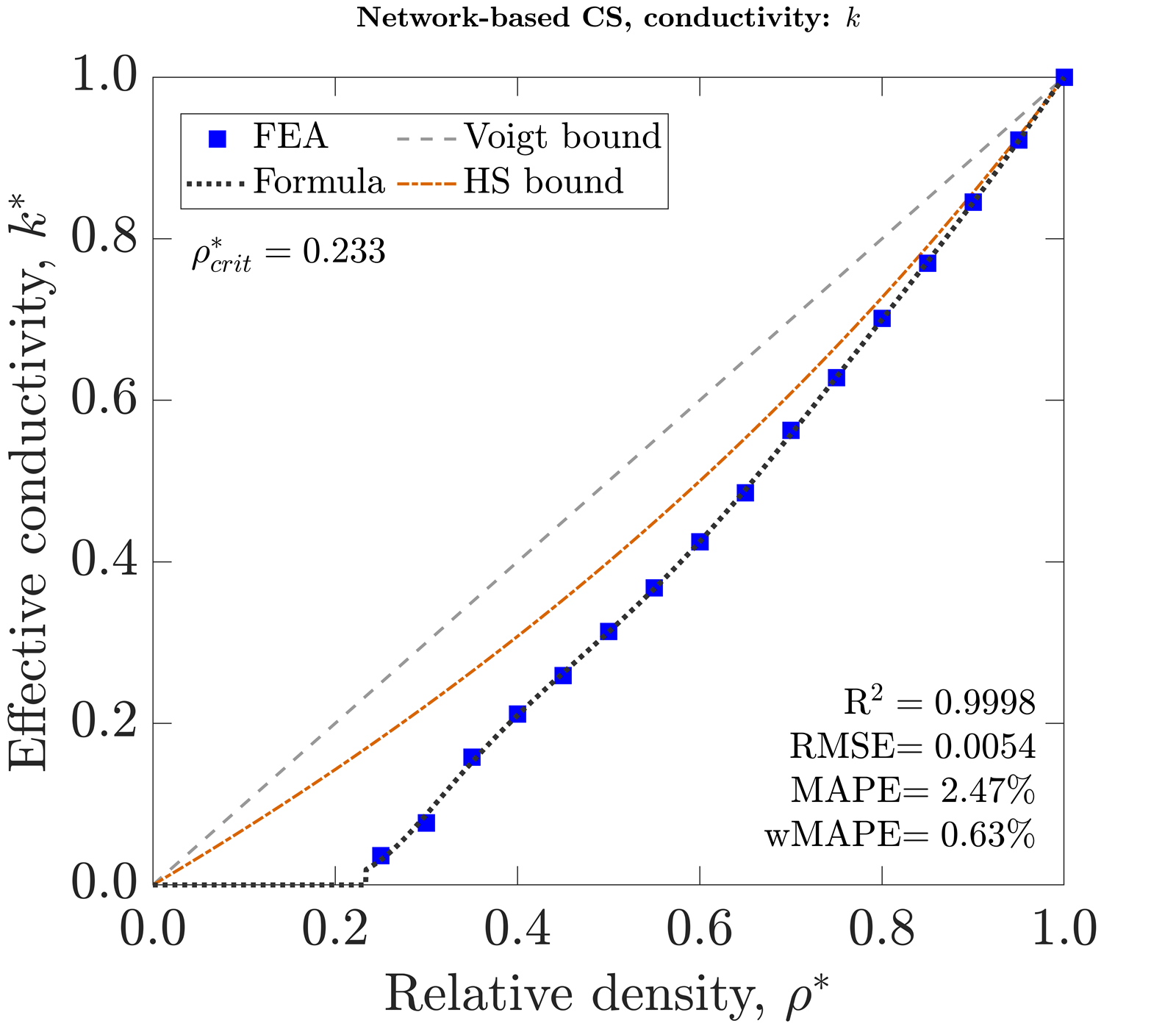}
      & \includegraphics[trim=0.1cm 0.1cm 1.1cm 0.8cm, clip=true, width=0.155\linewidth]{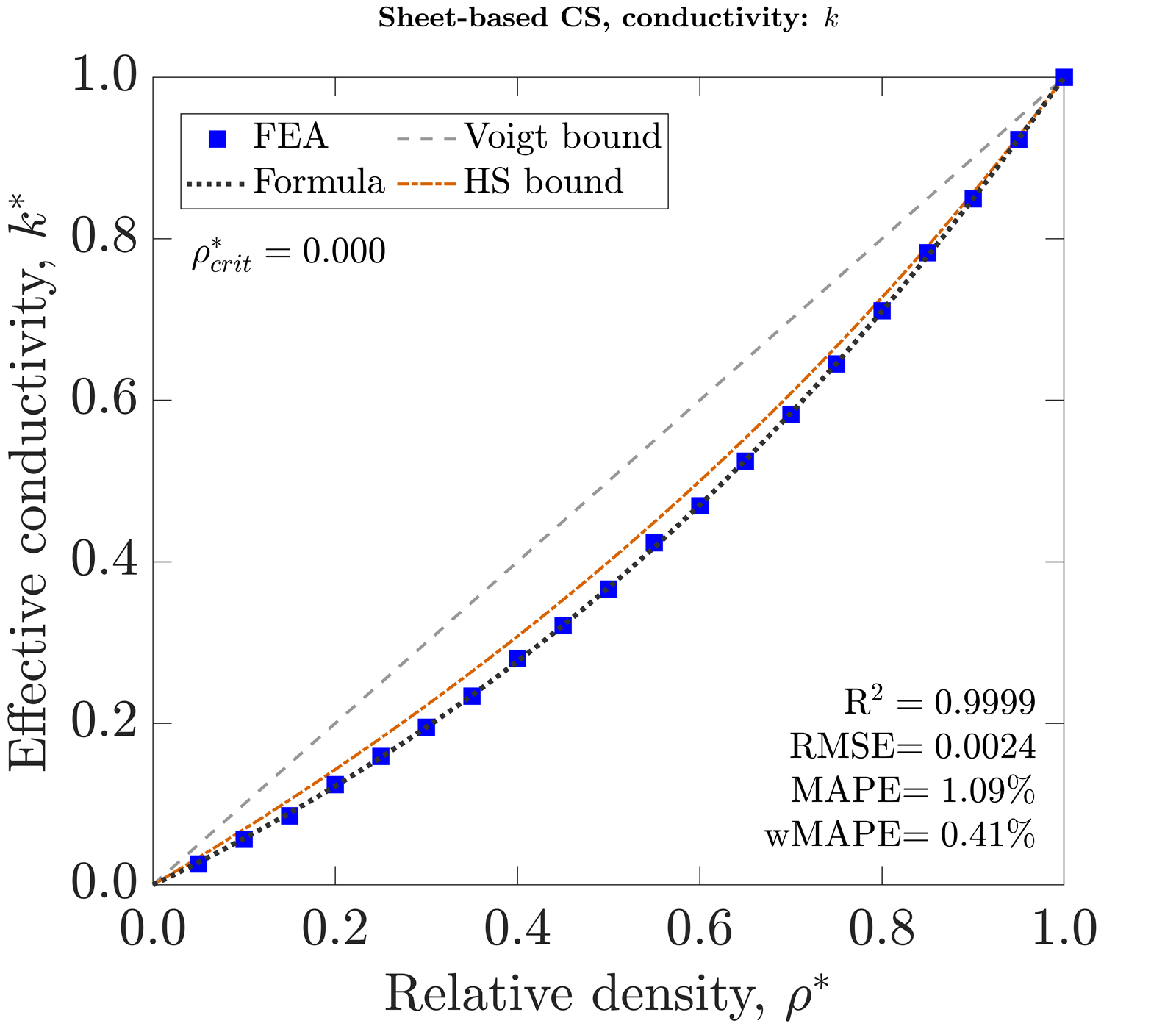}
      & \includegraphics[trim=0.1cm 0.1cm 1.1cm 0.8cm, clip=true, width=0.155\linewidth]{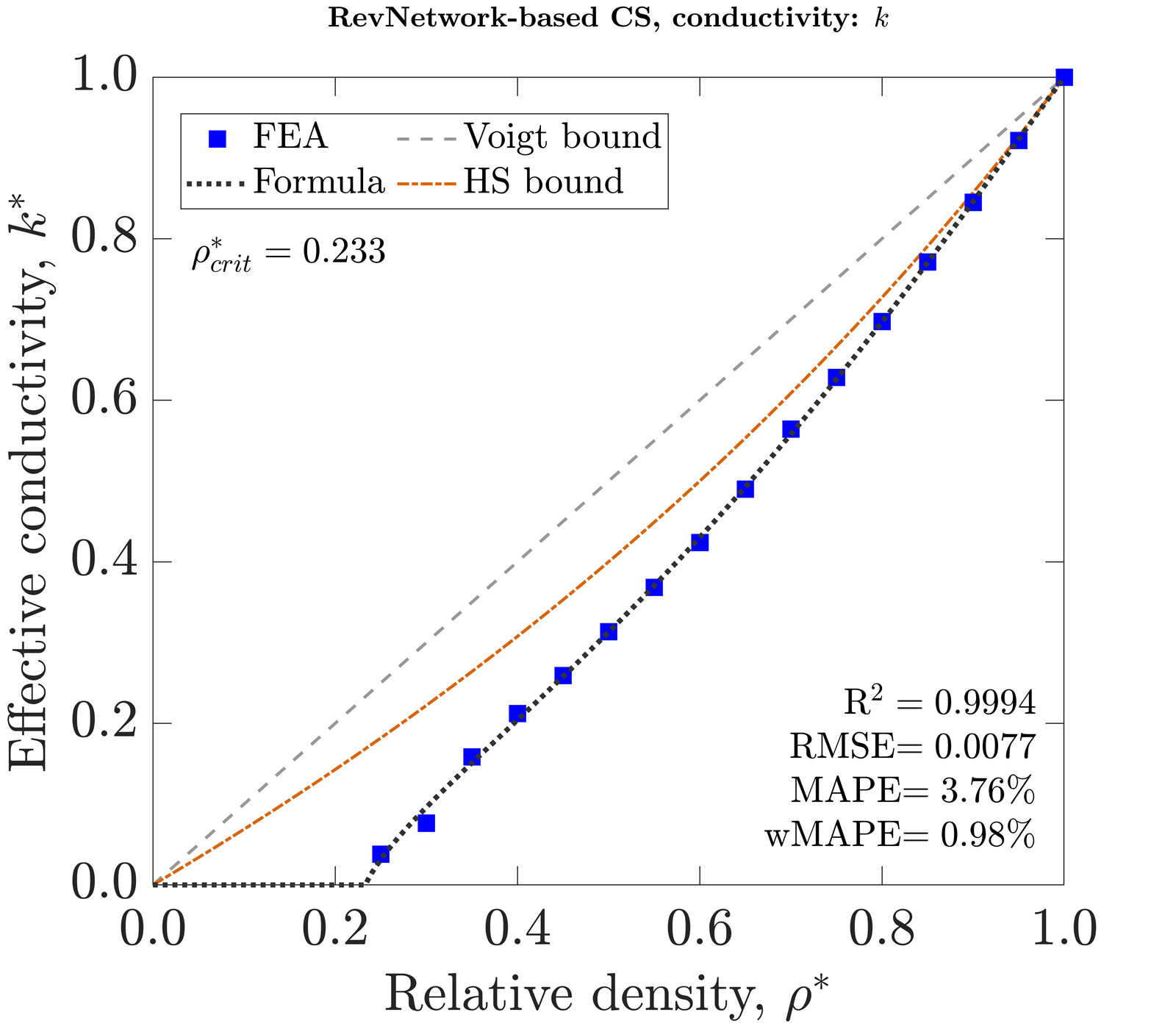} \\
    \appxlab{(11) C(Y)}
      & \includegraphics[trim=0.1cm 0.1cm 1.1cm 0.8cm, clip=true, width=0.155\linewidth]{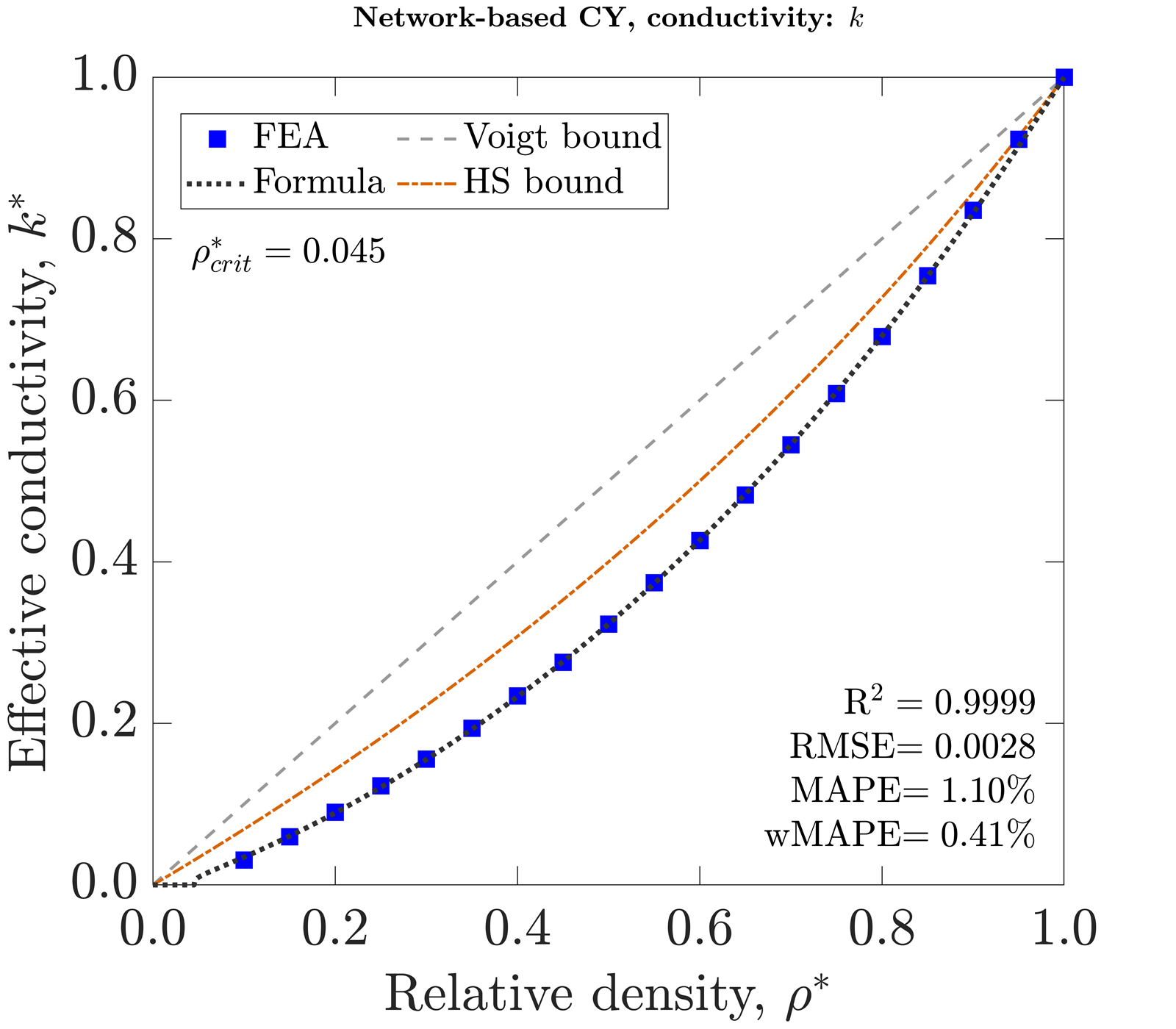}
      & \includegraphics[trim=0.1cm 0.1cm 1.1cm 0.8cm, clip=true, width=0.155\linewidth]{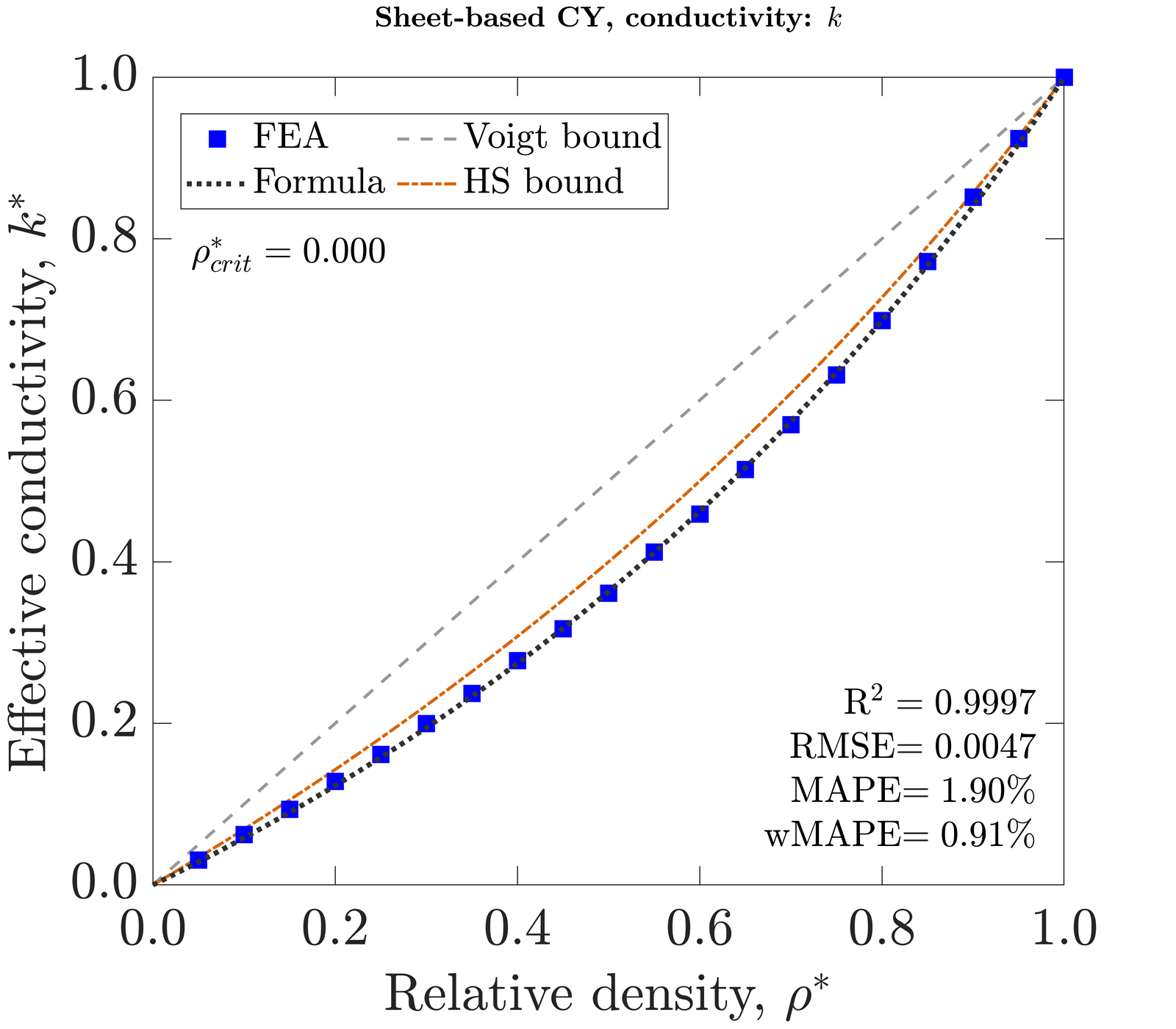}
      & \includegraphics[trim=0.1cm 0.1cm 1.1cm 0.8cm, clip=true, width=0.155\linewidth]{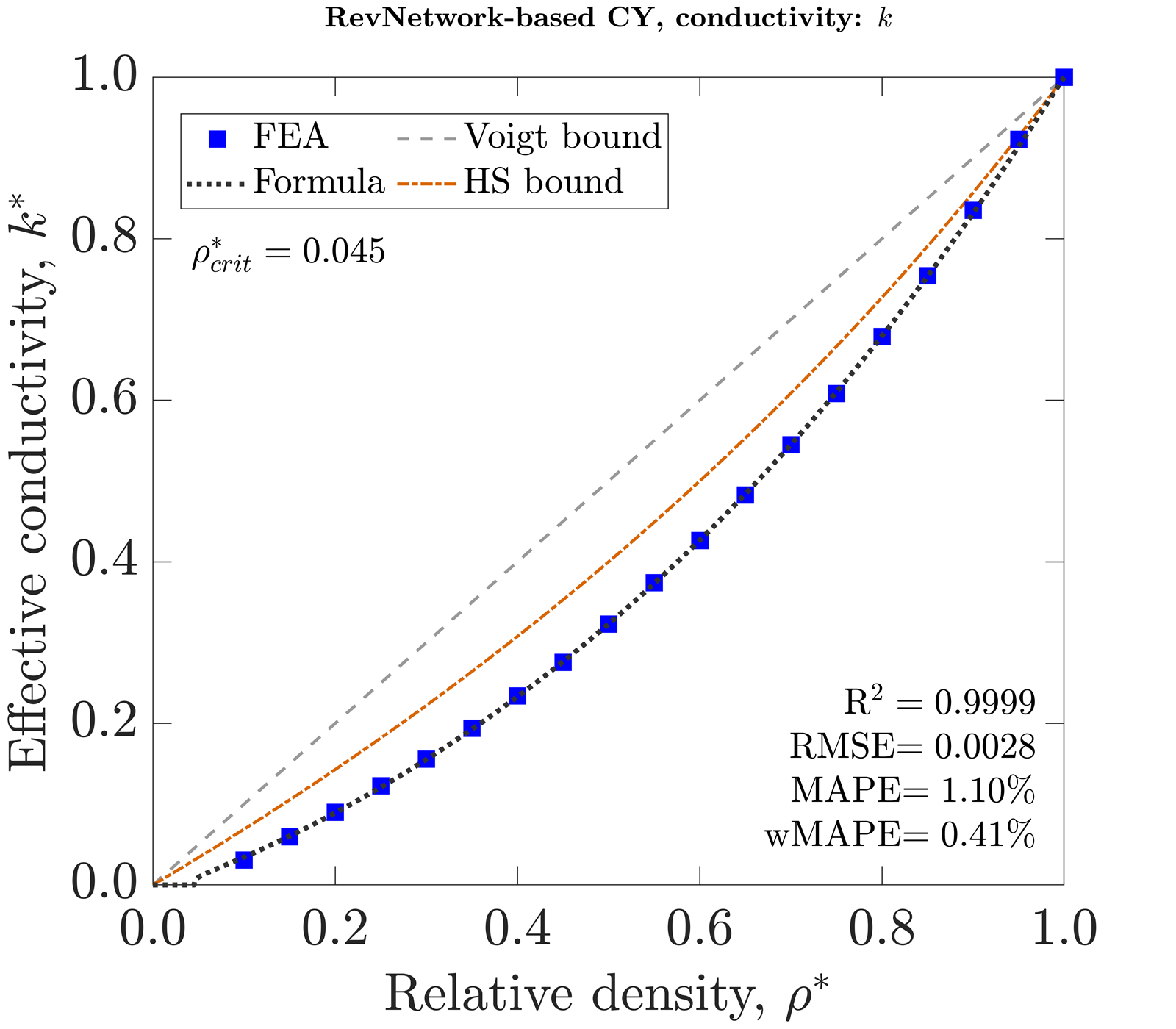} & \appxlab{(12) L}
      & \includegraphics[trim=0.1cm 0.1cm 1.1cm 0.8cm, clip=true, width=0.155\linewidth]{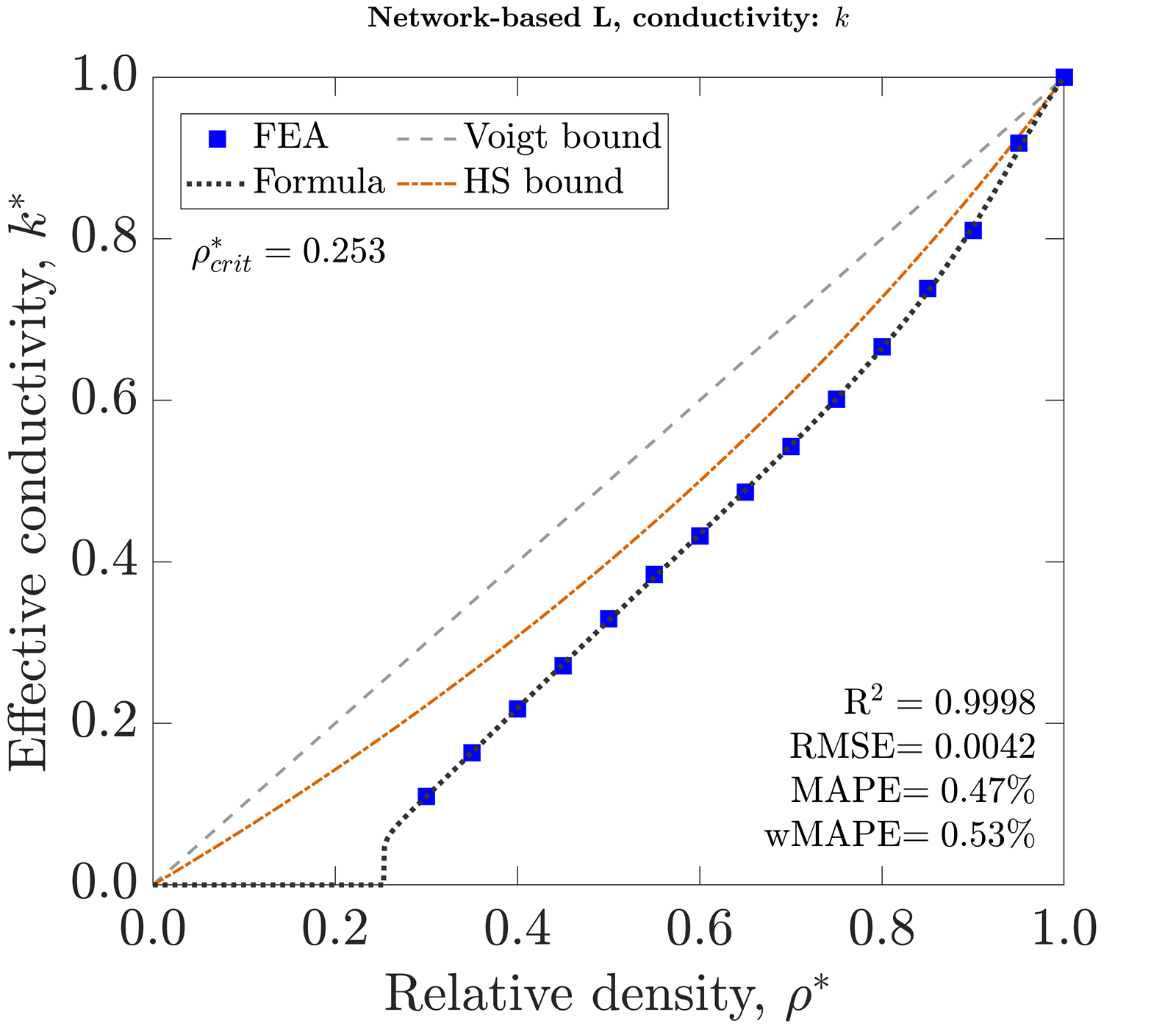}
      & \includegraphics[trim=0.1cm 0.1cm 1.1cm 0.8cm, clip=true, width=0.155\linewidth]{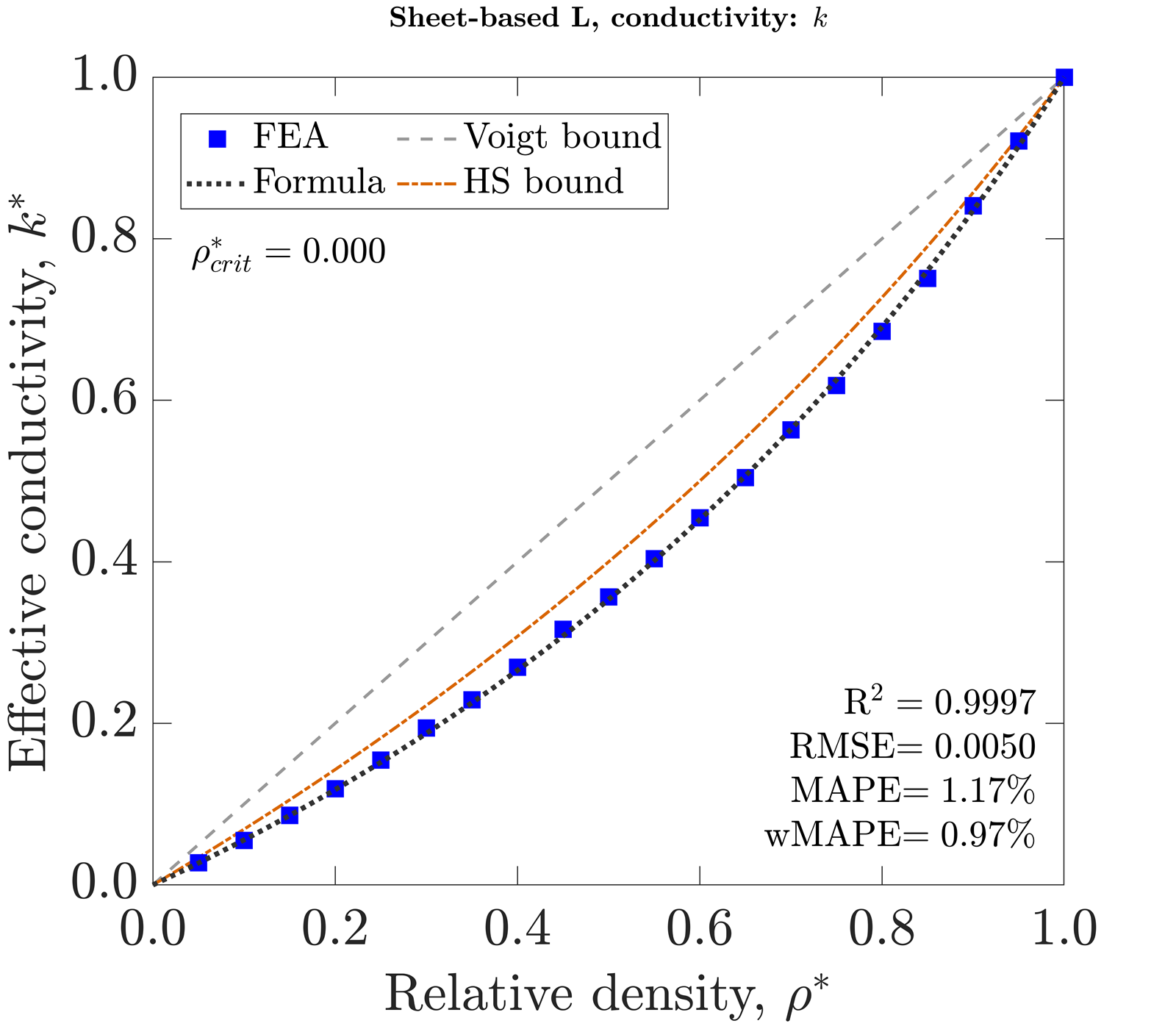}
      & \includegraphics[trim=0.1cm 0.1cm 1.1cm 0.8cm, clip=true, width=0.155\linewidth]{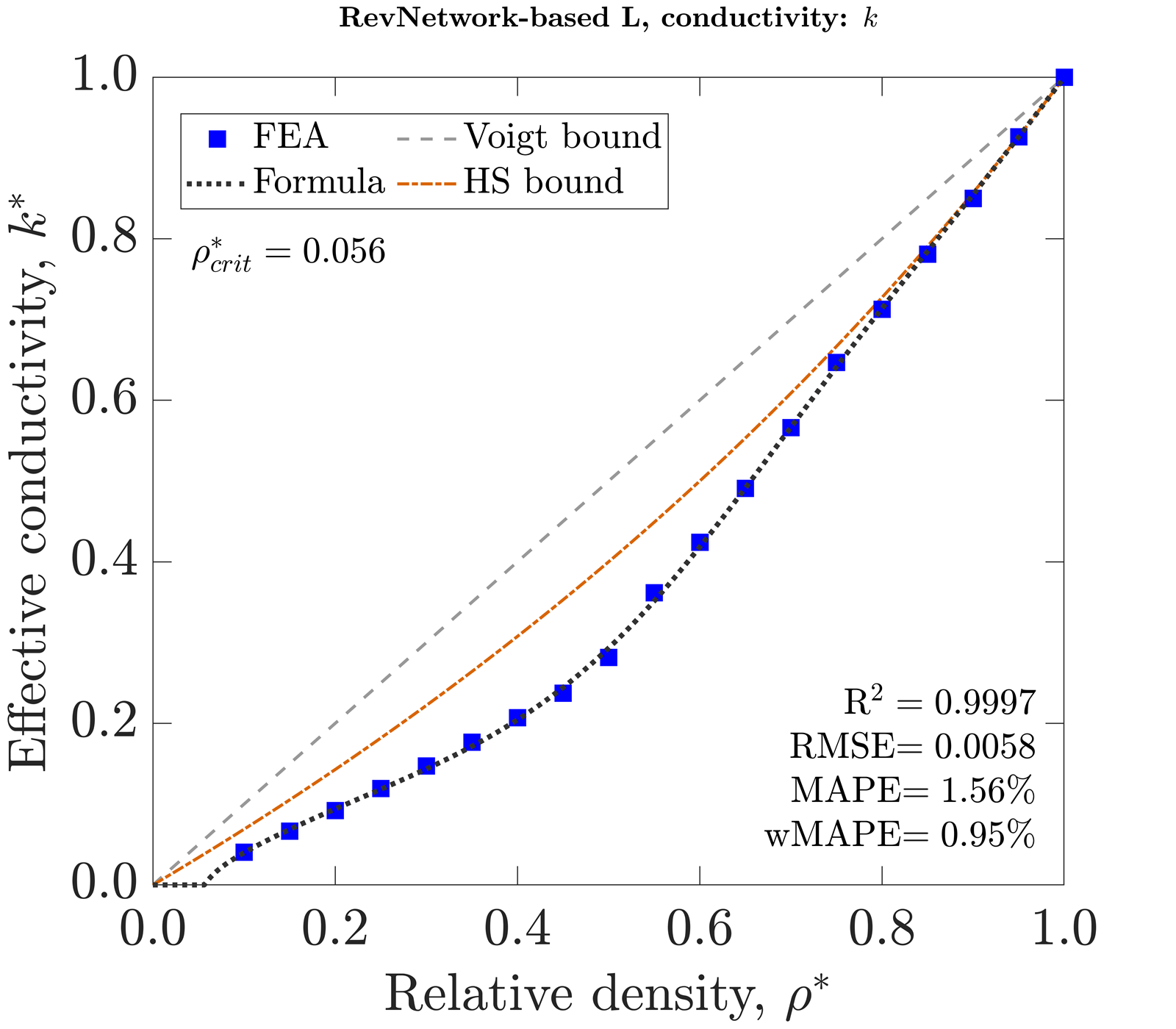} \\
    \appxlab{(13) K}
      & \includegraphics[trim=0.1cm 0.1cm 1.1cm 0.8cm, clip=true, width=0.155\linewidth]{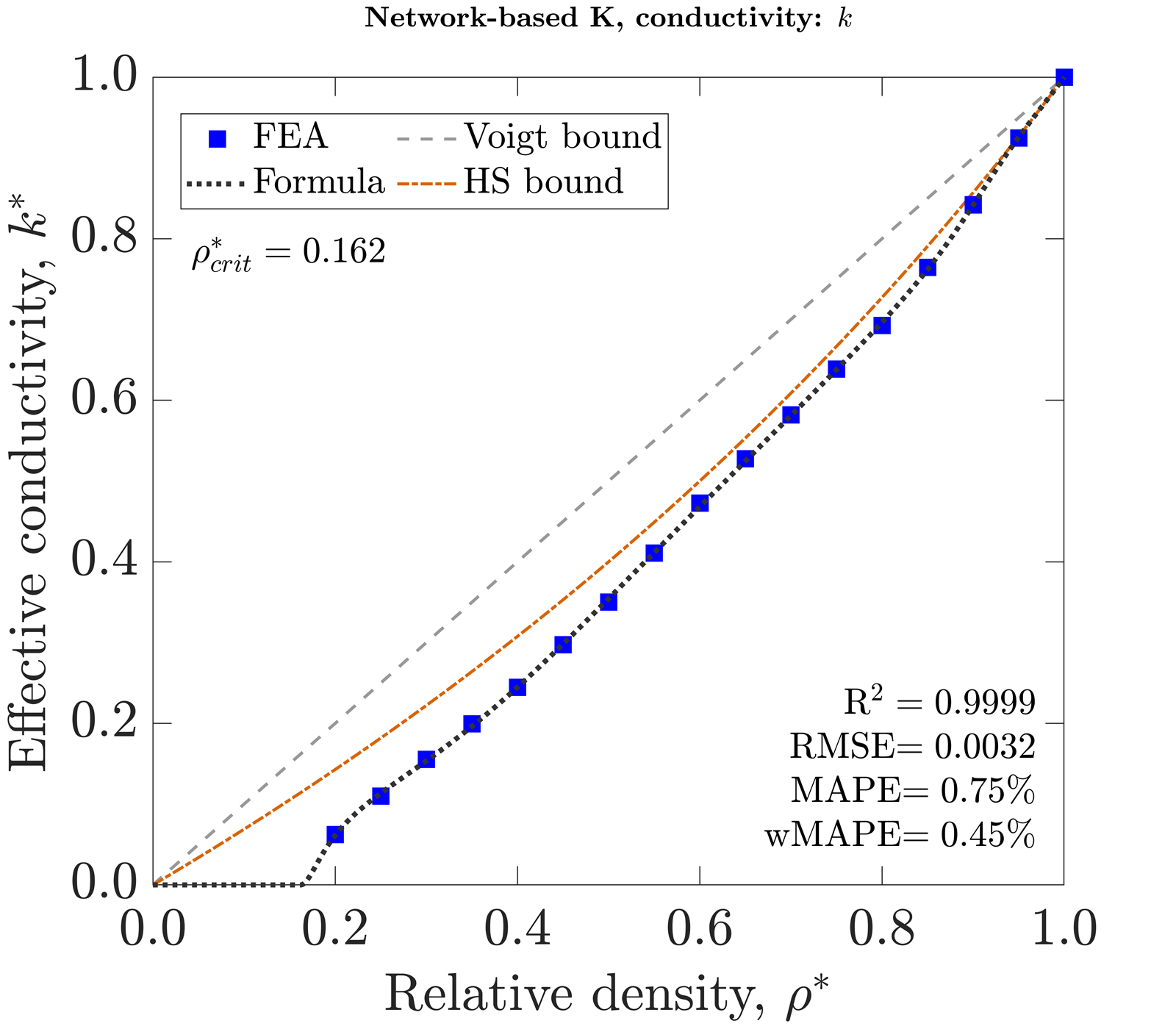}
      & \includegraphics[trim=0.1cm 0.1cm 1.1cm 0.8cm, clip=true, width=0.155\linewidth]{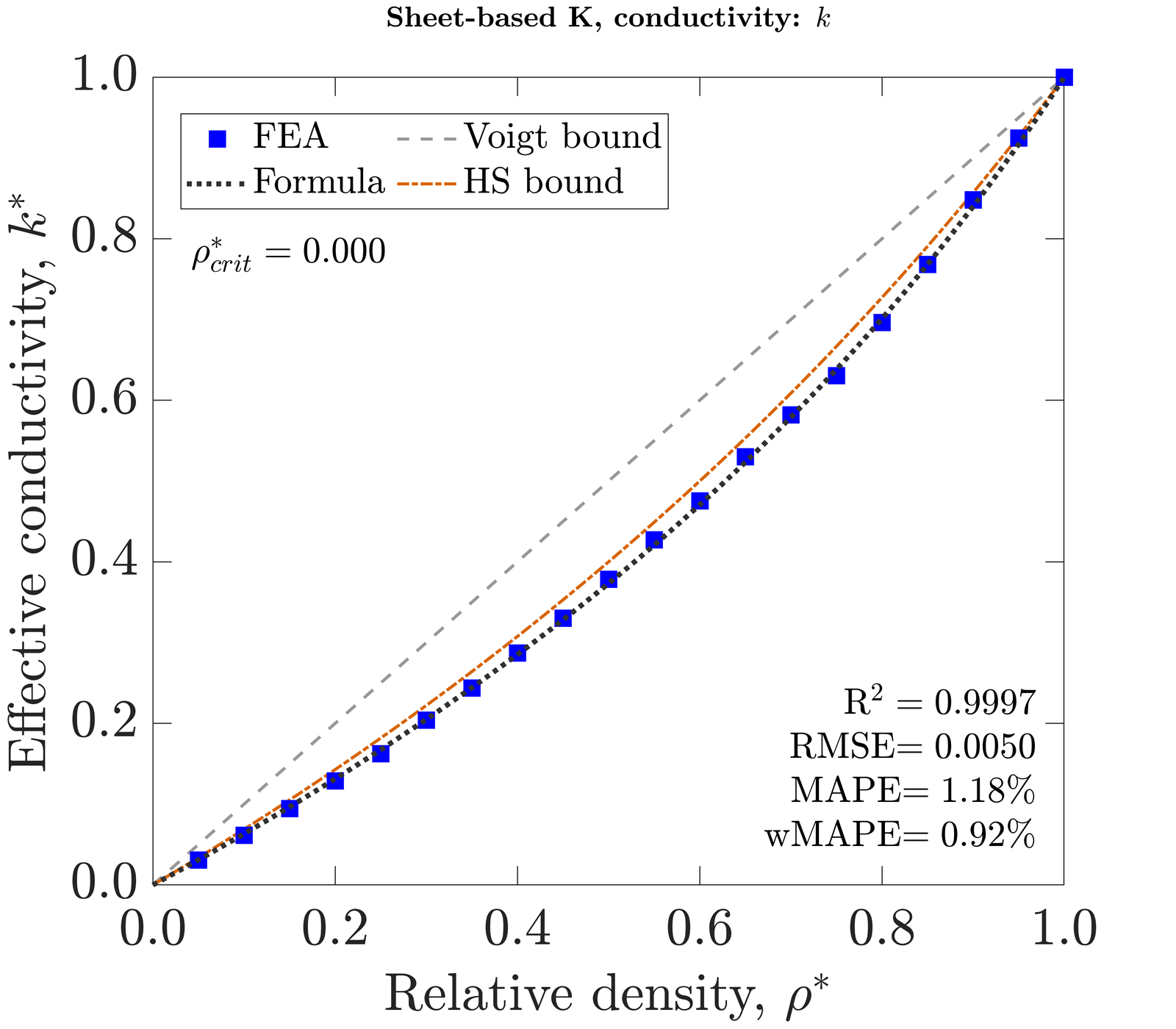}
      & \includegraphics[trim=0.1cm 0.1cm 1.1cm 0.8cm, clip=true, width=0.155\linewidth]{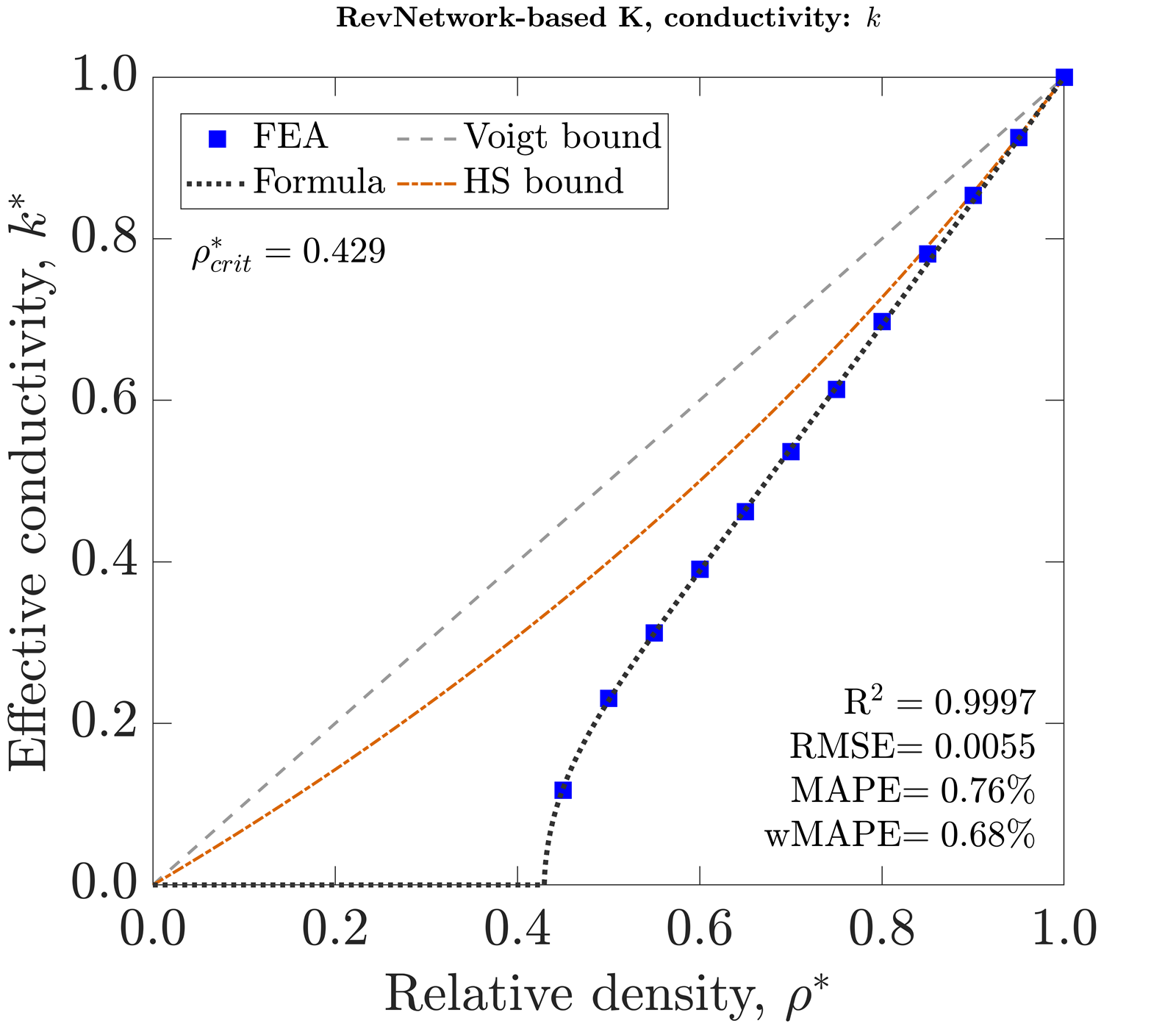} & \appxlab{(14) PN}
      & \includegraphics[trim=0.1cm 0.1cm 1.1cm 0.8cm, clip=true, width=0.155\linewidth]{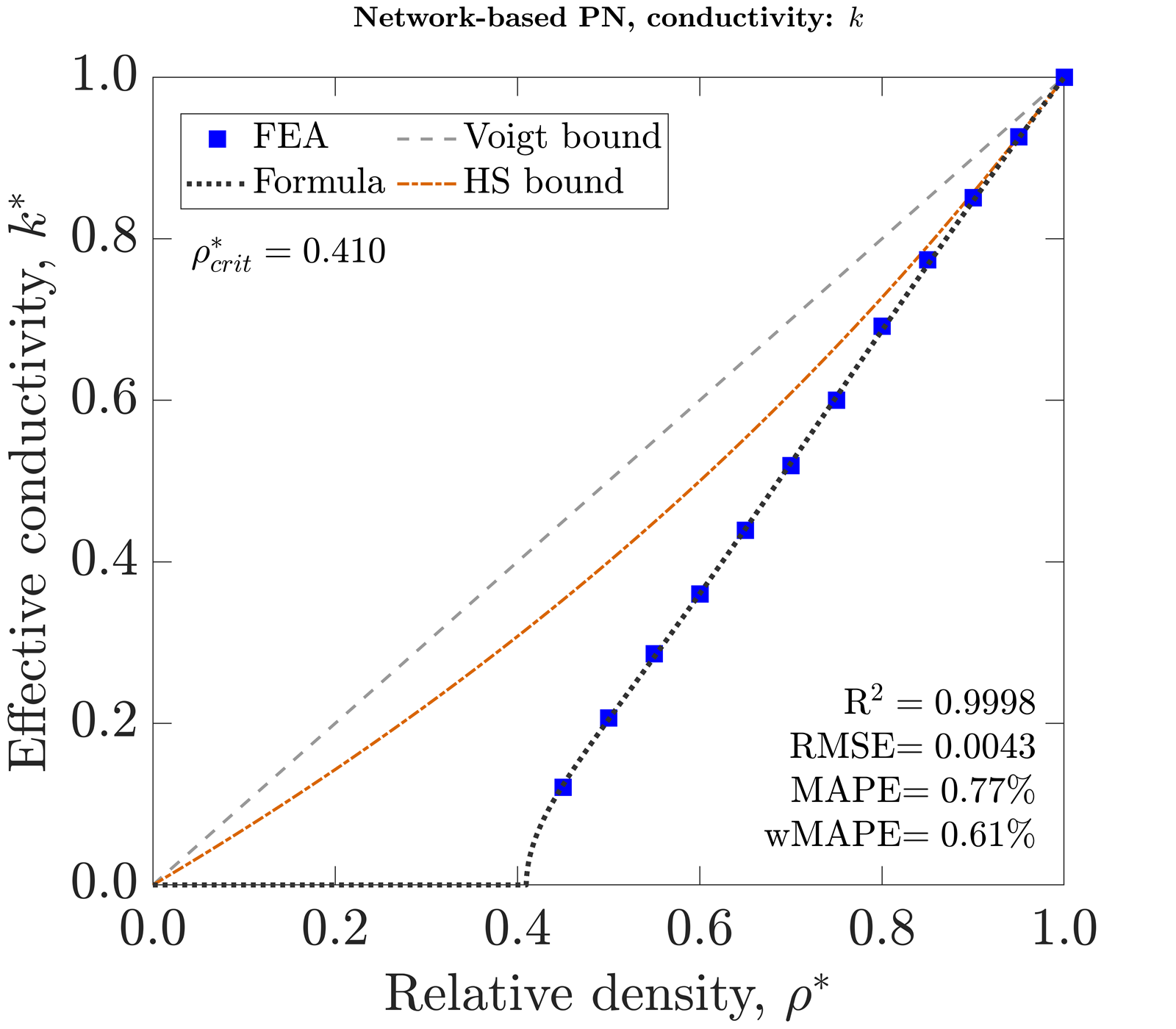}
      & \includegraphics[trim=0.1cm 0.1cm 1.1cm 0.8cm, clip=true, width=0.155\linewidth]{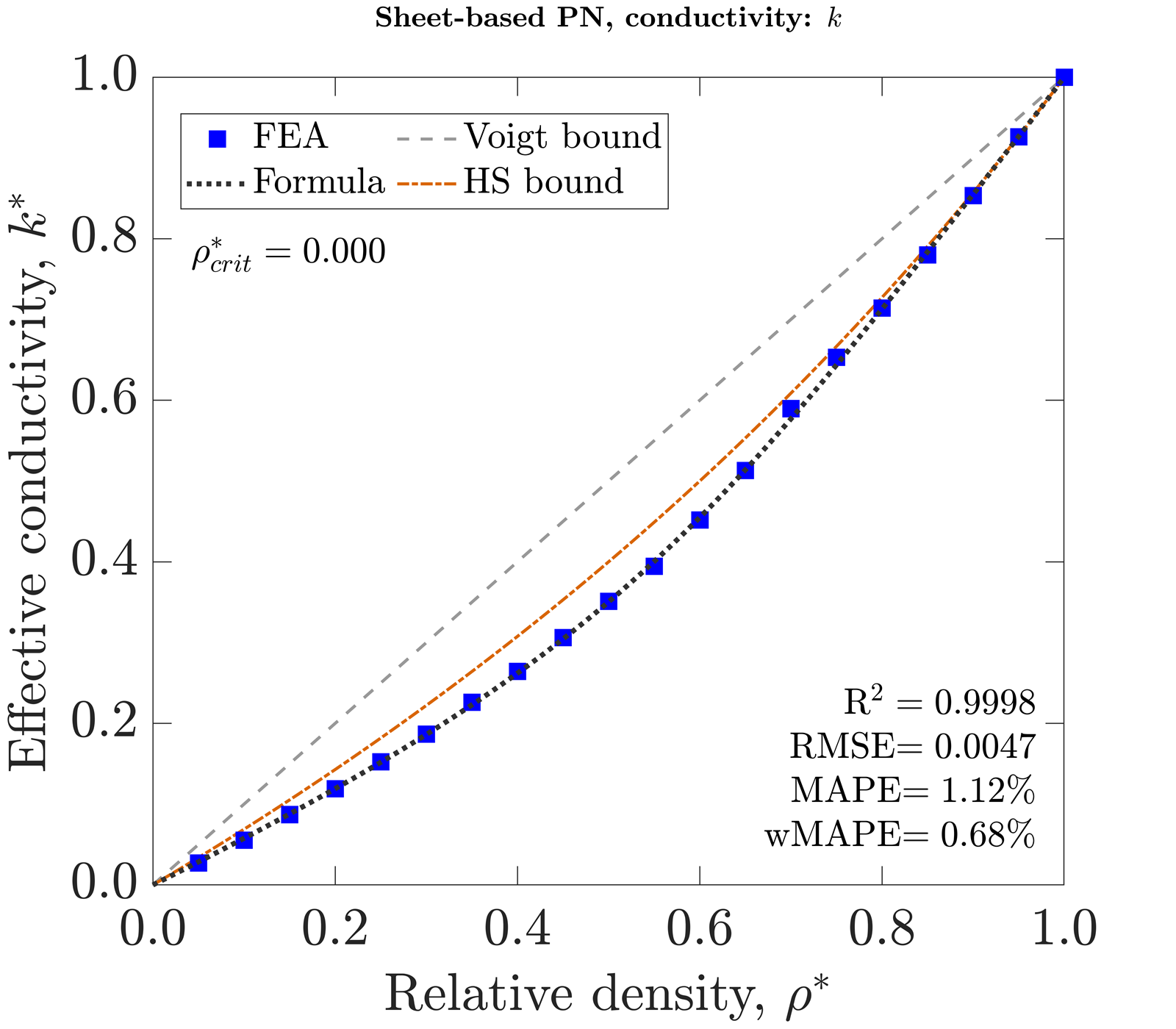}
      & \includegraphics[trim=0.1cm 0.1cm 1.1cm 0.8cm, clip=true, width=0.155\linewidth]{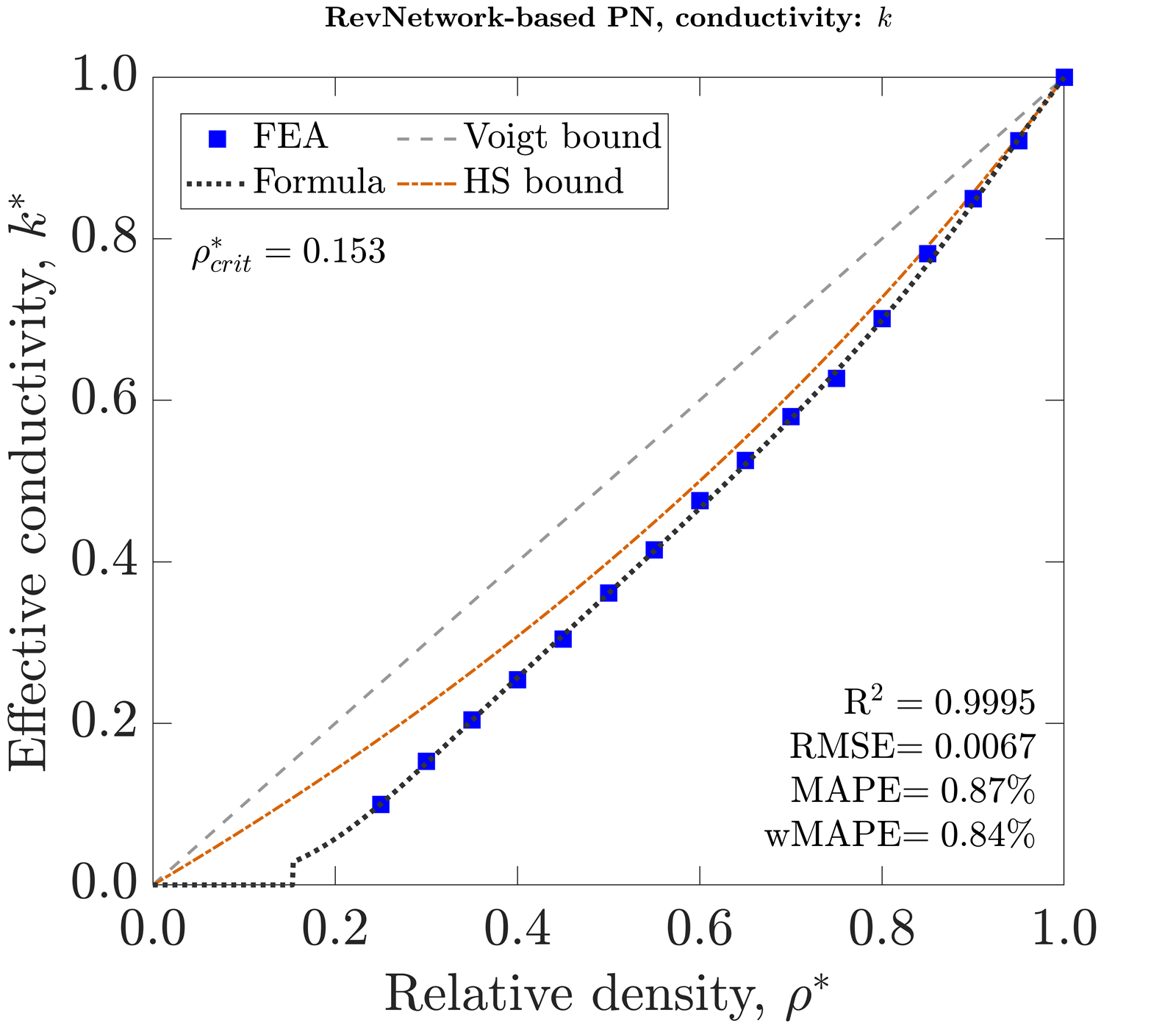} \\
    \end{tabular}
    \caption{Normalized effective conductivity $k^*$ versus relative density $\rho^*$ of the Network (left), Sheet (centre) and Reverse-network (right) lattices of TPMS types 9--14: FEA results of Step 1 (markers), formula of Step 2 (\Cref{eq: k*}, dotted lines) and the Voigt and HS upper bounds. FEA points below $\rho^*_{crit}$, where $k^* = 0$, are not shown.}
    \label{fig:appx_homo_2}
\end{figure}

\begin{figure}[p]
    \centering
    \setlength{\tabcolsep}{0.6pt}
    \begin{tabular}{@{}cccc@{\hspace{2.5mm}}cccc@{}}
     & \appxhead Network & \appxhead Sheet & \appxhead Reverse-network & & \appxhead Network & \appxhead Sheet & \appxhead Reverse-network \\
    \appxlab{(15) $\pm$Y}
      & \includegraphics[trim=0.1cm 0.1cm 1.1cm 0.8cm, clip=true, width=0.155\linewidth]{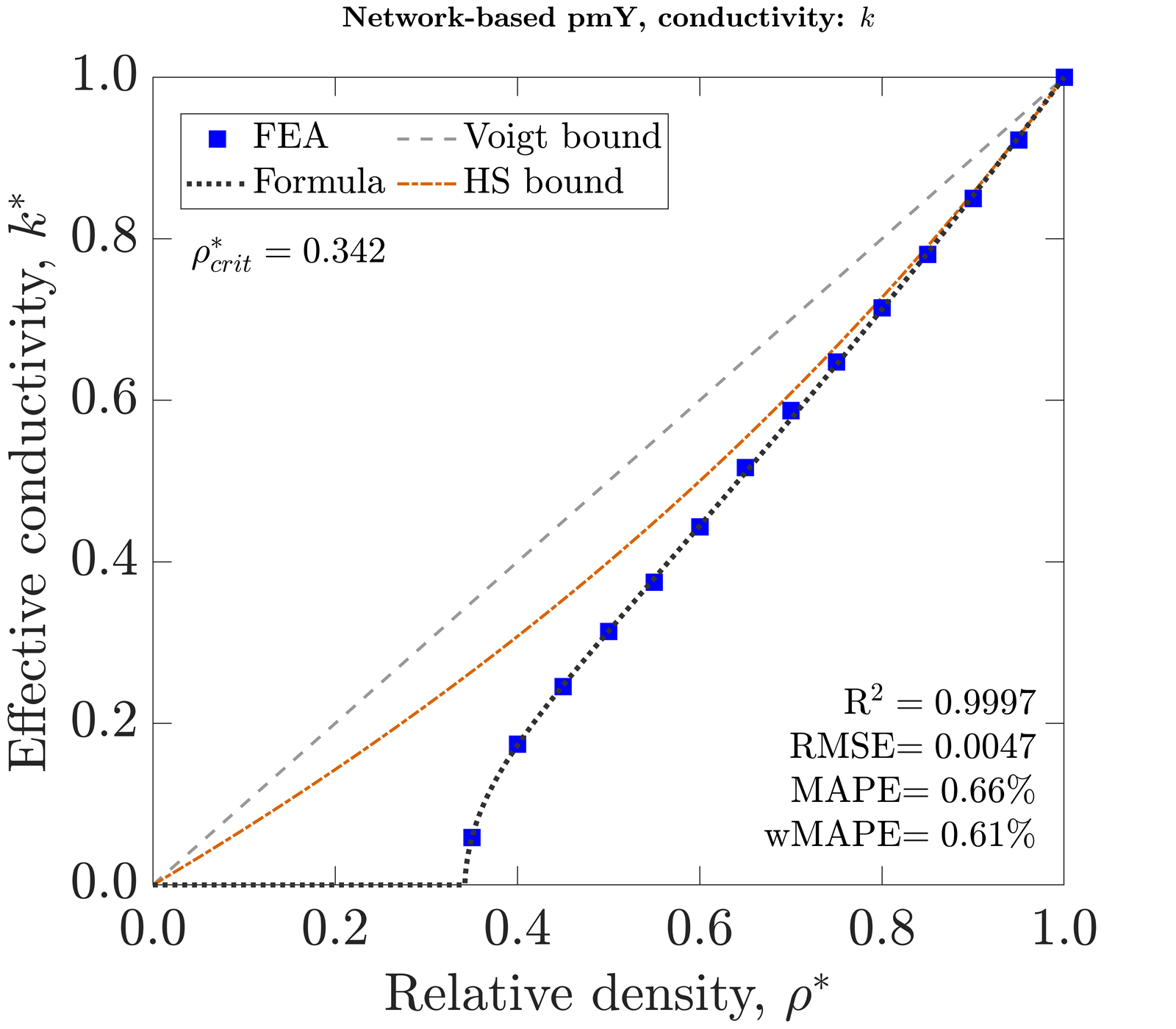}
      & \includegraphics[trim=0.1cm 0.1cm 1.1cm 0.8cm, clip=true, width=0.155\linewidth]{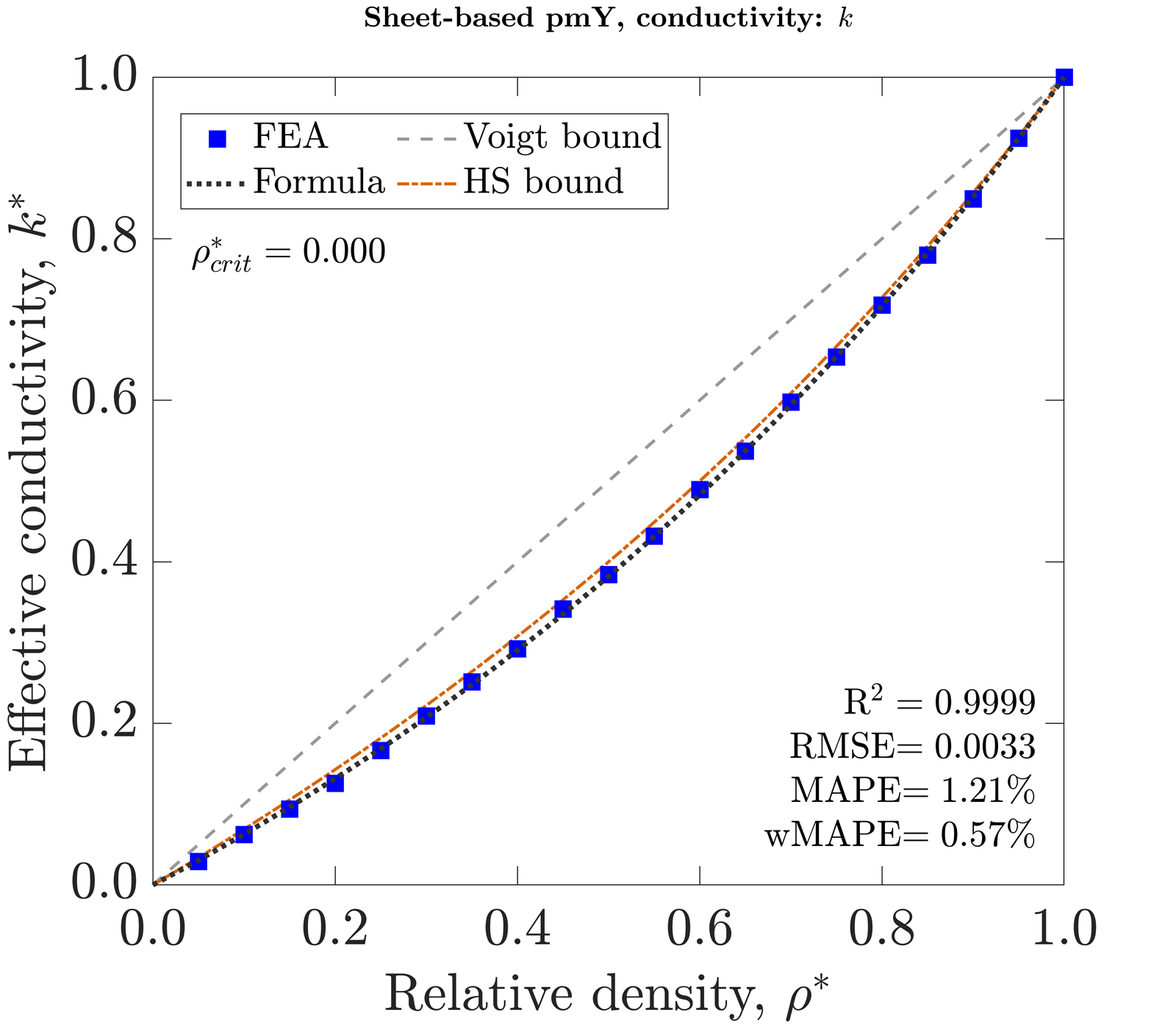}
      & \includegraphics[trim=0.1cm 0.1cm 1.1cm 0.8cm, clip=true, width=0.155\linewidth]{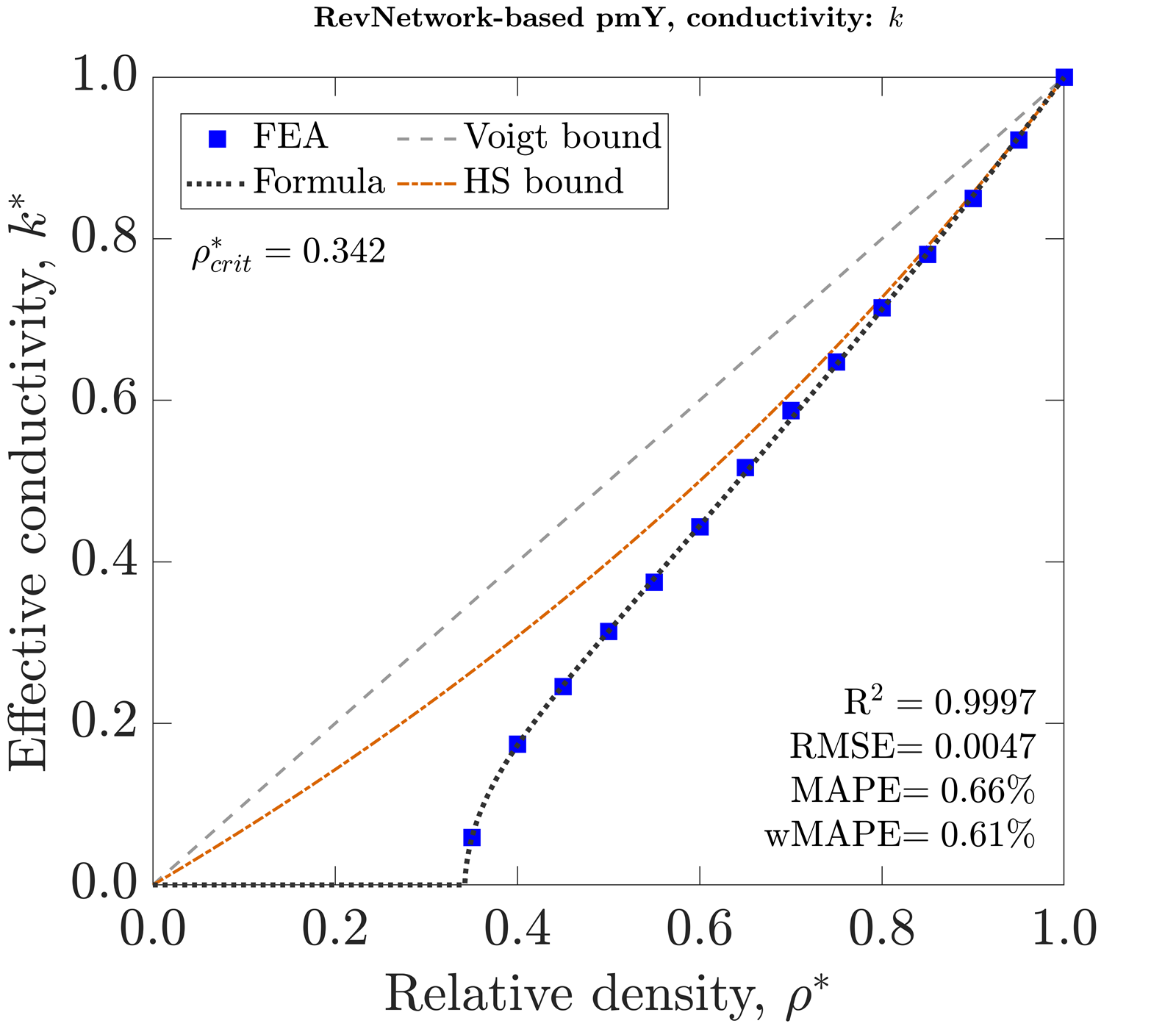} & \appxlab{(16) W}
      & \includegraphics[trim=0.1cm 0.1cm 1.1cm 0.8cm, clip=true, width=0.155\linewidth]{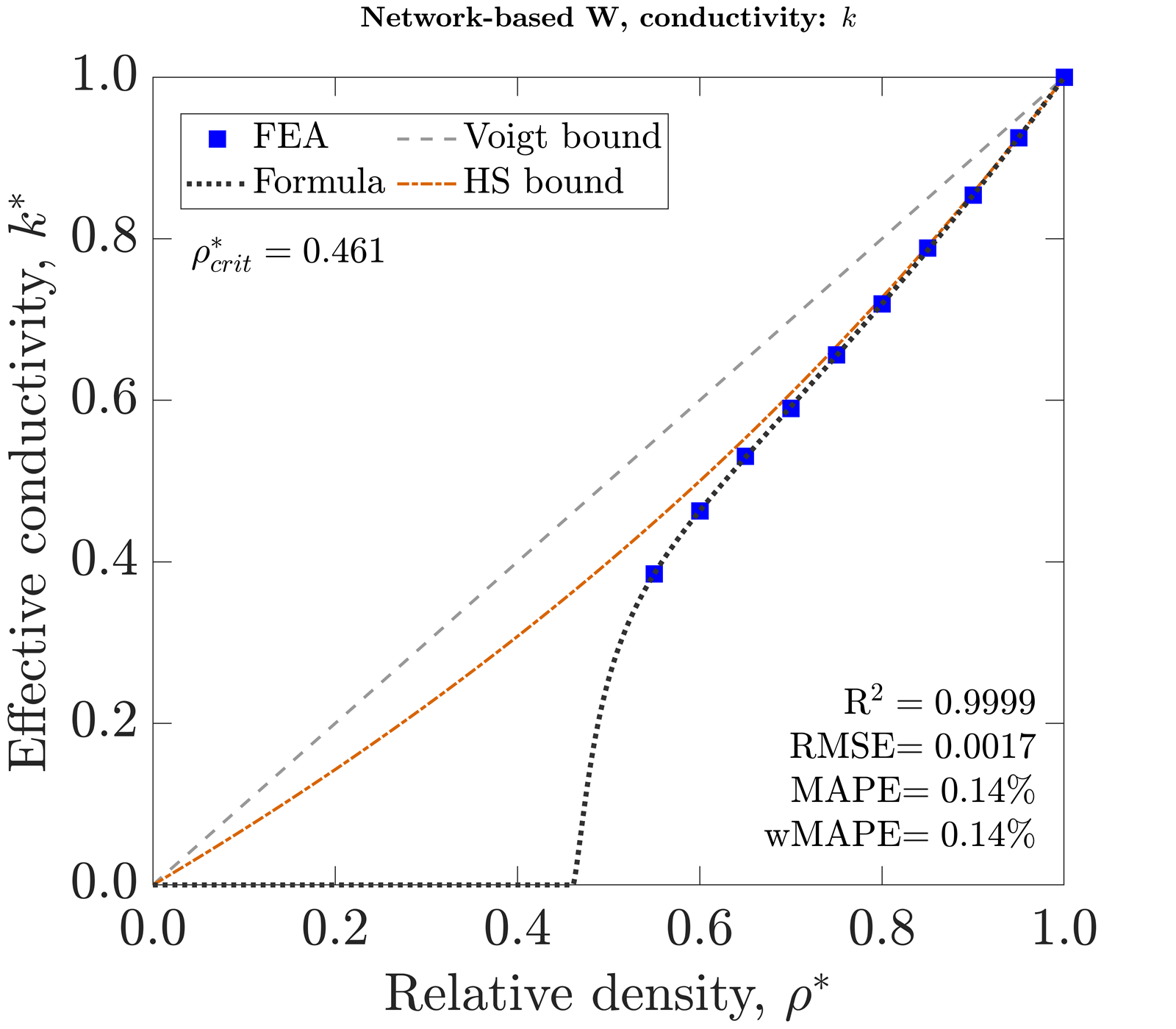}
      & \includegraphics[trim=0.1cm 0.1cm 1.1cm 0.8cm, clip=true, width=0.155\linewidth]{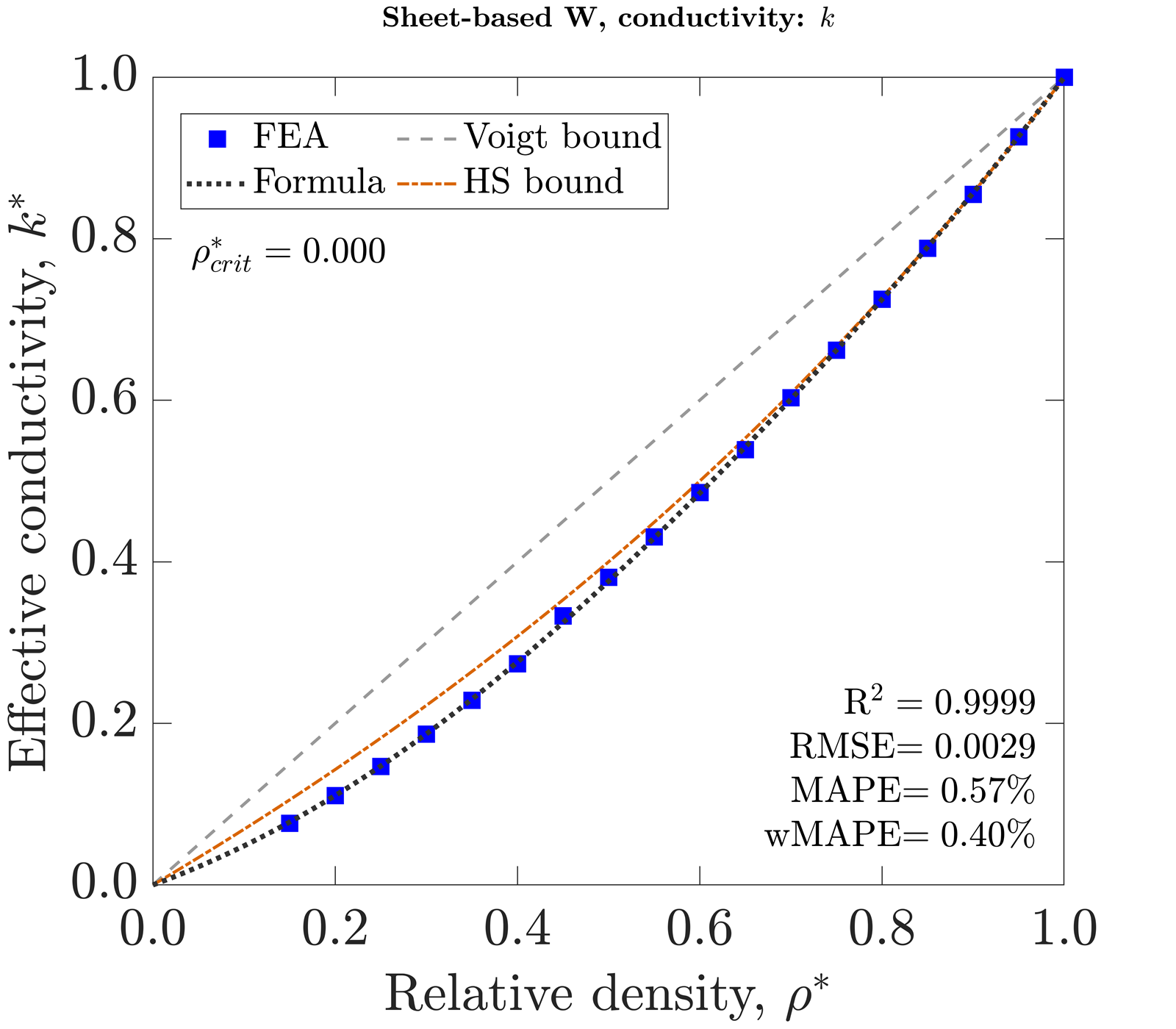}
      & \includegraphics[trim=0.1cm 0.1cm 1.1cm 0.8cm, clip=true, width=0.155\linewidth]{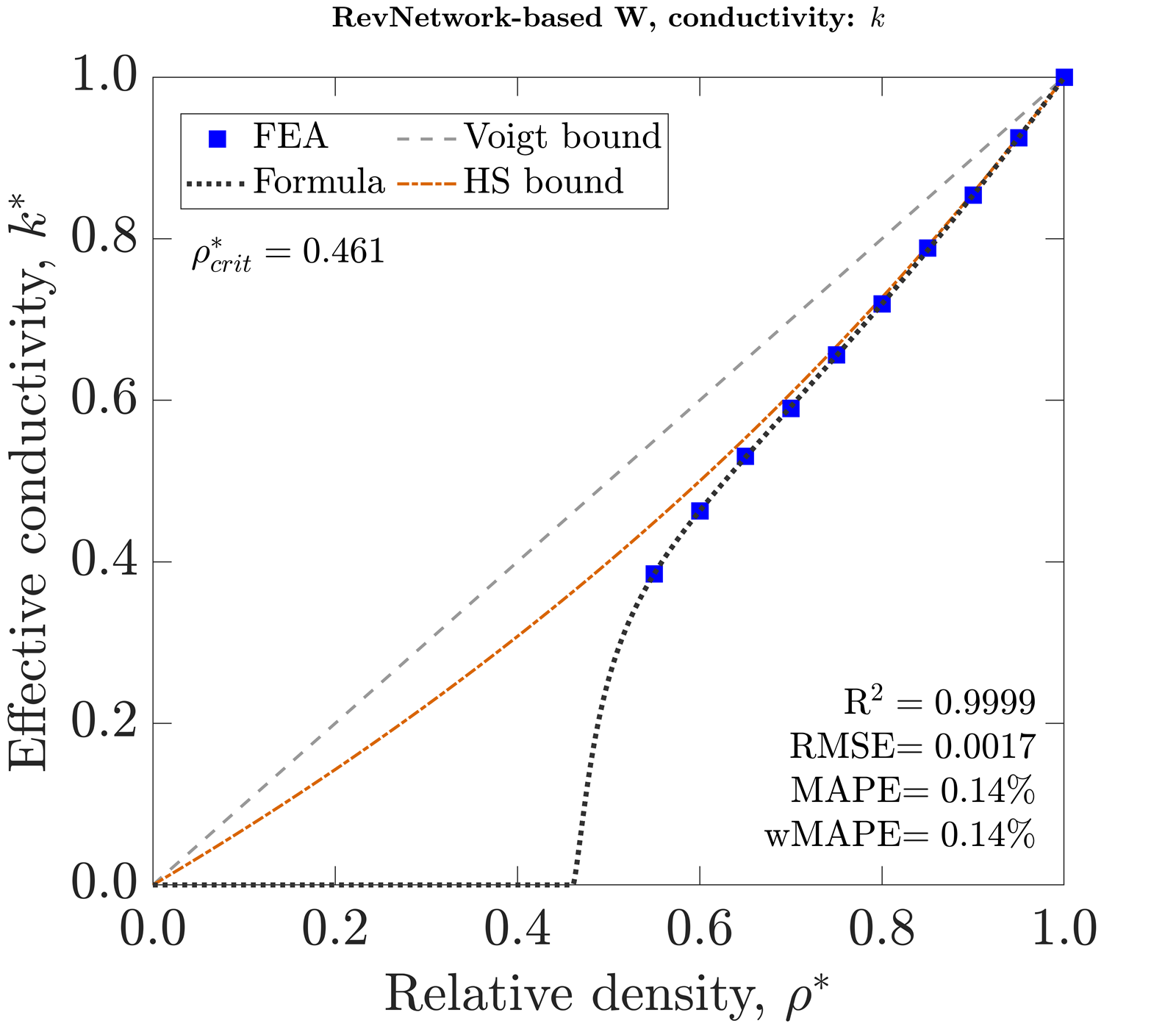} \\
    \appxlab{(17) F}
      & \includegraphics[trim=0.1cm 0.1cm 1.1cm 0.8cm, clip=true, width=0.155\linewidth]{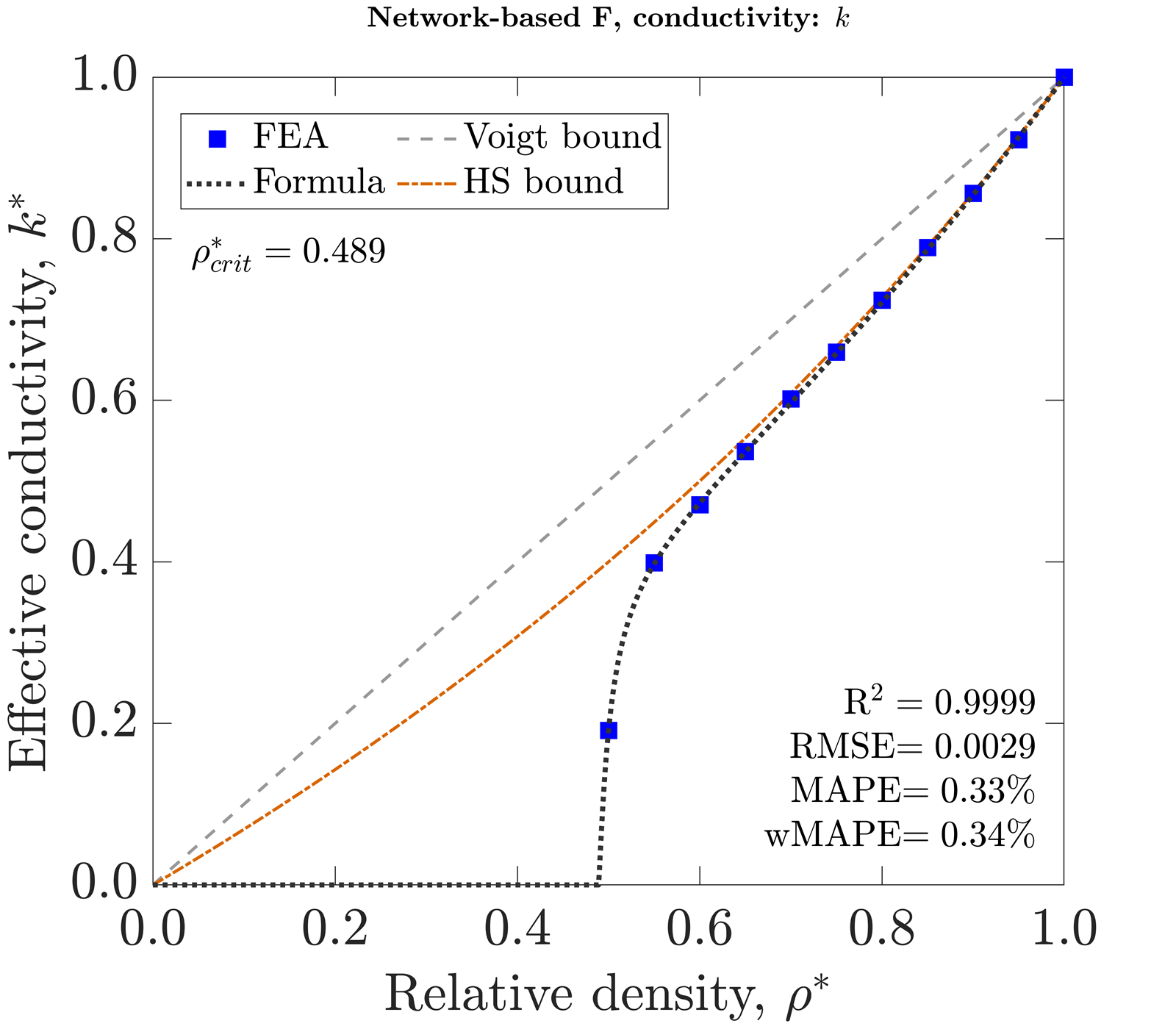}
      & \includegraphics[trim=0.1cm 0.1cm 1.1cm 0.8cm, clip=true, width=0.155\linewidth]{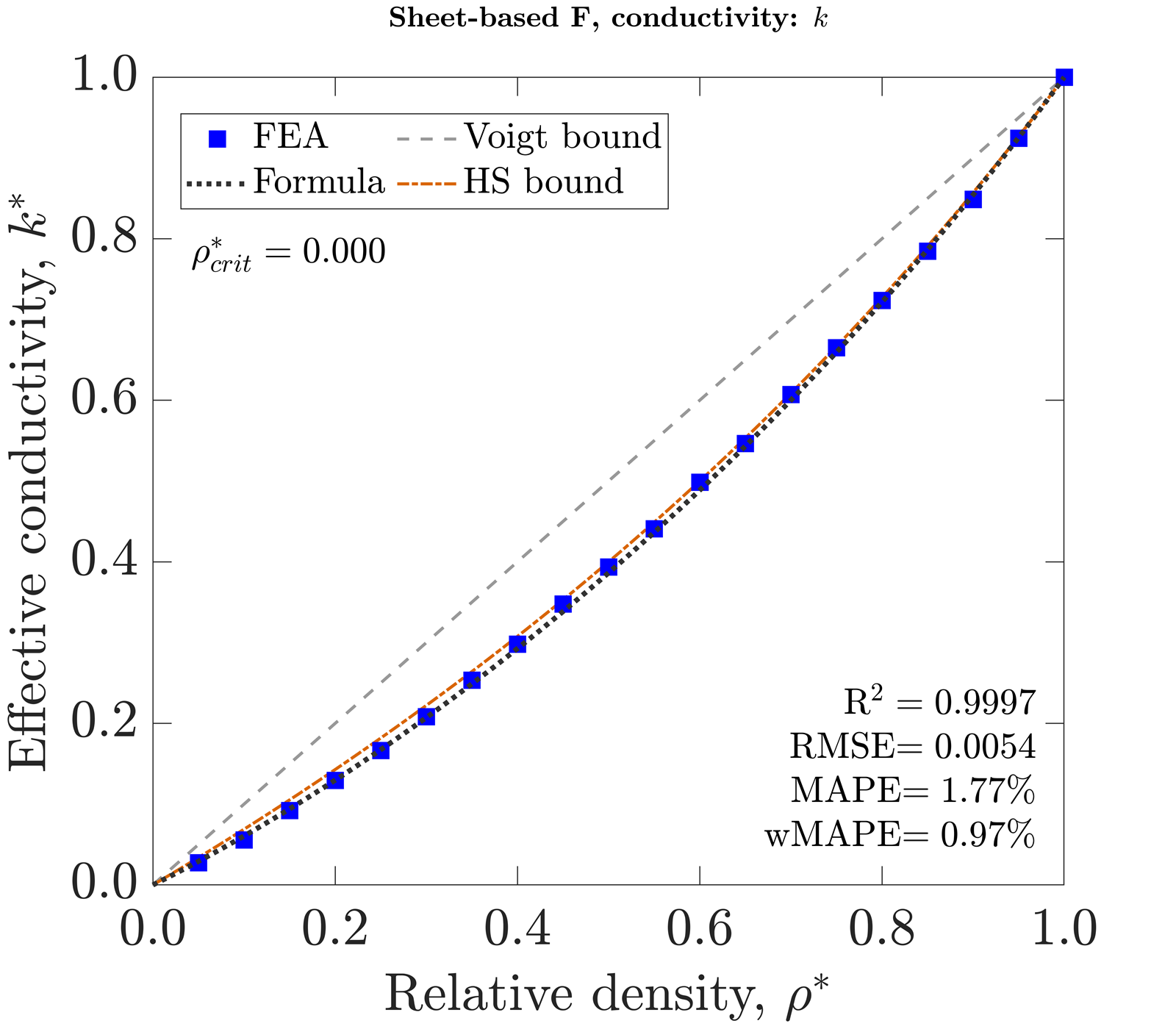}
      & \includegraphics[trim=0.1cm 0.1cm 1.1cm 0.8cm, clip=true, width=0.155\linewidth]{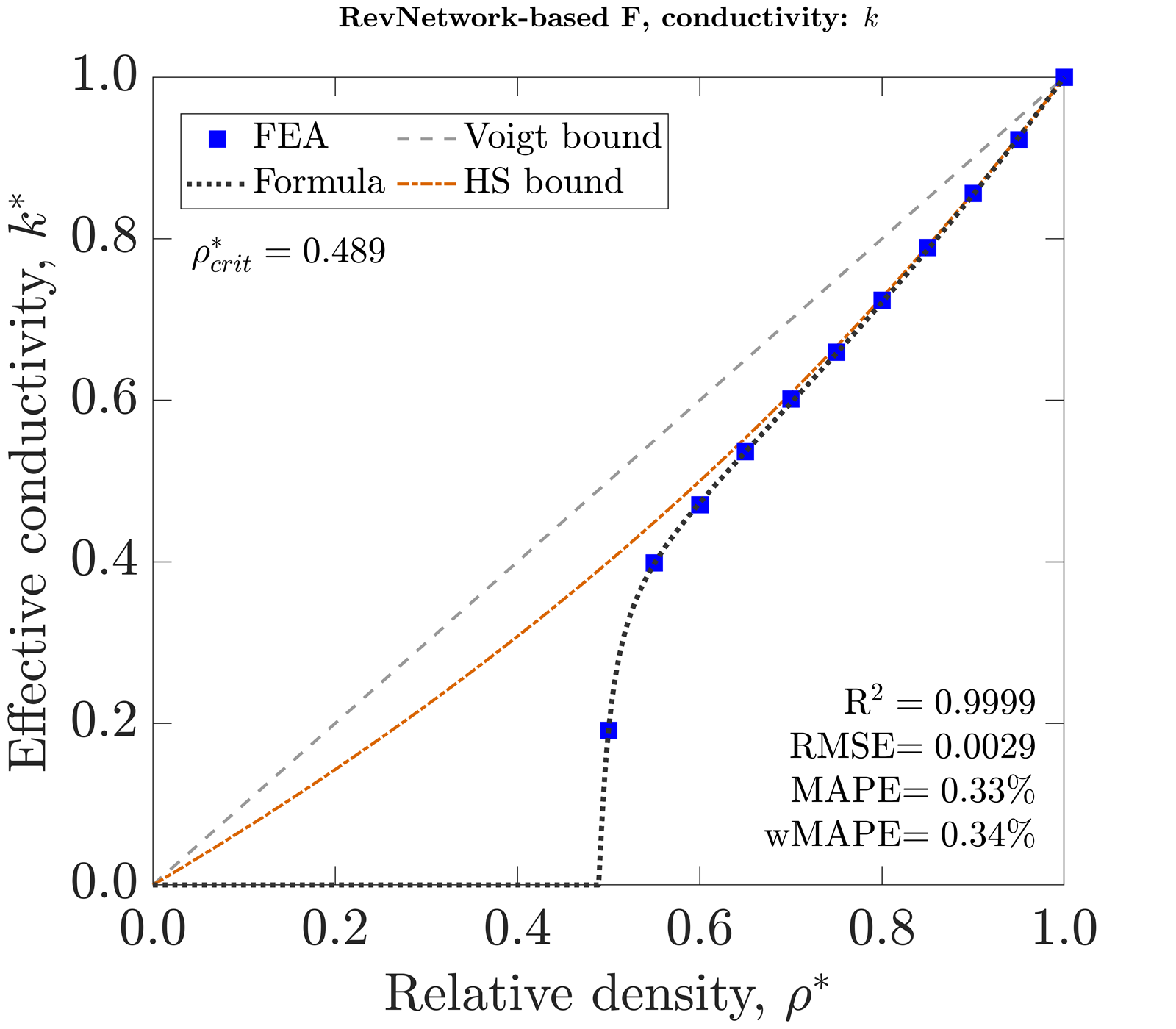} & \appxlab{(18) C(D)}
      & \includegraphics[trim=0.1cm 0.1cm 1.1cm 0.8cm, clip=true, width=0.155\linewidth]{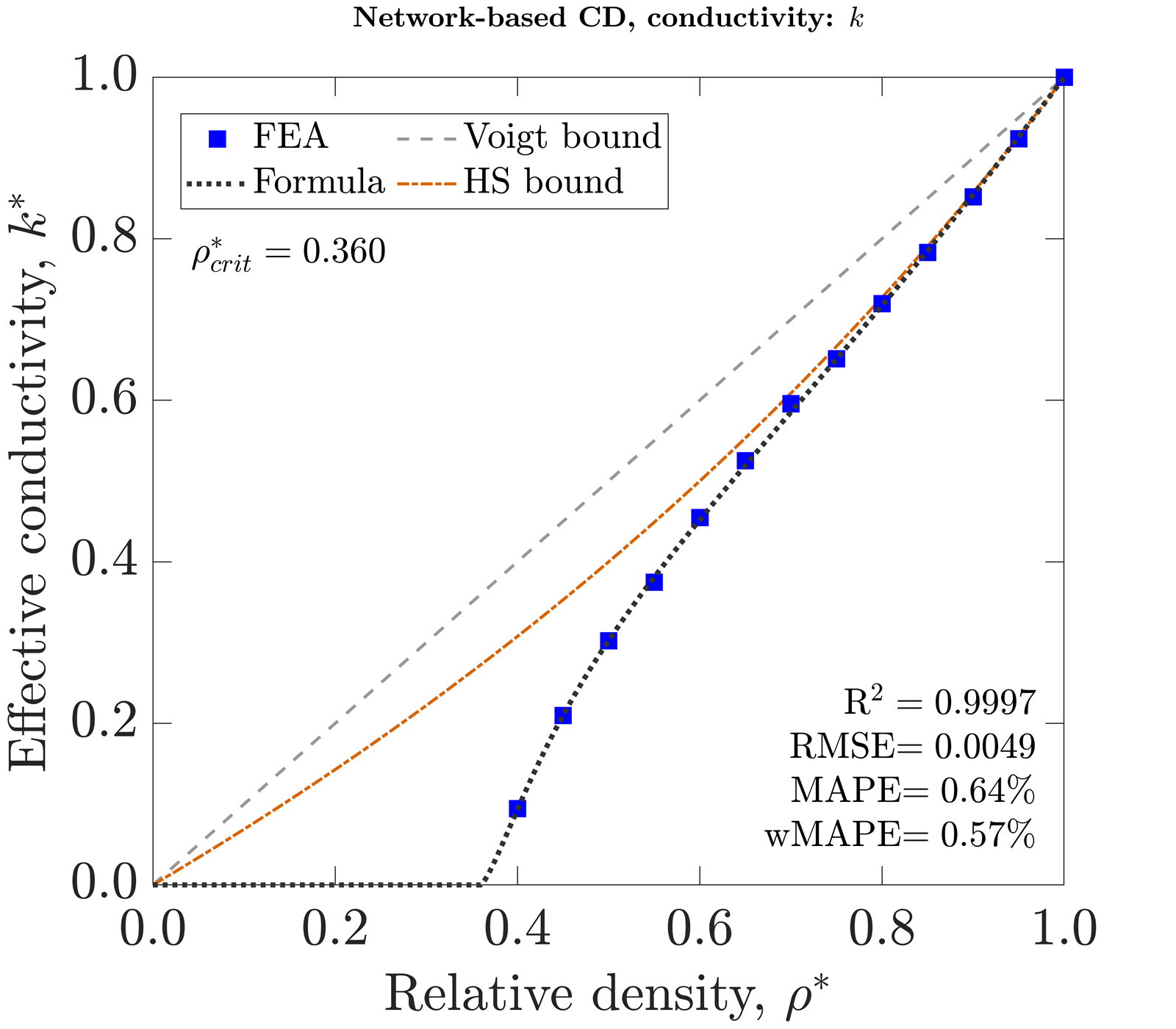}
      & \includegraphics[trim=0.1cm 0.1cm 1.1cm 0.8cm, clip=true, width=0.155\linewidth]{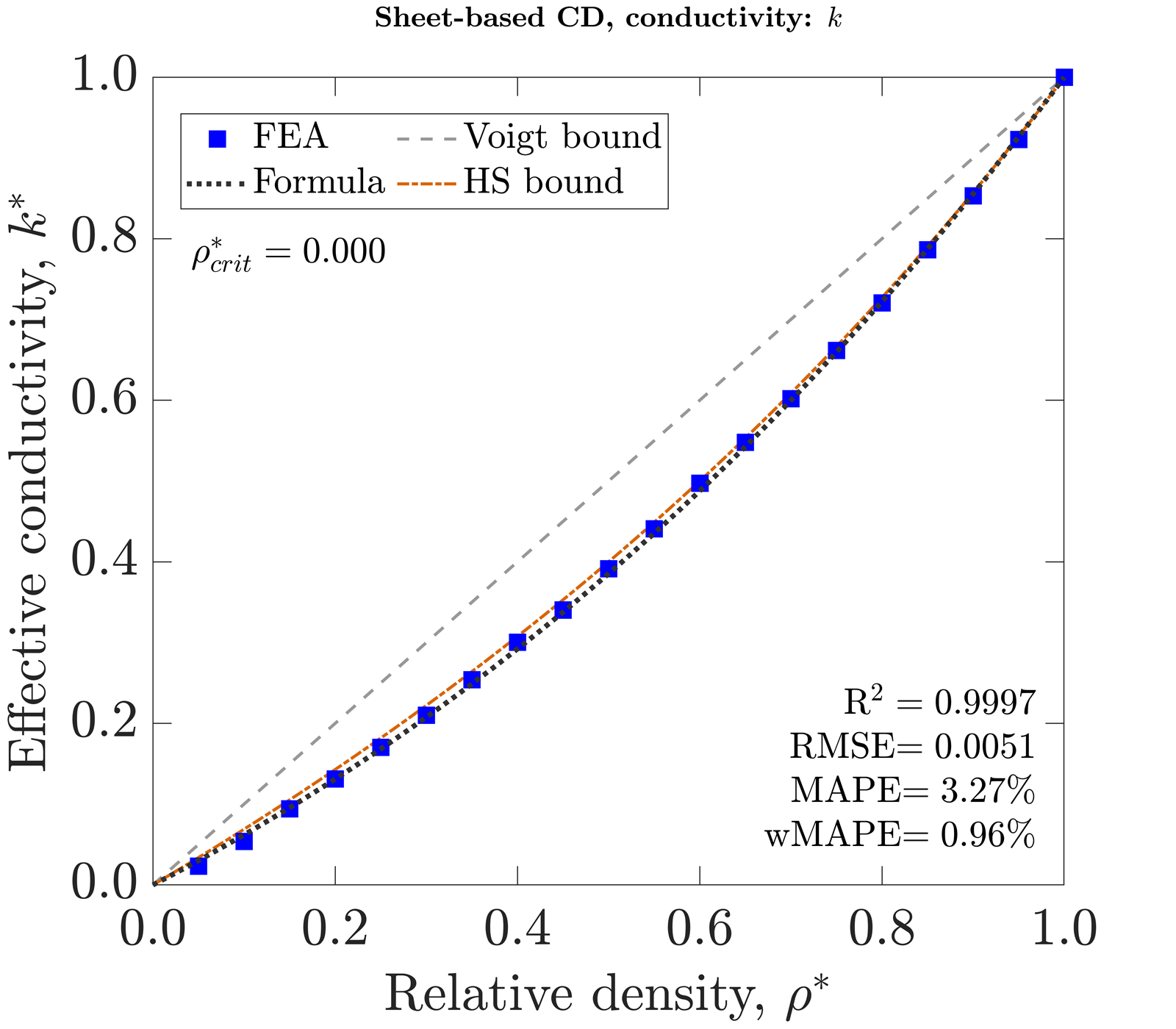}
      & \includegraphics[trim=0.1cm 0.1cm 1.1cm 0.8cm, clip=true, width=0.155\linewidth]{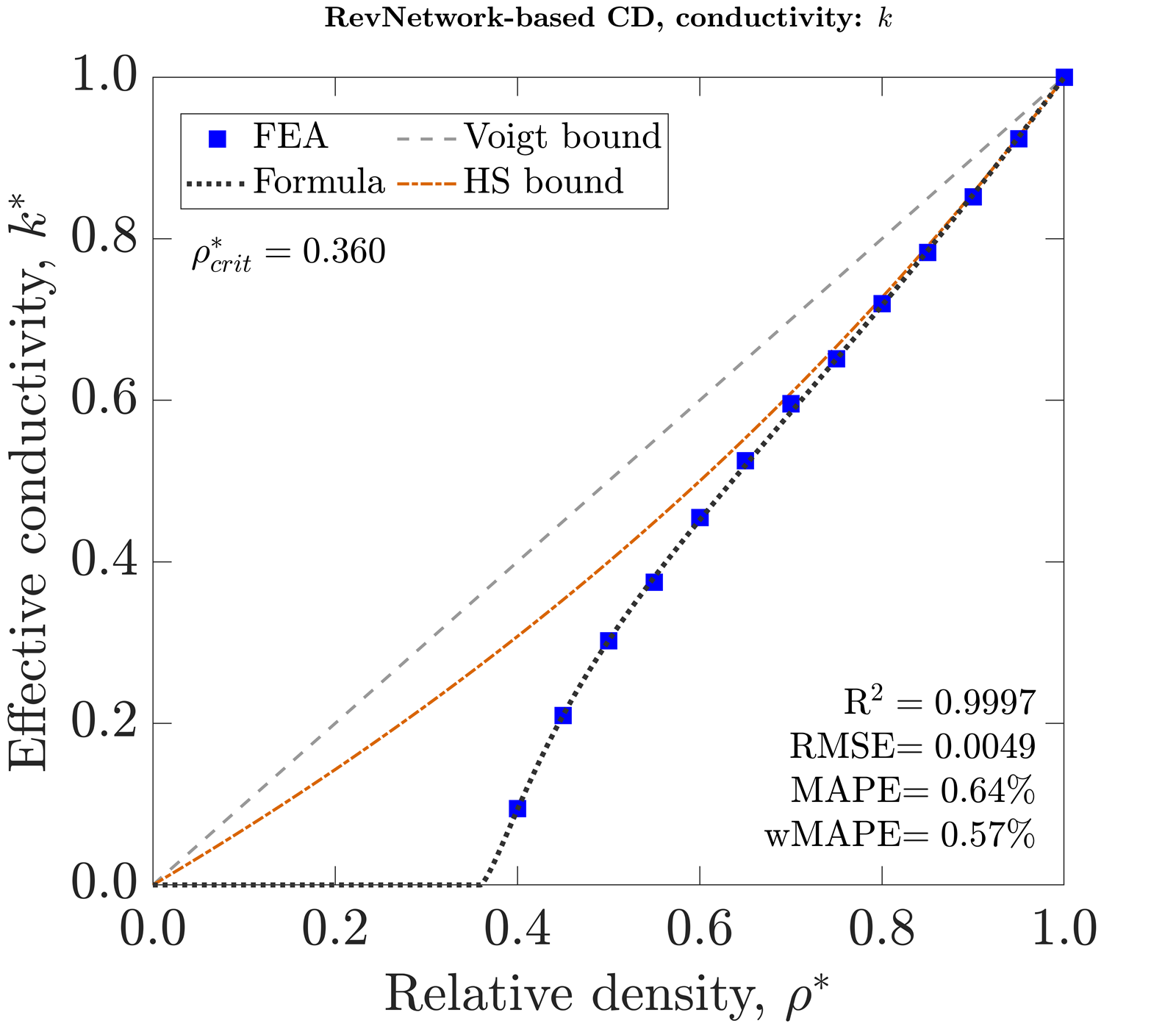} \\
    \appxlab{(19) C(G)}
      & \includegraphics[trim=0.1cm 0.1cm 1.1cm 0.8cm, clip=true, width=0.155\linewidth]{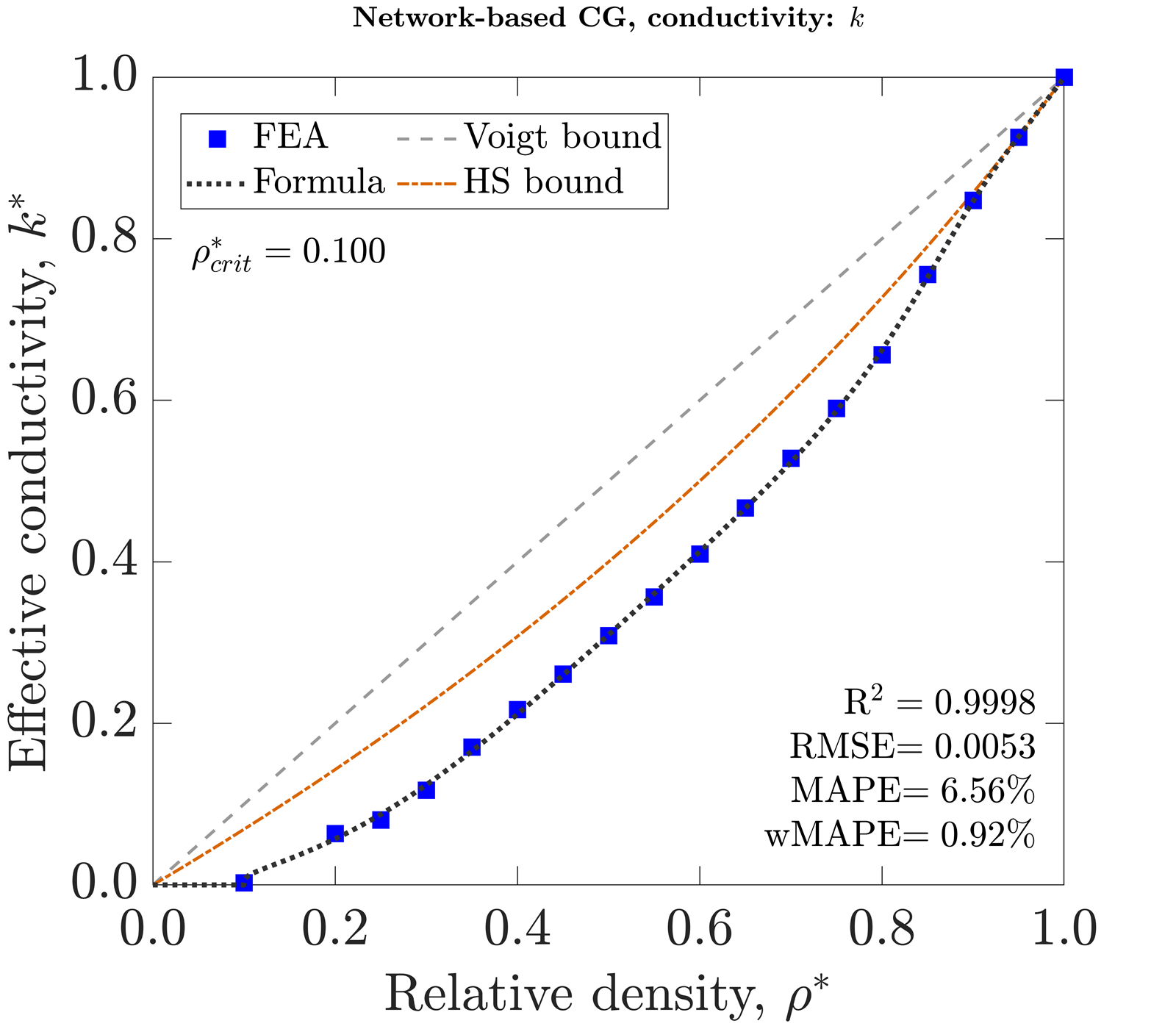}
      & \includegraphics[trim=0.1cm 0.1cm 1.1cm 0.8cm, clip=true, width=0.155\linewidth]{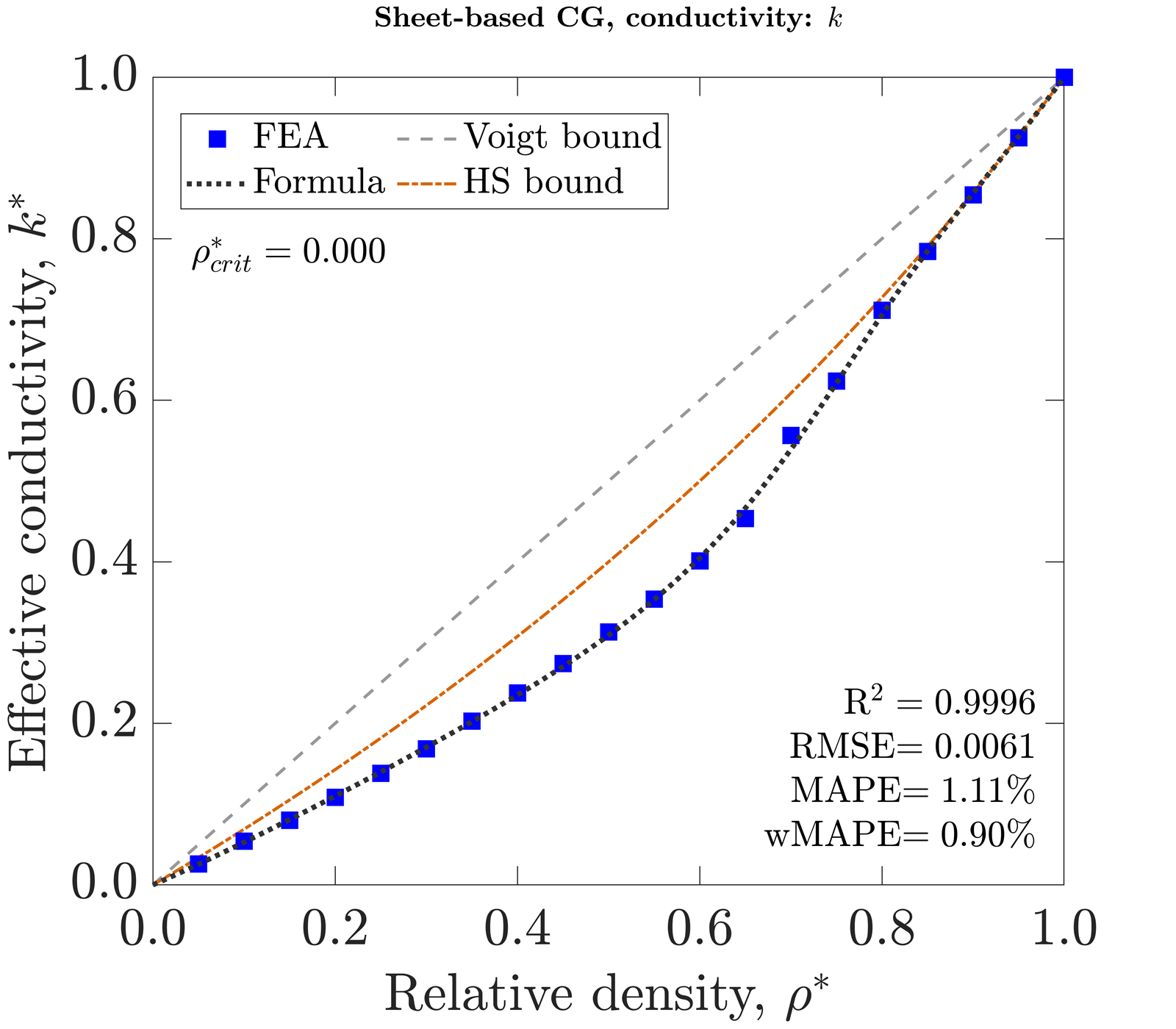}
      & \includegraphics[trim=0.1cm 0.1cm 1.1cm 0.8cm, clip=true, width=0.155\linewidth]{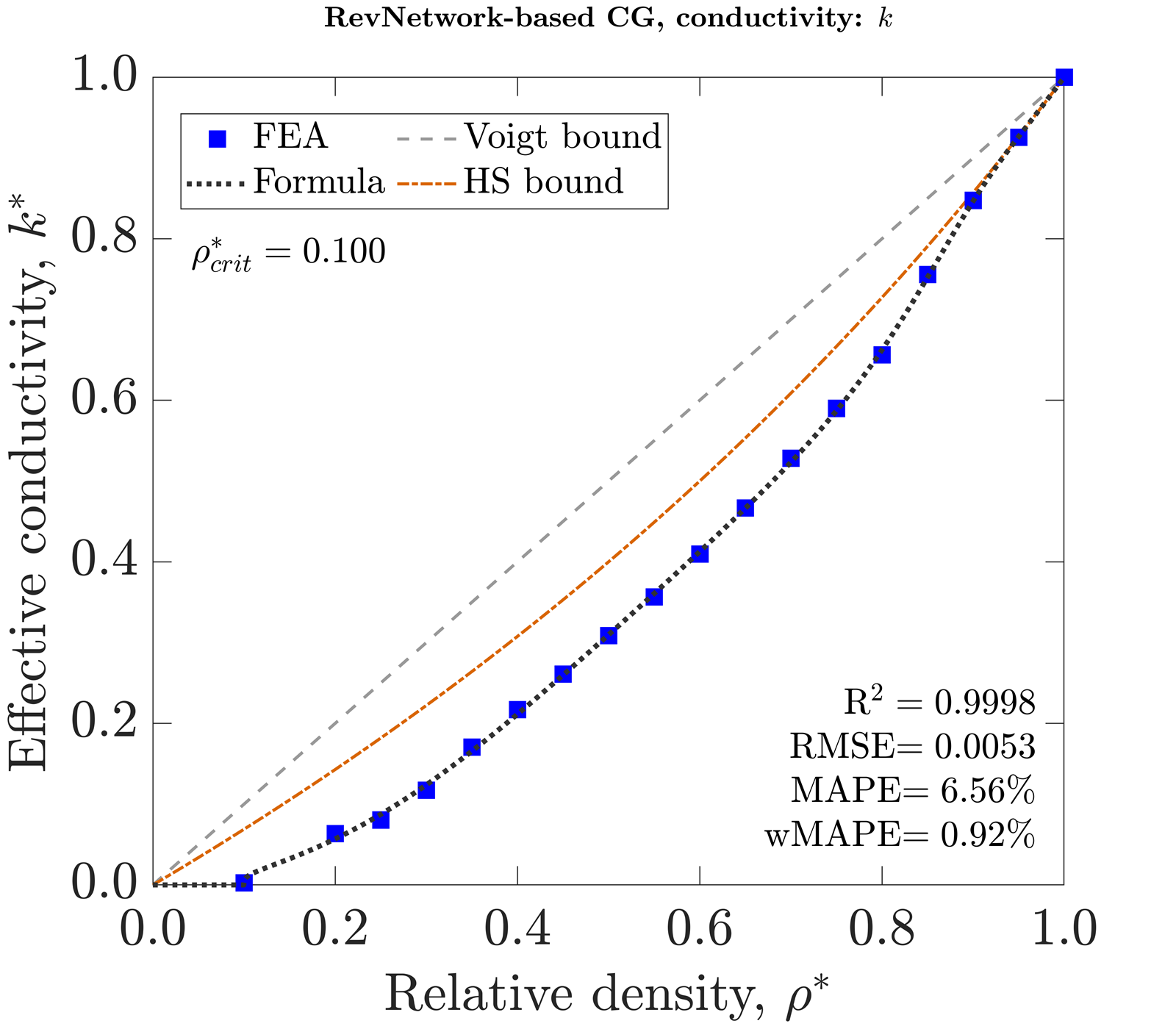} & \appxlab{(20) C(I$_2$-Y**)}
      & \includegraphics[trim=0.1cm 0.1cm 1.1cm 0.8cm, clip=true, width=0.155\linewidth]{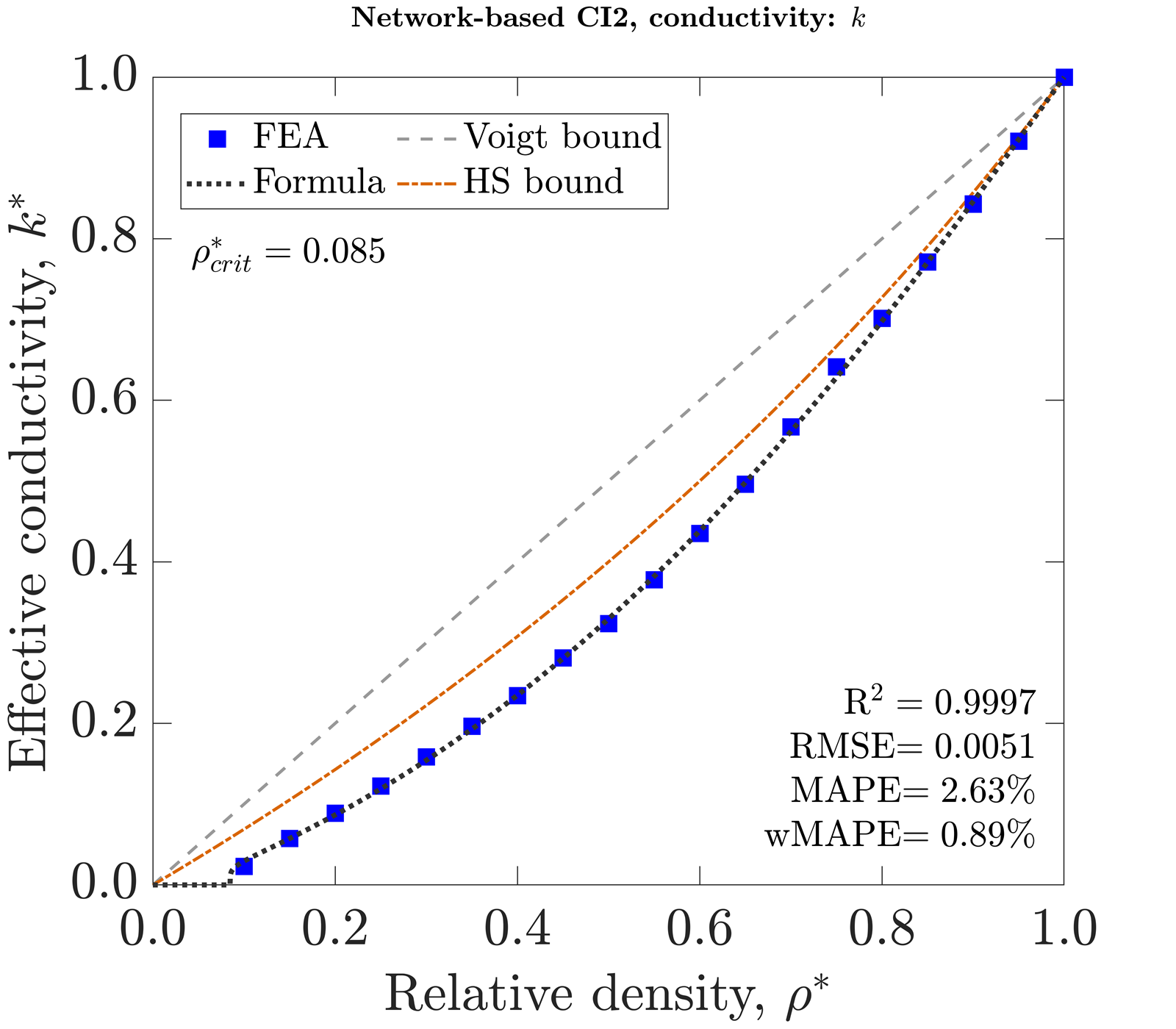}
      & \includegraphics[trim=0.1cm 0.1cm 1.1cm 0.8cm, clip=true, width=0.155\linewidth]{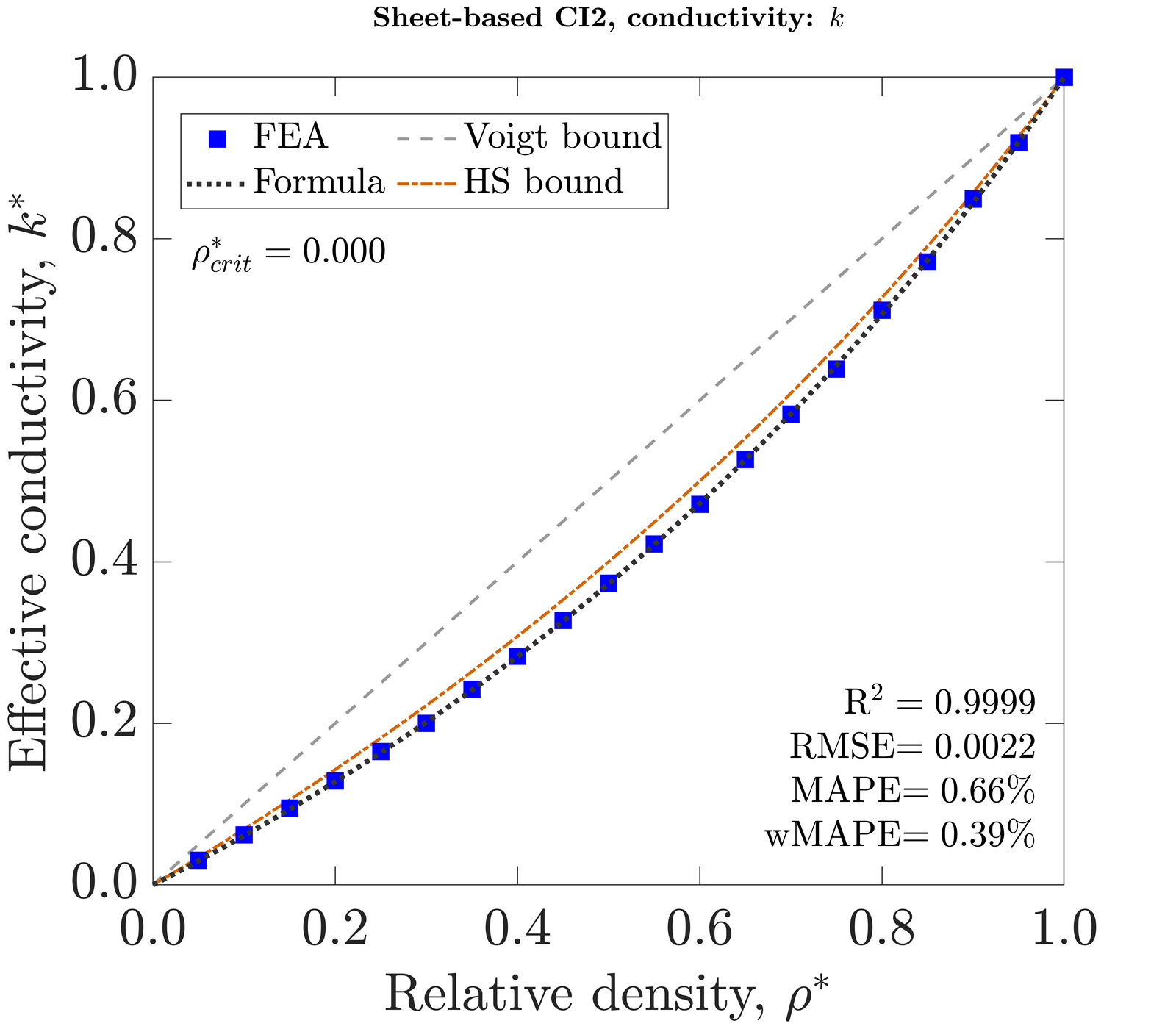}
      & \includegraphics[trim=0.1cm 0.1cm 1.1cm 0.8cm, clip=true, width=0.155\linewidth]{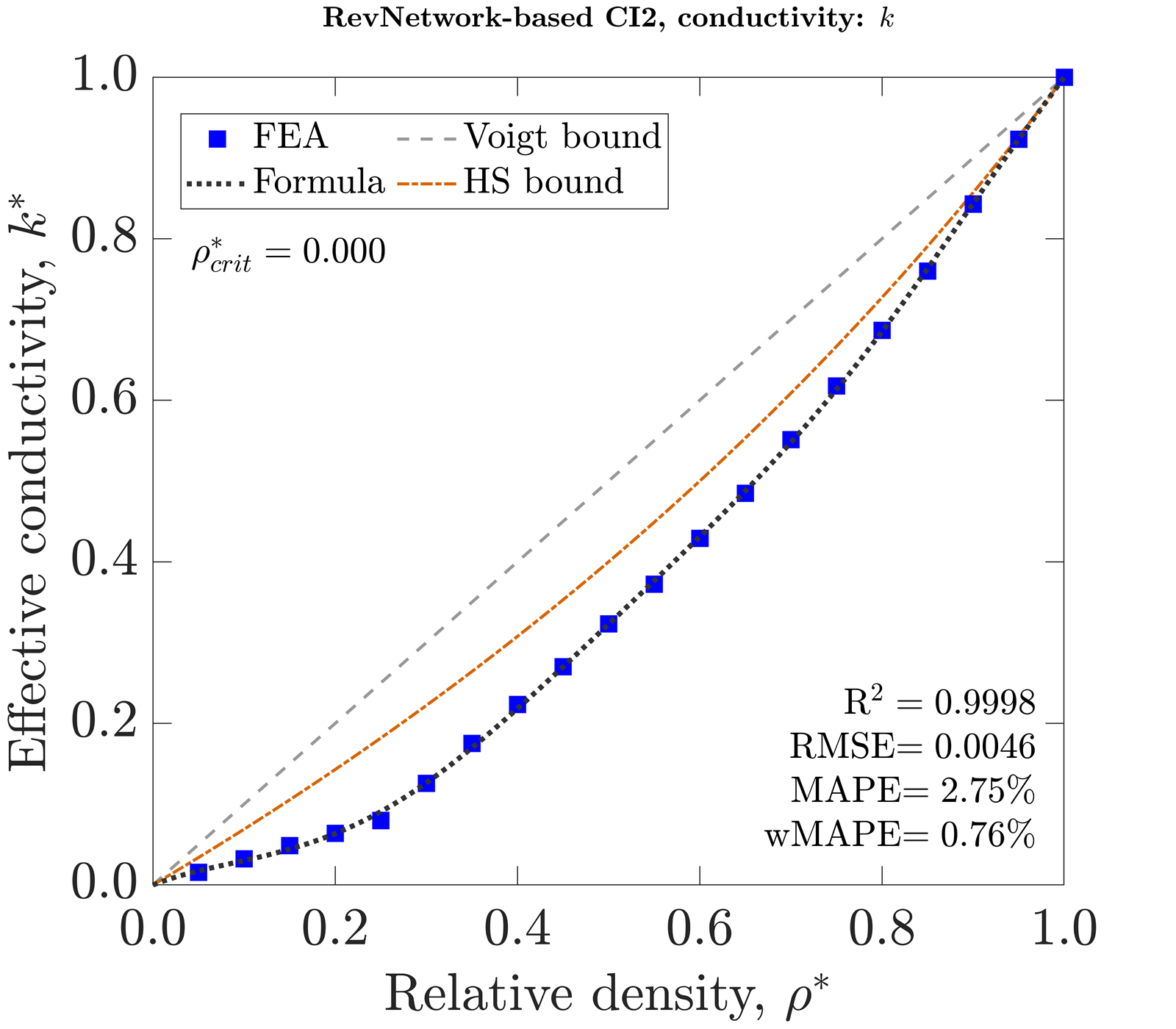} \\
    \end{tabular}
    \caption{Normalized effective conductivity $k^*$ versus relative density $\rho^*$ of the Network (left), Sheet (centre) and Reverse-network (right) lattices of TPMS types 15--20: FEA results of Step 1 (markers), formula of Step 2 (\Cref{eq: k*}, dotted lines) and the Voigt and HS upper bounds. FEA points below $\rho^*_{crit}$, where $k^* = 0$, are not shown.}
    \label{fig:appx_homo_3}
\end{figure}

\begin{figure}[p]
    \centering
    \setlength{\tabcolsep}{0.6pt}
    \begin{tabular}{@{}cccc@{\hspace{2.5mm}}cccc@{}}
     & \appxhead Network & \appxhead Sheet & \appxhead Reverse-network & & \appxhead Network & \appxhead Sheet & \appxhead Reverse-network \\
    \appxlab{(21) C($\pm$Y)}
      & \includegraphics[trim=0.1cm 0.1cm 1.1cm 0.8cm, clip=true, width=0.155\linewidth]{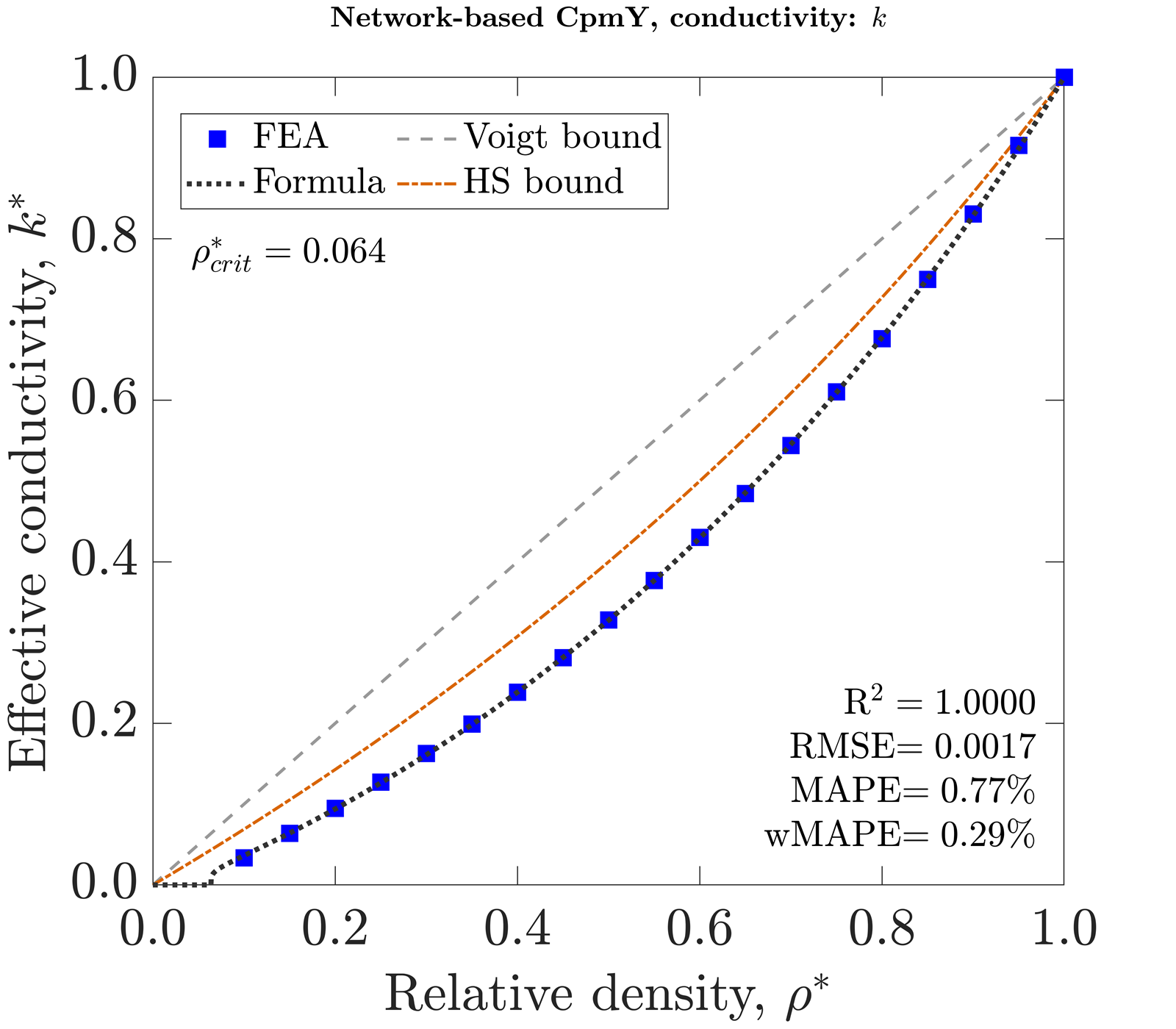}
      & \includegraphics[trim=0.1cm 0.1cm 1.1cm 0.8cm, clip=true, width=0.155\linewidth]{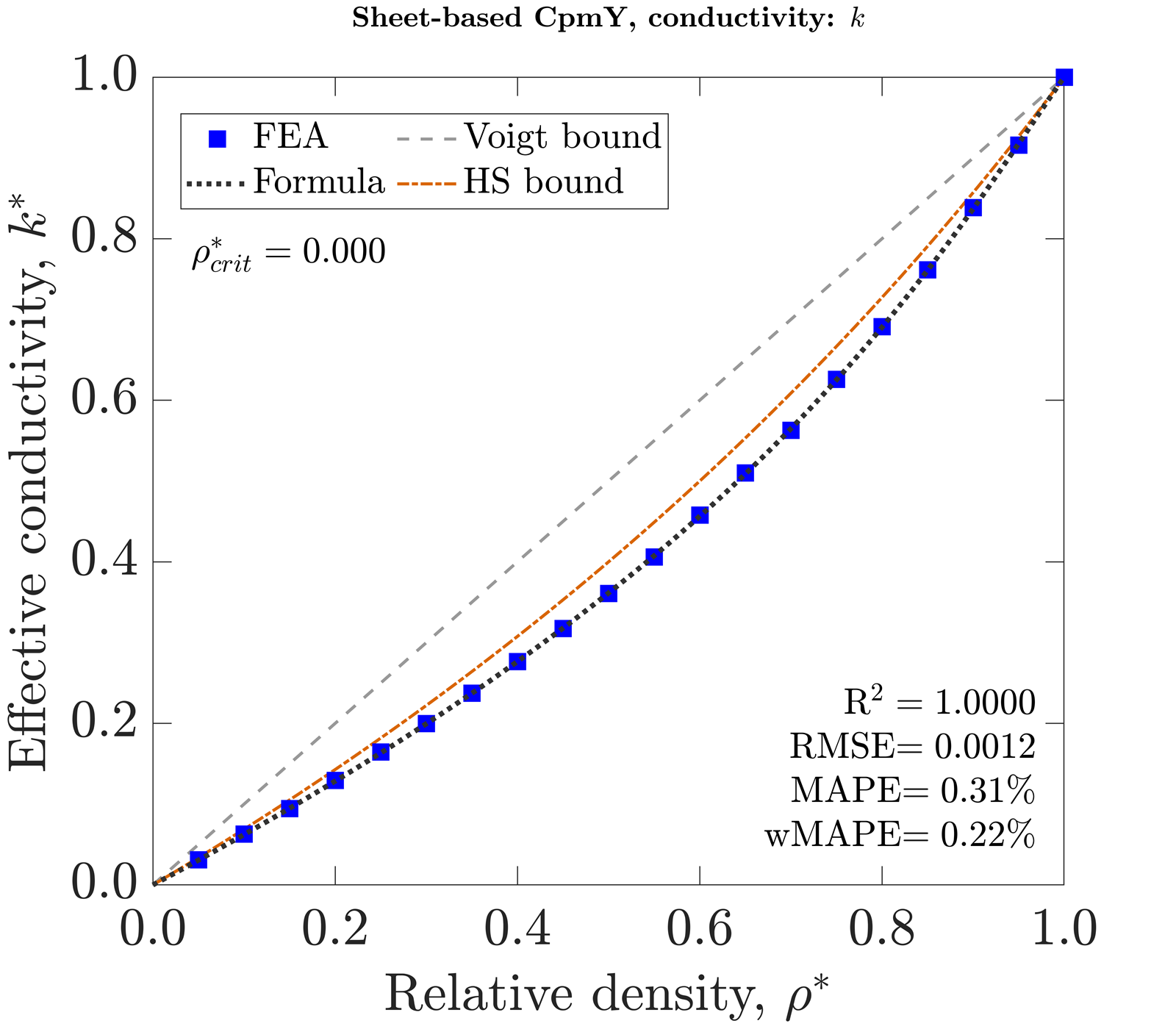}
      & \includegraphics[trim=0.1cm 0.1cm 1.1cm 0.8cm, clip=true, width=0.155\linewidth]{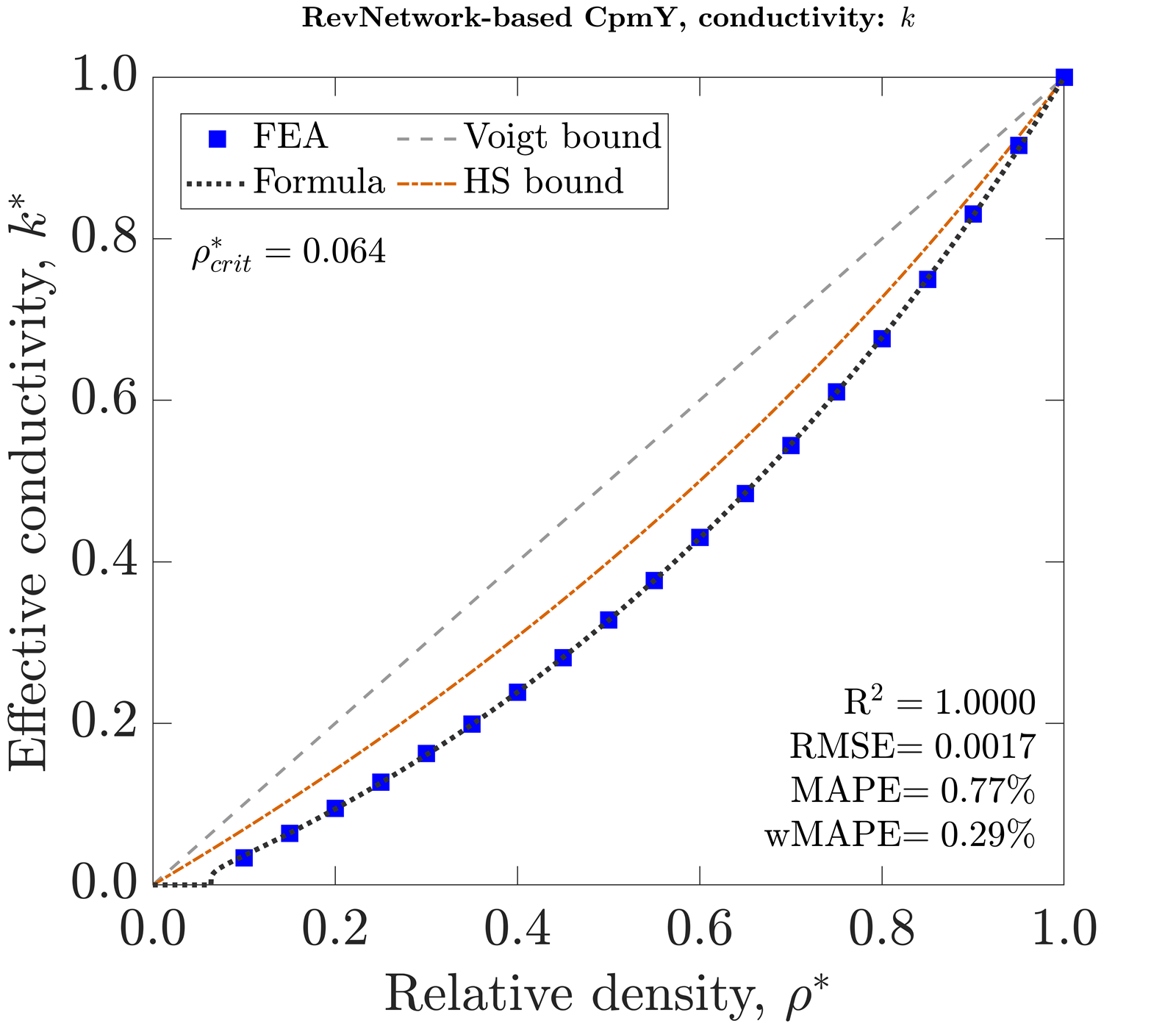} & \appxlab{(22) G$'$}
      & \includegraphics[trim=0.1cm 0.1cm 1.1cm 0.8cm, clip=true, width=0.155\linewidth]{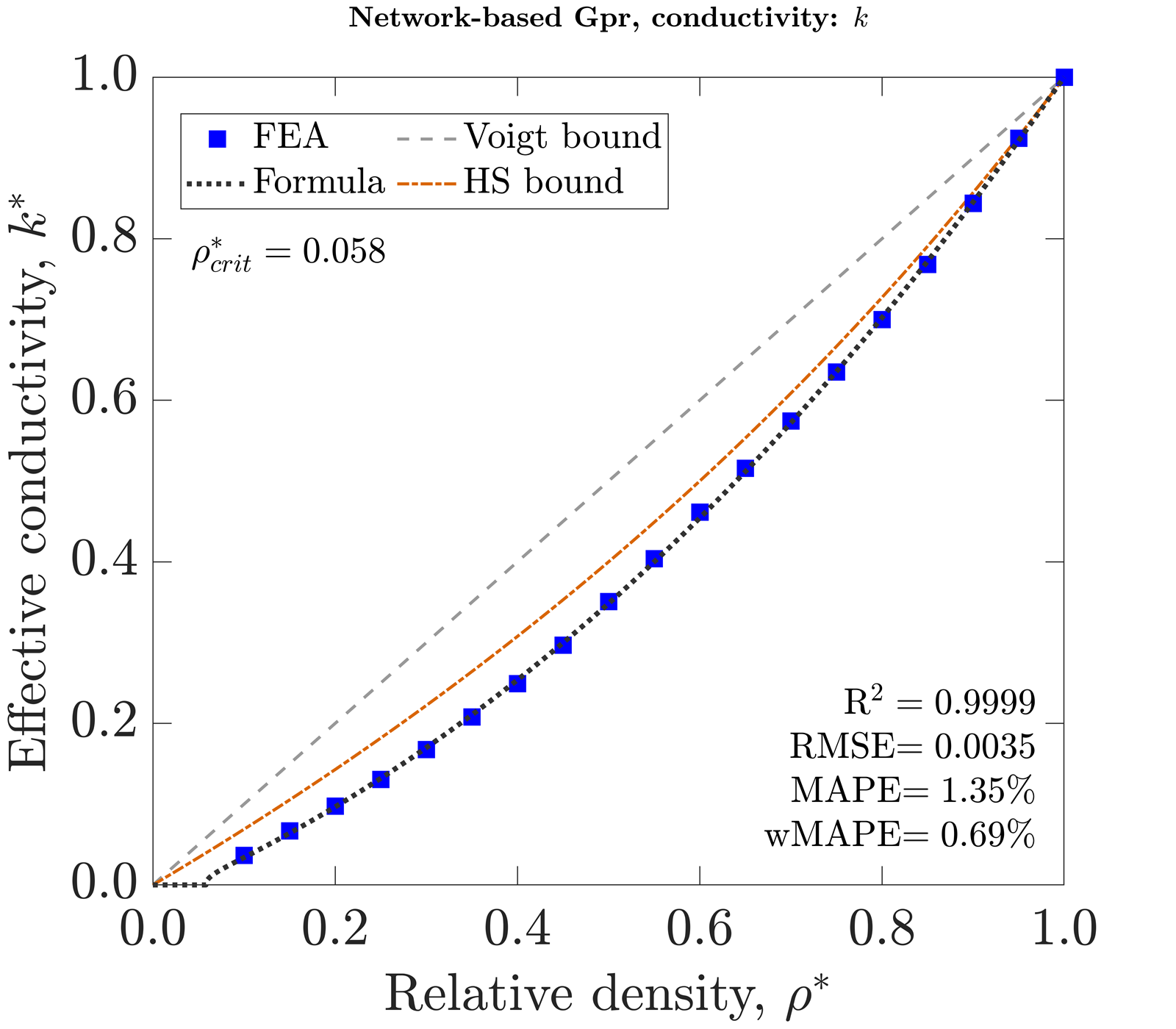}
      & \includegraphics[trim=0.1cm 0.1cm 1.1cm 0.8cm, clip=true, width=0.155\linewidth]{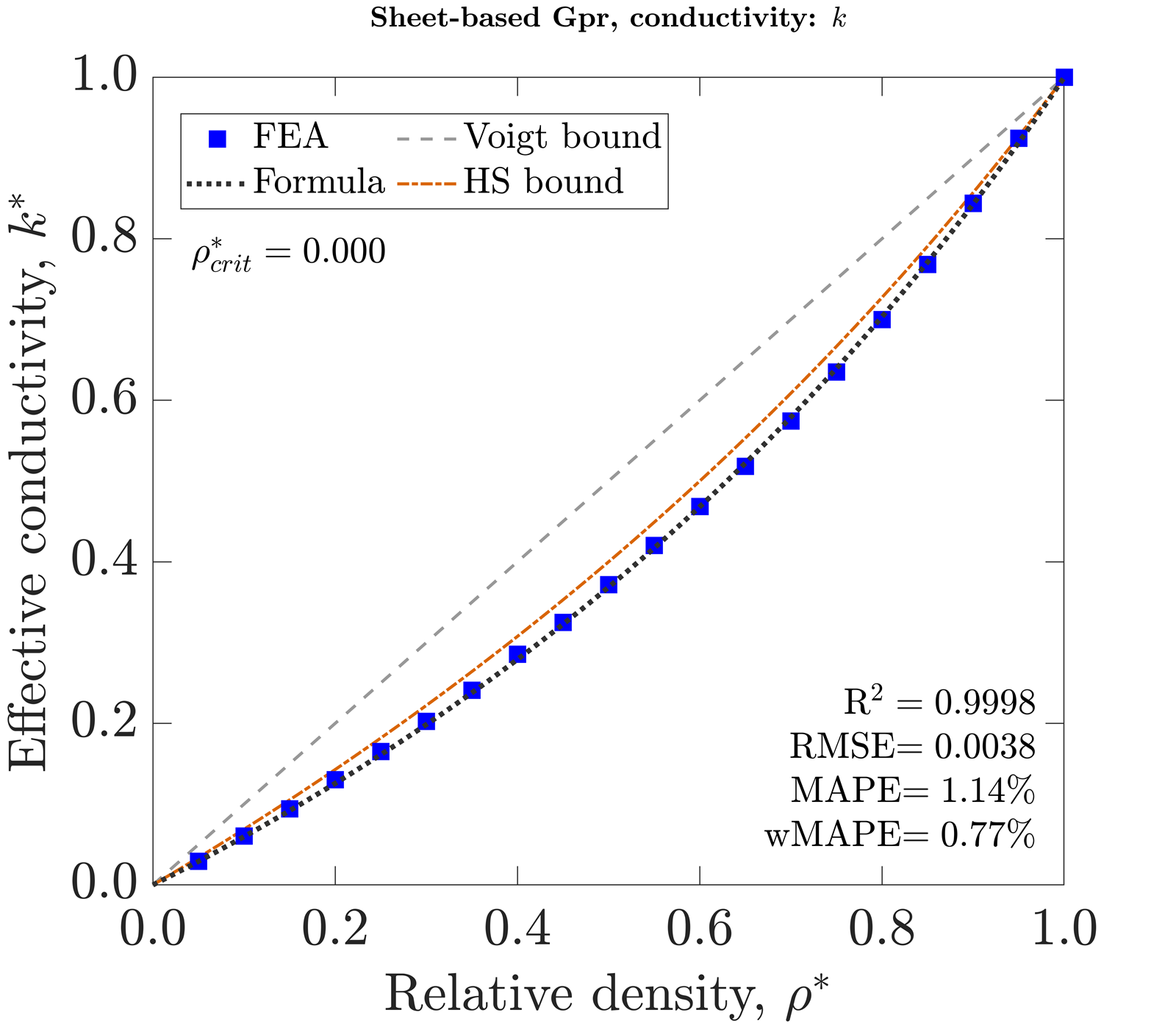}
      & \includegraphics[trim=0.1cm 0.1cm 1.1cm 0.8cm, clip=true, width=0.155\linewidth]{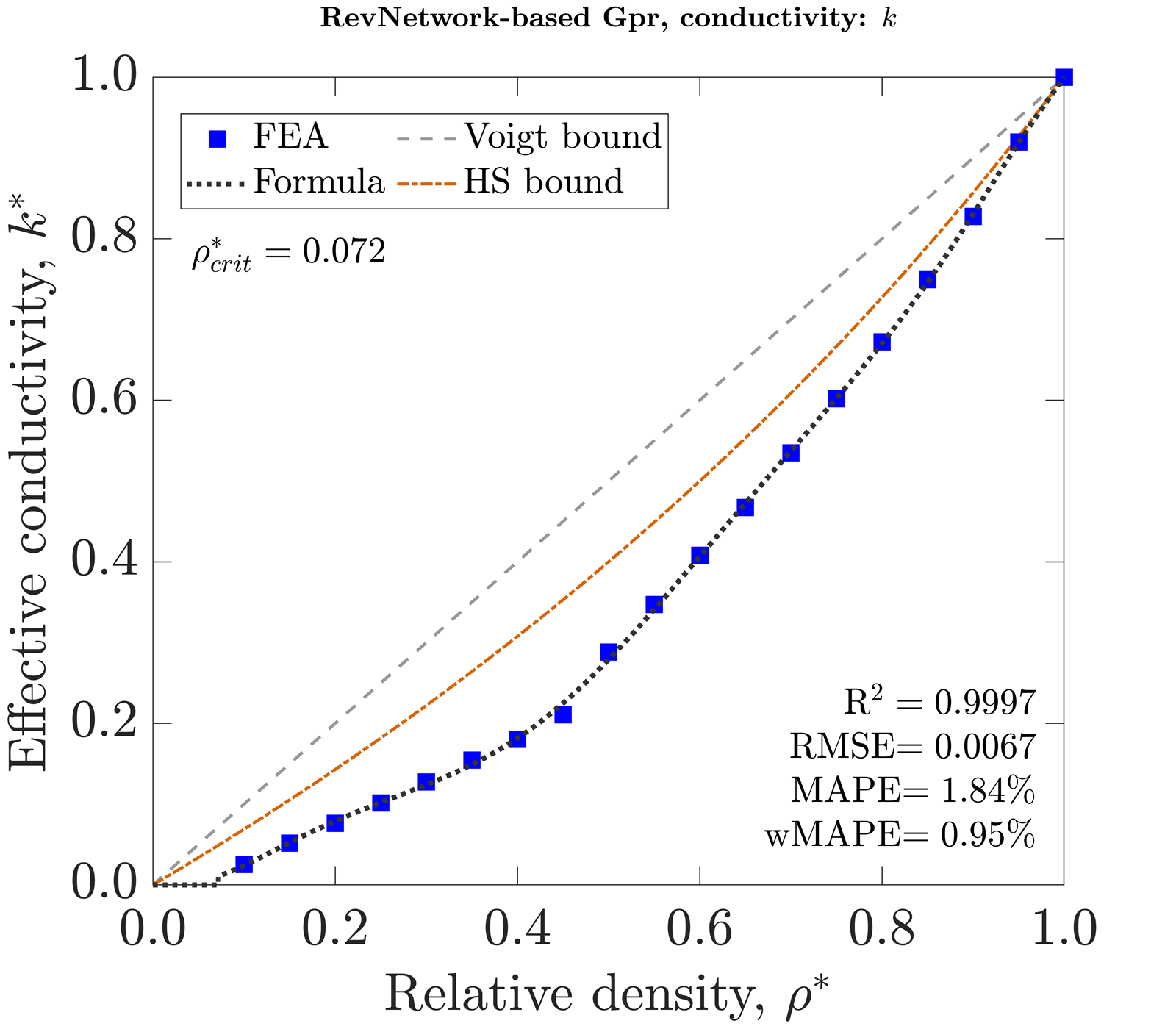} \\
    \appxlab{(23) G$'_2$}
      & \includegraphics[trim=0.1cm 0.1cm 1.1cm 0.8cm, clip=true, width=0.155\linewidth]{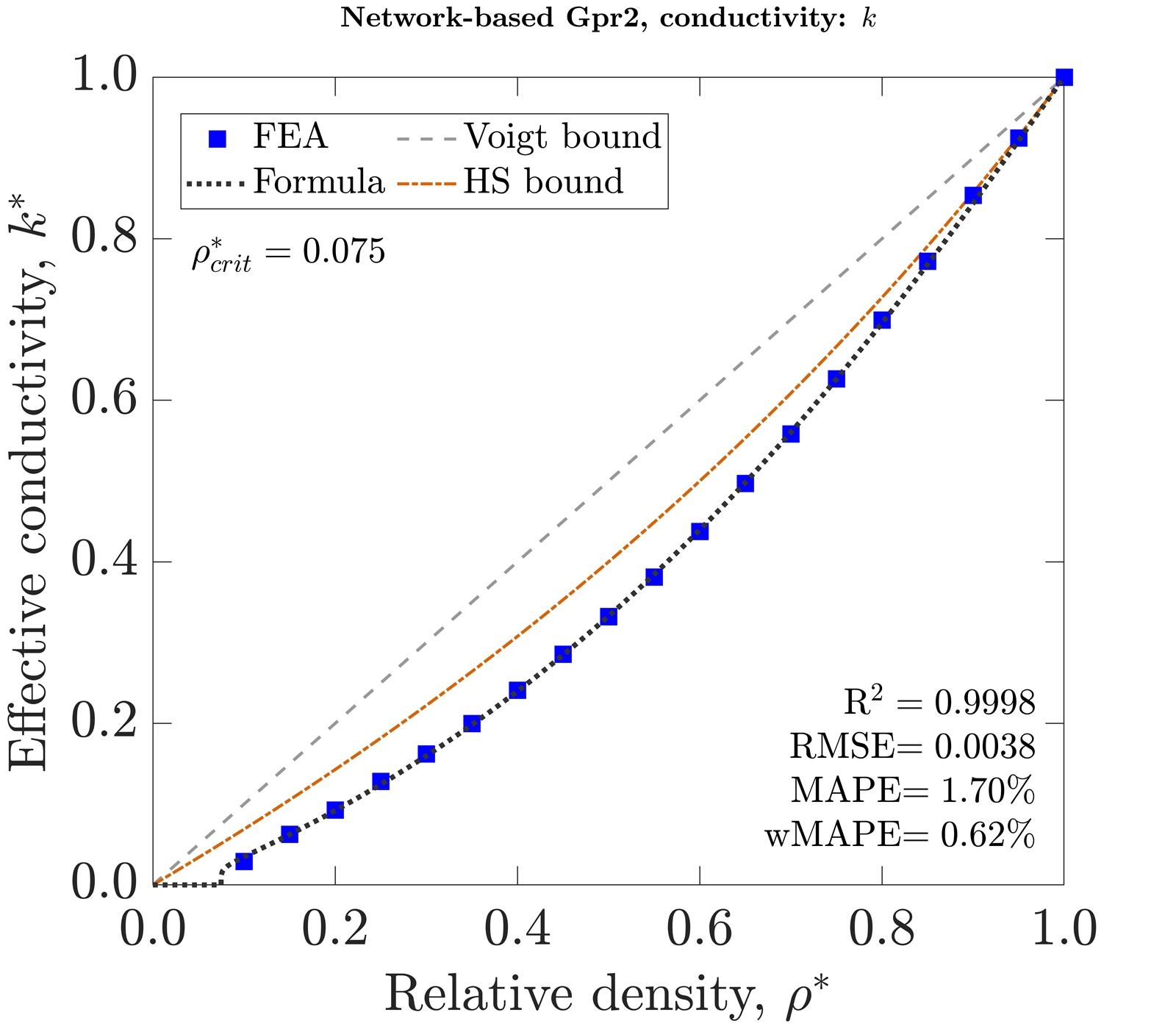}
      & \includegraphics[trim=0.1cm 0.1cm 1.1cm 0.8cm, clip=true, width=0.155\linewidth]{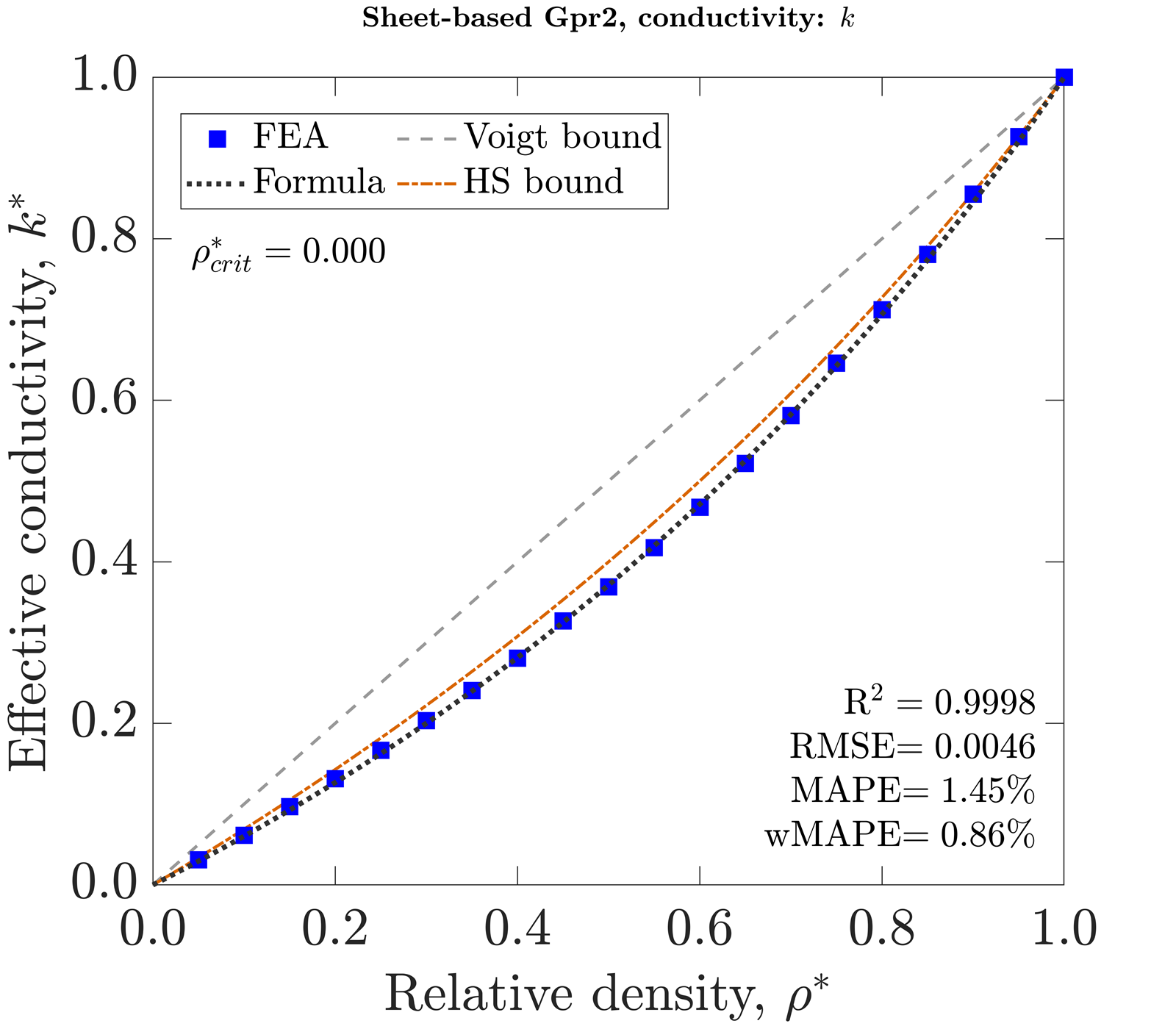}
      & \includegraphics[trim=0.1cm 0.1cm 1.1cm 0.8cm, clip=true, width=0.155\linewidth]{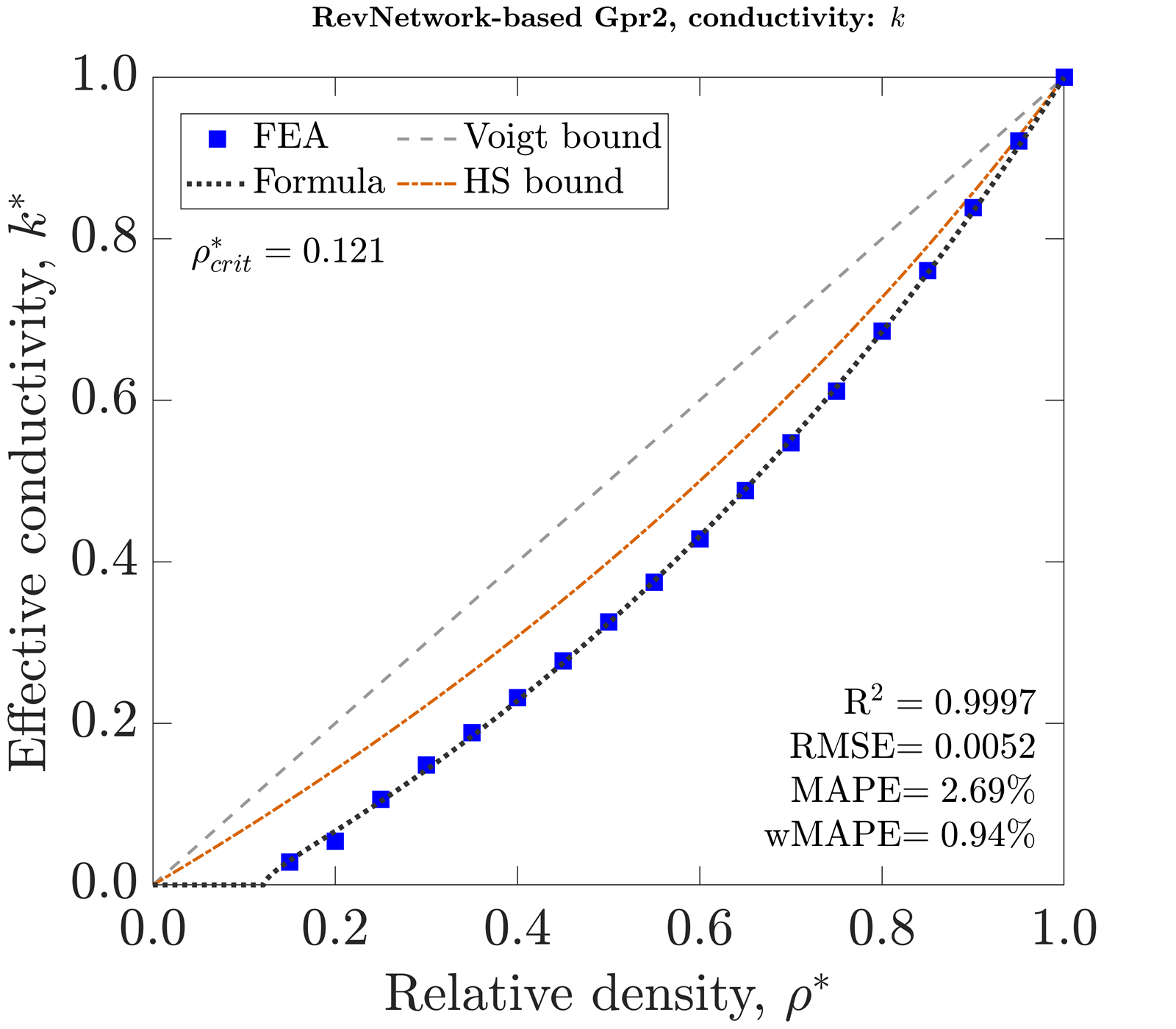} & \appxlab{(24) D$'$}
      & \includegraphics[trim=0.1cm 0.1cm 1.1cm 0.8cm, clip=true, width=0.155\linewidth]{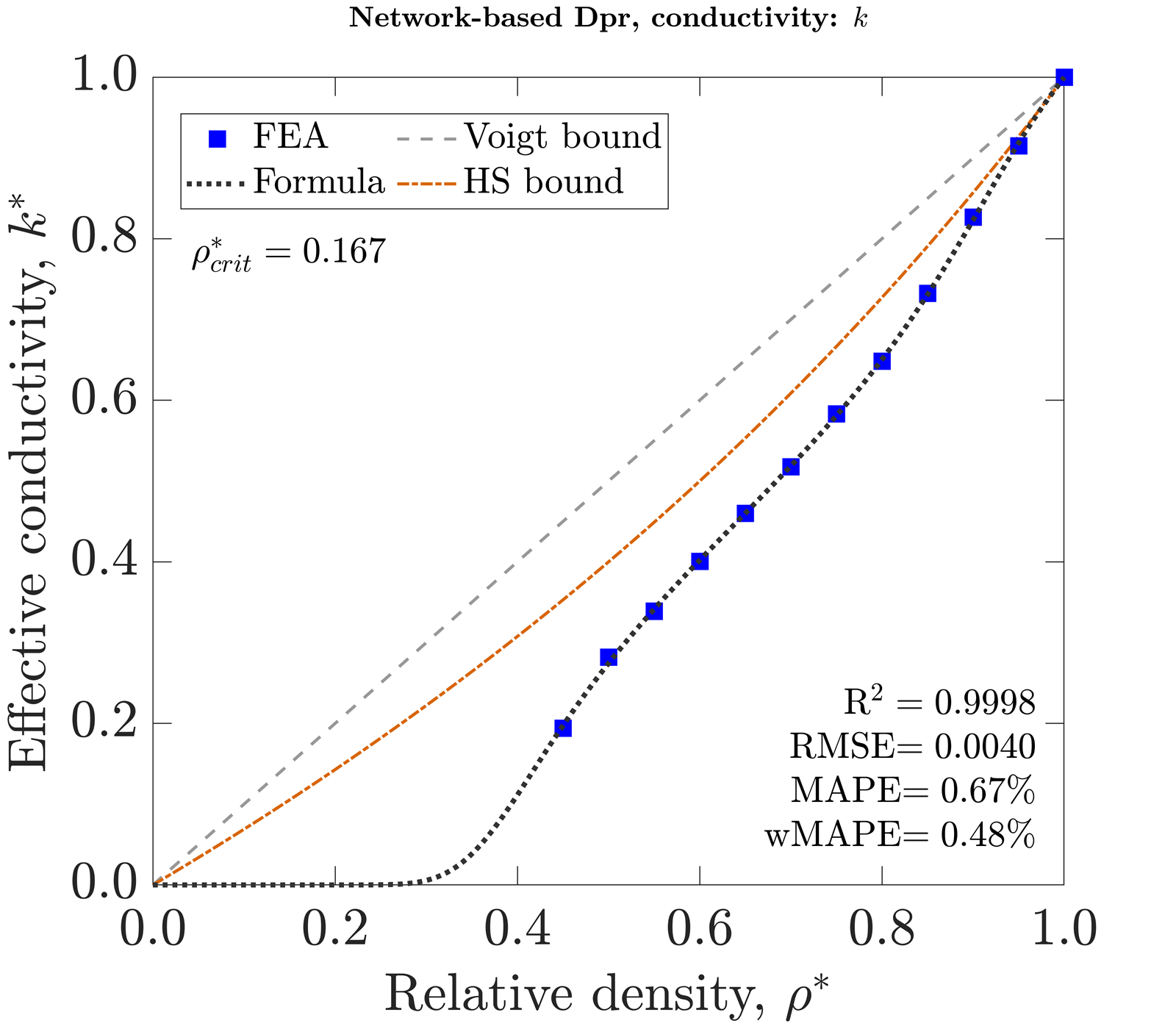}
      & \includegraphics[trim=0.1cm 0.1cm 1.1cm 0.8cm, clip=true, width=0.155\linewidth]{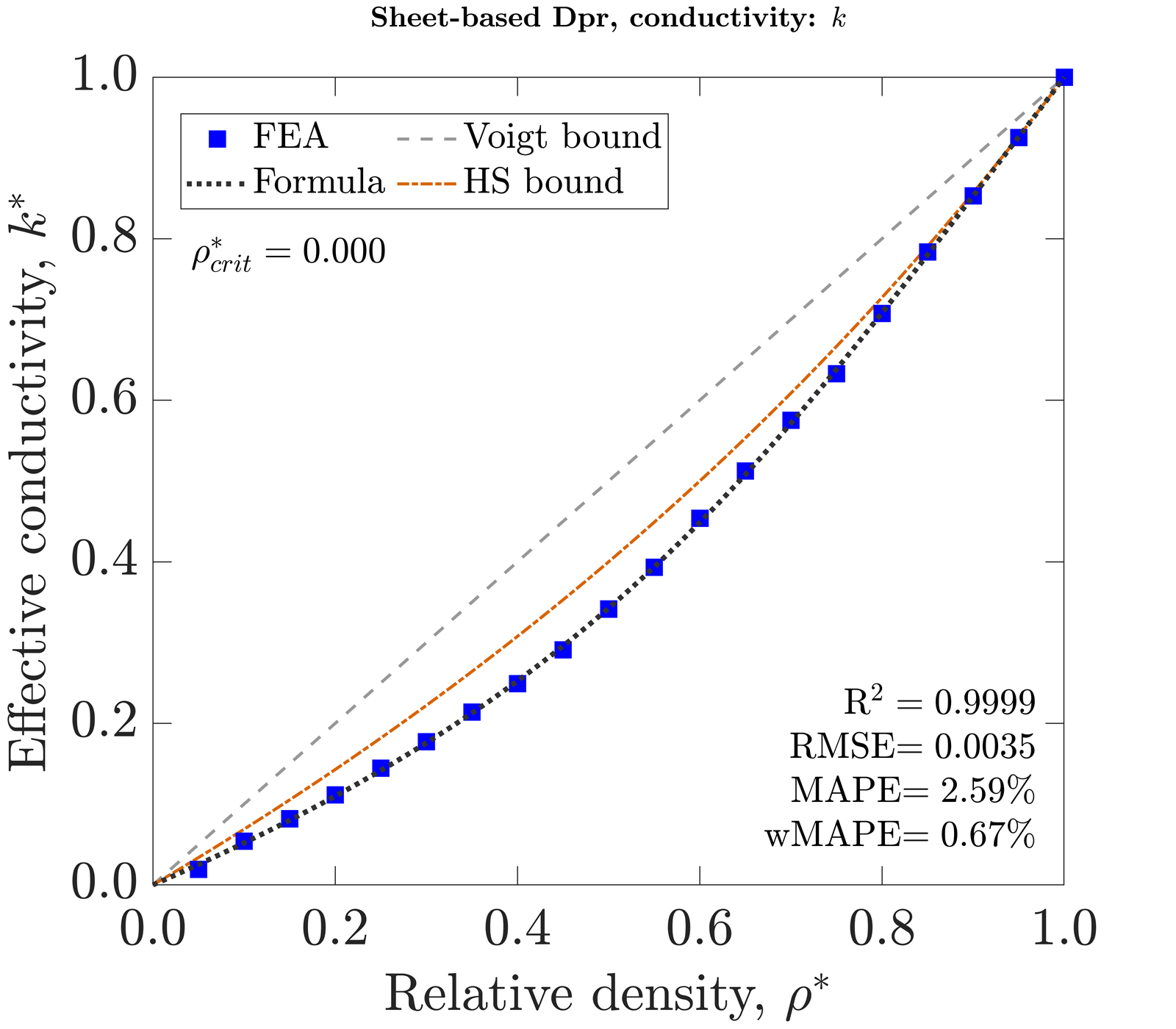}
      & \includegraphics[trim=0.1cm 0.1cm 1.1cm 0.8cm, clip=true, width=0.155\linewidth]{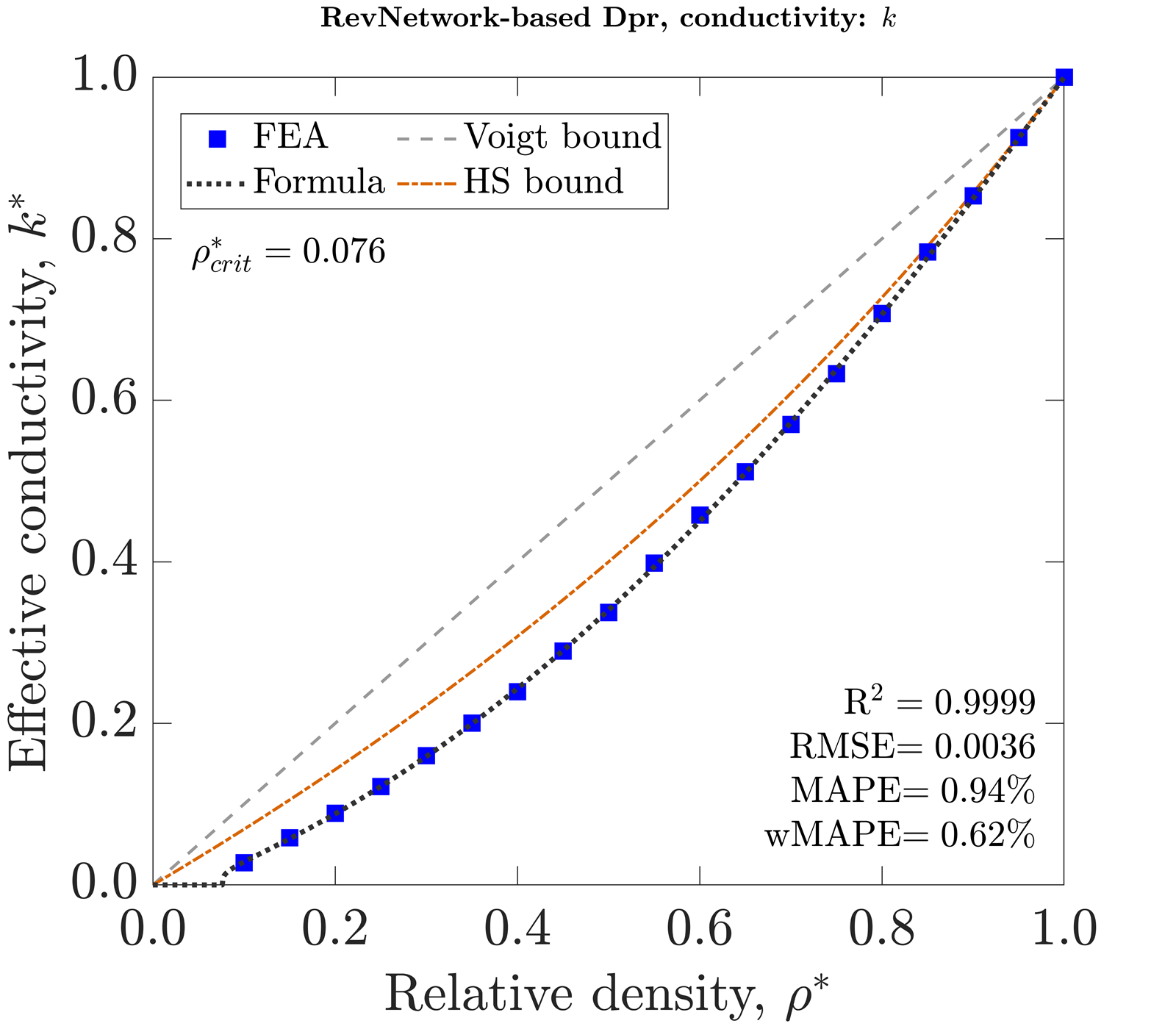} \\
    \appxlab{(25) P2-DG}
      & \includegraphics[trim=0.1cm 0.1cm 1.1cm 0.8cm, clip=true, width=0.155\linewidth]{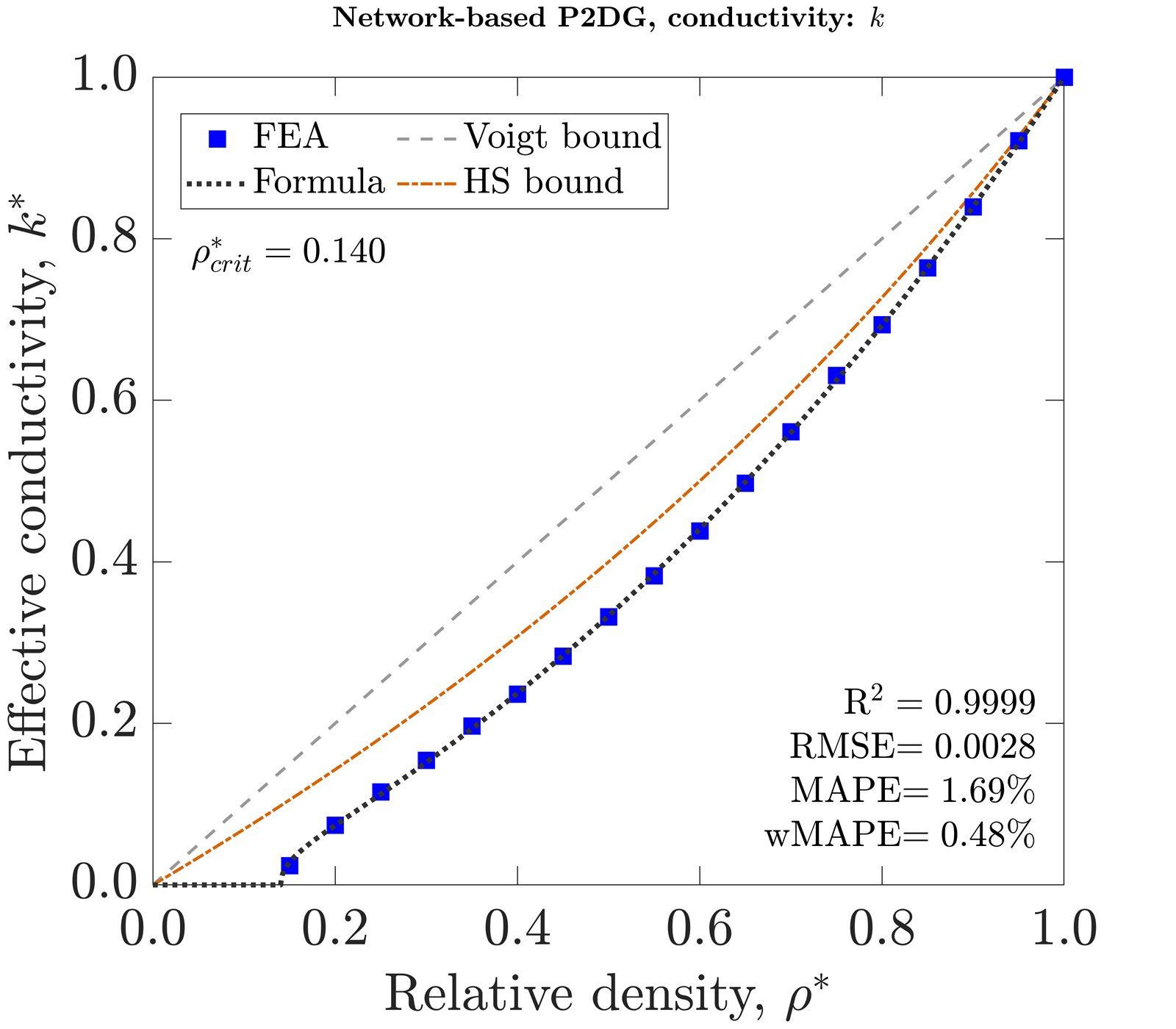}
      & \includegraphics[trim=0.1cm 0.1cm 1.1cm 0.8cm, clip=true, width=0.155\linewidth]{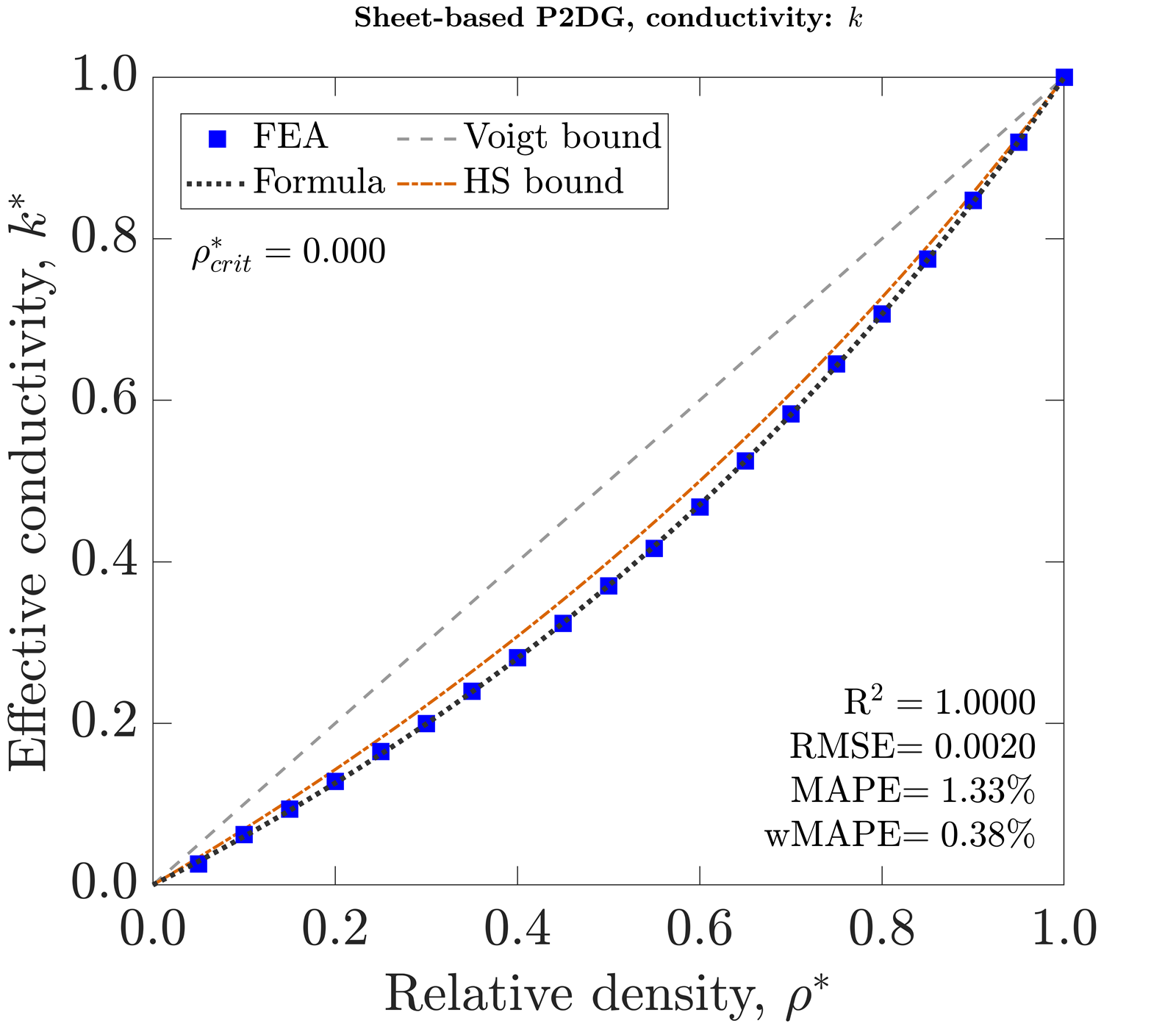}
      & \includegraphics[trim=0.1cm 0.1cm 1.1cm 0.8cm, clip=true, width=0.155\linewidth]{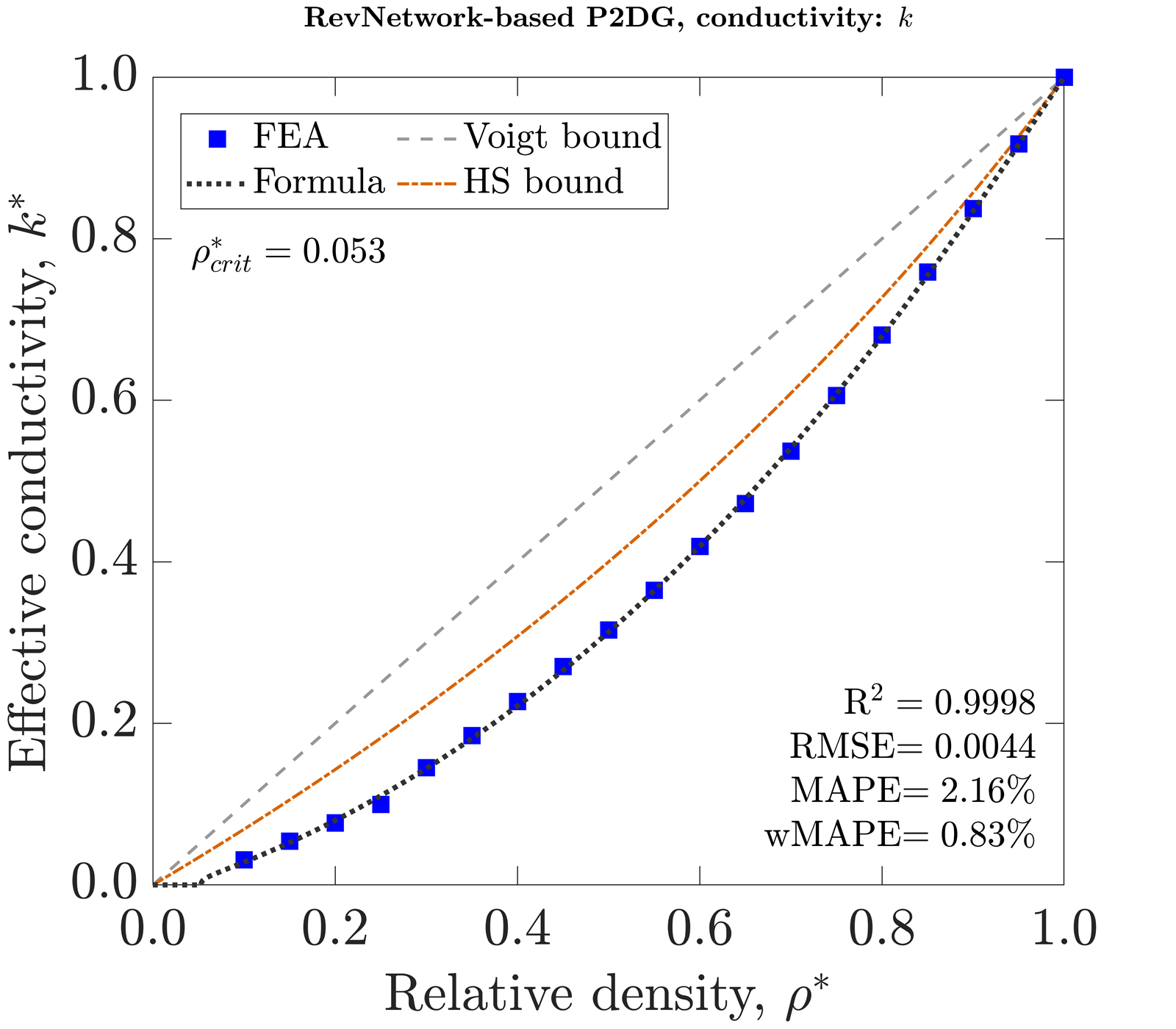} & \appxlab{(26) W$_z$I--W$_{xx}$}
      & \includegraphics[trim=0.1cm 0.1cm 1.1cm 0.8cm, clip=true, width=0.155\linewidth]{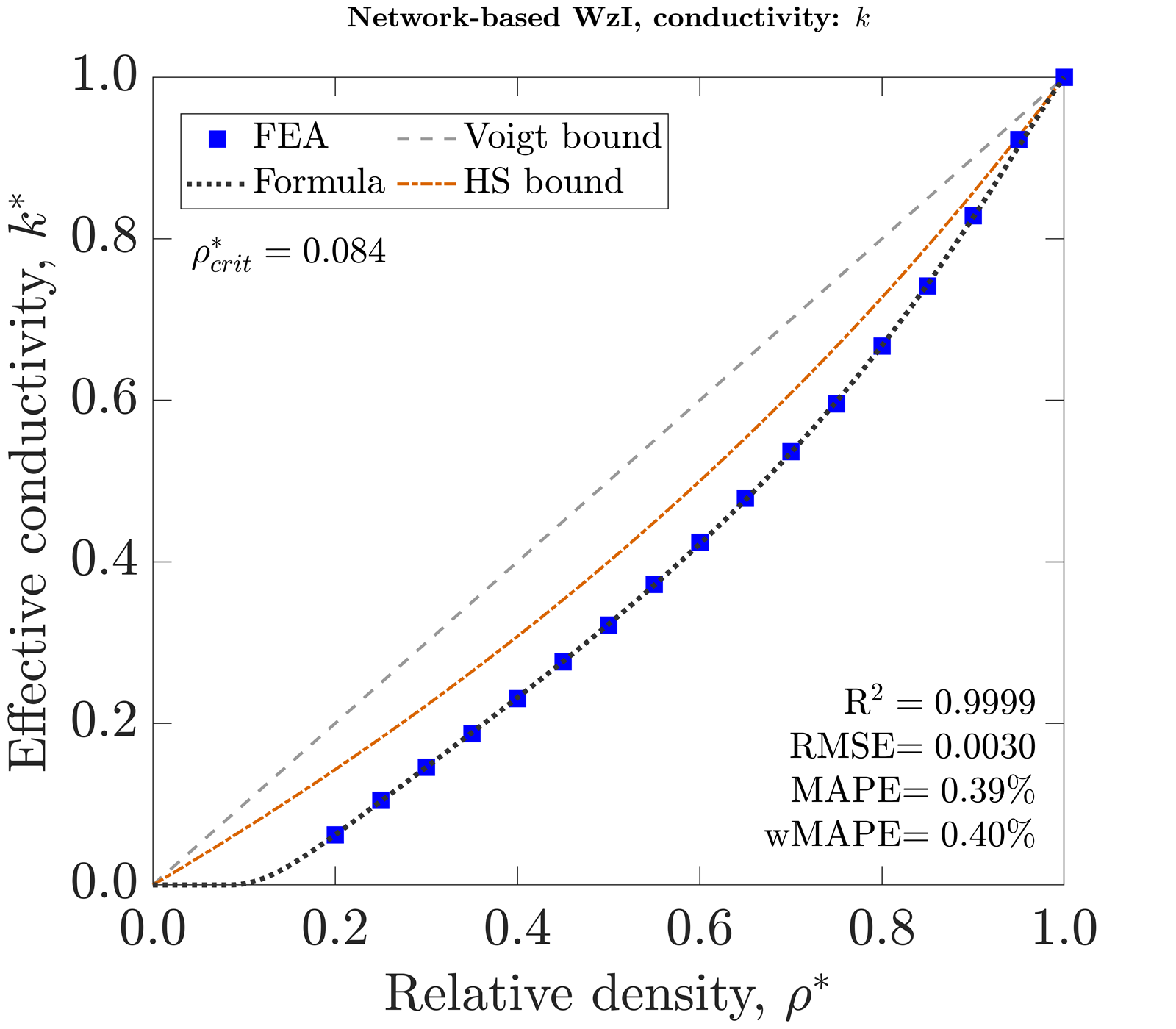}
      & \includegraphics[trim=0.1cm 0.1cm 1.1cm 0.8cm, clip=true, width=0.155\linewidth]{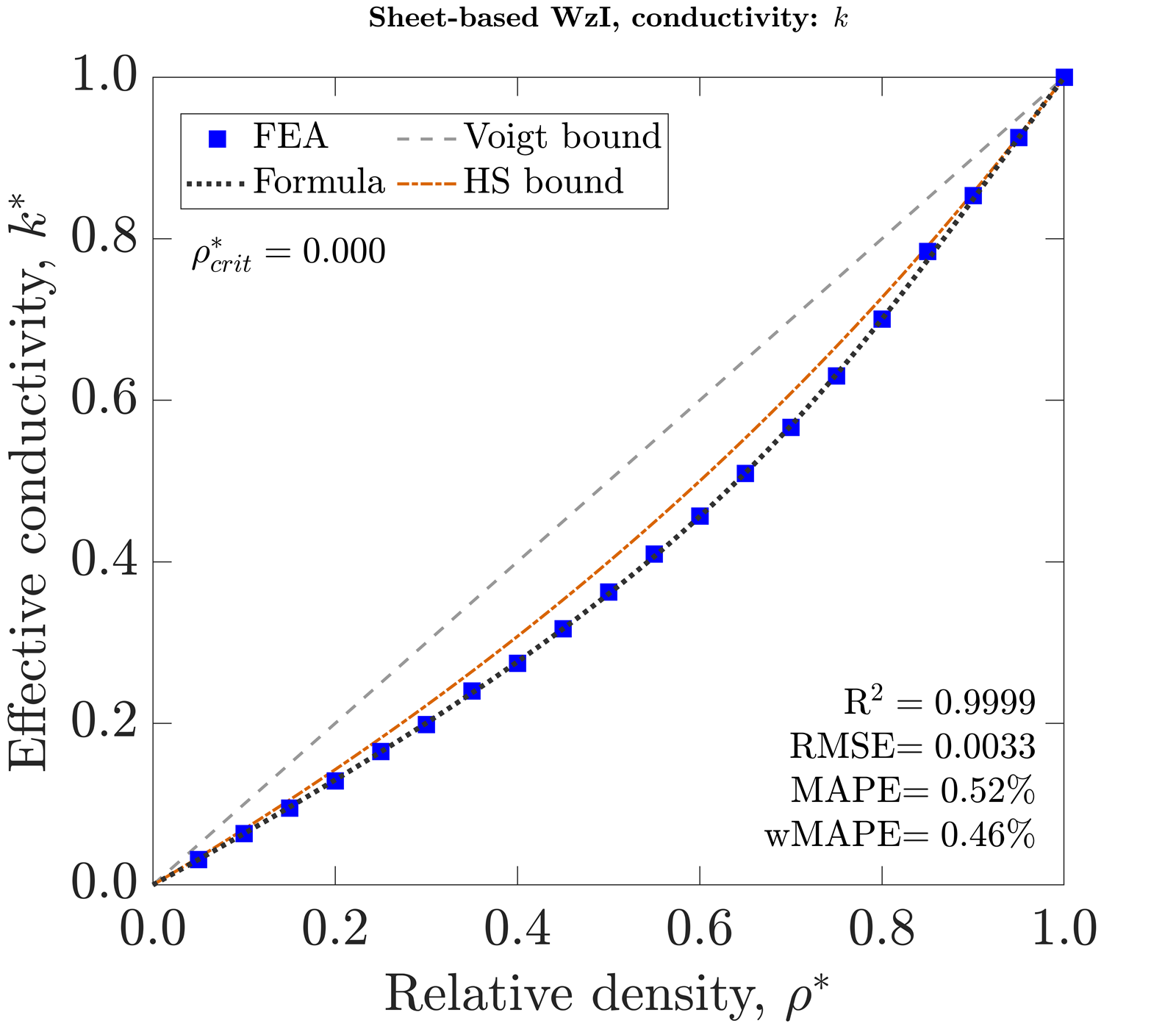}
      & \includegraphics[trim=0.1cm 0.1cm 1.1cm 0.8cm, clip=true, width=0.155\linewidth]{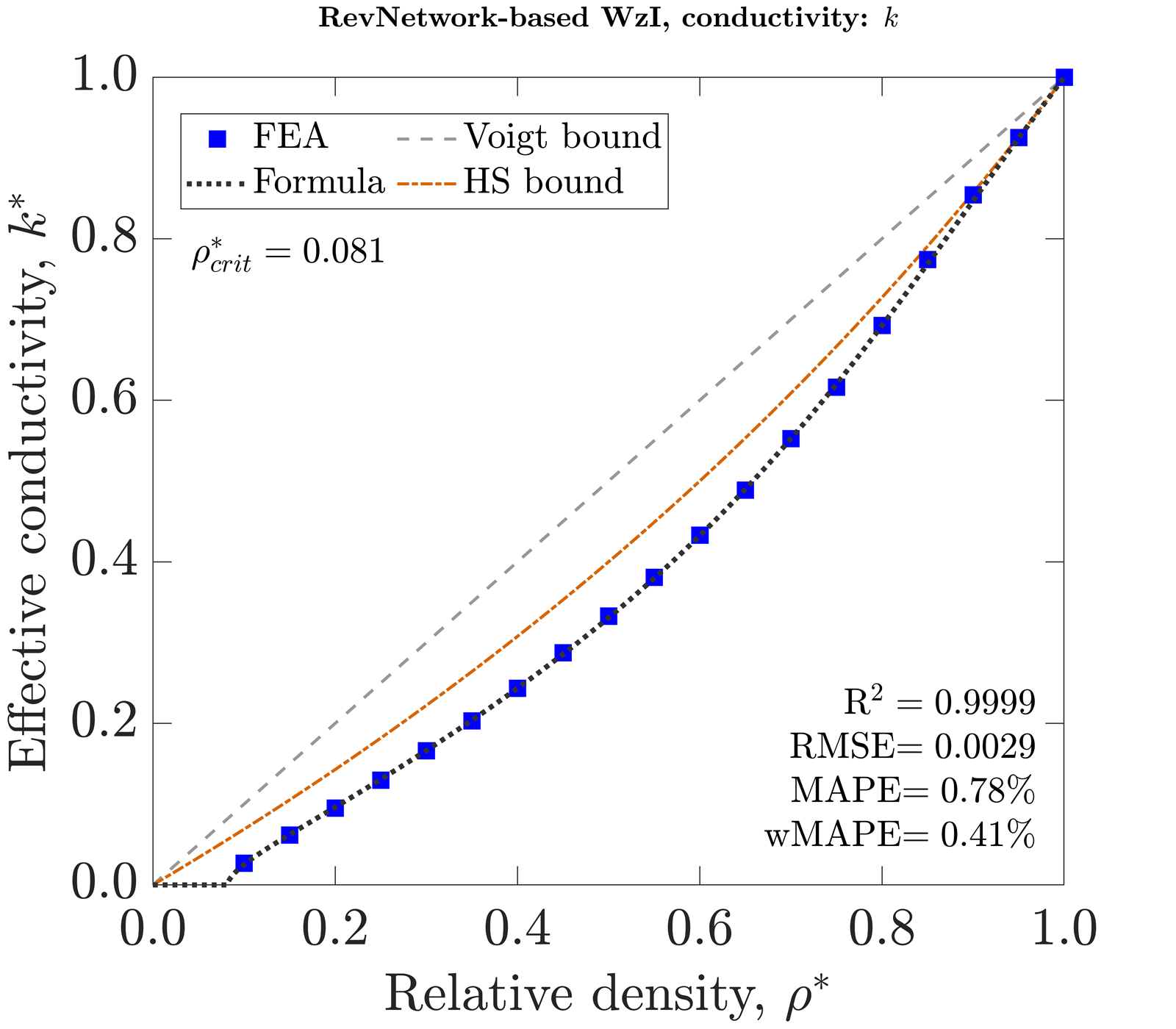} \\
    \end{tabular}
    \caption{Normalized effective conductivity $k^*$ versus relative density $\rho^*$ of the Network (left), Sheet (centre) and Reverse-network (right) lattices of TPMS types 21--26: FEA results of Step 1 (markers), formula of Step 2 (\Cref{eq: k*}, dotted lines) and the Voigt and HS upper bounds. FEA points below $\rho^*_{crit}$, where $k^* = 0$, are not shown.}
    \label{fig:appx_homo_4}
\end{figure}
\end{landscape}
\clearpage

\end{appendix}

\bibliographystyle{elsarticle-num-names}
\bibliography{references}

\end{document}

%% file: supports/initialize_command.tex
\usepackage{lineno}
\usepackage{xspace}
\usepackage{times}
\usepackage{enumitem}
\usepackage{amsfonts,amsmath,amssymb,amsthm,amsopn}
\usepackage[dvipsnames]{xcolor}
\usepackage{bm}
\usepackage{bigints}
\usepackage{graphicx,graphics,color}
\usepackage{epsfig}
\usepackage{caption,subcaption}
\usepackage[section]{placeins}
\usepackage{array}
\usepackage{booktabs}
\usepackage{multirow}
\usepackage{longtable}
\usepackage{threeparttable}
\usepackage{dcolumn}
\newcolumntype{d}[1]{D{.}{.}{#1}}
\usepackage{hyperref}
\usepackage{natbib}
\usepackage[capitalise,sort&compress]{cleveref}
\usepackage{xurl}
\usepackage[toc]{appendix}
\usepackage{appendix}

\newcolumntype{M}[1]{>{\centering\arraybackslash}m{#1}}

\crefname{figure}{Fig.}{Figs.}
\crefname{table}{Table}{Tables}
\crefname{equation}{Eq.}{Eqs.}
\crefname{section}{Section}{Sections}
\crefname{subsection}{Subsection}{Subsections}
\crefname{chapter}{Chapter}{Chapters}
\crefname{appendix}{}{}


